%% file: main.tex
\documentclass[aps,prx,reprint,superscriptaddress,amsmath,amssymb,floatfix]{revtex4-2}

\usepackage[T1]{fontenc}
\usepackage{graphicx}
\usepackage{bm}
\usepackage{amsthm}
\usepackage{booktabs}
\usepackage{xcolor}
\usepackage{hyperref}
\hypersetup{
  colorlinks=true,
  linkcolor=blue!55!black,
  citecolor=blue!55!black,
  urlcolor=blue!55!black
}

\newtheorem{theorem}{Theorem}

\newcommand{\E}{\mathbb{E}}
\newcommand{\pr}{\mathbb{P}}
\newcommand{\F}{\mathbb{F}_2}

\newcommand{\SMlocation}{accompanying this preprint}

\begin{document}

\title{Percolation and the Communication Cost of Recovering a\texorpdfstring{\\}{} Monitored Surface-Code Qubit}

\author{Ming-Rui Li}
\email{ml0153@princeton.edu}
\affiliation{Princeton Quantum Initiative, Princeton University, Princeton, New Jersey 08544, USA}
\affiliation{Chen-Ning Yang Institute for Advanced Study (YIAS), Tsinghua University, Beijing 100084, China}

\author{Shi-Xin Zhang}
\affiliation{Institute of Physics, Chinese Academy of Sciences, Beijing 100190, China}

\author{Shuo Liu}
\email{sl6097@princeton.edu}
\affiliation{Department of Physics, Princeton University, Princeton, New Jersey 08544, USA}

\date{December 2026}

\begin{abstract}
With perfect readout, measuring more qubits can reduce the classical communication needed to recover a Bell pair. We study a planar surface code entangled with a reference qubit. Alice receives the outcomes of one round of random destructive $X$ measurements at publicly known locations, and Bob retains the unmeasured qubits. We assume independent noise for which the full record permits reliable phase decoding but Bob's qubits alone do not. Bob's mean success probability for spin decoding sets a ceiling on the Bell fidelity. For any fixed target $F_*>1/2$ that stays a constant margin below this ceiling, we prove that the minimum worst-case cost is $\Theta(n\ln(2+n))$ bits with or without feedback, where $n$ is the effective span of the code. As the measurement rate $1/2-\zeta$ approaches percolation, frustration across multiple length scales suppresses Bob's unassisted phase-noise tolerance to $\Theta(\zeta/\ln(1/\zeta))$. With perfect readout, however, one parity bit conveys the exact relative sign across a long measured path. On an unrotated square of code distance $H$, these paths reduce $n$ from order $H$ at fixed subcritical rates in this regime to unity at percolation. In the absence of spin flips, the cost for any fixed $1/2<F_*<3/4$ then drops from $\Theta(H\ln H)$ bits to $\Theta(1)$. Yet the same paths destroy entanglement when they connect the logical-$X$ boundaries, so increasing the measurement rate can reverse the preferred orientation of a rectangular patch.
\end{abstract}

\maketitle

\section{Introduction}\label{sec:intro}

Measurements on a quantum memory can destroy the entanglement between a logical qubit and a reference qubit. Even when this entanglement survives, the ability of a decoder to recover the encoded information depends on how much of the classical measurement record is available~\cite{Wang2026Access,Jian2021QuantumError}. Two limiting cases have been extensively studied. At one extreme, discarding the outcomes of destructive measurements at known locations leaves erasures~\cite{Stace2009,Stace2010,Barrett2010,Ohzeki2012,Fujii2012}, connecting the recovery of encoded information to mixed-state topological order~\cite{Fan2024,Bao2026,Sang2024,LeeJianXu2023} and subsystem information capacity~\cite{Chen2025SIC}. At the other extreme, retaining the full measurement record reveals entanglement and purification transitions in monitored dynamics~\cite{Li2018,Skinner2019,Li2019,Choi2020,Gullans2020,Gullans2020Probes} and the sensitivity of these transitions to quantum noise~\cite{Liu2024Info,Liu2024Noise,Liu2026Noisy}. In monitored topological codes, full measurement records govern trajectory recoverability and information localization~\cite{Watanabe2026,Lee2026,Mackeprang2026}, as well as measurement-induced teleportation and weak-monitoring transitions~\cite{Eckstein2024,Eckstein2025,Botzung2025,Putz2025}.

The intermediate regime, in which the decoder accesses the measurement record only through limited classical communication, remains less well understood. The cost of classical communication is relevant to environment-assisted error correction~\cite{Gregoratti2003,Winter2005,Hayden2005}, entanglement distillation~\cite{AmbainisYang2004,Buscemi2013}, classical data compression with quantum side information~\cite{DevetakWinter2003,Renes2012,Hsieh2015}, and modular quantum architectures, including distributed decoding~\cite{FowlerProcessing2012,Delfosse2020Hier,Das2022,Skoric2023,Tan2023,Smith2023,Meister2024,My2026,Papanikolaou2026,Tang2026} and lattice surgery~\cite{Litinski2019,Hillmann2026}. In independent work on modular surface codes, Refs.~\cite{ScavinoAlfaro2026,ScavinoAlfaroBoundary2026} investigated the communication cost of decoding a logical sign across a fixed interface. For random measurements throughout the bulk, the minimum classical communication required to recover encoded quantum information at a given fidelity and its scaling with code distance remain open questions.

\begin{figure*}[t]
  \centering
  \includegraphics[width=\textwidth]{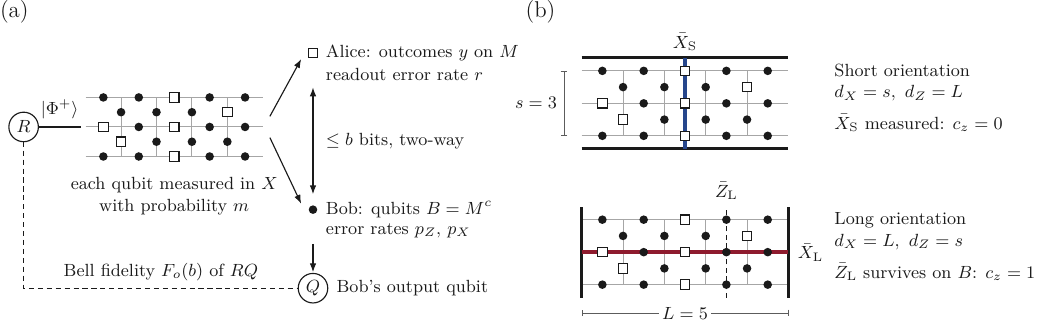}
  \caption{Split measurement record and the effect of boundary orientation.
  (a)~Both observers know which qubits were measured. Alice receives the outcomes on the measured set $M$ (open squares) with readout error rate $r$. Bob retains the remaining qubits $B=M^c$ (filled circles), subject to phase and spin flips at rates $p_Z$ and $p_X$, respectively. After at most $b$ bits of two-way communication, Bob outputs a qubit $Q$ whose Bell fidelity with the reference $R$ measures recovery.
  (b)~Thick bars mark the logical-$X$ boundaries of a patch with side lengths $s=3$ and $L=5$. Colored lines mark logical $\bar X$ strings (blue for the short orientation and red for the long orientation), and the dashed line marks a logical $\bar Z$ string. Here $c_z=1$ when a logical $\bar Z$ has a representative supported entirely on $B$ and $c_z=0$ otherwise. In the top patch (short orientation), the measured column implements a logical $\bar X$ measurement and destroys the entanglement with $R$. In the bottom patch (long orientation), the same layout leaves a logical $\bar Z$ on $B$ ($c_z=1$), so no logical $\bar X$ lies entirely on $M$, while the measured column blocks any logical $\bar X$ from lying entirely on $B$. Every logical $\bar X$ representative, such as the red string, must therefore intersect both $M$ and $B$, so recovering the logical phase requires information from both observers.}
  \label{fig:model}
\end{figure*}

To address these questions, we study a planar surface code~\cite{Kitaev2003,BravyiKitaev1998,Dennis2002,Fowler2012} whose logical qubit shares a Bell pair with an isolated reference qubit $R$. Each data qubit is independently measured destructively in the $X$ basis with probability $0<m\le 1/2$, and both Alice and Bob know the resulting measured set $M$ [Fig.~\ref{fig:model}(a)]. Alice receives the measurement outcomes with readout error rate $r$, while Bob retains the remaining qubits, subject to phase- and spin-flip rates $p_Z$ and $p_X$, respectively. Together, Alice and Bob hold the \emph{full record}. After exchanging at most $b$ classical bits with Alice, Bob outputs a qubit $Q$. We quantify recovery by the Bell fidelity of the joint state of $R$ and $Q$ with respect to the original Bell state. We focus on the communication-assisted regime (Phase~I), in which the full record allows reliable decoding of the logical phase, whereas Bob's retained qubits alone do not.

Recovering the Bell pair requires restoring both spin and phase correlations. Under independent noise, we show that the optimal Bell fidelity for each measurement layout factorizes into the optimal success probabilities of spin and phase recovery [Sec.~\ref{sec:model_css}, Eq.~\eqref{eq:css_factor}]. Bob decodes the spin correlation using his retained qubits alone, and this spin-recovery probability sets an upper bound on the achievable Bell fidelity, called the \emph{spin ceiling}, whose average over layouts defines the \emph{mean spin ceiling} $S$. Classical communication can improve only phase recovery. Although specifying a logical phase correction takes just one bit, inferring that correction from the information distributed between Alice and Bob can require far more communication~\cite{KornerMarton1979,Kushilevitz1997,Mossel2004,Braverman2014,Yu2022,Sawettamalya2025,Sherstov2026}.

At fixed measurement and error rates in Phase~I, with $0<p_Z<1/2$ and $(m,r)\neq(1/2,0)$, we find that reaching any fixed target Bell fidelity $F_*>1/2$ at a fixed margin below $S$ requires $\Theta(H\ln H)$ classical bits, whether one-way or two-way [Theorem~\ref{thm:scaling}, Eq.~\eqref{eq:dlogd}]. Here, $H=d_X$ is the minimum weight of a logical-$X$ operator, and the result holds for transverse widths $W=d_Z$ satisfying $C\ln H \le W \le e^{aH}$ for sufficiently large $C$ and small $a>0$. This logarithmic overhead originates from the random measurement geometry, which hides $\Theta(H)$ independent signs from each observer individually. Because the logical phase equals the product of these signs, small uncertainties compound across the code; keeping the product bias nonzero therefore demands increasingly accurate information per sign, producing the $\ln H$ factor. Alice matches this scaling using one-way communication by sending her measurement outcomes in a boundary strip of width $O(\ln H)$.

As the measurement rate $m$ approaches the percolation threshold from below, Bob's phase-noise tolerance without Alice's outcomes vanishes as $\Theta(\zeta/\ln(1/\zeta))$, faster than linearly in $\zeta=1/2-m$ [Theorem~\ref{thm:boundaries}, Eq.~\eqref{eq:near_crit}]. This logarithmic correction originates from frustration at two-bond bottlenecks across multiple length scales. At such a bottleneck, a single hidden phase flip leaves the relative sign between two regions completely undetermined.

Counterintuitively, with perfect readout ($r=0$), measuring more qubits can reduce the communication required for recovery. A single classical bit from Alice conveys the exact relative sign between the endpoints of a fully measured path. Near percolation, these paths bridge increasingly large distances, lowering the number of signs whose uncertainties accumulate across the code. This observation leads to a unified communication law: for a fixed target $F_*>1/2$ at a fixed margin below $S$, the optimal communication cost scales as $\Theta(n\ln(2+n))$ bits, where $n$ is the effective span of the code. At fixed parameters away from $(m,r)=(1/2,0)$, $n$ grows proportionally to $H$. Near percolation with perfect readout and a fixed phase-flip rate $0<p_Z<1/2$, however, the effective span on unrotated rectangles with $H$ between $W$ and a fixed power of $W$ shrinks to $n=H/\min\{W,L_{\rm perc}\}$, where $L_{\rm perc}$ is the percolation crossing scale [Theorem~\ref{thm:critical_cost}, Eq.~\eqref{eq:critical_cost}]. At criticality, an unrotated square code with $p_X=0$ can therefore reach any fixed Bell fidelity between $1/2$ and $3/4$ using a bounded number of classical bits as the code distance diverges (Sec.~\ref{sec:critical_r0}). Even reaching $F_*=3/4-1/H$ requires only $\Theta((\ln H)^{3/2})$ bits, with or without feedback.

This communication advantage comes at a price. The same measured paths that aid phase recovery destroy the encoded entanglement upon spanning the code [Fig.~\ref{fig:model}(b)]. On an elongated patch, a shorter logical-$X$ distance reduces the communication required for phase recovery but also increases the risk of measurement-induced collapse. Exchanging rough and smooth boundaries therefore introduces a trade-off between communication cost and entanglement protection. Under a fixed communication budget with perfect readout, increasing the measurement rate can thus reverse the preferred boundary orientation [Sec.~\ref{sec:measurement_reversal}, Eq.~\eqref{eq:three_regimes}].

The remainder of this paper is organized as follows. Section~\ref{sec:model} introduces the physical model and identifies the information required for recovery. Section~\ref{sec:scaling} establishes the communication law at fixed parameters and explains the origin of the logarithmic overhead. Section~\ref{sec:phases} examines how proximity to percolation changes both the phase boundaries and the communication cost. Section~\ref{sec:orientation} explores the consequences for boundary orientation and fidelity reversals, from large patches to finite quantum memories. We conclude in Sec.~\ref{sec:discussion} with a discussion of broader implications and open questions. Further details are provided in the Supplemental Material~\cite{SuppMat}.


\section{Model and decoding framework}\label{sec:model}

\subsection{Split measurement record and recovery cost}\label{sec:model_setup}

We treat both unrotated and rotated planar surface codes on a rectangle of logical distances $H = d_X \ge 2$ and $W = d_Z \ge 2$. An unrotated patch contains $N = HW + (H-1)(W-1)$ data qubits, whereas a rotated checkerboard patch~\cite{Bombin2007,Horsman2012,Tomita2014} contains $N = HW$ data qubits (SM Sec.~S1.2 and Fig.~S1). Unless stated otherwise, our results hold on both lattices and for both checkerboard parities. Exchanging rough and smooth boundaries on a fixed $s\times L$ patch ($s\le L$) gives two orientations on the same $N$ data qubits, named by which side $\bar X$ spans [Fig.~\ref{fig:model}(b)]. The \emph{short} orientation ($\mathrm{S}$) has $(H,W)=(d_X,d_Z)=(s,L)$, whereas the \emph{long} orientation ($\mathrm{L}$) has $(H,W)=(d_X,d_Z)=(L,s)$; in both cases, $H$ always denotes $d_X$ even when $\bar X$ runs horizontally in the figure.

For a given surface code, an isolated noiseless reference qubit $R$ initially shares the Bell state $|\Phi^+\rangle = (|0\bar{0}\rangle + |1\bar{1}\rangle)/\sqrt{2}$ with the logical qubit [Fig.~\ref{fig:model}(a)]. Each data qubit enters the public measurement layout $M$ independently with probability $0<m\le 1/2$ and is measured destructively in the $X$ basis. Both observers know $M$ in advance, for example from a shared schedule. The upper limit $m=1/2$ is the self-dual percolation point of the measured set. Alice receives the outcomes $y\in\F^{|M|}$, subject to independent readout flips at rate $0\le r<1/2$. Bob retains the complementary qubits $B = M^c$, subject to independent Pauli-$Z$ (phase) flips at rate $p_Z\in(0, 1/2)$ and Pauli-$X$ (spin) flips at rate $p_X\in[0, 1/2)$.

After the measurements, Bob aims to recover the encoded information by exchanging at most $b$ classical bits with Alice. Alice may send individual outcomes or more general functions of her measurement record. Bob may use his retained qubits and Alice's previous messages to decide what information to request next. Between messages, he may apply arbitrary local quantum instruments on $B$. We represent such a protocol $\Pi$ by a binary tree of depth at most $b$. Each internal node corresponds to one transmitted bit, with the sender determined by the public layout $M$ and the preceding transcript. The budget counts bits in both directions on every branch, so $b$ bounds the worst-case communication. Local computation and private randomness are unrestricted, whereas neither pre-shared entanglement nor postselection is allowed.

Bob's goal is to restore the original Bell pair between the reference $R$ and an output qubit $Q$. For a given layout $M$, let $\rho_{RQ}(\Pi,M)$ be the joint state of $R$ and $Q$ after recovery, averaged over measurement outcomes, noise, and protocol outcomes. The optimal layout-averaged Bell fidelity is
\begin{equation}
  F_o(b) := \sup_{\Pi:\,\text{depth}\le b} \E_M\bigl[\langle\Phi^+|\rho_{RQ}(\Pi, M)|\Phi^+\rangle\bigr], \label{eq:F_def}
\end{equation}
where $o\in\{\mathrm{S},\mathrm{L}\}$ labels the orientation. We write $F_o^{\to}(b)$ for one-way communication from Alice to Bob and $F_o^{\leftrightarrow}(b)$ for unrestricted two-way (interactive) communication, allowing feedback from Bob to Alice. For a fixed layout $M$, we denote the corresponding optimum by $F_{o,M}(b)$ and suppress $o$ when only one orientation is considered. Because $M$ is public, Alice and Bob can optimize the protocol separately for each layout, so $F_o(b)=\E_M[F_{o,M}(b)]$. We write $c_z=1$ if a logical $\bar Z$ has a representative supported entirely on $B$ and $c_z=0$ otherwise [Fig.~\ref{fig:model}(b)]. Layouts with $c_z=0$ destroy the entanglement with $R$~\cite{BravyiTerhal2009} and still enter the average in Eq.~\eqref{eq:F_def}.

At a fixed budget $b$, we compare $F_{\mathrm S}(b)$ and $F_{\mathrm L}(b)$. At a fixed target fidelity $F_*\in(1/2,1)$, we instead compare the minimum communication costs
\begin{equation}
 C_o(F_*)=\min\{b\in\mathbb Z_{\ge 0}:F_o(b)\ge F_*\},
 \label{eq:cost_def}
\end{equation}
setting $C_o(F_*)=\infty$ if even the full record is insufficient. Replacing $F_o(b)$ by $F_o^{\to}(b)$ or $F_o^{\leftrightarrow}(b)$ in Eq.~\eqref{eq:cost_def} defines the one-way and interactive costs $C_o^{\to}(F_*)$ and $C_o^{\leftrightarrow}(F_*)$. Alice can send her entire record in $|M|\le N$ bits, so $F_o(N)$ is the full-record fidelity.

\subsection{Factorization of spin and phase recovery}\label{sec:model_css}

Under the independent noise model of Sec.~\ref{sec:model_setup}, the optimal Bell fidelity at a fixed layout $M$ factors into the optimal spin- and phase-recovery probabilities. Only phase recovery can benefit from communication, as shown in Fig.~\ref{fig:model}(b).

A spin flip on $Q$ reverses the $Z_R Z_Q$ correlation of $|\Phi^+\rangle$. In the lower patch of Fig.~\ref{fig:model}(b), the dashed $\bar Z$ string lies entirely on $B$. Bob infers the parity of spin flips along this string from the $Z$ checks supported entirely on $B$, treating $M$ as erased. The optimal success probability sets the \emph{spin ceiling} $S_M$. In the upper patch, the measured column implements a logical $\bar X$ measurement, so no $\bar Z$ survives on $B$ and $S_M=1/2$. Without spin flips, geometry alone determines both $S_M$ and the layout average, the \emph{mean spin ceiling} $S=\E_M[S_M]$,
\begin{equation}
  S_M=\frac{1+c_z}{2},\qquad S=\frac{1+\pr(c_z=1)}{2}
  \quad (p_X=0).
  \label{eq:spin_geometry}
\end{equation}

A phase flip on $Q$ reverses the $X_R X_Q$ correlation. Consider the red $\bar X$ string $x$ in the lower patch of Fig.~\ref{fig:model}(b). The parity of the ideal outcomes on $x\cap M$ sets the sign of the correlation between $X_R$ and the remaining string on $x\cap B$. Each phase flip on $x\cap B$ reverses this sign. If the locations of all readout and phase flips were known (including the noiseless case $r=p_Z=0$), Alice could send her corrected parity on $x\cap M$ in one bit, allowing Bob to recover the phase exactly (SM Sec.~S1.3). On surviving layouts, unknown phase flips on $B$ ($0<p_Z<1/2$) preclude exact phase recovery even with the full record at $r=0$. A single parity bit can still suffice for lower Bell-fidelity targets (Sec.~\ref{sec:critical_r0}). A diverging communication cost thus requires both a split record that Bob cannot decode alone (otherwise zero bits suffice) and hidden flips (otherwise one bit suffices); away from critical perfect readout, this combination drives the $\Theta(H\ln H)$ law of Sec.~\ref{sec:scaling}.

To quantify phase recovery, consider a classical split-parity game. Draw $u\in\F^N$ uniformly among binary strings with even parity on every $X$ check. All logical-$X$ strings $x$ have the same parity $x\cdot u$, because any two representatives differ by a product of $X$ checks. Alice receives $Y_A$ and Bob receives $Y_B$, and the target bit is $T$:
\begin{equation}
  Y_A=u_M\oplus e_M,\quad Y_B=u_B\oplus e_B,\quad T=x\cdot u\in\F.
  \label{eq:sign_game}
\end{equation}
Here $e_M$ marks readout flips on $M$ and $e_B$ marks phase flips on $B$. Let $P_M(b)$ be Bob's maximum probability of estimating $T$ correctly from $Y_B$ and at most $b$ bits of communication with Alice. Bob can achieve this same phase-recovery accuracy without measuring the logical qubit, using retained-check syndrome measurements~\cite{Fletcher2008} that preserve any surviving logical subspace.

The exact factorization is
\begin{equation}
  F_M(b)=S_M P_M(b),\qquad F(b)=\E_M\bigl[S_M P_M(b)\bigr].
  \label{eq:css_factor}
\end{equation}
Equation~\eqref{eq:css_factor} holds separately for one-way and interactive communication, even when Bob applies arbitrary local quantum operations (SM Theorem~S1.1, see also the full-record factorization in Corollary~1 of Ref.~\cite{Wang2026Access}). On a surviving layout, fixing Bob's syndromes leaves a mixture of four Bell states. For each transcript, the recovery fidelity is a convex combination of their posterior probabilities [SM Eq.~(S8)]. Correcting the most likely logical Pauli error attains the largest of these probabilities. Under independent noise, the posterior factorizes, and only its phase component depends on the transcript. On collapsed layouts ($c_z=0$), communication can improve $F_M(b)=P_M(b)/2$ but cannot restore entanglement. Since both factors depend on $M$, the mean fidelity need not equal the product of $S$ and $P(b)=\E_M[P_M(b)]$ (see the 18-qubit example in SM Sec.~S10.4). Because both $S_M$ and $P_M(b)$ lie in $[1/2,1]$ on every layout,
\begin{equation}
 \begin{aligned}
 \tfrac12 S&\le F(b)\le\min\{S,P(b)\},\\
 \tfrac12[1-P(b)]&\le S-F(b)\le 1-P(b).
 \end{aligned}
 \label{eq:bell_bounds}
\end{equation}
On any layout, random guessing of both correlations gives $F_M=1/4$, whereas recovering only one correlation reaches at most the separable-state limit $F_M=1/2$. Surpassing $F_*=1/2$ therefore certifies nontrivial recovery of both spin and phase correlations, while Eq.~\eqref{eq:bell_bounds} shows that the phase error $1-P(b)$ governs how closely Bob can approach the mean spin ceiling $S$.

\subsection{Ising mapping and decoding phases}\label{sec:criteria}

To determine when Bob's retained qubits alone fail to decode the phase yet the full record succeeds (Phase~I), we map the classical phase game in Eq.~\eqref{eq:sign_game} onto the two-dimensional random-bond Ising model (RBIM) on the Nishimori line~\cite{Dennis2002,Nishimori1981,Nishimori2001,Merz2002,Wang2003,Honecker2001,Ohzeki2009,Chubb2021,Wan2026Nishimori}. Identifying each data qubit with a dual edge (bond) $e=\langle v,v'\rangle$ turns $M$ and $B$ into measured and retained bonds. Because every $X$ check imposes even parity around an elementary dual plaquette, the ideal outcome signs can be written as $(-1)^{u_e}=\sigma_v\sigma_{v'}$ with Ising spins $\sigma_v\in\{\pm 1\}$. Pinning the bottom boundary to $\sigma_{\rm bot}=+1$ fixes the global sign, and interior spins cancel along any logical-$X$ path $x$ between the two boundaries:
\[
  \tau := (-1)^T = \prod_{e\in x}(-1)^{u_e} = \sigma_{\rm bot}\sigma_{\rm top} = \sigma_{\rm top}.
\]
Phase decoding therefore asks for the relative orientation of the two boundary spins~\cite{Bravyi2014,Yang2026Boundary}.

On each observed bond $e=\langle v,v'\rangle$, the corresponding bit $Y_e$ of $Y_A$ ($e\in M$) or $Y_B$ ($e\in B$) gives a noisy observation $\xi_e=(-1)^{Y_e}\in\{\pm 1\}$ of the ideal spin product $\sigma_v\sigma_{v'}$, flipped with probability $p=r$ on $M$ and $p=p_Z$ on $B$. Each noisy bond ($p>0$) enters the posterior with Nishimori weight $\exp(K_e\xi_e\sigma_v\sigma_{v'})$, where $K_e=\tfrac12\ln[(1-p)/p]$ sets the coupling strength and $\xi_e$ sets the random bond sign; at perfect readout ($r=0$), each observed measured bond instead imposes the hard constraint $\sigma_v\sigma_{v'}=\xi_e$, while unobserved bonds are omitted. Summing these weights over spin configurations with $\sigma_{\rm bot}=+1$, $\sigma_{\rm top}=\pm 1$, and all exact constraints satisfied defines two boundary partition functions $Z_\pm$, which obey $Z_++Z_->0$ because the true configuration satisfies every constraint. The posterior mean of $\tau$ is
\begin{equation}
  D(M,\text{data}) := \E[\tau\mid M,\text{data}] = \frac{Z_+ - Z_-}{Z_+ + Z_-},
  \label{eq:D_rbim}
\end{equation}
and the optimal decoder chooses the sign of $D$. This decoder succeeds with probability $P=(1+\beta)/2$, where $\beta=\E|D|$ is the mean bias averaged over $M$ and the observations.

Physically, Bob's record $Y_B$ leaves holes at $M$ in the Ising lattice, whereas Alice's record $Y_A$ supplies noisy or exact observations of those missing bond products for the same spin configuration. Equivalently, any noisy report of error rate $p$ can be generated by revealing the exact bond sign with probability $1-2p$ and outputting an independent fair sign otherwise. In this \emph{exact-bond representation}, a bond is an exact retained bond for Bob with probability $qv$, where $q=1-m$ and $v=1-2p_Z$. Whenever $qv<1/2$, Bob's exact bonds lie below the bond-percolation threshold, so long-range connections across his punctured lattice decay exponentially~\cite{Kesten1980,DuminilCopin2015}.

To classify bulk behavior without partial communication, we consider the three fixed observation channels $i\in\{\mathrm{Alice},\mathrm{Bob},\mathrm{full}\}$ (reports on $M$, $B$, or both) and define bulk disorder and order by
\[
\begin{aligned}
  \mathcal D_i:\quad &\beta_i = O\bigl((1+W)e^{-aH}\bigr),\\
  \mathcal O_i:\quad &1 - P_i = O\bigl((1+H)e^{-cW}\bigr),
\end{aligned}
\]
with size-independent constants $a,c>0$. In the disordered regime $\mathcal D_i$, the boundary spins lose memory of each other as $H$ grows at fixed aspect ratio, whereas in the ordered regime $\mathcal O_i$, increasing the transverse width $W$ exponentially suppresses phase-decoding errors. Equivalent finite-box tests certify both criteria on either lattice (SM Secs.~S2.2 and S3.1). Bob's unassisted spin decoder corrects $X$ flips at rate $p_X$ on $B$ and treats $M$ as erased. This problem maps onto the Bob-only RBIM on the transposed lattice, with $H$ and $W$ exchanged. This yields the spin-order criterion $\mathcal O_X$: $1-S = O((1+W)e^{-c_X H})$ for some size-independent $c_X>0$. The two logical distances therefore play asymmetric roles: $H=d_X$ protects the spin correlation while setting the distance across which phase information must travel, whereas $W=d_Z$ provides the transverse redundancy that protects the phase correlation.

Away from possible critical regions, these criteria divide the parameter space into three phases. In Phase~0 ($\mathcal O_{\rm Bob}$), Bob's punctured lattice is already ordered, so zero communication suffices to approach the mean spin ceiling $S$ once $W/\ln H$ is sufficiently large. In Phase~II ($\mathcal D_{\rm full}$), even the full record is disordered, so the phase bias vanishes at any subexponential width and Eq.~\eqref{eq:css_factor} gives $F(N)=S/2+o(1)$. Thus $\limsup_{H\to\infty}F(N)\le1/2$, with $F(N)\to1/2$ under spin order and $F(N)\to1/4$ when the mean spin ceiling $S$ tends to $1/2$. Between these two phases lies the communication-assisted regime, Phase~I,
\begin{equation}
  \mathcal D_{\rm Bob}\cap\mathcal O_{\rm full},
  \label{eq:phaseI_def}
\end{equation}
where Bob alone sees disorder yet Alice's record restores bulk order. Because Phase~I governs phase decoding only, reaching a fixed Bell target also requires a sufficient mean spin ceiling.

\section{Communication law at fixed parameters}\label{sec:scaling}

We now focus on Phase~I to determine the worst-case classical communication cost of Bell recovery, the all-budget fidelity envelope, and the critical perfect-readout exception.

\subsection{Fixed-fidelity scaling and strip upper bound}\label{sec:thm1}

In Phase~I, full-record decoding succeeds at logarithmic width ($W\ge C\ln H$), whereas Bob alone fails unless $W$ grows exponentially in $H$; Theorem~\ref{thm:scaling} gives the communication cost across this intermediate width regime.

\begin{theorem}[Communication cost of Bell recovery]
\label{thm:scaling}
Consider the independent noise model of Sec.~\ref{sec:model_setup} with fixed rates $0<m\le 1/2$, $0\le r<1/2$, $0<p_Z<1/2$, and $0\le p_X<1/2$, with $(m,r)\ne(1/2,0)$. Assume that the system lies in Phase~I [Eq.~\eqref{eq:phaseI_def}]. Fix a target Bell fidelity $F_*=1/2+\delta$ with $0<\delta<1/2$ and a margin $0<\Delta<1-F_*$.

There exist constants $a_{\rm dir}>0$ and $C_\Delta>0$, independent of $H$ and $W$, with the following property. Consider any sequence of patches with $H=d_X\to\infty$ and $W=d_Z$ satisfying
\begin{equation}
 W\ge C_\Delta\ln(2+H),\qquad
 \limsup_{H\to\infty}\frac{\ln W}{H}<a_{\rm dir}.
 \label{eq:direct_width}
\end{equation}
If the mean spin ceiling satisfies $S(H,W)\ge F_*+\Delta$ for all sufficiently large $H$, then the minimum worst-case communication costs scale as
\begin{equation}
 C^{\leftrightarrow}(F_*)=\Theta(H\ln H),\qquad
 C^\to(F_*)=\Theta(H\ln H).
 \label{eq:dlogd}
\end{equation}
The two-way cost counts bits in both directions and allows Bob to perform arbitrary local quantum operations between messages. All constants may depend on the fixed parameters.
\end{theorem}

Theorem~\ref{thm:scaling} imposes $S(H,W)\ge F_*+\Delta$ separately because Eq.~\eqref{eq:direct_width} controls only phase decoding and does not prevent measurement-induced collapse. Under spin order $\mathcal O_X$, $S\to 1$ automatically whenever $\ln W=o(H)$. At $m=1/2$ and $p_X=0$, however, the aspect ratio controls $S$: on an unrotated square, self-duality gives $S=3/4$ [Eq.~\eqref{eq:spin_geometry}]. Within Eq.~\eqref{eq:direct_width}, a wide patch ($W/H\to\infty$, e.g., $W=H^2$) fits many edge-disjoint $H\times H$ squares side by side, making a measured $\bar X$ crossing almost certain ($S\to 1/2$), whereas stacking edge-disjoint $W\times W$ squares in a narrow patch ($W=\lceil C_\Delta\ln(2+H)\rceil$) gives $\pr(c_z=1)\to 1$ and $S\to 1$.

\begin{figure*}[t]
\centering
\includegraphics[width=\textwidth]{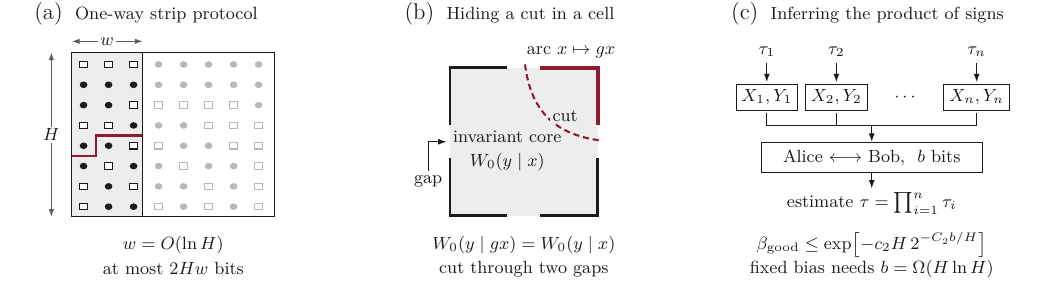}
\caption{Origin of the $\Theta(H\ln H)$ communication law.
(a)~Alice sends the outcomes on measured qubits (open squares) in a boundary strip of width $w=O(\ln H)$. Filled circles denote retained qubits. The red path is a transverse crossing in the symmetric difference of two competing error configurations.
(b)~Throughout $\mathcal D_{\rm Bob}$, cuts can pass through gaps between boundary arcs of large cells. The part $W_0(y\mid x)$ of Bob's report distribution invariant under arc flips $x\mapsto gx$ hides the cut, and boundary correlations~\cite{Groeneveld1978} control the weight of $W_0$ (SM Sec.~S3.2).
(c)~Each hidden sign $\tau_i$ affects only correlations between Alice's auxiliary input $X_i$ and Bob's $Y_i$. Alice and Bob can use all $n$ layers jointly to estimate the product $\tau=\prod_{i=1}^n\tau_i$. The bound on the good-geometry bias $\beta_{\rm good}$ applies to every $b$-bit interactive protocol.}
\label{fig:mech}
\end{figure*}

To establish the $O(H\ln H)$ upper bound in Eq.~\eqref{eq:dlogd}, note that under $S\ge F_*+\Delta$, Eq.~\eqref{eq:bell_bounds} shows that a phase error of at most $\Delta$ suffices to reach $F_*$. Alice sends all her outcomes in a boundary strip of width $w\le W$ [Fig.~\ref{fig:mech}(a)]. The public layout $M$ lets Alice and Bob order the measured sites without exchanging coordinates. The strip contains at most $2Hw$ qubits on the unrotated lattice and $Hw$ on the rotated lattice. Bob performs maximum-likelihood phase decoding on the strip~\cite{Bravyi2014} and uses the entire retained patch for spin decoding. Full-record order $\mathcal O_{\rm full}$ gives
\begin{equation}
 1-P^\to(2Hw)\le A_F(1+H)e^{-c_Fw},
 \label{eq:strip_direct}
\end{equation}
where $A_F,c_F>0$ are independent of size. Two error configurations with the same syndrome but opposite logical signs differ by a chain containing a transverse crossing of the strip. Each of $O(H)$ starting regions contributes an amount exponentially small in $w$ to the error bound (SM Sec.~S2.2 and Fig.~S2), so a logarithmic width compensates for the linear growth in the number of starting regions. Taking $C_\Delta$ sufficiently large in Eq.~\eqref{eq:direct_width} ensures $w=\lceil c_F^{-1}\ln[A_F(1+H)/\Delta]\rceil\le W$. The phase error is then at most $\Delta$, giving $C^\to(F_*)\le 2Hw=O(H\ln H)$. Summing over $2^{O(w)}$ spin configurations per row gives the exact maximum-likelihood phase decision in polynomial time in $H$.

\subsection{Communication lower bound with feedback}\label{sec:converse_mech}

A natural question is whether Bob can save communication by asking Alice only about regions where his record is ambiguous. Under the conditions of Theorem~\ref{thm:scaling}, even an adaptive exchange requires $\Omega(H\ln H)$ bits. By Eq.~\eqref{eq:bell_bounds}, reaching $F_*=1/2+\delta$ requires a phase bias $2P^{\leftrightarrow}(b)-1\ge 2\delta$, so we may focus on the classical sign game in Eq.~\eqref{eq:sign_game}.

We simulate the two records by hiding independent signs along $n=\Theta(H)$ disjoint transverse cuts of the Ising lattice. Start with both boundary spins fixed to $+1$, and for each cut~$i$ multiply all spins above the cut by an independent fair sign $\tau_i$; this changes only the bond products crossing cut~$i$, leaving the top-boundary spin equal to $\tau=\prod_{i=1}^n\tau_i$. Under $\mathcal D_{\rm Bob}$, we tile the bulk with large square cells whose boundary correlations decay exponentially: passing cuts through noisy gaps between boundary arcs restricts Bob's cell channel to an arc-flip-invariant core $W_0(y\mid x)$, making every $\tau_i$ invisible to Bob [Fig.~\ref{fig:mech}(b)]. Whenever Alice's informative measured bonds stay below percolation, as holds throughout Theorem~\ref{thm:scaling} (SM Sec.~S4.4), a \emph{good geometry} provides $n=\Theta(H)$ such cuts crossing only disjoint, bounded-size clusters of informative measured bonds away from both terminals. Adding local masks hides each $\tau_i$ from Alice as well. On each cut~$i$, Bob holds independent random signs $Y_{ij}$ while Alice receives noisy copies $X_{ij}$ that match $\tau_i Y_{ij}$ with a fixed, size-independent probability strictly less than $1$. At perfect readout, phase flips on $B$ supply the noise. From these blocks $(X_i,Y_i)$, the observers locally generate $(Y_A,Y_B)$ [Fig.~\ref{fig:mech}(c)]. Averaging over all geometries reproduces the physical records and $\tau$ exactly, while the probability of failing to find a good geometry obeys (SM Secs.~S3.2 and S4.4)
\begin{equation}
 q_{\rm bad}\le A_{\rm sim}(1+W)e^{-a_{\rm sim}H}.
 \label{eq:bad_geometry}
\end{equation}

To see the origin of the logarithm, note that because each pair $(X_{ij},Y_{ij})$ is only a noisy vote on $\tau_i$, a single bit per cut cannot determine $\tau_i$ exactly. If the observers instead estimate the $n$ signs separately with independent errors $\varepsilon\le 1/2$, the product bias is $(1-2\varepsilon)^n\le e^{-2n\varepsilon}$, so maintaining a fixed positive bias requires $\varepsilon=O(1/n)$. Since the error per cut decays exponentially with the number of noisy pairs communicated, reaching $\varepsilon=O(1/n)$ takes order $\ln n$ bits per sign, or $H\ln H$ bits in total. The same logarithmic overhead arises in computing parity from noisy single-bit queries~\cite{Feige1994}.

An interactive protocol can estimate the product $\tau$ directly without resolving the individual signs. For example, Alice can send $X_{11}X_{21}$, which Bob multiplies by $Y_{11}Y_{21}$ to obtain a noisy vote on $\tau_1\tau_2$ without learning either sign separately. To bound the advantage of joint estimation, we fix the public configuration and random coins. Each transcript then defines a rectangle in the input space~\cite{Kushilevitz1997}. Conditioning on a transcript can correlate the hidden signs. The weighted contraction inequality of SM Lemma~S3.5 allows the constraints on either side of the rectangle to couple all $n$ cuts. The contraction factors therefore multiply even when the individual sign biases do not. Summing over at most $2^b$ transcripts and averaging over geometries gives (SM Theorem~S3.6 and Sec.~S4.4)
\begin{equation}
 2P^{\leftrightarrow}(b)-1
 \le q_{\rm bad}+(1-q_{\rm bad})
 \exp\bigl[-c_2 H\,2^{-C_2 b/H}\bigr],
 \label{eq:interactive}
\end{equation}
where $c_2,C_2>0$ are independent of $H$, $W$, and $b$. Taking $a_{\rm dir}=a_{\rm sim}/2$ in Eq.~\eqref{eq:direct_width} makes $q_{\rm bad}$ in Eq.~\eqref{eq:bad_geometry} exponentially small. A bias of at least $2\delta$ in Eq.~\eqref{eq:interactive} then forces $H\,2^{-C_2 b/H}=O(1)$, hence $b=\Omega(H\ln H)$. Together with the strip protocol, this proves Theorem~\ref{thm:scaling}. The same scaling holds for the mean communication of variable-length protocols (SM Sec.~S1.3).

\subsection{Fidelity at arbitrary communication budgets}\label{sec:budget_fidelity}

Theorem~\ref{thm:scaling} fixes the cost of a constant target fidelity up to the technical width exponent $a_{\rm dir}$. We now track how the Bell fidelity rises from the guessing floor $S/2$ toward the mean spin ceiling $S$ as the budget increases. Fix rates in Phase~I with $r>0$. Each observer $i\in\{\mathrm{Alice},\mathrm{Bob}\}$ can infer the phase alone with a fixed positive bias once the width is of order $W_c^{(i)}(H)=\exp[\mu_i H+o(H)]$, where $\mu_i>0$ (SM Sec.~S4.2, Theorem~S4.3).

Let $\mu_*=\min(\mu_{\rm Alice},\mu_{\rm Bob})$. For widths satisfying $\limsup_{H\to\infty}H^{-1}\ln W<\mu_*$, the phase bias $A_b=2P(b)-1$ obeys
\begin{equation}
 e^{-CH e^{-cb/H}}\le A_b^{\to}\le A_b^{\leftrightarrow}\le e^{-c'H e^{-C'b/H}}
 \label{eq:full_envelope}
\end{equation}
for sufficiently large $H$ and every worst-case budget $0\le b\le N$, with positive constants depending only on the noise and measurement rates and the gap $\mu_*-\limsup_{H\to\infty}H^{-1}\ln W$. The extension beyond the width range of Theorem~\ref{thm:scaling} uses independent random flips extracted from Alice's readout noise, which requires $r>0$ (SM Sec.~S4.3). The normalized Bell bias $2F(b)/S-1$ obeys the same bounds with different constants (SM Lemma~S4.6 and Theorem~S4.7). Thus, with or without feedback, $F(b)=S/2+o(1)$ for $b=o(H\ln H)$ and $F(b)=S-o(1)$ for $C_0H\ln H\le b\le N$ with sufficiently large $C_0$.
Inverting Eq.~\eqref{eq:full_envelope} shows that achieving any attainable phase-error target $1-P(b)\le\varepsilon$ ($0<\varepsilon\le 1/4$) costs $\Theta(H\ln(H/\varepsilon))$ bits. Likewise, for a fixed Bell target $1/2<F_*\le F(N)$ with margin $\delta_S=S-F_*>0$, the cost is $\Theta(H\ln(H/\delta_S))$ bits, even when $\delta_S$ shrinks with $H$ (SM Secs.~S4.3 and S4.4).

Beyond the crossover, the two observers play different roles. If $W/W_c^{(\rm Bob)}\to\infty$, Bob's phase error vanishes, so zero bits suffice for any target a fixed margin below $S$. If $W/W_c^{(\rm Alice)}\to\infty$, Alice's phase error $e_{\rm Alice}$ vanishes and she can send her estimate in one bit. Because surviving layouts hide the phase from Alice, $S-1/2\le e_{\rm Alice}$ (SM Sec.~S1.1); in this limit $S\to 1/2$, so no fixed Bell target above $1/2$ is attainable.

\subsection{Perfect readout at the percolation threshold}\label{sec:critical_r0}

On an unrotated square with $p_X=0$, the point $(m,r)=(1/2,0)$ is exceptional. Any fixed Bell target $1/2<F_*<3/4$ costs only $O(1)$ bits. At $r=0$, Alice's measured bonds are noiseless; at $m=1/2$, these bonds reach percolation and can nearly span the patch, leaving only a few noisy retained bonds on a logical-$X$ path. For these targets, any fixed shift to $m<1/2$ or $r>0$ within Phase~I restores the $\Theta(H\ln H)$ scaling of Theorem~\ref{thm:scaling}.

Fix $(m,r)=(1/2,0)$, $p_X=0$, and any $0<p_Z<1/2$ on an unrotated square. Let $K_{\rm ret}$ be the minimum number of retained bonds on a logical-$X$ path. Using the public layout and a fixed rule, Alice and Bob choose the same minimizing path without communicating. Alice sends one bit (her measured-bond parity along the path), and Bob adds his retained-bond parity in the classical game of Eq.~\eqref{eq:sign_game}, leaving any surviving logical qubit intact (Sec.~\ref{sec:model_css}). The event $K_{\rm ret}\ge j$ means that every bottom-to-top logical-$X$ path must cross at least $j$ retained bonds, which by planar duality requires $j$ edge-disjoint left-to-right walls of retained bonds. Self-duality and the van den Berg--Kesten inequality~\cite{BK1985} then give $\pr(K_{\rm ret}=0)=1/2$ and $\pr(K_{\rm ret}\ge j)\le 2^{-j}$ for all $j\ge 1$ (SM Sec.~S4.5).

Only those $K_{\rm ret}$ retained bonds can flip the path parity, so with $v=1-2p_Z$ the combined parity is correct with probability $(1+v^{K_{\rm ret}})/2$. When $K_{\rm ret}=0$, the fully measured $\bar X$ path destroys the logical $\bar Z$ correlation ($c_z=0$, $S_M=1/2$), so the logical qubit collapses even though the phase is known exactly; when $K_{\rm ret}\ge 1$, the qubit survives ($c_z=1$, $S_M=1$). Since $\pr(c_z=1)=\pr(K_{\rm ret}\ge 1)=1/2$, Eq.~\eqref{eq:spin_geometry} gives $S=3/4$. Averaging $S_M$ times the phase accuracy over layouts yields, at every square size,
\[
 F^\to(1)\ge \tfrac12+\frac{v}{4(2-v)}=\frac{3+2p_Z}{4(1+2p_Z)}.
\]
Collapsed layouts contribute $1/4$ to this average, so the mean fidelity conditioned on survival ($c_z=1$) is at least $1/(1+2p_Z)$. At $p_Z=0.042$, one bit guarantees over $71\%$ overall and over $92\%$ on surviving layouts.

At zero bits, Bob stays disordered since $qv=v/2<1/2$ (Sec.~\ref{sec:criteria}), so $F(0)\to S/2=3/8$. Hence the exact worst-case cost is one bit, $C^\to(F_*)=C^{\leftrightarrow}(F_*)=1$, on sufficiently large squares for every fixed $1/2<F_*\le(3+2p_Z)/[4(1+2p_Z)]$.

To reach any fixed target $F_*<3/4$ above this one-bit range, Alice and Bob vote over $t$ logical-$X$ paths (fixed odd $t$). Because Alice's readout is noiseless, these paths may share measured bonds; choosing them from the public layout with at most $K_0$ retained bonds each and no shared retained bonds makes their errors conditionally independent. Alice sends her $t$ measured parities, and Bob takes a majority vote. For large enough fixed $K_0$ and $t$, chosen from $p_Z$ and $F_*$, the total phase error stays below $3/4-F_*$ on sufficiently large squares, including the chance of finding fewer than $t$ paths. Equation~\eqref{eq:bell_bounds} gives $F^\to(t)>F_*$, so $C^{\leftrightarrow}(F_*)\asymp C^\to(F_*)\asymp 1$ (SM Sec.~S4.5).

For phase error $\varepsilon\to0$ with $T=\ln(1/\varepsilon)\le c_0(\ln H)^2$, we can hide $j\asymp\sqrt T$ signs with probability at least $\pr(K_{\rm ret}\ge j+1)$. The cost is $\Theta(T^{3/2})$ bits (SM Sec.~S8.5).

The bounded cost at fixed fidelity is fragile. Any fixed $0<p_X<1/2$ reduces the spin-decoding exact-bond density to $(1-2p_X)/2<1/2$ and drives $S\to 1/2$, while wide patches ($W/H\to\infty$) already collapse $S\to 1/2$ at $p_X=0$ (Sec.~\ref{sec:thm1}).

On finite critical squares, however, one parity bit can still raise the Bell fidelity above $1/2$ despite spin flips and readout errors. We choose the path with the largest phase bias, including a factor $1-2r$ for each measured bond. For $H=W=49$ and $p_Z=0.042$, we obtain the sampled bounds $F(0)<0.395$ and $F^\to(1)>0.507$ throughout $0\le r,p_X\le0.003$ (SM Sec.~S4.5).

Section~\ref{sec:critical_comm} returns to perfect readout and connects the $\Theta(1)$ cost on critical squares to the $\Theta(H\ln H)$ law at fixed subcritical $m$ in Phase~I.

\section{Phase boundaries and communication near percolation}\label{sec:phases}

Section~\ref{sec:scaling} leaves two natural questions open: where in parameter space does Phase~I actually occur, and how does the perfect-readout communication cost bridge the bulk $\Theta(H\ln H)$ law (Theorem~\ref{thm:scaling}) and the bounded cost on critical squares (Sec.~\ref{sec:critical_r0}) as $m$ approaches the percolation threshold $1/2$? As $\zeta=1/2-m$ vanishes, Bob tolerates less phase noise without Alice's outcomes (Secs.~\ref{sec:phase_window} and~\ref{sec:analytic_bounds}). With perfect readout, however, longer measured paths can reduce the communication needed for phase recovery (Sec.~\ref{sec:critical_comm}).

\subsection{Phase diagram and near-critical scaling}\label{sec:phase_window}

\begin{figure*}[t]
  \centering
  \includegraphics[width=\textwidth]{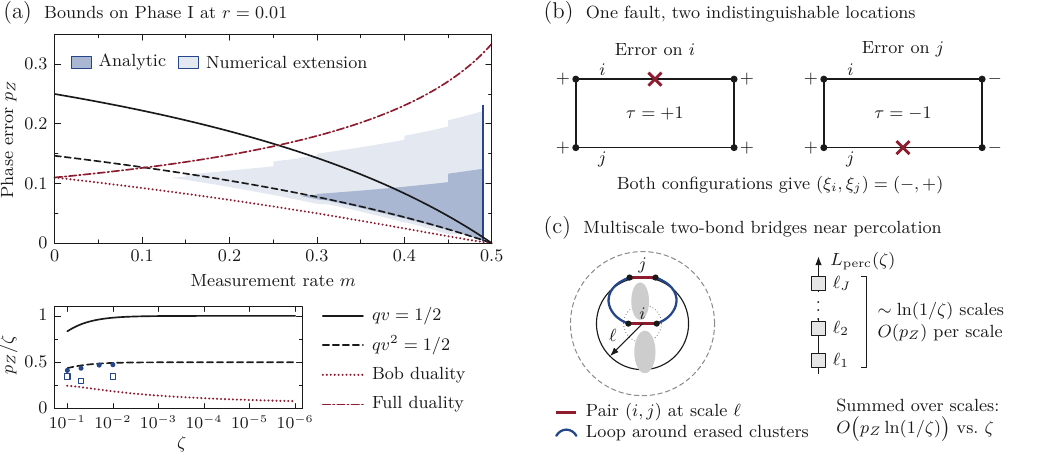}
  \caption{Phase~I and the origin of the logarithmic correction to Bob's noise tolerance.
  (a)~Bounds on Phase~I at $r=0.01$. Dark shading shows the analytic region (SM Tables~S3 and S5). Light shading adds sampled bounds (SM Table~S6, nominal joint risk at most $1.311\times10^{-10}$ under the assumptions of SM Sec.~S6). The last plotted slice is at $m=0.490$. Solid and dashed lines mark $qv=1/2$ and $qv^2=1/2$. Red curves show duality estimates for Bob (dotted) and the full record (dash-dotted) from SM Sec.~S7. The lower panel shows $p_Z/\zeta$ as $\zeta=1/2-m$ approaches zero. The single-bond criteria approach finite ratios, whereas Bob's duality estimate vanishes logarithmically. Circles and squares give analytic and sampled upper bounds, respectively, on $p_{\rm dis}^{\rm Bob}/\zeta$.
  (b)~Moving the error from bond $i$ to $j$ and reversing the spins on the right leaves both reports unchanged but reverses the logical sign $\tau$.
  (c)~A pair of retained bonds (red) lies on a loop around erased clusters (gray). The contributions of such pairs over order $\ln(1/\zeta)$ scales compete with the excess bond density $\zeta$ (SM Fig.~S5).}
  \label{fig:phase}
\end{figure*}

Theorem~\ref{thm:scaling} assumes that Bob alone sees disorder while the full record is ordered [Phase~I, Eq.~\eqref{eq:phaseI_def}]. Figure~\ref{fig:phase}(a) shows where we can establish both conditions at $r=0.01$. The phase diagram is independent of $p_X$.

For Bob alone, treating the exact bonds in the representation of Sec.~\ref{sec:criteria} as heralded gives disorder when $qv<1/2$, with $q=1-m$ and $v=1-2p_Z$. Because Bob does not actually know which retained bonds are exact rather than random, bounding the posterior second moment $\E[D^2]$ [Eq.~\eqref{eq:D_rbim}] lowers each bond's effective weight from $v$ to $v^2$ and yields the stronger criterion $qv^2<1/2$~\cite{AbbeBoix2020,PolyanskiyWu2019}. Going beyond these single-bond bounds, ideal bond signs multiply to $+1$ around every plaquette, so a negative product of the four reports certifies an odd number of errors; treating bonds jointly on alternating plaquettes therefore establishes disorder at still lower noise rates (SM Secs.~S5.2 and S5.3).

For the full record, a bound on the overlap of the two logical sectors shows that the phase error decays exponentially with strip width (SM Sec.~S5.1). Combining these results at $r=0.01$ gives a nonempty analytic Phase~I window across $m\in[0.280,0.490]$ that enters the $qv>1/2$ region and even crosses $qv^2=1/2$ (SM Tables~S3 and S5), showing that Bob can lose phase order beyond both single-bond criteria. In part of this window, we also certify spin order $\mathcal O_X$ at positive $p_X$ (SM Table~S4 and Corollary~S5.3), confirming a regime where communication is needed for phase recovery while spin errors remain correctable. Under the sampling assumptions of SM Sec.~S6, the sampled tests extend the shaded region in Fig.~\ref{fig:phase}(a) down to $m=0.134$ (SM Table~S6). Applying the transfer bounds of SM Sec.~S6.1 to the rectangle and matching tests (SM Tables~S7 and S8) extends the statistically certified region to $m=0.1275$.

These intervals give sufficient conditions for Phase~I. The next theorem describes how the Phase~I boundaries scale near percolation.

\begin{theorem}[Near-critical phase-boundary scaling]\label{thm:boundaries}
Consider $0<r<1/2$ and any $p_X\in[0,1/2)$. For $\alpha\in\{\mathrm{Bob},\mathrm{full}\}$, let $p_{\rm ord}^{\alpha}(m)$ and $p_{\rm dis}^{\alpha}(m)$ be the supremum of ordered and the infimum of disordered $p_Z$ values, respectively. We include $m=0$ and $p_Z\in\{0,1/2\}$ in the phase criteria. As $\zeta=1/2-m$ tends to zero from above,
\begin{equation}
  p_{\rm ord}^{\rm Bob}(m)\asymp p_{\rm dis}^{\rm Bob}(m)
  \asymp\frac{\zeta}{\ln(1/\zeta)},
  \label{eq:near_crit}
\end{equation}
where $0<p_{\rm ord}^{\rm Bob}\le p_{\rm dis}^{\rm Bob}$. For each fixed $0<r<1/2$, there exists $b_r>0$ such that $p_{\rm ord}^{\rm full}(m)\ge b_r$ for all $0\le m\le 1/2$. As $\zeta\downarrow0$ and $r\uparrow1/2$ jointly, including $\zeta=0$, both full-record endpoints are of order $\zeta_{\rm eff}/\ln(1/\zeta_{\rm eff})$ with $\zeta_{\rm eff}=\zeta+(1-2r)^2$.
\end{theorem}

Thus Phase~I extends to $m=1/2$. The transposed geometry of Sec.~\ref{sec:criteria} implies that the spin-flip tolerance also vanishes on the scale $\zeta/\ln(1/\zeta)$ [Eq.~\eqref{eq:near_crit}]. Phase order alone therefore does not guarantee Bell recovery.

\subsection{Multiscale frustration behind the logarithmic correction}\label{sec:analytic_bounds}

Both single-bond bounds ($qv=1/2$ and $qv^2=1/2$) predict a linear scaling $p_Z\asymp\zeta$ as $\zeta=1/2-m\downarrow 0$, whereas Theorem~\ref{thm:boundaries} gives the smaller scale $\Theta(\zeta/\ln(1/\zeta))$. The same linear scaling holds in an unfrustrated bond-diluted Ising ferromagnet where every retained bond carries positive coupling $+K$: its critical coupling obeys $e^{-2K_c}\asymp\zeta$~\cite{Stephen1977,Coniglio1981,Aizenman1987Dilute}, so matching only the Nishimori coupling magnitude $e^{-2K}=p_Z/(1-p_Z)\sim p_Z$ again gives $p_Z\asymp\zeta$. In Bob's actual RBIM, however, each hidden phase flip also reverses a bond's coupling from $+K$ to $-K$. As shown next, the resulting frustration changes the local effect of a two-bond bottleneck from $O(p_Z^2)$ to $O(p_Z)$ and generates the extra logarithmic suppression.

Consider two regions joined only by bonds $i$ and $j$ [Fig.~\ref{fig:phase}(b)]. If both couplings are positive, reversing the spins in one region violates both bonds and costs a relative weight $e^{-4K}\sim p_Z^2$. A single hidden flip, however, makes the two reports disagree. Either relative orientation now violates exactly one bond. Moving the fault from $i$ to $j$ and reversing one region preserves every report and flips the relative sign. This frustration erases all information about that sign with probability $2p_Z(1-p_Z)$, linear in $p_Z$.

Near percolation, two-bond bottlenecks occur on many length scales [Fig.~\ref{fig:phase}(c)]. Let $L_{\rm perc}(\zeta)$ be the smallest dyadic size at which the probability of an erased crossing of a fixed-shape rectangle falls below a small constant $\epsilon_0$ (SM Sec.~S7). The number of scales grows as $\ln L_{\rm perc}\asymp\ln(1/\zeta)$~\cite{Kesten1987,DuminilCopin2026}. At larger scales the pairs are rarer, but losing one pair cuts off a longer detour. We show that near the transition, these bottlenecks collectively suppress connectivity at least as much as a reduction of order $p_Z\ln(1/\zeta)$ in the bond density (SM Sec.~S7, Steps~2 and~3). This loss competes with the excess density $q-1/2=\zeta$, setting the characteristic noise scale $p_Z\asymp\zeta/\ln(1/\zeta)$.

To establish disorder, we turn each single-flip two-bond bottleneck into a genuine pair erasure and simulate Bob's reports from exact bond signs on the resulting depleted graph. We assign each bond to at most one scale using the smallest radius within which its endpoints reconnect after its removal [SM Fig.~S5(b)]. This keeps the deletion probability per bond at $O(p_Z)$. The cumulative loss of connectivity across scales makes the comparison graph subcritical once $p_Z\ln(1/\zeta)/\zeta$ exceeds a sufficiently large constant. For the matching order bound, a decoding error requires a chain of faults across the box of size $L_{\rm perc}(\zeta)$: isolated faults contribute at the linear scale $p_Z/\zeta$, while pairing faults separated by scale $\ell\le L_{\rm perc}(\zeta)$ and summing over scales adds at most one factor of $\ln(1/\zeta)$ per pair. The box error then passes the finite-box order test whenever $p_Z\ln(1/\zeta)/\zeta$ is sufficiently small (SM Theorem~S7.1 and Fig.~S5).

The duality estimate~\cite{NishimoriNemoto2002,Ohzeki2012} in Fig.~\ref{fig:phase}(a) predicts the same scale. With $h_2$ the binary entropy in bits, $m+(1-m)h_2(p_Z)=1/2$ gives
\[
 p_{\rm Bob}^{\rm dual}\sim\frac{2(\ln 2)\zeta}{\ln(1/\zeta)}.
\]
Theorem~\ref{thm:boundaries} establishes this scaling for both the ordered and disordered endpoints without assuming that they coincide. The prefactor $2\ln 2$ remains conjectural.

By contrast, restoring Alice's noisy record ($0<r<1/2$) bridges the gaps and explains the full-record endpoints of Theorem~\ref{thm:boundaries}. At $m=1/2$ and $p_Z=0$, the roles of $M$ and $B$ reverse relative to Sec.~\ref{sec:critical_r0}: paths that are disjoint on the noisy measured bonds $M$ (even if they share noiseless retained bonds) give conditionally independent votes on $\tau$. Majority voting then establishes full-record order for any fixed $r<1/2$. By continuity of the finite-box order criterion, this order persists for sufficiently small positive $p_Z$. In the weak-readout limit $r\uparrow1/2$, each measurement report carries information of order $(1-2r)^2$, producing the additional term in $\zeta_{\rm eff}$ (SM Sec.~S7).

\subsection{Near-critical communication with perfect readout}\label{sec:critical_comm}

We now show how perfect readout ($r=0$) turns the same near-critical geometry into a communication advantage, connecting the $\Theta(H\ln H)$ law of Theorem~\ref{thm:scaling} [Eq.~\eqref{eq:dlogd}] to the bounded cost on critical squares (Sec.~\ref{sec:critical_r0}). Multiplying Alice's outcomes along a measured path cancels all interior spins: a single parity bit conveys the exact relative sign of the path endpoints, and the public layout identifies the path for both observers.

A measured path can typically span a block whose size $\ell$ is limited by both the crossing scale and the patch width. This sets the effective span $n_{\rm eff}$ along the logical-$X$ direction,
\[
 \ell=\min\{W,L_{\rm perc}(\zeta)\},\qquad
 n_{\rm eff}=\frac{H}{\ell},
\]
where $L_{\rm perc}(0)=\infty$. Thus $n_{\rm eff}\asymp H$ at fixed $m<1/2$ for large $W$, and $n_{\rm eff}=H/W$ at percolation. The proof uses the crossing geometry of Sec.~\ref{sec:analytic_bounds} and is independent of the phase-boundary estimates in Theorem~\ref{thm:boundaries}.

\begin{theorem}[Communication cost near percolation]\label{thm:critical_cost}
Fix $r=0$, $0<p_Z<1/2$, any $p_X\in[0,1/2)$, an aspect exponent $B_{\rm asp}\ge1$, a target Bell fidelity $F_*\in(1/2,1)$, and a margin $\Delta>0$. Consider unrotated rectangles with $W\le H\le W^{B_{\rm asp}}$ and $S\ge F_*+\Delta$. For sufficiently large $W$ and sufficiently small $\zeta\ge0$, including $\zeta=0$, there exist constants $c,C>0$ depending only on $(p_Z,B_{\rm asp},F_*,\Delta,\epsilon_0)$ such that the worst-case communication costs satisfy
\begin{equation}
\begin{aligned}
  c\,n_{\rm eff}\ln(2+n_{\rm eff})
  &\le C^{\leftrightarrow}(F_*)
  \le C^\to(F_*) \\
  &\le C\,n_{\rm eff}\ln(2+n_{\rm eff}).
\end{aligned}
  \label{eq:critical_cost}
\end{equation}
For classical phase recovery at any fixed accuracy $P_*\in(1/2,1)$, the same two-sided scaling holds without the spin-margin condition (with constants depending on $P_*$ instead of $F_*,\Delta$).
\end{theorem}

The proof uses crossing estimates on the unrotated lattice, and the upper-bound construction requires $H$ to grow at most polynomially in $W$ (SM Sec.~S8). The logarithm in Eq.~\eqref{eq:critical_cost} again arises from the accumulation of uncertainty across a product of hidden signs, as in Sec.~\ref{sec:converse_mech}. For the lower bound, splitting off a fraction of Bob's retained reports as independent fair signs matches the densities of measured and informative retained bonds. At large $n_{\rm eff}$, every logical-$X$ crossing built from these two bond types switches between them $\Omega(n_{\rm eff})$ times with high probability. These switches allow us to hide $\Theta(n_{\rm eff})$ independent signs between the logical-$X$ boundaries, yielding the lower bound even with feedback (SM Sec.~S8.3).

For the upper bound, Alice sends measured-path parities that let Bob compare spins on a coarse grid of spacing comparable to $\ell$, spanning $O(n_{\rm eff})$ steps along $H$. Because readout is noiseless, the paths for each comparison can share measured bonds while using disjoint noisy retained bonds for independent majority voting. On narrow patches, the observers refine the grid locally using the public layout. On rare layouts where the required messages would exceed the budget, Bob simply guesses, and these events are absorbed into the allowed error (SM Secs.~S8.2 and S8.4).

Theorems~\ref{thm:scaling} and~\ref{thm:critical_cost} give the same $\Theta(n\ln(2+n))$ communication law in their respective regimes of Phase~I, with effective span $n$. Near percolation at $r=0$, every fixed $0<p_Z<1/2$ lies automatically in Phase~I; fixed small $\zeta>0$ recovers $n_{\rm eff}\asymp H$ and matches Eq.~\eqref{eq:dlogd}, while Theorem~\ref{thm:scaling} covers Phase~I further below percolation. Because $c$ and $C$ are independent of $\zeta$, Eq.~\eqref{eq:critical_cost} also holds uniformly as $\zeta\to 0$ with the patch size (Sec.~\ref{sec:measurement_reversal}).

At percolation ($m=1/2$) with $r=p_X=0$, a square has $n_{\rm eff}=1$ and $S=3/4$, so every fixed $1/2<F_*<3/4$ costs $\Theta(1)$ bits. Approaching this ceiling as $F_*=3/4-1/H$ raises the cost to $\Theta((\ln H)^{3/2})$ bits even with feedback (SM Sec.~S8.5). By contrast, a tall rectangle $(H,W)=(s^2,s)$ has $n_{\rm eff}=s$ and $S\to 1$, costing $\Theta(s\ln s)$ bits for any fixed $1/2<F_*<1$. Yet the spin margin is delicate: within Theorem~\ref{thm:critical_cost}, any fixed $0<p_X<1/2$ drives $S\to 1/2$ as $m\to 1/2$ (SM Proposition~S8.2), and even at $p_X=0$ exchanging $H$ and $W$ in the tall rectangle yields a wide patch where measured crossings collapse the entanglement. The same measured paths that lower the communication cost can therefore destroy the logical qubit.

\begin{figure*}[t]
\centering
\includegraphics[width=\textwidth]{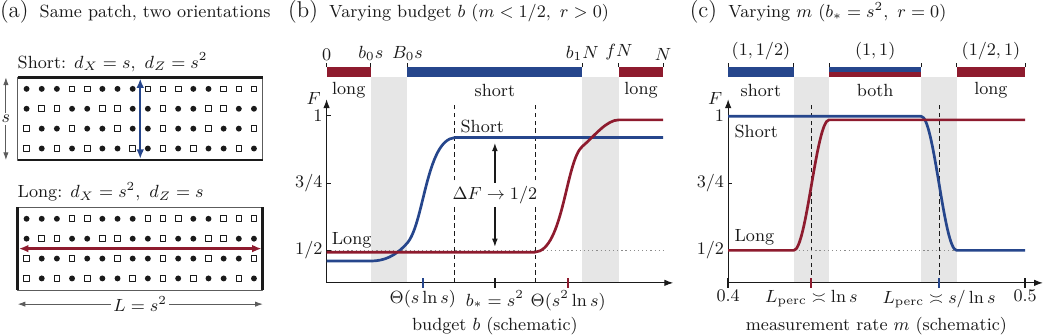}
\caption{Boundary orientation and Bell fidelity on an $s\times s^2$ patch.
(a)~Exchanging rough and smooth boundaries changes $(d_X,d_Z)$ from $(s,s^2)$ (short, blue) to $(s^2,s)$ (long, red) on the same qubits and measurement layout. Open squares mark measured qubits and filled circles mark retained qubits.
(b)~Schematic fidelities $F_{\rm S}^{\to}$ and $F_{\rm L}^{\leftrightarrow}$ versus communication budget $b$ for large finite $s$, with fixed $r>0$ and $m$ sufficiently close to $1/2$ from below, under the conditions of SM Theorem~S9.1 (Secs.~\ref{sec:shared_budget} and~\ref{sec:double_reversal}). Colored bars mark intervals where one orientation strictly leads even if only the other has feedback, and gray bands mark intervals containing at least one reversal; small differences near $1/2$ and $1$ are exaggerated, and the constants $b_0,B_0,b_1,f$ are specified in the same theorem. Between the dashed lines [Eq.~\eqref{eq:interval}], including $b_*=s^2$ [Eq.~\eqref{eq:three_limits}], $\Delta F=F_{\rm S}^{\to}-F_{\rm L}^{\leftrightarrow}\to 1/2$.
(c)~Schematic limiting fidelities $(F_{\rm S}(b_*),F_{\rm L}(b_*))$ on an unrotated patch versus measurement rate $m$ at fixed budget $b_*=s^2$ with $p_Z=0.042$ and $p_X=r=0$ [Sec.~\ref{sec:measurement_reversal}, Eq.~\eqref{eq:three_regimes}], holding for both one-way and interactive communication. As $m$ approaches $1/2$, phase recovery in $\mathrm L$ turns on at $L_{\rm perc}\asymp \ln s$ before measurement-induced collapse suppresses $\mathrm S$ at $L_{\rm perc}\asymp s/\ln s$, producing a broad intermediate regime where both orientations recover the Bell pair (curves near $F=1$ are slightly offset for visibility).}
\label{fig:shared_budget}
\end{figure*}


\section{Boundary orientation and fidelity reversals}\label{sec:orientation}

On an elongated $s\times L$ patch with fixed measurement layout and basis, switching between the short orientation $\mathrm S$ [$(d_X,d_Z)=(s,L)$] and the long orientation $\mathrm L$ [$(d_X,d_Z)=(L,s)$] directly trades communication cost against entanglement protection [Fig.~\ref{fig:shared_budget}(a)]. In Phase~I at fixed subcritical rates, a shorter $d_X$ reduces the communication needed for phase recovery, while a longer $d_X$ protects the spin correlation against errors and measurement-induced collapse. This competition differs from the one encountered when tuning the aspect ratio for biased circuit noise~\cite{Lee2021,Chung2026}.

\subsection{Shared-budget fidelity gap}\label{sec:shared_budget}

First set $L=s^2$. On either lattice, take fixed rates in Phase~I with $m<1/2$ and spin order $\mathcal O_X$. With the full record, both fidelities approach one. By Theorem~\ref{thm:scaling} [Eq.~\eqref{eq:dlogd}], reaching any fixed $1/2<F_*<1$ costs $\Theta(s\ln s)$ bits in $\mathrm S$ and $\Theta(s^2\ln s)$ bits in $\mathrm L$. A shared budget $b_*=s^2$ lies between these scales. As $s\to\infty$ [Fig.~\ref{fig:shared_budget}(b)],
\begin{align}
 F_{\rm S}^{\to}(b_*)&\longrightarrow 1,\qquad
 F_{\rm L}^{\leftrightarrow}(b_*)\longrightarrow\tfrac12,\nonumber\\
 F_{\rm S}(N)&\longrightarrow 1,\qquad F_{\rm L}(N)\longrightarrow 1,
 \label{eq:three_limits}
\end{align}
where $N$ is the total number of data qubits. The gap comes entirely from phase recovery. Both spin ceilings tend to one. In $\mathrm S$, Alice can send every outcome in a strip of width $\lfloor s/2\rfloor$, making the phase error exponentially small in $s$ [Eq.~\eqref{eq:strip_direct}]. In $\mathrm L$, the same budget allows just one bit per unit of $d_X$. Even with feedback, the phase bias vanishes by Eq.~\eqref{eq:interactive}.

More generally, if $L/s\to\infty$ and $\ln L=o(s)$, the same limits hold uniformly over the budget window
\begin{equation}
 B_{\rm win} s\ln s\le b\le\alpha_{\rm win} L\ln L
 \label{eq:interval}
\end{equation}
for sufficiently large $B_{\rm win}$ and sufficiently small $\alpha_{\rm win}>0$ [Fig.~\ref{fig:shared_budget}(b)]. Below this window, $\mathrm L$ still cannot resolve the phase. Above this window, $\mathrm S$ already approaches unit fidelity. Thus any advantage of $\mathrm L$ vanishes uniformly over all budgets as $s\to\infty$ (SM Sec.~S9.1).

\subsection{Budget-driven fidelity reversals}\label{sec:double_reversal}

At large but finite $s$, better spin protection can give $\mathrm L$ the lead at both low and high budgets.

Consider again the $s\times s^2$ patch [Fig.~\ref{fig:shared_budget}(b)]. Fix $0<r,p_Z<1/2$ such that the full record is ordered at $m=1/2$. Choose $m<1/2$ sufficiently close to $1/2$ and take $p_X=0$ or sufficiently small $p_X>0$. Then $S_{\rm L}>S_{\rm S}$ and the spin error exponent $\sigma_X$ is smaller than the full-record phase exponent $\sigma_{\rm full}$. The comparisons below hold even if only the lower-fidelity orientation has feedback (SM Theorem~S9.1).

For $b\le b_0s$, phase recovery in $\mathrm S$ cannot offset its lower spin ceiling, so $\mathrm L$ leads even without communication. More efficient phase recovery lets $\mathrm S$ overtake $\mathrm L$ at $b=\Theta(s)$, when both fidelities are still exponentially close to $1/2$. The lead of $\mathrm S$ grows to nearly $1/2$ in the window of Eq.~\eqref{eq:interval} and shrinks again as $\mathrm L$ recovers the phase.

The long orientation regains the lead at $b=\Theta(N)=\Theta(s^3)$. In $\mathrm S$, even the full record leaves an infidelity of at least $1-S_{\rm S}=e^{-\sigma_X s+o(s)}$. In $\mathrm L$, since $\sigma_{\rm full}>\sigma_X$, Alice can for some fixed $0<f<1$ send the outcomes in a strip of width $\Theta(s)$ within $fN$ bits except on exponentially rare layouts (where Bob guesses the phase), yielding
\begin{equation}
 \frac{1-F_{\rm L}^{\to}(b)}{1-S_{\rm S}}\le e^{-\eta s}
 \qquad (b\ge fN)
 \label{eq:infidelity_ratio}
\end{equation}
for some $\eta>0$ and all sufficiently large $s$. Conversely, surpassing $S_{\rm S}$ in $\mathrm L$ ($H=s^2$) requires pushing the phase error below $\varepsilon=1-S_{\rm S}=e^{-\sigma_X s+o(s)}$ [Eq.~\eqref{eq:bell_bounds}]; by the precision scaling $\Theta(H\ln(H/\varepsilon))$ of Sec.~\ref{sec:budget_fidelity} [Eq.~\eqref{eq:full_envelope}], this demands $\Theta(s^2\cdot s)=\Theta(N)$ bits even with feedback, far above the $\Theta(s^2\ln s)$ bits needed in $\mathrm L$ for a fixed target $1/2<F_*<1$.

\subsection{Measurement-driven reversal near percolation}\label{sec:measurement_reversal}

Whereas Sec.~\ref{sec:double_reversal} varies the budget at fixed $r>0$, a reversal also occurs at fixed budget $b_*=s^2$ when we set $r=0$ and raise $m$ toward percolation [Fig.~\ref{fig:shared_budget}(c)]. On the unrotated $s\times s^2$ patch with $p_Z=0.042$ and $p_X=r=0$, the $m=0.400$ bounds of Sec.~\ref{sec:phase_window} still hold once readout and spin errors are removed, so Eq.~\eqref{eq:three_limits} gives limiting fidelities $(1,1/2)$ in the order $(\mathrm S,\mathrm L)$. At $m=0.500$, the limits reverse to $(1/2,1)$: measured $\bar X$ crossings destroy the $\bar Z$ correlation in $\mathrm S$ ($S_{\rm S}\to 1/2$), whereas percolating measured paths lower the phase-recovery cost in $\mathrm L$ to $\Theta(s\ln s)$, well below $b_*$ (Sec.~\ref{sec:critical_comm}). For every sufficiently large finite $s$, the two curves therefore cross at least once between $m=0.400$ and $m=0.500$, with or without feedback (SM Sec.~S9.3). Simulations show that the drop in the spin ceiling of $\mathrm S$ shifts toward $m=1/2$ as the patch size increases (SM Fig.~S6).

As $m_s\to 1/2$ from below, the crossing scale $L_{{\rm perc},s}=L_{\rm perc}(1/2-m_s)$ controls the two curves in Fig.~\ref{fig:shared_budget}(c) through separate mechanisms. In $\mathrm L$ ($W\le H$), a measured $\bar X$ crossing must traverse all $s$ successive $s\times s$ squares (probability at most $2^{-s}$), so spin survival is guaranteed ($S_{\rm L}\to 1$) and $F_{\rm L}(b_*)$ is limited only by phase recovery $P_{\rm L}(b_*)$. Because measured paths compress the effective span to $s^2/\min\{s,L_{{\rm perc},s}\}$, Theorem~\ref{thm:critical_cost} [Eq.~\eqref{eq:critical_cost}] gives $C_{\rm L}(F_*)=\Theta((s^2\ln s)/\min\{s,L_{{\rm perc},s}\})$ for any fixed $1/2<F_*<1$, which drops below $b_*$ once $L_{{\rm perc},s}$ grows faster than $\ln s$. In $\mathrm S$ ($H<W$), by contrast, a boundary strip within $b_*$ resolves the phase throughout this interval, so $F_{\rm S}(b_*)$ tracks the spin ceiling $S_{\rm S}$. A measured $\bar X$ crossing in any of the $s$ side-by-side edge-disjoint $s\times s$ squares destroys the $\bar Z$ correlation, and balancing these $s$ opportunities against the exponential decay in $s/L_{{\rm perc},s}$ keeps $S_{\rm S}\to 1$ until the larger scale $s/\ln s$ (SM Sec.~S9.3). Because $\mathrm L$ recovers the phase well before $\mathrm S$ loses its spin correlation, an intermediate $(1,1)$ plateau opens; writing $x_s\ll y_s$ for $x_s/y_s\to 0$, either communication model gives
\begin{equation}
 \bigl(F_{\rm S}(b_*),F_{\rm L}(b_*)\bigr)\to
 \begin{cases}
  (1,1/2), & L_{{\rm perc},s}\ll\ln s,\\
  (1,1), & \ln s\ll L_{{\rm perc},s}\ll s/\ln s,\\
  (1/2,1), & L_{{\rm perc},s}\gg s/\ln s.
 \end{cases}
 \label{eq:three_regimes}
\end{equation}

This reversal relies on perfect readout. At $m=0.500$, adding $r=0.010$ leaves the full-record limits $(1/2,1)$ unchanged but lowers the $b_*$ limits to $(1/2,1/2)$: measured crossings still limit $\mathrm S$, whereas readout noise restores the $\Theta(s^2\ln s)$ phase-recovery cost in $\mathrm L$ (Theorem~\ref{thm:scaling}, Eq.~\eqref{eq:dlogd}, and SM Sec.~S9.3).

\subsection{Target-driven cost reversal in a finite memory}\label{sec:ladder}

\begin{figure}[!tb]
  \centering
  \includegraphics[width=\columnwidth]{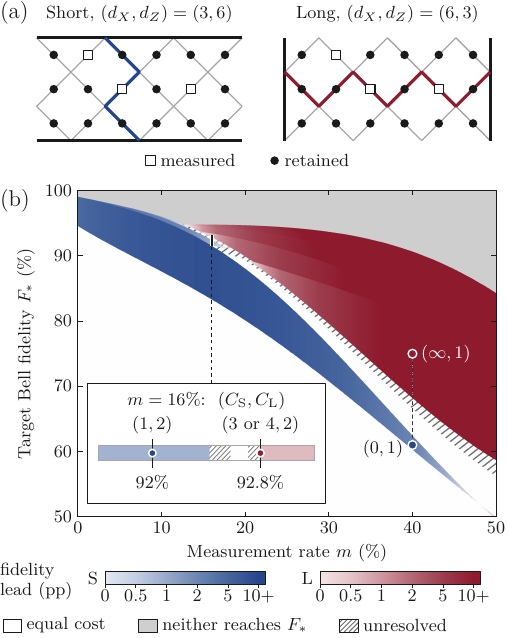}
  \caption{Minimum communication costs on a rotated $3\times6$ patch at $p_X=0.01$, $p_Z=0.04$, and $r=0.03$.
  (a)~The two orientations share a measurement layout. Open squares mark measured qubits and filled circles mark retained qubits. Bars mark logical-$X$ boundaries and lines trace a logical $\bar X$ string.
  (b)~Blue and red indicate a strictly lower cost for $\mathrm S$ and $\mathrm L$, respectively, with or without feedback. White indicates equal finite costs, gray marks targets neither orientation reaches, and hatching marks unresolved comparisons. Shading gives the guaranteed fidelity lead in percentage points (pp) at the smallest budget certified to reach $F_*$ in the cheaper orientation. The scale saturates at $10$\,pp. Jumps reflect changes in this budget. Labels give $(C_{\rm S},C_{\rm L})$ at $m=40\%$ in the main panel and $m=16\%$ in the inset. An infinite cost means that even the full record cannot reach the target (SM Sec.~S10.4).}
  \label{fig:ladder}
\end{figure}

As the target fidelity approaches the spin ceiling of the short orientation, the long orientation can become cheaper. For the rotated $3\times6$ patch in Fig.~\ref{fig:ladder}(a), we bound both costs [Eq.~\eqref{eq:cost_def}] by enumerating all $2^{18}$ layouts at $p_X=0.01$, $p_Z=0.04$, and $r=0.03$. One-way protocols give the upper bounds, and the lower bounds allow feedback (SM Sec.~S10).

At $m=0.16$, one bit gives a higher fidelity in $\mathrm S$, but with two bits $\mathrm L$ surpasses the spin ceiling of $\mathrm S$, $F_{\rm L}^{\to}(2)>S_{\rm S}\ge F_{\rm S}(18)$. The inset of Fig.~\ref{fig:ladder}(b) gives
\[
\begin{aligned}
 C_{\rm S}(0.920) &= 1 < 2 = C_{\rm L}(0.920), \\
 C_{\rm L}(0.928) &= 2 < C_{\rm S}(0.928) \le 4.
\end{aligned}
\]
Raising $F_*$ from $0.920$ to $0.928$ thus costs two or three additional bits in $\mathrm S$. In $\mathrm L$, the same two-bit protocol reaches both targets.

At $m=0.40$, one bit from Alice raises the fidelity in $\mathrm L$ from about $0.602$ to over $0.80$, so $C_{\rm L}=1$ throughout $0.61\le F_*\le0.75$ [Fig.~\ref{fig:ladder}(b)]. In $\mathrm S$, Bob reaches $0.61$ on his own. Raising the target to $0.682$ costs two to four bits, and $0.75$ lies above the spin ceiling $S_{\rm S}\simeq0.688$.


\section{Discussion}\label{sec:discussion}

Our scaling laws [Theorems~\ref{thm:scaling} and~\ref{thm:critical_cost}; Eqs.~\eqref{eq:dlogd} and~\eqref{eq:critical_cost}] show that recovering a single logical phase bit at fixed accuracy from a split bulk measurement record costs $\Theta(n\ln(2+n))$ bits, with an effective span $n$ set by the measurement geometry and readout quality. Here the logarithm arises because errors compound across the product of $n\gg 1$ hidden signs, forcing an $\Omega(n\ln n)$ bit budget to maintain a finite bias even for joint, interactive protocols. By contrast, the logarithm in Bob's unassisted phase-noise tolerance $\Theta(\zeta/\ln(1/\zeta))$ near percolation [Theorem~\ref{thm:boundaries}, Eq.~\eqref{eq:near_crit}] comes from frustration: a single hidden phase flip on a two-bond bottleneck erases the relative sign between two regions, and such bottlenecks accumulate across roughly $\ln(1/\zeta)$ length scales. With perfect readout near percolation, fully measured paths transmit exact relative signs in one bit and reduce $n$ from $H$ to $n_{\rm eff}$, whereas any fixed positive readout error removes this shortcut and restores the bulk $\Theta(H\ln H)$ scaling in the regime of Theorem~\ref{thm:scaling}. Because those same measured paths destroy entanglement upon connecting the logical-$X$ boundaries, exchanging rough and smooth boundaries trades classical communication cost against measurement-induced collapse and spin protection.

Under a finite communication budget, a boundary orientation optimized for full-record decoding can become suboptimal across both asymptotic patches and small memories [Secs.~\ref{sec:shared_budget} and~\ref{sec:ladder}, Eqs.~\eqref{eq:three_limits} and~\eqref{eq:interval}], while raising the measurement rate with perfect readout can reverse the preferred orientation altogether [Sec.~\ref{sec:measurement_reversal}, Eq.~\eqref{eq:three_regimes}]. In the regime of Sec.~\ref{sec:double_reversal}, $\mathrm L$ needs $\Theta(s^2\ln s)$ bits to reach any fixed $1/2<F_*<1$ and $\Theta(N)$ bits to exceed the spin ceiling of $\mathrm S$ [Eq.~\eqref{eq:infidelity_ratio}].

Discarding Alice's measurement outcomes is equivalent to perfectly flagged erasure of the qubits in $M$. For independent erasures~\cite{Wu2022Erasure,Chang2025,deGraaf2025}, Theorem~\ref{thm:boundaries} therefore implies that the tolerable phase-flip rate of the surviving qubits vanishes as $\Theta(\zeta/\ln(1/\zeta))$ when the erasure rate $m=1/2-\zeta$ approaches $1/2$.

Although Bob's ordered and disordered endpoints have the same asymptotic scaling, Theorem~\ref{thm:boundaries} leaves open whether they coincide. Proving sharpness~\cite{BollobasHarris2006,DuminilCopin2015} would give a single threshold for comparison with existing estimates~\cite{Ohzeki2012,Wan2026Nishimori,Mukherjee2026}. A difficulty for a graphical approach~\cite{Chayes1998,Machta2008} is that frustration can erase phase information without breaking connectivity [Fig.~\ref{fig:phase}(b)]. On an unrotated critical square with $p_X=0$ and fixed $0<p_Z<1/2$, the communication cost for any fixed $1/2<F_*<3/4$ remains bounded if $rH^2\to0$ and diverges if $L_{\rm perc}(r)=o(H)$ (SM Sec.~S8.1). The scale separating these regimes and the crossover away from percolation remain open. For a split record from $T$ rounds of syndrome extraction~\cite{Krinner2022,Google2023,Google2025}, the minimum number of bits per round needed to maintain a fixed Bell fidelity is unknown. Whether imperfect erasure flags~\cite{Chang2025} or coherent $Z$ rotations~\cite{Bravyi2018Coherent,Yan2026,Dai2026Coherent} change how this cost scales with $T$ is also open.

\emph{Note added.} In independent and concurrent work, Ref.~\cite{ScavinoAlfaro2026} obtained a cost of $\Theta(T\ln(T+1))$ bits for $T$ rounds in a modular surface code at fixed error and low noise [Eq.~(F4) of the revised version]. In our single-round setting, the spatial measurement geometry determines the number of hidden signs.

\begin{acknowledgments}
S.L. was supported by the Gordon and Betty Moore Foundation (grant GBMF8685) towards the Princeton theory program, the Gordon and Betty Moore Foundation's EPiQS Initiative (grant GBMF11070), the Global Collaborative Network Grant at Princeton University, the Simons Investigator Grant No. 404513, the NSF MRSEC (grant DMR-2011750), the Simons Collaboration on New Frontiers in Superconductivity (grant SFI-MPS-NFS-00006741-01), the Princeton Catalysis Initiative (PCI), and the Schmidt Transformative Technology Fund at Princeton University. S.-X.Z. was supported by the National Natural Science Foundation of China (No. 12574546), and the Chinese Academy of Sciences (No. XDB1680201 and No. YSBR-150).
\end{acknowledgments}

\section*{Data Availability}
All data supporting the findings of this article are included in the article and the Supplemental Material~\cite{SuppMat}, and the associated code is available from the authors upon reasonable request.

\section*{Conflicts of Interest}
The authors declare no conflict of interest.

\section*{AI Use Disclosure}
The authors used OpenAI Codex (GPT-6.2 Astra and GPT-6.3 Astra) and Claude (Opus 5.5) to assist with derivations, and Antigravity (Neon) to assist with writing and polishing the text. The authors proposed the model and protocols, checked the AI-assisted results, and take full responsibility for the results and text.

\nocite{Aizenman2019,Hoeffding1963,KohlerSchindler2020,OSSS2005SM,CalderbankShor1996,Steane1996,Gottesman1997,Hadar2019,Kasteleyn1963,FordFulkerson1956,Higgott2025,WaudbySmith2024,Harris1960,FKG1971,Reimer2000}
\bibliography{references,supp/supplement}

\end{document}


\title{Supplemental Material for \texorpdfstring{``}{"}Percolation and the Communication Cost of Recovering a Monitored Surface-Code Qubit\texorpdfstring{''}{"}}

\author{Ming-Rui Li}
\email{ml0153@princeton.edu}
\affiliation{Princeton Quantum Initiative, Princeton University, Princeton, New Jersey 08544, USA}
\affiliation{Chen-Ning Yang Institute for Advanced Study (YIAS), Tsinghua University, Beijing 100084, China}

\author{Shi-Xin Zhang}
\affiliation{Institute of Physics, Chinese Academy of Sciences, Beijing 100190, China}

\author{Shuo Liu}
\email{sl6097@princeton.edu}
\affiliation{Department of Physics, Princeton University, Princeton, New Jersey 08544, USA}

\date{December 2026}

\maketitle

\begingroup
\renewcommand{\baselinestretch}{0.77}\small
\tableofcontents
\endgroup

\par\noindent\textbf{Guide to the proofs.}
Sampling enters the finite-distance check in Sec.~\ref{sec:S9_critical}, the phase-diagram tests in Sec.~\ref{sec:S7_numerical}, and the finite-size comparison in Sec.~\ref{sec:S9_finite}. The proofs of all three main-text theorems are independent of these tests.

\noindent\textbf{Theorem~1.} The CSS factorization (Sec.~\ref{sec:S1_css}) reduces recovery to two classical tasks. Sections~\ref{sec:S3_ordered} and~\ref{sec:S2_converse} give the strip protocol and the lower bound with feedback. Sections~\ref{sec:S2_wide} and~\ref{sec:S9_width} establish the width and precision bounds.

\noindent\textbf{Theorem~2.} Section~\ref{sec:S4_nearcrit} derives the logarithmic correction using Secs.~\ref{sec:S1_css}, \ref{sec:S3_mirror}, and~\ref{sec:S2_pfaffian}.

\noindent\textbf{Theorem~3.} Section~\ref{sec:S10_critical} combines the sign model of Secs.~\ref{sec:S1_css} and~\ref{sec:S1_rotated}, the lower-bound tools of Secs.~\ref{sec:S2_sim} and~\ref{sec:S2_twoweight}, and the geometric estimates of Sec.~\ref{sec:S4_nearcrit} (\hyperref[step:S4_box]{Step~1} and Lemma~\ref{lem:S4_extraction}).
\begin{center}
  \footnotesize
  \setlength{\tabcolsep}{4pt}
  \begin{tabular}{@{}lp{5.1cm}p{5.4cm}@{}}
    \toprule
    Main-text result & Derivation & Figures and tables \\
    \midrule
    II.A, II.B. Model and CSS factorization & Thm.~\ref{thm:S1_css}, Secs.~\ref{sec:S1_rotated}--\ref{sec:S1_flags_markov} & Main-text Fig.~1, Table~\ref{tab:S1_notation}, Fig.~\ref{fig:S1_rotated} \\
    II.C. Tests of disorder and order & Props.~\ref{prop:S3_O} ($\mathcal O$), \ref{prop:S2_D} ($\mathcal D$) & Table~\ref{tab:S2_experiments} \\
    III.A. Fixed-fidelity scaling and strip bound & Prop.~\ref{prop:S3_O}, Sec.~\ref{sec:S9_width} & Main-text Fig.~2(a), Fig.~\ref{fig:S3_strip_plaquette} \\
    III.B. Lower bound with feedback & Thm.~\ref{thm:S2_converse}, Secs.~\ref{sec:S9_width}, \ref{sec:S1_flags_markov} & Main-text Fig.~2(b,c), Fig.~\ref{fig:S2_geom} \\
    III.C. All communication budgets ($r>0$) & \raggedright Thm.~\ref{thm:S4_crossover}, Lem.~\ref{lem:S2_narrow_lower}, \mbox{Thm.~\ref{thm:S2_wide}, Sec.~\ref{sec:S9_width}} & Fig.~\ref{fig:S5_windows} \\
    III.D. Perfect readout at percolation & Sec.~\ref{sec:S9_critical}, Lem.~\ref{lem:S4_extraction}$^{\rm a}$ &  \\
    IV.A. Phase diagram & Secs.~\ref{sec:S4_disorder} and~\ref{sec:S7_numerical} & Main-text Fig.~3(a), Tables~\ref{tab:S3_coin_phase}, \ref{tab:S4_analytic_Q}, \ref{tab:S6_phasemap}$^{\rm b}$ \\
    IV.A, IV.B. Near-critical scaling and frustration & Thm.~\ref{thm:S4_nearcrit} & Main-text Fig.~3(b,c), Fig.~\ref{fig:S4_cut_pairs} \\
    IV.C. Communication cost ($r=0$) & Thm.~\ref{thm:S10_critical_cost}, Props.~\ref{prop:S10_px_collapse}, \ref{prop:S10_error_floor}, \ref{prop:S10_precision}, \mbox{Secs.~\ref{sec:S10_local}--\ref{sec:S10_precision}} &  \\
    V.A. Shared-budget fidelity gap & Sec.~\ref{sec:S5_window} & Main-text Fig.~4(a,b) \\
    V.B. Budget-driven fidelity reversals & Sec.~\ref{sec:S5_ordering}, Prop.~\ref{prop:S4_rates}, Thm.~\ref{thm:S5_double} & Main-text Fig.~4(b) \\
    V.C. Measurement-driven reversal & Prop.~\ref{prop:S10_endpoints}, Secs.~\ref{sec:S10_endpoints} and~\ref{sec:S9_finite} & Main-text Fig.~4(c), Fig.~\ref{fig:S9_finite} \\
    V.D. Target-driven cost reversal (18 qubits) & Secs.~\ref{sec:S6_rotated_cost}, \ref{sec:S6_costs} & Main-text Fig.~5 \\
    \bottomrule
  \end{tabular}
  \begin{flushleft}
  \footnotesize $^{\rm a}$Fixed-target recovery on critical squares is proved in Sec.~\ref{sec:S9_critical}. Elongated and logarithmic-width critical rectangles are treated in Secs.~\ref{sec:S10_simulation} and~\ref{sec:S10_grids}. $^{\rm b}$Tables~\ref{tab:S3_coin_phase}, \ref{tab:S4_analytic_Q}, and~\ref{tab:S6_phasemap} supply the Phase~I shading of main-text Fig.~3(a). Corollary~\ref{cor:S3_thresholds}(2) and Table~\ref{tab:S3_coin_spin} certify $\mathcal O_X$. Section~\ref{sec:S7_tests} gives the sampled block tests (Tables~\ref{list:S6_bob} and~\ref{list:S6_full}), and Sec.~\ref{sec:S7_transfer} gives the off-plot extensions.
  \end{flushleft}
\end{center}

\input{supp/sec01_model.tex}
\input{supp/sec02_strip_protocol.tex}
\input{supp/sec03_converse.tex}
\input{supp/sec04_budget_width.tex}
\input{supp/sec05_analytic_bounds.tex}
\input{supp/sec06_numerical.tex}
\input{supp/sec07_near_critical.tex}
\input{supp/sec08_critical_communication.tex}
\input{supp/sec09_orientation.tex}
\input{supp/sec10_rotated_cost.tex}

\bibliography{references,supp/supplement}

%% file: supp/sec01_model.tex
\section{From the quantum memory to two classical signs}\label{sec:S1_model}

At fixed layout $M$, the optimal Bell fidelity factors into Bob's unassisted spin success and his communication-assisted phase success, even with adaptive quantum operations (Theorem~\ref{thm:S1_css}; main-text Sec.~II.B). Sections~\ref{sec:S1_rotated} and~\ref{sec:S1_flags_markov} give the boundary conventions and treat heralded errors and variable-length protocols. Unless stated otherwise, all results hold on unrotated patches and on rotated patches of either checkerboard parity $\epsilon\in\{0,1\}$. Table~\ref{tab:S1_notation} summarizes our notation.

\begin{table}[hbp]
  \caption{Notation for the code, recovery task, and phase experiments.}
\label{tab:S1_notation}
\footnotesize
\setlength{\tabcolsep}{6pt}
\renewcommand{\arraystretch}{1.12}
\begin{tabular}{@{}lp{11.6cm}@{}}
\toprule
Symbol & Meaning \\
\midrule
$H = d_X$, $W = d_Z$, $N$ & Logical $X$ span, logical $Z$ span, and physical data-qubit count \\
$s\le L$ & Side lengths. Orientations $\mathrm S,\mathrm L$ have $(d_X,d_Z)=(s,L),(L,s)$, respectively \\
$M$, $B=M^c$ & Measured (Alice) and retained (Bob) qubit sets. Each data qubit enters $M$ independently with probability $m$. Write $q=1-m$ and $\zeta=1/2-m$ \\
$r$, $p_Z$, $p_X$ & Readout error rate on $M$, phase- and spin-flip rates on $B$ \\
$F_M(b)$, $F_o^{\to}(b)$, $F_o^{\leftrightarrow}(b)$ & Optimal Bell fidelities at budget $b$ for fixed layout, one-way, and interactive protocols ($o=\mathrm S,\mathrm L$) \\
$S_M$, $S=\E_M S_M$ & Optimal spin success from retained $Z$ checks. At $p_X=0$, $S_M=(1+c_z)/2$ with $c_z$ the retained primal crossing indicator \\
$P_M(b)$, $P(b)=\E_M P_M(b)$ & Optimal success for the phase bit $T\in\F$ with sign $\tau=(-1)^T$ \\
$C_o(F_*)$, $C_{\mathrm{err}}(\varepsilon)$ & Least worst-case bits achieving Bell fidelity $\ge F_*$ or phase error $1 - P(b) \le \varepsilon$ ($\infty$ if unattainable) \\
$D$, $\beta=\E|D|$, $\chi=\E[D^2]$ & Posterior correlation $\E[\tau\mid\text{data},M]=(Z_+-Z_-)/(Z_++Z_-)$, mean bias, and second moment \\
$\mathcal O_i$, $\mathcal D_i$ & Phase order and disorder tests ($i\in\{\mathrm{Alice},\mathrm{Bob},\mathrm{full}\}$; Secs.~\ref{sec:S3_mirror} and~\ref{sec:S2_pfaffian}) \\
$\mathcal O_X$ & Spin order test given by the transposed Bob channel (Sec.~\ref{sec:S1_rotated}) \\
$\sigma_X$, $\sigma_{\rm full}$, $\mu_*$ & Spin and full-record strip error exponents (Proposition~\ref{prop:S4_rates}) and separate-record width exponent $\mu_*=\min(\mu_{\rm Alice},\mu_{\rm Bob})$ (Theorem~\ref{thm:S4_crossover}) \\
$K$, $K_{\rm ret}$ & Cell side (Sec.~\ref{sec:S2_sim}) and minimum retained-bond count on a logical-$X$ path (Sec.~\ref{sec:S9_critical}) \\
$L_{\rm perc}(\zeta)$, $n_{\rm eff}$ & Dyadic percolation crossing scale [Eq.~\eqref{eq:S4_scale_n}, $L_{\rm perc}(0)=\infty$] and effective span $H/\min\{W,L_{\rm perc}\}$ (Sec.~\ref{sec:S10_setup}) \\
$\lambda_A$, $\lambda_B$, $\rho_{\rm aux}$ & Flag probabilities for the two observers and the correlation parameter of the auxiliary sign game [Eq.~\eqref{eq:S2_block_law}] \\
$\beta_{\mathcal P}$, $h_{\mathcal P}=1-\beta_{\mathcal P}$, $\nu_{\rm w}$ & Separate-record bias and overlap (Sec.~\ref{sec:S2_experiments}), and window width exponent (Lemma~\ref{lem:S2_window_decomp}) \\
\bottomrule
\end{tabular}
\end{table}

\subsection{Factorization of the Bell fidelity}\label{sec:S1_css}

Let a Calderbank--Shor--Steane (CSS) code~\cite{CalderbankShor1996,Steane1996} encode one half of $|\Phi^+\rangle$ on $N$ qubits, with reference $R$. The check spaces $D_X,D_Z\subset\F^N$ satisfy $D_X\perp D_Z$ and $\dim D_X+\dim D_Z=N-1$~\cite{Gottesman1997}. Fix logical representatives $x\in D_Z^\perp\setminus D_X$ and $z\in D_X^\perp\setminus D_Z$, so that $x\cdot z=1$, and for a public layout $M$ write $B=M^c$.

\paragraph*{Classical phase data.}
Measuring all $N$ data qubits in the $X$ basis without faults would yield outcomes $(-1)^{u_i}$ with $u$ uniform on $D_X^\perp$, because the maximally mixed logical state has $X$-string expectation $1$ on $D_X$ and $0$ elsewhere. The initial stabilizer $X_R\bar X$ fixes the target phase bit $T=x\cdot u$. The ideal outcomes on the measured qubits are $\omega=u_M$.

Let $e=(e_M,e_B)$ denote the readout flips on $M$ and the phase flips on $B$, and let $t_B$ denote the spin flips on $B$. We assume mutual independence at fixed layout,
\begin{equation}
  p(u,e,t_B\mid M)=p(u\mid M)\,p(e\mid M)\,p(t_B\mid M).
  \label{eq:S1_mutual_indep}
\end{equation}
Correlations within $e$ and within $t_B$ are unrestricted. The classical split-parity game pairs Alice's record $Y_A$ with Bob's virtual $X$ readout $Y_B$ after the faults,
\begin{equation}
  Y_A = u_M \oplus e_M, \qquad Y_B = u_B \oplus e_B, \qquad T = x\cdot u \in \F, \qquad \tau = (-1)^T \in \{\pm 1\}. \label{eq:S1_game}
\end{equation}
Let $P_M(b)$ be Bob's optimal success probability in inferring $T$ from $Y_B$ with at most $b$ bits exchanged under the rules of main-text Sec.~II.A.

\paragraph*{Spin recovery with erasures.}
For spin decoding, independent fair bits $t_M$ represent erasures on $M$. With $t=(t_M,t_B)$, define $S_M$ as the maximum probability of inferring $z\cdot t$ from the full $Z$ syndrome $(k\cdot t)_{k\in D_Z}$. Changing $z$ by an element of $D_Z$ shifts $z\cdot t$ by a known syndrome bit, so $S_M$ does not depend on the choice of logical-$Z$ representative.

\begin{theorem}[Exact single-qubit CSS factorization]\label{thm:S1_css}
For any CSS code encoding one logical qubit, any public layout $M$, and any noise law satisfying Eq.~\eqref{eq:S1_mutual_indep}, the optimal Bell fidelity at budget $b\ge 0$ satisfies
\begin{equation}
  F_M(b) = S_M P_M(b), \qquad F(b) = \E_M\bigl[S_M P_M(b)\bigr]. \label{eq:S1_css}
\end{equation}
These identities hold separately for one-way and interactive communication, allowing arbitrary adaptive quantum instruments at Bob. Writing $S=\E_M S_M$ and $P(b)=\E_M P_M(b)$, we have
\begin{equation}
  \tfrac12 S\le F(b)\le\min\{S,P(b)\},\qquad
  \tfrac12[1-P(b)]\le S-F(b)\le 1-P(b).
  \label{eq:S1_sandwich}
\end{equation}
\end{theorem}

\begin{proof}
\emph{Commuting checks.}
With $\pi_B$ denoting restriction to $B$, define
\begin{equation}
  L_B = \pi_B D_X, \qquad K_B = \pi_B\{z\in D_Z : z_M = 0\}, \label{eq:S1_retained_checks}
\end{equation}
and take orthogonal complements by extending test vectors by zero on $M$, giving
\begin{equation}
  K_B^\perp = \pi_B(D_Z^\perp) = L_B + \langle x_B\rangle. \label{eq:S1_annihilator}
\end{equation}
Zero extension sends $K_B$ into $D_Z$, so the $Z$ checks in $K_B$ commute with all $X$ checks in $L_B$. Bob can measure both without disturbing the logical qubit~\cite{Gottesman1997,Fletcher2008}, obtaining $U=(l\cdot Y_B)_{l\in L_B}$ and $V=(k\cdot t_B)_{k\in K_B}$. For $l=\pi_B d$ with $d\in D_X$, the ideal parity $d_M\cdot\omega$ acquires the error $l\cdot e_B$.

\emph{Simulating the phase data.}
The phase correction depends on the bit
\[
  \ell_Z=x_M\cdot\omega\oplus x_B\cdot e_B=T\oplus x_B\cdot Y_B.
\]
Directly reading $Y_B$ would measure any surviving logical $X$. Bob instead samples $Y'_B$ uniformly from
\[
  \mathcal C(U)=\{y_B\in\F^{|B|}:l\cdot y_B=U_l\ \text{for all }l\in L_B\}.
\]
At fixed $(\omega,e)$, the completions $u_B$ form a uniform coset of $L_B^\perp$ by Eq.~\eqref{eq:S1_mutual_indep}. Translation by $e_B$ gives the same uniform law on $\mathcal C(U)$ for every $(\omega,e)$ consistent with $(Y_A,U,\ell_Z)$. Thus $T'=\ell_Z\oplus x_B\cdot Y'_B$ gives $(Y_A,U,Y'_B,T')$ the law of $(Y_A,U,Y_B,T)$. Adding $x_B\cdot Y'_B$ modulo $2$ converts any estimate of $T'$ into an estimate of $\ell_Z$ with the same success probability.

\emph{Case 1. The logical qubit survives ($x_B\notin L_B$, $c_z=1$).}
When $x_B\notin L_B$, some $z_B\in L_B^\perp$ satisfies $z_B\cdot x_B=1$; extending $z_B$ by zeros on $M$ yields a logical-$Z$ representative supported on $B$, and conversely any such representative certifies $x_B\notin L_B$.
By Eq.~\eqref{eq:S1_annihilator}, $\dim L_B+\dim K_B=|B|-1$, so each joint syndrome block $(U,V)$ has dimension two. Choose the Pauli strings $X(x_B)$ and $Z(z_B)$ supported on $x_B$ and $z_B$ as the logical operators on each block. The initial Bell stabilizers $X_R\bar X$ and $Z_R\bar Z$ fix the signs of $X_R X(x_B)$ and $Z_R Z(z_B)$ to $(-1)^{\ell_Z}$ and $(-1)^{\ell_X}$, respectively, where
\begin{equation}
  \ell_Z = x_M\cdot\omega \oplus x_B\cdot e_B = T \oplus x_B\cdot Y_B, \qquad \ell_X = z_B\cdot t_B. \label{eq:S1_frames}
\end{equation}
Thus each block contains a mixture of four Bell states labeled by $(\ell_X,\ell_Z)$. Equation~\eqref{eq:S1_mutual_indep} makes $(Y_A,U,\ell_Z)$ independent of $(V,\ell_X)$.
The fair completion $t_M$ preserves $\ell_X$ and randomizes the full $Z$ syndrome uniformly subject to $V$, since exactly the checks in $K_B$ avoid $M$. Thus $V$ alone achieves spin success $S_M$.

\emph{Optimality against adaptive quantum recovery.}

The state is block diagonal, so Bob can read $(U,V)$ first. Fix these syndromes, both private seeds, and a reachable transcript $\pi$. Bob's operations along $\pi$ compose to a trace-nonincreasing completely positive map $\Lambda$ from the logical qubit to $Q$. Each Bell projector $\Phi_j$ has marginal $I_2/2$, so Bob's branch probability $q_\pi=\Tr[\Lambda(I_2/2)]$ is frame independent at every prefix. With $\Phi_0=|\Phi^+\rangle\langle\Phi^+|$,
\begin{equation}
  \sum_{j=0}^3 \Tr\bigl[\Phi_0(\mathrm{id}_R\otimes\Lambda)(\Phi_j)\bigr]
  = \Tr\bigl[\Phi_0(I_2\otimes\Lambda(I_2))\bigr]
  = \Tr\bigl[\Lambda(I_2/2)\bigr]=q_\pi,
  \label{eq:S1_bell_sum}
\end{equation}
since $\sum_j\Phi_j=I_4$. Dividing the summands by $q_\pi$ makes the conditional fidelity a convex combination of posterior frame probabilities. Correcting the most likely frame on the untouched qubit attains the maximum posterior probability.

Bob can therefore simulate his messages classically using $I_2/2$. Alice uses only $Y_A$ and the transcript. Given $V$, the exchange adds no information about $\ell_X$, so
\[
  \pr(\ell_X,\ell_Z\mid U,V,\pi)
  =\pr(\ell_X\mid V)\,\pr(\ell_Z\mid U,V,\pi).
\]
For each $V=v$, a classical Bob computes $U$ from $Y_B$, simulates the exchange at $v$, and returns $\hat T=\hat\ell_Z\oplus x_B\cdot Y_B$. Independence of $V$ from the phase data bounds the conditional phase success by $P_M(b)$ at every $v$. Averaging the optimal spin success over $v$ gives $F_M(b)\le S_MP_M(b)$.

To achieve equality, Bob runs the optimal phase protocol on $Y'_B$, decodes the spin from $V$, and applies $X^{\hat\ell_X}Z^{\hat\ell_Z}$. The decisions succeed independently with probabilities $P_M(b)$ and $S_M$.

\emph{Case 2. The logical qubit collapses ($x_B\in L_B$, $c_z=0$).}
Adding an $X$ check gives a logical representative supported on $M$. Measuring the parity of this representative projects $R$ onto the $X$ eigenstate $|T_X\rangle$ of eigenvalue $(-1)^T$. Shifting $t_M$ by this representative preserves the law of $t_M$ and the syndrome but toggles the spin parity, so $S_M=1/2$.

Here $\dim L_B+\dim K_B=|B|$, so each joint syndrome block is one-dimensional, and a classical Bob can compute $U$ from $Y_B$, sample the independent syndrome $V$, and simulate the known conditional state. Because the Bell overlap $\tfrac12\langle T_X|\rho_Q|T_X\rangle$ equals half the probability of recovering $T$ by measuring $Q$ in the $X$ basis, $F_M(b)\le P_M(b)/2$. Since $x_B\cdot Y_B$ is constant on $\mathcal C(U)$, $T'=T$, and running the optimal protocol on $Y'_B$ before preparing $|\hat T_X\rangle$ attains equality.

Finally, $M$ is public, so the parties can optimize separately on each layout. Averaging gives Eq.~\eqref{eq:S1_css}. Since both success probabilities lie in $[1/2,1]$, Eq.~\eqref{eq:S1_sandwich} follows from
\[
  1-F(b)=(1-S)+\E_M[S_M(1-P_M(b))].
\]
Only the second term depends on the communication budget. For $p_X=0$ the spin parity is known on every surviving layout, giving $S_M=(1+c_z)/2$ and $S=[1+\pr(c_z=1)]/2$.
\end{proof}

\paragraph*{Alice alone on surviving layouts.}
In Case~1 no logical-$X$ representative lies inside $M$, so the fair bit $T$ is independent of $Y_A$. Alice's minimum phase error $e_{\rm Alice}$ from her record alone is therefore at least $\frac12\pr(x_B\notin L_B)$. Collapsed layouts have $S_M=1/2$, and $S_M\le1$ on every layout, so $S-1/2\le\frac12\pr(x_B\notin L_B)\le e_{\rm Alice}$.

\subsection{Boundary conventions and strip decoding on a rotated patch}\label{sec:S1_rotated}

The unrotated and rotated patches have the same dual-gradient structure~\cite{Kitaev2003,Bombin2007,Horsman2012,Tomita2014}.
On an unrotated patch of distances $(H, W) = (d_X, d_Z)$ with $N = HW + (H-1)(W-1)$ data qubits, primal $X$-stars correspond to the $H(W-1)$ interior dual plaquettes and dual $Z$-stars to the $W(H-1)$ interior dual vertices, with check ranks summing to $N - 1$. Assigning potential bits $\psi_v\in\F$ and Ising spins $\sigma_v=(-1)^{\psi_v}$ to the dual vertices, with bottom terminal fixed to $\psi_{\mathrm{bot}}=0$ and top terminal $\psi_{\mathrm{top}}=T$, identifies $D_X^\perp$ with the dual coboundary space $\operatorname{im}(\nabla)$ defined by $(\nabla\psi)_{vv'}=\psi_v\oplus\psi_{v'}$ across each dual bond.

\begin{figure}[tbp]
  \centering
  \includegraphics[width=0.92\textwidth]{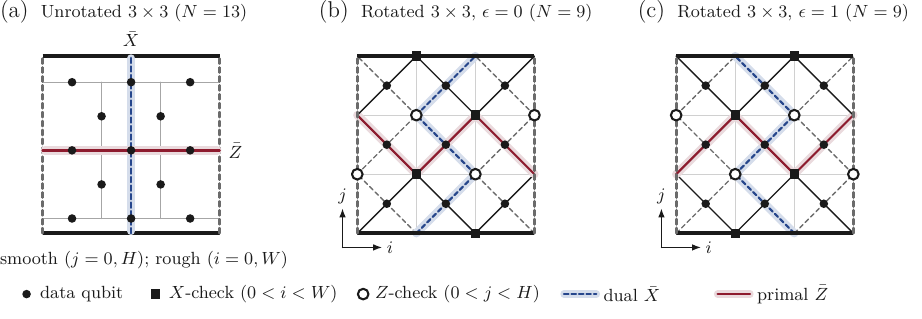}
  \caption{Patches with $(d_X,d_Z)=(3,3)$. (a)~The unrotated code has 13 qubits, fused smooth boundaries at $j=0,H$ and free rough boundaries at $i=0,W$. (b),(c)~Both rotated parities have nine qubits and four checks of each type. Vertical dual and horizontal primal zigzags represent $\bar X$ and $\bar Z$, respectively.}
  \label{fig:S1_rotated}
\end{figure}

On a rotated $W\times H$ patch ($W,H\ge2$), each unit cell carries one data qubit and two crossing diagonals (Fig.~\ref{fig:S1_rotated}). For checkerboard parity $\epsilon\in\{0,1\}$, vertices $(i,j)$ with $i+j\equiv\epsilon\pmod2$ are primal and the rest are dual. We place $X$ checks at primal vertices with $0<i<W$ and $Z$ checks at dual vertices with $0<j<H$, wiring the omitted primal vertices separately on the left and right boundaries and the omitted dual vertices separately on the bottom and top boundaries. Opposite checks meet only across a grid edge: interior edges share two cells and boundary edges omit one check, so all checks commute and no corner carries a weight-one check.

\begin{proposition}[Arbitrary-parity rank sum, distances, and dual-gradient kernel]\label{prop:S1_rot}
For all integers $W, H\ge 2$ and either checkerboard parity $\epsilon\in\{0, 1\}$, all rotated $X$-checks and $Z$-checks are linearly independent, satisfy
\begin{equation}
  \dim D_X = \tfrac{1}{2}\bigl[(W-1)(H+1) - (-1)^\epsilon \delta_W \delta_H\bigr], \qquad
  \dim D_Z = \tfrac{1}{2}\bigl[(W+1)(H-1) + (-1)^\epsilon \delta_W \delta_H\bigr], \label{eq:S1_rot_individual}
\end{equation}
where $\delta_n = \mathbf{1}_{n\text{ even}}$, so $\dim D_X + \dim D_Z = HW - 1$ identically.
In addition, $d_X = H$, $d_Z = W$, and $D_X^\perp = \operatorname{im}(\nabla)$ is the space of dual-graph gradients with bottom terminal fixed to $\psi_{\mathrm{bot}} = 0$ and top terminal $\psi_{\mathrm{top}} = T$.
\end{proposition}

\begin{proof}
Any linear relation among primal checks has constant coefficients along each diagonal, which vanish upon tracing diagonals left to $i=0$; tracing dual diagonals down to $j=0$ similarly establishes independence of the dual checks. Counting the two parities with $\sum_{i=0}^n(-1)^i=\delta_n$ and $\sum_{i=1}^{n-1}(-1)^i=-\delta_n$ gives Eq.~\eqref{eq:S1_rot_individual}.

Each column gives a vertical dual zigzag and each row a horizontal primal one. Each vertical zigzag meets each horizontal zigzag once, so any logical operator of one type meets every disjoint zigzag of the other, giving the stated distances. Interior dual stars and the top terminal star span a subspace of $D_X^\perp$ of dimension $HW-\dim D_X$, proving equality.

Primal-dual exchange transposes $(H,W)$ and flips $\epsilon$, identifying $S_M$ with the transposed Bob channel. At $p_X=0$, $S_M=1$ when $B$ contains a primal left-to-right crossing ($c_z=1$) and $S_M=1/2$ otherwise, recovering $S=[1+\pr(c_z=1)]/2$.
\end{proof}

Each infinite diagonal lattice embeds isomorphically onto $\mathbb{Z}^2$ via $(i, j)\mapsto ((i+j)/2, (i-j)/2)$ (up to a half-integer shift), altering physical $\ell_\infty$ distances by at most a factor~$2$.
Substrips of $w$ consecutive columns retain complete interior $X$-stars and transmit at most $Hw$ bits.

\paragraph*{Computing the phase from a strip.}
Bob restricts any $Y'_B\in\mathcal C(U)$ and Alice's strip outcomes to the substrip, evaluates the wired posterior correlation $D=(Z_+-Z_-)/(Z_++Z_-)$~\cite{Bravyi2014} from Table~\ref{tab:S1_notation}, and XORs the resulting decision with $x_B\cdot Y'_B$. Changing representatives by $\delta_B\in L_B^\perp$ shifts both terms by $x_B\cdot\delta_B$ since $(0,\delta_B)\in D_X^\perp$. With fair tie-breaking the decision law is unchanged.

\subsection{Known errors and variable message lengths}\label{sec:S1_flags_markov}

\paragraph*{One parity bit for heralded errors.}
Suppose the locations of all readout errors on $M$ and phase flips on $B$ are public. Alice corrects her readout along a logical-$X$ path and sends $x_M\cdot\omega$, while Bob corrects the known phase flips on $B$. On surviving layouts this determines $\ell_Z$ by Eq.~\eqref{eq:S1_frames}. On collapsed layouts the $X$ checks give $x_B\cdot u_B$, so Bob knows $T$ and prepares $|T_X\rangle$. Thus $P_M(1)=1$ and $F_M(1)=S_M$ for every layout and any allowed $p_X$, giving $F(1)=S$; for $p_X=0$, $S=[1+\pr(c_z=1)]/2$. Perfect readout alone does not reveal the phase flips on $B$.

\paragraph*{From an expected length to a hard budget.}
Suppose $\Pi$ attains $F(\Pi)\ge1/2+\delta$ at mean length $\bar b$ for fixed $\delta>0$. We truncate $\Pi$ at $b_{\max}=\lceil4\bar b/\delta\rceil$ and output $I_2/2$ on overflow, which occurs with probability at most $\delta/4$ by Markov's inequality, or zero when $\bar b=0$. Replacing the output by $I_2/2$, which has Bell overlap $1/4$, reduces the mean fidelity by at most $(3/4)(\delta/4)=3\delta/16$. Thus $C^{\leftrightarrow}(1/2+3\delta/4)\ge cH\ln H$ implies $\bar b\ge(\delta/4)(cH\ln H-1)=\Omega_\delta(H\ln H)$.

%% file: supp/sec02_strip_protocol.tex
\section{Phase decoding and the strip protocol}\label{sec:S3_ordered}

Section~\ref{sec:S2_experiments} fixes the phase-decoding experiments and cost conventions used throughout the upper and lower bounds. Under $\mathcal O_{\rm full}$, the overlap of the two logical phase sectors decays exponentially with strip width (Sec.~\ref{sec:S3_mirror}), so Alice needs to send only the measured outcomes in a boundary strip of width $O(\ln H)$ whenever it fits inside the patch.

\subsection{Three phase experiments}\label{sec:S2_experiments}

In the dual-potential representation of Sec.~\ref{sec:S1_rotated}, we pin $\psi_{\rm bot}=0$ and draw the interior vertex bits together with $\psi_{\rm top}=T$ independently and uniformly, targeting the terminal sign $\tau=(-1)^T$. Table~\ref{tab:S2_experiments} compares the two physical observation channels with a separate-record experiment $\mathcal P$. In the physical experiment both records probe the same spin configuration, whereas in $\mathcal P$ they probe independent interior configurations conditional on $(M,T)$. This reference law lets us compare separated windows in Sec.~\ref{sec:S2_wide}.

\begin{table}[tbp]
  \caption{Phase experiments at public layout $M$. Only the physical inputs, which share the field $\psi$, are used for communication.}
\label{tab:S2_experiments}
\footnotesize
\setlength{\tabcolsep}{5pt}
\renewcommand{\arraystretch}{1.15}
\begin{tabular}{@{}lp{3.4cm}p{5.0cm}p{4.0cm}@{}}
\toprule
Experiment & Who sees which variables & Latent fields and reports & Optimal bias / error \\
\midrule
Zero-bit ($\mathrm{Bob}$) & Bob sees $(M, Y_B)$; Alice silent & Shared $\psi$; $Y_B = (\nabla\psi)|_B \oplus e_B$ & $2P(0) - 1 = \beta_{\mathrm{Bob}}$, $e_{\mathrm{Bob}} = (1 - \beta_{\mathrm{Bob}})/2$ \\
Full-record ($\mathrm{full}$) & Bob sees $(M, Y_A, Y_B)$ & Single shared $\psi$; both reports & $2P(N) - 1 = \beta_{\mathrm{full}}$, $e_{\mathrm{full}} = (1 - \beta_{\mathrm{full}})/2$ \\
Separate-record ($\mathcal{P}$) & Alice sees $(M, y_A)$; Bob sees $(M, y_B)$ & Shared $(M, T)$, \emph{independent} $\psi_A, \psi_B$ & $\beta_{\mathcal{P}} = \TV(P_0^{\mathcal{P}}, P_1^{\mathcal{P}})$, overlap $h_{\mathcal{P}} = 1 - \beta_{\mathcal{P}}$ \\
\bottomrule
\end{tabular}
\end{table}

Conditional on $T = t\in\{0, 1\}$, the law of $\mathcal{P}$ factors over the two independent interior fields,
\begin{equation}
  P_t^{\mathcal{P}}(M, y_A, y_B) = \pr(M)\,\pr_A(y_A\mid M, t)\,\pr_B(y_B\mid M, t), \label{eq:S2_P_sep}
\end{equation}
with overlap mass $h_{\mathcal{P}} = \sum_{M, y_A, y_B}\min\bigl(P_0^{\mathcal{P}}, P_1^{\mathcal{P}}\bigr) = 1 - \beta_{\mathcal{P}}$.

For targets stated as a phase error $\varepsilon\ge0$ we write
\begin{equation}
  C_{\mathrm{err}}^{\leftrightarrow}(\varepsilon) = \min\bigl\{b\in\mathbb{Z}_{\ge 0} : 1 - P^{\leftrightarrow}(b) \le \varepsilon\bigr\}, \qquad
  C_{\mathrm{err}}^{\to}(\varepsilon) = \min\bigl\{b\in\mathbb{Z}_{\ge 0} : 1 - P^{\to}(b) \le \varepsilon\bigr\}, \label{eq:S2_Cerr}
\end{equation}
with the value $\infty$ if $\varepsilon < 1 - P(N)$ is unattainable even with the full record.
For Bell targets $F_*\in[0, 1]$ we likewise write $C_o(F_*) = \min\{b\in\mathbb{Z}_{\ge 0} : F_o(b)\ge F_*\}$, with $C_o(F_*)=\infty$ if $F_o(N) < F_*$.

\subsection{From a finite patch to the width of a strip}\label{sec:S3_mirror}

\begin{figure}[htbp]
  \centering
  \includegraphics[width=0.96\textwidth]{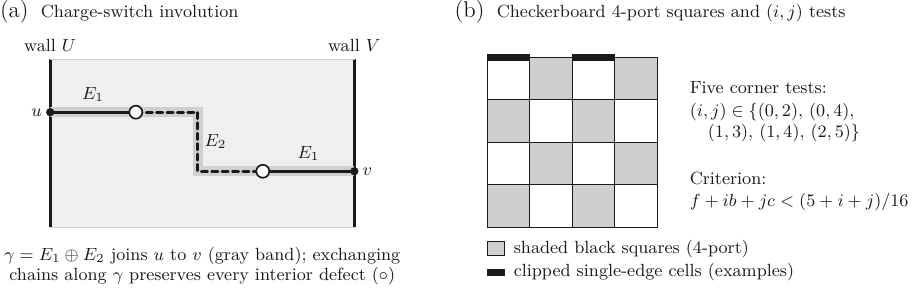}
  \caption{(a)~Chains $E_1$ (solid) and $E_2$ (dashed) have the same interior defects ($\circ$) and opposite wall parities. Exchanging $E_1$ and $E_2$ along $\gamma$ (gray) preserves weight and toggles both parities (Lemma~\ref{lem:S3_switch}). (b)~Black squares (shaded) and clipped edges (bold) in the checkerboard partition used for the analytic phase bounds of Sec.~\ref{sec:S4_disorder}. In Sec.~\ref{sec:S4_frustrated}, $(i,j)$ counts winning single-edge and two-edge configurations. The probabilities $f,b,c$ refer to joining all four corners, revealing only a specified bond and revealing only a specified pair, respectively.}
  \label{fig:S3_strip_plaquette}
\end{figure}

We now describe phase faults on the primal syndrome graph [main-text Fig.~2(a) and Fig.~\ref{fig:S3_strip_plaquette}(a)]. Each data qubit lies on a primal edge. Independent phase faults form chains, and each $X$ check detects the parity of incident faults. The left-wall representative $x_L$ follows a shortest logical-$X$ path of $H$ dual bonds between the smooth boundaries. For disjoint vertex sets $U,V$ in a planar subgraph $G$, we retain only the total charge parity in each set and resolve every other charge. At fixed public bond qualities, write $P(z)$ for this charge law and $\delta_{UV}$ for the simultaneous toggle of both totals, and define the Bhattacharyya overlap
\begin{equation}
  B_G(U, V) = \sum_z \sqrt{P(z) P(z\oplus\delta_{UV})}. \label{eq:S3_bhatt}
\end{equation}

Taking $U$ and $V$ to be the left and right vertical rough walls across width $W$, we write $z=(s,\ell)$ with interior syndrome $s$ and left-wall fault parity $\ell=x_L\cdot e$. Global parity conservation fixes the right-wall parity. Since $T=x_L\cdot Y\oplus\ell$, the terminal bias is $D=(-1)^{x_L\cdot Y}[P(s,0)-P(s,1)]/[P(s,0)+P(s,1)]$. Substitution gives
\begin{equation}
  B_G(U, V) = \E\bigl[\sqrt{1 - D^2}\mid\text{public bond qualities}\bigr], \label{eq:S3_bhatt_D}
\end{equation}
and $b(H,W):=\E B_G(U,V)=\E\sqrt{1-D^2}$. On rotated strips let $\bar b,\bar e$ be the maxima of $b_\epsilon,e_\epsilon$ over checkerboard parity $\epsilon$. For each placement use $1-|D|\le\sqrt{1-D^2}$ and average the unit vector $(\sqrt{1-D^2},|D|)$. Since $\beta=1-2e$,
\begin{equation}
  2 e(H, W) \le b(H, W) \le 2\sqrt{e(H, W)}, \qquad b(H, W)^2 + \beta(H, W)^2 \le 1. \label{eq:S3_eb_sandwich}
\end{equation}
Taking maxima gives $2\bar e\le\bar b\le2\sqrt{\bar e}$ and $\bar b^2+(1-2\bar e)^2\le1$, since $1-2\bar e=\min_\epsilon\beta_\epsilon$.
Forgetting syndrome information or convolving with independent bond noise only increases $B_G(U, V)$ by Cauchy--Schwarz.

\begin{lemma}[Seam factorization and charge-switch subadditivity]\label{lem:S3_switch}
Fix the public bond qualities.
\begin{enumerate}
  \item \emph{Seam factorization.} If a vertex set $I$ separates $U$ from $V$ into edge-disjoint subgraphs $G_1, G_2$, then $B_G(U, V) \le B_{G_1}(U, I)\, B_{G_2}(I, V)$.
  \item \emph{Cover subadditivity.} For arbitrary covers $U = \bigcup_i U_i$ and $V = \bigcup_j V_j$, $B_G(U, V) \le \sum_{i,j} B_G(U_i, V_j)$.
\end{enumerate}
\end{lemma}

\begin{proof}
(1)~Forget individual seam charges. Parity conservation fixes each half's total seam charge from the remaining charges on that half. The halves now factor, multiplying the two overlaps.

(2)~Draw independent chains $E_1,E_2$ conditioned on $z,z\oplus\delta_{UV}$, omitting zero-mass terms. The symmetric difference $E_1\oplus E_2$ has odd total degree on each wall and even degree elsewhere. Choose a simple path $\gamma$ from $U$ to $V$ deterministically from that difference [Fig.~\ref{fig:S3_strip_plaquette}(a)]. Exchanging the chains along $\gamma$ is a weight-preserving involution reversing both sectors.

Assign the endpoints of $\gamma$ deterministically to a covering pair $(U_i,V_j)$. Restricted to this assignment, the first chain before and after the switch gives a subcoupling. For finer sectors $y,y'=y\oplus\delta_{U_iV_j}$ the subcoupling mass is bounded by the geometric mean of $P_i(y)/P(z)$ and $P_i(y')/P(z\oplus\delta_{UV})$. Multiplying by the coarse overlap term cancels the denominators. Each fine pair fixes a unique coarse pair, so summing proves the bound.
\end{proof}

\begin{proposition}[Finite renormalization and rotated-lattice equivalence of $\mathcal{O}$]\label{prop:S3_O}
With $e(H, W)$ on unrotated strips and $\bar{e}(H, W)$ the parity maximum on rotated strips,
\begin{align}
  \mathcal{O} &\iff e(3\ell_0, \ell_0) < 192^{-2} \quad\text{for some } \ell_0\in\mathbb{N} \nonumber\\
  &\iff \bar{e}(3\ell_0, \ell_0) < 192^{-2} \quad\text{for some } \ell_0\in\mathbb{N} \nonumber\\
  &\iff e(H, W) \le C(1 + H)e^{-cW} \quad(\forall\, H, W\ge 1) \nonumber\\
  &\iff \bar{e}(H, W) \le C'(1 + H)e^{-c'W} \quad(\forall\, H, W\ge 1). \label{eq:S3_O_equiv}
\end{align}
Specifically, a test passed at scale $\ell_0$ on one lattice implies, on that lattice, $e(H, W) \le \frac{1}{2}\lceil H/\ell_0\rceil 2^{-\lfloor(W-1)/\ell_0\rfloor}$ (and identically for $\bar{e}(H, W)$).
\end{proposition}

\begin{proof}
We start from a boundary interval of at most $\ell_0$ vertices, or $\ell_0$ coordinate spacings on the rotated lattice, and cut the strip at $\ell_\infty$ distance $\ell_0$ from this interval, assigning rotated corner diagonals to the interior so none skips the rim. Along each of the at most four straight sides, fusing vertices behind the near source plane and completing the slab to a $3\ell_0\times\ell_0$ rectangle with fresh bonds bounds each mean inner overlap by $b(3\ell_0,\ell_0)$, or by the parity maximum $\bar b(3\ell_0,\ell_0)$.

Cover the rim by at most 12 intervals of length $\ell_0$. Independence across the seam and Lemma~\ref{lem:S3_switch} give contraction $4\cdot12\,b(3\ell_0,\ell_0)\le96\sqrt{e(3\ell_0,\ell_0)}<1/2$ per shell, also for the parity maxima. Each shell advances at most $\ell_0$. Iterating $\lfloor(W-1)/\ell_0\rfloor$ times from $\lceil H/\ell_0\rceil$ left-wall intervals gives the stated error bound by Eq.~\eqref{eq:S3_eb_sandwich}.

Starting from one vertex gives $\E B_{G'}(\{u\},V)\le Ce^{-c\operatorname{dist}_\infty(u,V)}$ on any subgraph, without a common-face condition. The diagonal isomorphism of Sec.~\ref{sec:S1_rotated} changes distances by at most a factor two. Splitting the starting wall into $O(H)$ vertices therefore gives $e,\bar e\le C(1+H)e^{-cW}$ on both lattices, passing both finite tests at large $\ell_0$.
\end{proof}

\paragraph*{One-way upper bound in main-text Theorem~1.}
For $S\ge F_*+\Delta$ with fixed $F_*>1/2$ and $\Delta>0$, Eq.~\eqref{eq:S1_sandwich} makes phase error at most $\Delta$ sufficient. Under $\mathcal O_{\rm full}$, Proposition~\ref{prop:S3_O} achieves this accuracy on a strip of width $w=O(\ln H)$ at one-way cost at most $2Hw$ whenever $w\le W$.

\FloatBarrier

%% file: supp/sec03_converse.tex
\section{Interactive communication lower bound}\label{sec:S2_converse}

We next bound the phase bias of an interactive protocol under $\mathcal D_{\rm Bob}$. For $0<m<1/2$, $0\le r<1/2$, and $0<p_Z<1/2$, the simulation in Sec.~\ref{sec:S2_sim} hides the phase in $\Theta(H)$ independent signs across transverse layers (Fig.~\ref{fig:S2_geom}). When $W\le e^{a_0H}$ for sufficiently small $a_0>0$, the transcript bound in Sec.~\ref{sec:S2_twoweight} forces $\Omega(H\ln H)$ bits for any fixed positive bias. Section~\ref{sec:S9_width} handles $m=1/2$ with $r>0$.

\subsection{Boundary correlations and the disorder test}\label{sec:S2_pfaffian}

A Pfaffian identity for spins on one face extends the finite disorder test to exponential decay on every subgraph, as required in Sec.~\ref{sec:S2_sim}.

We express vertex potentials as Ising spins $\sigma_v = (-1)^{\psi_v}$ with a free global sign, so each bond report is a noisy product $\xi_e\in\{\pm 1\}$ with flip rate $0 < q_e \le 1/2$ and visibility $v_e = 1 - 2q_e\in[0, 1)$. Erased bonds have $q_e = 1/2$ and $v_e = 0$, while noiseless reports follow by continuity below.
At fixed public bond qualities and supported observations, we set $x_e = v_e\xi_e\in(-1, 1)$ and $Z_A = \sum_{\partial E = A}\prod_{e\in E} x_e$ for even vertex sets $A$.
Expanding $\prod_e(1 + x_e\sigma_i\sigma_j)$ yields the posterior spin moments $\langle\sigma_A\rangle = Z_A/Z_\varnothing$.

\begin{lemma}[Signed cofacial Pfaffian identity and exit bound]\label{lem:S2_cofacial}
On any embedded planar graph $G$ with arbitrary signed weights $x_e\in(-1, 1)$ ($Z_\varnothing > 0$), let $s$ followed by an ordered odd list $I = (t_1, \dots, t_{2j-1})$ lie in cyclic order on a single face boundary.
Then
\begin{equation}
  Z_{\{s\}\cup I}\, Z_\varnothing = \sum_{i=1}^{2j-1} (-1)^{i-1} Z_{\{s, t_i\}}\, Z_{I\setminus\{t_i\}}, \label{eq:S2_pfaff}
\end{equation}
whereas for an ordered list $I$ of either parity cofacial with $s$ in the same order and any assignment $z\in\{\pm1\}^{|I|}$,
\begin{equation}
  \bigl\langle \sigma_s \ind_{\{\sigma_I = z\}}\bigr\rangle
  = \tfrac{1}{2}\sum_{i\in I} z_i\,\langle\sigma_s\sigma_i\rangle\,
  \pr\bigl(\sigma_{I\setminus\{i\}} = (-z_{<i}, z_{>i})\mid Y, M\bigr). \label{eq:S2_cofacial}
\end{equation}
Consequently, disclosing the true spins on $I$ yields pointwise conditional advantage obeying
\begin{equation}
  \bigl|\E[\sigma_s\mid \sigma_I, Y, M]\bigr|\ \text{has mean over }\sigma_I\text{ at most }\sum_{i\in I} |\langle\sigma_s\sigma_i\rangle|, \label{eq:S2_exit_pt}
\end{equation}
and averaging over $(Y, M)$ yields $d(s; I) := \E\bigl[|\E[\sigma_s\mid \sigma_I, Y, M]|\bigr] \le \sum_{i\in I} a(s, i)$, where $a(u, v) := \E|\langle\sigma_u\sigma_v\rangle|$.
\end{lemma}

\begin{proof}
In each product fix the doubled edges $D$ and single edges $F$, where $\partial F=\{s\}\cup I$. A proposed first boundary must match $\partial D$ in parity on every component of $F$, including isolated vertices. Solving on spanning trees gives equal multiplicity for all feasible assignments.

The components partition the cyclic marks into noncrossing even blocks. Each intervening gap contains whole even blocks, so alternating signs starting with $-1$ at $s$ sum to zero on each block. If $\partial D$ is even on every component, the right-hand side of Eq.~\eqref{eq:S2_pfaff} sums over the block of $s$ with $s$ omitted, giving one. If exactly two components are odd and one contains $s$, the other contributes zero. All remaining patterns have no matching term. This proves the identity for signed weights~\cite{Groeneveld1978,Aizenman2019}; when a face boundary is nonsimple, inserting noiseless copies of repeated boundary vertices on a regular neighborhood reduces the claim to a simple face.
Expanding $\ind_{\{\sigma_I = z\}} = 2^{-|I|}\sum_{S\subseteq I} z_S \sigma_S$ and applying Eq.~\eqref{eq:S2_pfaff} to every odd $S\subseteq I$ gives Eq.~\eqref{eq:S2_cofacial}, where the sign reversals on $z_{<i}$ absorb the alternating cofactors.

For each $i$ the shifted probabilities sum to one over $z_{I\setminus\{i\}}$ and are independent of $z_i$. Summing over $z_i$ cancels the factor $1/2$, giving Eq.~\eqref{eq:S2_exit_pt} by the triangle inequality.
\end{proof}

\paragraph*{Perturbing cofacial moments.}
For $d$ spins in cyclic order on one face with free global sign, let $A$ be the skew matrix of pair moments above the diagonal. By Eq.~\eqref{eq:S2_pfaff}, their law is $P_A(z)=2^{-d}\sum_{S\text{ even}}\operatorname{Pf}(A_S)z_S$, with $z_S=\prod_{i\in S}z_i$. The Pfaffian expansion is polynomial in the pair moments. For every supported observation, $Z_\varnothing>0$, so these moments extend continuously to noiseless bonds. For arbitrary skew $A$, the same formula defines a signed mass. Changing an upper entry $A_{ij}$ by $\delta$ adds $\delta z_i z_j P_{\widehat{i,j}}(z_{<i},-z_{i+1:j-1},z_{>j})/4$ by Pfaffian expansion, where the marginal omits $i,j$. The increment therefore has $\ell^1$ norm at most $|\delta|\|P_A\|_1$. Iterating and telescoping gives, also after multiplication by any common scalar,
\begin{equation}
 \|P_{A+\Delta}-P_A\|_1\le (e^\eta-1)\|P_A\|_1,\qquad
 \eta=\sum_{i<j}|\Delta_{ij}|. \label{eq:S2_pf_perturb}
\end{equation}

\begin{proposition}[Finite renormalization and rotated-lattice equivalence of $\mathcal{D}$]\label{prop:S2_D}
Let $\beta(H, W)$ be the mean wired terminal advantage on the unrotated lattice and $\widehat{\beta}(H, W)$ its maximum over both checkerboard parities on the rotated lattice. Then
\begin{align}
  \mathcal{D} &\iff (8kh)^2 \beta(h, 2kh + 1)^k < 1 \quad\text{for some } h, k\in\mathbb{N} \nonumber\\
  &\iff (8kh)^2 \widehat{\beta}(h, 2kh)^k < 1 \quad\text{for some } h, k\in\mathbb{N} \nonumber\\
  &\iff \beta(H, W) \le C(1 + W)e^{-cH} \quad(\forall\, H, W\ge 1) \nonumber\\
  &\iff \widehat{\beta}(H, W) \le C'(1 + W)e^{-c'H} \quad(\forall\, H, W\ge 1). \label{eq:S2_D_equiv}
\end{align}
Under $\mathcal{D}$, every deterministic subgraph $G'$ of either lattice satisfies the averaged cofacial decay
\begin{equation}
  a_{G'}(u, v) = \E\bigl|\langle\sigma_u\sigma_v\rangle_{G'}\bigr| \le C_0 e^{-c_0\|u - v\|_\infty} \label{eq:S2_sub_decay}
\end{equation}
for all cofacial pairs $(u, v)$, with constants independent of $G'$.
\end{proposition}

\begin{proof}
For a cofacial pair $(s,t)$ in a deterministic subgraph $G'$ with $\|s-t\|_\infty>R=kh$, we cut the graph along the $\ell_\infty$ square of radius $R$ about $s$, placing bonds incident to the strict interior together with any inner corner diagonals in $U$ and the remaining bonds in $V$. The shared rim $I$ has at most $8R$ sites. Disclosing their relative spins separates the two experiments, and $\sigma_s\sigma_t$ factors through a reference rim spin. Conditional Jensen's inequality, gauge invariance, and Eq.~\eqref{eq:S2_exit_pt} on both sides give
\begin{equation}
  a_{G'}(s, t) \le d_U(s; I)\, d_V(t; I) \le \Bigl(\sum_{i\in I} a_U(s, i)\Bigr)\Bigl(\sum_{j\in I} a_V(j, t)\Bigr). \label{eq:S2_shell_step}
\end{equation}

In $U$, the original face containing $(s, t)$ links $s$ to the exterior of the cut. In $V$, excising the open square merges that face with every rim site $j\in I$, preserving cofaciality across all subsequent excisions.

For each $i\in I$, we orient the displacement $R=kh$ vertically. Completing any missing bonds in the $2R\times2R$ square and disclosing relative spins on $k+1$ horizontal cuts spaced by $h$ can only increase $a_U(s,i)$. The $k$ cut-to-cut increments are independent fair bits with disjoint slab interiors, while along-cut bonds and the half-space behind $s$ carry no increment information. Hence $a_U(s,i)\le\beta^k$ with $\beta=\beta(h,2kh+1)$, or $\widehat\beta(h,2kh)$ on the rotated grid. Summing over both rim indices gives contraction $(8kh)^2\beta^k<1$, and iterating on disjoint edge sets proves Eq.~\eqref{eq:S2_sub_decay}.

Because the rotated diagonal lattice is isomorphic to $\mathbb{Z}^2$ with $\ell_\infty$ distances changing by at most a factor~$2$, Eq.~\eqref{eq:S2_sub_decay} holds on one lattice if and only if the same decay holds on the other.
To recover wired strip decay $\beta(H, W)\le C(1+W)e^{-cH}$, disclose relative signs on the first interior row (bounding the bottom row by~$1$) and apply Eq.~\eqref{eq:S2_exit_pt} from the $W$ interior sites to the wired top wall (stopping before any radius-$R$ square meets the top).
Conversely, $\beta(H, W)\le C(1+W)e^{-cH}$ passes the finite test at $k = 1$ and large $h$.
\end{proof}

\subsection{Isolating the hidden signs}\label{sec:S2_sim}

\begin{figure}[tbp]
  \centering
  \includegraphics[width=0.96\textwidth]{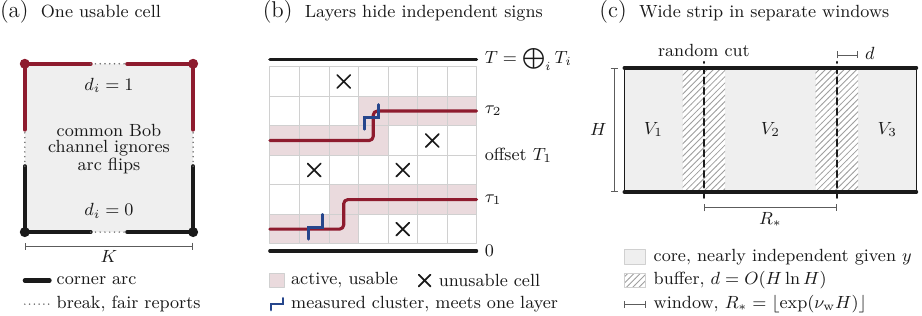}
  \caption{Location of the hidden signs. (a)~Four breaks divide the rim of a usable cell into corner arcs. The invariant core of Bob's channel is unchanged when whole arcs flip, so Bob cannot detect the step from $d_i=0$ to $d_i=1$. (b)~Two of the $n\propto H$ layers, not to scale. Crossing layer $i$ adds $T_i$, with $\tau_i=(-1)^{T_i}$, and the layers avoid unusable cells. Each measured cluster meets at most one layer. (c)~On wider strips, buffers at randomly placed cuts separate the windows. The cores then factor up to a controlled relative error (Lemma~\ref{lem:S2_window_decomp}).}
  \label{fig:S2_geom}
\end{figure}

On a good geometry, we hide the logical phase in the product of $n=\Theta(H)$ independent signs $\tau_i\in\{\pm1\}$ along separated transverse cuts. Start with both terminal spins at $+1$. Multiplying the spins above each cut $i$ by $\tau_i$ sets the top spin to $\tau=\prod_i\tau_i$. To hide these signs from Bob, the cuts pass through cells where his channel is invariant under whole-arc flips [Fig.~\ref{fig:S2_geom}(a)], and each crossed cluster has bounded size, misses both terminals, and meets only one cut. For $m<1/2$ we test the measured components of $M$. At $m=1/2$ and $r>0$, the same tests apply to the informative measured subset $A_0\subseteq M$ of Sec.~\ref{sec:S9_width}, while Bob retains $B=M^c$.

On component $j$ of cut $i$, Bob holds a fair mask $Y_{ij}$ and Alice holds $X_{ij}=\tau_iY_{ij}Z_{ij}$ [main-text Fig.~2(c)]. The masks and noise signs are independent, with $\E Z_{ij}=\rho_{\rm aux}\in(0,1)$. Only the correlation reveals $\tau_i$. Bounded component size lets us draw the hidden noise from readout errors for $r>0$ or from retained phase faults for $r=0$, keeping $\rho_{\rm aux}$ independent of patch size.

\begin{lemma}[Channel inversion]\label{lem:S2_inversion}
Let $P_0,P_1$ be probability laws on a finite set with $P_1\le L P_0$ and $P_0\le L P_1$ for some $L\ge1$, and let $0<\epsilon<1/2$ with $\epsilon\le 1/(1+L)$. Then
\[
 R_b=\frac{(1-\epsilon)P_b-\epsilon P_{1-b}}{1-2\epsilon}\qquad(b\in\{0,1\})
\]
are probability laws with $(1-\epsilon)R_b+\epsilon R_{1-b}=P_b$. Consequently, if $N\sim\mathrm{Bernoulli}(\epsilon)$ is independent of a bit $t$, a draw from $R_{t\oplus N}$ has law $P_t$.
\end{lemma}

\noindent Nonnegativity follows from $\epsilon P_{1-b}\le\epsilon L P_b\le(1-\epsilon)P_b$, and the identity from direct expansion. For $k\le D$ independent rate-$s$ flips ($0<s<1/2$), apply the lemma to the flip-vector law and the bitwise-complement law. The likelihood ratio is at most $[(1-s)/s]^D$. Thus the flip vector can be written as $Z\oplus N\mathbf1$ with independent residual vector $Z\sim R_0$ and common flip $N$ of any rate $0<\epsilon\le\epsilon_D(s):=[1+((1-s)/s)^D]^{-1}$ for $D\ge1$.

\begin{proposition}[Whole-patch hidden-sign simulation]\label{prop:S2_sim}
Assume $0 < m < 1/2$, $0 \le r < 1/2$, $0 < p_Z < 1/2$, and $\mathcal{D}_{\mathrm{Bob}}$.
For some $\gamma_{\rm cut},c_1,C_1>0$ and $0<\rho_{\rm aux}<1$ depending only on the rates and passing scale, the following simulation realizes the exact law of $(M,Y_A,Y_B,\tau)$. Draw a public configuration $\mathcal R$ independent of the hidden signs, with exceptional event $E_{\rm bad}$ satisfying
\begin{equation}
  q_{\mathrm{bad}} = \pr(E_{\mathrm{bad}}) \le C_1(1 + W)e^{-c_1 H}. \label{eq:S2_qbad}
\end{equation}
For every $\mathcal R\notin E_{\rm bad}$,
\begin{enumerate}
  \item $n\ge\gamma_{\rm cut}H$ independent fair signs give $\tau=\prod_{i=1}^n\tau_i$,
  \item given the signs, Alice's and Bob's block pairs $(x^{(i)},y^{(i)})$ of lengths $k_i(\mathcal R)$ are independent across $i$, with conditional law for $\tau_i=\sigma$
  \begin{equation}
    \mu_\sigma(x^{(i)}, y^{(i)}) = 4^{-k_i}\prod_{j=1}^{k_i}\bigl(1 + \sigma\rho_{\rm aux}\, x_j^{(i)} y_j^{(i)}\bigr), \label{eq:S2_block_law}
  \end{equation}
  \item each party generates the physical input locally from the corresponding blocks and $\mathcal R$, preserving worst-case depth $b$.
\end{enumerate}
\end{proposition}

\begin{proof}
We work in physical coordinates on both lattices and represent each bit $t\in\F$ by the sign $(-1)^t$. For the cell side $K$ chosen below, take $H_0(K)$ large enough that $H\ge H_0(K)$ gives at least $32$ cell rows. For smaller $H$, declare the geometry bad, draw a fair terminal bit $T$, and sample the physical law directly. Increasing $C_1$ ensures Eq.~\eqref{eq:S2_qbad} for these sizes.

\emph{1. Splitting a noisy cell into channels with a flag.}
By strictness and continuity of the finite test (Proposition~\ref{prop:S2_D}), we choose $0<p'<p_0\le p_Z$ still in $\mathcal D_{\rm Bob}$, with equality $p_0=p_Z$ exactly when $r>0$. We flag each bond independently with probability $\lambda_B=1-(1-2p_0)/(1-2p')$, returning a fair report on flagged retained bonds and $\mathrm{BSC}(p')$ otherwise so that forgetting the flags recovers $\mathrm{BSC}(p_0)$.
We partition the middle half of the patch into $J=\Theta(H/K)$ rows of $K\times K$ cells [Fig.~\ref{fig:S2_geom}(a)], using $\max(1,\lceil(W-1)/K\rceil)$ columns on the unrotated lattice. On the rotated lattice we take $K$ divisible by four, start at a height where every cell corner is a dual vertex, and use $\lceil W/K\rceil$ columns. Rightmost partial cells are completed with independent auxiliary spins, bond types, flags, and reports that are marginalized at the end, and every seam bond is assigned to a single cell.

Integrating uniform interior spins inside each cell $C$ defines a Bob channel $W_C(y\mid x)$ from the perimeter port spins $x$ to the internal Bob reports $y$.

Along the middle half of each cell side, we search for $2a$ consecutive sites whose incident edges are all flagged. Trials spaced by one unused site are independent and succeed with probability at least $\lambda_B^{8a}$. We place a break at the center of the first successful run and share it across the seam; on failure we use a common deterministic split, mark both adjacent cells unavailable, and retain their original channels. The four side breaks partition the cell perimeter into four corner arcs.
For the group $G_{\mathrm{arc}}$ of up to $16$ whole-arc spin flips, define the invariant core $W_0(y\mid x) = \min_{g\in G_{\mathrm{arc}}} W_C(y\mid gx)$.
For any port translation $t$, extend $t$ to the interior and translate reports by the corresponding gradient $\pi_t$. Gauge covariance gives $W_C(\pi_t y\mid tx)=W_C(y\mid x)$, and because $t$ commutes with every arc flip, $W_0$ inherits the same covariance. Thus the unnormalized mass $b_C=\sum_yW_0(y\mid x)$ is independent of the entire assignment $x$.

Given the layout and flags, we select the core channel $W_0/b_C$ with probability $b_C$ and the residual $(W_C-W_0)/(1-b_C)$ otherwise, using independent tag coins across cells and omitting any branch of zero mass. Both channels are invariant under global complement.

With a uniform prior on the perimeter spins, let $A$ be their skew matrix of posterior pair moments given $y$. An arc flip $g$ replaces $A$ by $\operatorname{diag}(g)A\operatorname{diag}(g)$, with $\eta\le2s_y$ for $s_y=\sum_{\rm cross}|A_{ij}|$ over pairs on distinct arcs. By Eq.~\eqref{eq:S2_pf_perturb} the total variation is at most $\min\{1,(e^{2s_y}-1)/2\}\le4s_y$. Summing this bound over the at most 16 translates gives
\begin{equation}
  1 - b_C \le \E_y\bigl[\min(1, 64 s_y)\bigr] \le 64\,\E_y[s_y]. \label{eq:S2_bC_bound}
\end{equation}

When all four breaks succeed, the $2a$-site flagged gaps isolate their sites completely. Thus surviving cross-arc pairs have rim separation $d\ge 2a$ and $\ell_\infty$ distance at least $d/2$, with at most $8d$ pairs at separation $d$.
For any such flag configuration, the informative bonds form the diluted $p'$ model on the subgraph of unflagged edges. Since this model satisfies $\mathcal{D}_{\mathrm{Bob}}$, averaging over the independent layout and applying Proposition~\ref{prop:S2_D} gives $\E_{M,y}[s_y] \le \sum_{d\ge 2a} 8d\,C_0 e^{-c_0 d/2}$.
Choosing $a$ large and then $K$ large makes both break failure and residual-tag failure arbitrarily small.

\emph{2. Finding a linear number of separated layers.}
We call a cell $C$ \emph{usable} if all four side breaks succeed, its tag selects the invariant core, and no measured path in $M$ reaches $\ell_\infty$ displacement $K$ from any site of $C$ [Fig.~\ref{fig:S2_geom}(b)].
Because $m < 1/2$, subcritical bond percolation on $\mathbb{Z}^2$~\cite{Kesten1980,BollobasHarris2006,DuminilCopin2015} bounds the measured-arm failure probability by $C(K+1)^2 e^{-cK}$.
Usability depends only on the layout, flags, and tag coins within a radius-$K$ halo, so cells with identical index pairs modulo~$10$ are mutually independent.
Choose the marginal unusability rate $\eta$ small enough that $128\,\eta^{1/200} < 1/2$. Then any rooted king-connected set of $j$ cells has at least half unusable with probability at most $100\cdot 2^j \eta^{j/200}$. For each cell corner $v$, let $D(v)$ be the minimum cost from the bottom to $v$, charging $1$ to cross a usable cell and $0$ otherwise, and let $D_{\rm top}$ be the minimum of $D(v)$ over the top corners. Summing over at most $8^{2j}$ rooted king-connected sets of size $j\ge J$ bounds the probability that $D_{\rm top} < J/2$ by $q_{\mathrm{bad}} \le C_1(1 + W)e^{-c_1 H}$.

On the complementary good event, take $n = \lfloor J/16\rfloor \ge \gamma_{\rm cut} H$ thresholds $8i \le J/2$ and define $d_i(v) = \ind_{\{D(v)\ge 8i\}}$ at cell corners $v$, extending constantly along each arc and by $0$ below and $1$ above the band.
On any cell, corner costs differ by at most its charge, $0$ or $1$, so at most one index $i$ is nonconstant on any cell, and every active cell is usable.
Active cells at distinct levels $i\neq i'$ lie at distance $> K$, because closer cells have corners within three king steps. Any measured component meeting an active cell therefore misses both terminals, has at most $D_0 = 4(2K + 1)^2$ edges, and meets at most one active level $i$.

\emph{3. Completing the observations with the terminal held fixed.}
We draw independent fair bits $T_i$ with $\tau_i=(-1)^{T_i}$ and $T=\bigoplus_iT_i$. On good geometry, we draw a uniform zero-terminal skeleton $\psi^0$ together with Bob's word $y^0$ from the tagged channels and exterior bonds. Whole-arc invariance on active cells and complement invariance elsewhere preserve the likelihood of $y^0$ under every shift $\bigoplus_i T_i d_i$.

We then sample baseline cell interiors from the original posteriors given flags, ports, and $y^0$, and in each cell active at level $i$ also sample a second interior from the posterior with ports shifted by $d_i$. Their difference extends $d_i$ inside the active cell, while constant increments are extended by the same constant throughout. Complement symmetry makes these extensions valid for all combinations of shifts, so the baseline and extensions remain independent of the hidden bits, which enter only through $\widetilde\psi=\psi^0\oplus\bigoplus_iT_i d_i$.

On $E_{\rm bad}$ we reveal the $T_i$ and sample directly with terminals $(0,T)$ using the same tags and original posteriors. For every fixed bit vector, layout, and flag assignment, the resulting skeleton is uniform for each tag configuration, and mixing over tags restores the cell channels and interior priors, yielding the flagged physical law of $(\widetilde\psi,y^0)$ across both branches.

On good geometry, call a measured component $g$ \emph{touched} if $w_g = (\nabla d_i)|_g \neq 0$ at its unique active level $i$, and let $h_g$ equal $d_i$ on sites of $g$ and $0$ elsewhere.
We supply Bob with independent fair bits $Y_g\in\F$ and draw a fresh public uniform zero-terminal potential $A$.
Taking the sum over $g$ to be empty on $E_{\mathrm{bad}}$ and setting
\begin{equation}
  L = A \oplus \bigoplus_g Y_g h_g, \qquad \psi = \widetilde{\psi} \oplus L, \qquad Y_B = y^0 \oplus (\nabla L)|_B \label{eq:S2_gauge}
\end{equation}
makes $\psi$ conditionally uniform in its sector given every pre-gauge choice while keeping the retained noise residual $Y_B \oplus (\nabla\psi)|_B = y^0 \oplus (\nabla\widetilde{\psi})|_B$ pointwise unchanged.
Here Bob computes $Y_B$ on good geometry using only $(y^0, A, \{Y_g\}, \{h_g\})$, without $(T_1, \dots, T_n)$.

\emph{4. Simulating Alice's observations one layer at a time.}
When $r>0$, so that $p_0 = p_Z$, Alice requires on each touched component $g$ of at most $D_0$ measured bonds a rate-$r$ noisy report of $(T_i\oplus Y_g)w_g$ shifted by the public baseline $\nabla(\psi^0\oplus A)|_g$.
The two conditional report laws $P_0, P_1$ have likelihood ratio at most $L_* = [(1 - r)/r]^{D_0}$ in both directions. Applying Lemma~\ref{lem:S2_inversion} with $\epsilon = 1/(1 + L_*)$ and setting $\rho_{\rm aux} = 1 - 2\epsilon$, we give Alice $X_g = T_i \oplus Y_g \oplus N_g$, where $N_g\sim\mathrm{Bernoulli}(\epsilon)$ is hidden from both parties, and draw her report from $R_{X_g}$ to realize $P_{T_i\oplus Y_g}$ exactly, while untouched components use the baseline and ordinary readout noise.

When $r=0$, we instead draw the hidden noise from part of Bob's phase-flip rate. Keeping $\widetilde\psi$ and $y^0$ from Step~3 on the padded graph, we set $E_0=y^0\oplus(\nabla\widetilde\psi)|_B$, choose $s\in(0,1/2)$ satisfying $(1-2p_0)(1-2s)^2=1-2p_Z$, and modify Eq.~\eqref{eq:S2_gauge} as follows.

For each touched component $g$, the boundary set $J_g=\{e\in B:(\nabla h_g)_e=1\}$ has size $k_g\le D=4(D_0+1)$ by the vertex-degree bound and Step~2. Because measured components are vertex-disjoint, each retained edge belongs to at most two sets $J_g$. We therefore assign two noise slots to every retained edge, allocating one slot to each incident touched component $g$ with $e\in J_g$ in public order and leaving any remaining slots unallocated.

Applying Lemma~\ref{lem:S2_inversion} with $\epsilon=\epsilon_D(s)$, we write $R_k$ for the residual law on $k\le D$ slots so that XORing with one common rate-$\epsilon$ flip restores $k$ independent rate-$s$ flips.

With Bob's fair bits $Y_g$, hidden independent bits $N_g\sim\mathrm{Bernoulli}(\epsilon)$, Alice's bits $X_g=T_{i(g)}\oplus Y_g\oplus N_g$, and a fresh public uniform zero-terminal potential $A$, we set
\[
 \psi=\widetilde\psi\oplus A\oplus\bigoplus_g(Y_g\oplus N_g)h_g,\qquad
 Y_B=y^0\oplus\nabla\Bigl(A\oplus\bigoplus_gY_gh_g\Bigr)\big|_B\oplus Z.
\]
Bob forms $Z_e$ by XORing the two slots on $e$, drawing independent vectors $Z_g\sim R_{k_g}$ on allocated slots and independent rate-$s$ flips on unallocated slots. Alice adds $X_gw_g$ to the baseline $\nabla(\psi^0\oplus A)|_g$ on touched components and uses the baseline elsewhere, producing $Y_A=(\nabla\psi)|_M$ exactly.

Bob's total phase-error residual is $E_0\oplus E_{\rm add}$ with $E_{\rm add}=Z\oplus\bigoplus_gN_g(\nabla h_g)|_B$. On $E_{\rm bad}$ no slots are allocated: we use the direct sample from Step~3, report the measured gradients without error, and let Bob add the XOR of two independent rate-$s$ flips per retained edge. Averaging over $A$ makes $\psi$ uniform at fixed $T$ independently of both residuals. Adding $N_g$ restores independent rate-$s$ slots on good geometry, so $E_{\rm add}$ has independent $\mathrm{Bernoulli}(2s(1-s))$ entries on either branch. Mixing tags and flags across both branches gives independent rate-$p_0$ entries for $E_0$, hence rate $p_Z$ for their XOR.

Discarding the right-hand padding completes the simulation. For the converse, we condition on a good public configuration, including $A$, together with all independent local sampling coins, leaving only $(T_i,Y_g,N_g)$ random so that the blocks satisfy Eq.~\eqref{eq:S2_block_law} independently with $\rho_{\rm aux}=1-2\epsilon$.
\end{proof}

\subsection{Contraction of the bias by a transcript}\label{sec:S2_twoweight}

Unlike the usual noiseless XOR setting~\cite{Sawettamalya2025,Sherstov2026}, even the joint input need not determine $\prod_i\tau_i$. With the public configuration and protocol coins fixed, each transcript constrains the two inputs separately and therefore specifies a combinatorial rectangle~\cite{Kushilevitz1997} that can couple all layers on either side. Lemma~\ref{lem:S2_oneblock} bounds the bias attainable on one layer in terms of the divergence cost of the rectangle, and Theorem~\ref{thm:S2_converse} composes these bounds with nonproduct weights before summing over transcripts (see also Ref.~\cite[Eq.~(F10)]{ScavinoAlfaro2026}).

The unit of contraction must be the entire block: because all pairs in a block share one hidden sign, as in Ref.~\cite{Hadar2019}, $\E[\tau x_1x_2\mid Y]=0$, whereas tensoring the single-pair operator would yield $\rho_{\rm aux}^2y_1y_2$.

For one block of arbitrary length $k\ge 1$ with conditional mass $\mu_\sigma(x, y) = 4^{-k}\prod_{j=1}^k(1 + \sigma\rho_{\rm aux} x_j y_j)$ ($\sigma\in\{\pm 1\}$, $0 < \rho_{\rm aux} < 1$), write $Q = (\mu_+ + \mu_-)/2$, and define the conditional operators $(\mathcal{M}f)(y) = \E_Q[f(X)\mid y]$, $(\mathcal{N}g)(x) = \E_Q[g(Y)\mid x]$, and $(Kf)(y) = \E_Q[\tau f(X)\mid y]$.
For any tilted distribution $R(x, y) = Q(x, y)u(x)v(y)/Z$ ($u, v\ge 0$, $Z = \E_Q[uv] > 0$), define the rectangular divergence cost in nats
\begin{equation}
  G_Q(R) = 2 D(R\| Q) - D(R_X\| Q_X) - D(R_Y\| Q_Y) \ge 0. \label{eq:S2_GQ}
\end{equation}

\begin{lemma}[Whole-block single-sign contraction]\leavevmode\label{lem:S2_oneblock}%
Set $a = 1 - \rho_{\rm aux}$, $C = 2\rho_{\rm aux}/a^2$, and $c = \min\{e^{-1} 2^{-2C}, 1/(4C)\}$.
For every block length $k\ge 1$, every rectangular tilt $R = Q u(x)v(y)/Z$, and any binary sign functions $s(X), t(Y)\in\{\pm 1\}$,
\begin{equation}
  1 - \bigl|\E_R[\tau\, s(X) t(Y)]\bigr| \ge c\,e^{-C G_Q(R)}. \label{eq:S2_X5}
\end{equation}
For positive weights $v(X),w(Y)$, real $f(X)$ and $0<\theta\le\theta_0=2cC\le1/2$, put $d=1-\theta$. Then
\begin{equation}
  \E_Y\Bigl[(Kf)^2 \Bigl(\frac{w}{\mathcal{M}v}\Bigr)^d\Bigr]
  \le \eta_\theta^2\,\E_X\Bigl[f^2 \Bigl(\frac{\mathcal{N}w}{v}\Bigr)^d\Bigr], \qquad
  \eta_\theta = \exp\!\left[-\frac{\theta}{2C}\Bigl(1 + \ln\frac{\theta_0}{\theta}\Bigr)\right]. \label{eq:S2_X6}
\end{equation}
\end{lemma}

\begin{proof}
The proof proceeds in three steps: hypercontractivity at fixed sign bounds the log-likelihood ratio between $\mu_+$ and $\mu_-$ on any rectangle, data processing turns that divergence bound into the residual uncertainty~\eqref{eq:S2_X5}, and weighted Cauchy--Schwarz lifts Eq.~\eqref{eq:S2_X5} to the two-weight contraction~\eqref{eq:S2_X6}.

\emph{1. Forward and reverse hypercontractivity for a fixed sign $\sigma$.}
Under $\mu_\sigma$, every pair of nonnegative functions $u(X), v(Y)$ satisfies the two-function forms of the forward and reverse Bonami--Beckner inequalities~\cite[Thms.~3.1 and~3.2]{Mossel2004},
\begin{equation}
  \|u\|_a \|v\|_a \le \E_{\mu_\sigma}[uv] \le \|u\|_{1+\rho_{\rm aux}}\|v\|_{1+\rho_{\rm aux}} \label{eq:S2_hyper}
\end{equation}
in uniform marginal norms. For one coordinate normalize $u=1+\delta X$ and put $|\delta|=\tanh z$. The log ratio of $\cosh(qz)^{2/q}$ to $1+q\sinh^2 z$ has derivative of sign $q-1$ for $0<q<2$, $z>0$, by monotonicity of $\sinh z/z$. Thus $\|u\|_q^2$ lies above $1+(q-1)\delta^2$ for $q>1$ and below $1+(q-1)\delta^2$ for $q<1$. For slopes $\delta,\delta'$ both squared comparisons with $1\pm\rho_{\rm aux}|\delta\delta'|$ leave the gap $\rho_{\rm aux}(|\delta|-|\delta'|)^2\ge0$. Iterate on slice norms over independent coordinates at fixed $\sigma$.

\emph{2. The residual uncertainty in one sign [Eq.~\eqref{eq:S2_X5}].}
For any supported rectangular law $Q u v / Z$, put $Z_\sigma = \E_{\mu_\sigma}[uv]$, $R_\sigma = \mu_\sigma u v / Z_\sigma$, $D_\sigma = D(R_\sigma\|\mu_\sigma)$, and $J_\sigma = D((R_\sigma)_X\|Q_X) + D((R_\sigma)_Y\|Q_Y)$.
We use the variational inequality $\E_P[\ln\phi] \le D(P\|P_0) + \ln\E_{P_0}[\phi]$. Applying the upper inequality of Eq.~\eqref{eq:S2_hyper} to the two marginal density ratios raised to $1/(1+\rho_{\rm aux})$ yields $J_\sigma \le (1 + \rho_{\rm aux})D_\sigma$. Applying the lower inequality at the opposite sign $-\sigma$ and the variational inequality on each marginal to power $a$ yields
\begin{equation}
  \ln Z_{-\sigma} \ge \E_{R_\sigma}[\ln(uv)] - J_\sigma/a = \ln Z_\sigma + D_\sigma - J_\sigma/a, \label{eq:S2_Zratio}
\end{equation}
whence $\ln(Z_\sigma/Z_{-\sigma}) \le (2\rho_{\rm aux}/a^2) G_{\mu_\sigma}(R_\sigma)$ since $2D_\sigma - J_\sigma \ge a D_\sigma$.

We compare the probabilities of the decisions under the two signs. Extend $R$ by the original kernel $Q(\tau\mid X,Y)$. For $L=(s(X),t(Y))$, each nonempty event $L=\ell$ is a rectangle. Put
\[
 z_{\ell\sigma}=\E_{\mu_\sigma}[uv\,\ind\{L=\ell\}],\qquad
 q(\ell,\sigma)=\pr_R(L=\ell,\tau=\sigma)=z_{\ell\sigma}/(2Z),\qquad
 \widetilde q(\ell,\sigma)=q(\ell,-\sigma).
\]
Ignore rectangles of zero tilted mass. Full support of both sign laws gives positive mass to both signs on every remaining rectangle. Write $R_\ell$ and $R_{\ell\sigma}$ for the input laws conditioned on $L=\ell$ and on $(L,\tau)=(\ell,\sigma)$, respectively. Applying the log-mass bound just proved to the restricted rectangular weight and averaging gives
\[
 D(q\|\widetilde q)=\sum_{\ell,\sigma}q(\ell,\sigma)\ln\frac{z_{\ell\sigma}}{z_{\ell,-\sigma}}
 \le C\sum_{\ell,\sigma}q(\ell,\sigma)G_{\mu_\sigma}(R_{\ell\sigma}).
\]
Fix $\ell$ and write $d_\ell=D(q(\tau\mid\ell)\|\mathrm{Unif}\{\pm1\})$. Adjoining $\tau$ preserves the joint divergence because the conditional kernel of $\tau$ is unchanged. Expanding this divergence in the opposite order gives
\[
 \sum_\sigma q(\sigma\mid\ell)D(R_{\ell\sigma}\|\mu_\sigma)
 =D(R_\ell\|Q)-d_\ell .
\]

Each input separately is independent of $\tau$ under the reference law. Thus the averaged conditional $X$ divergence is $D((R_\ell)_X\|Q_X)+I_{R_\ell}(X;\tau)$, and likewise for $Y$. Subtracting these marginal terms gives
\begin{align*}
 \sum_\sigma q(\sigma\mid\ell)G_{\mu_\sigma}(R_{\ell\sigma})
 &=G_Q(R_\ell)-2d_\ell-I_{R_\ell}(X;\tau)-I_{R_\ell}(Y;\tau)\le G_Q(R_\ell),\\
 \sum_\ell q(\ell)G_Q(R_\ell)
 &=G_Q(R)+2H_R(L)-I_R(X;L)-I_R(Y;L)\le G_Q(R)+2\ln 2 .
\end{align*}
Indeed the last two mutual informations sum to at least $H_R(s)+H_R(t)\ge H_R(L)$. Reverse one decision if needed so that $\E_R[\tau st]=\xi=|\E_R[\tau st]|$. The event $st=\tau$ has probabilities $1-h$ and $h$ under $q$ and $\widetilde q$, with $h=(1-\xi)/2$. Data processing now gives
\begin{equation}
  \xi\ln\frac{1 + \xi}{1 - \xi} = D\bigl(\mathrm{Bern}(1 - h)\,\big\|\,\mathrm{Bern}(h)\bigr) \le C\bigl(G_Q(R) + 2\ln 2\bigr). \label{eq:S2_Phi}
\end{equation}
Since $\ln[1/(1-\xi)] - \xi\ln[(1+\xi)/(1-\xi)] = -(1-\xi)\ln(1-\xi) - \xi\ln(1+\xi) \le 1$, Eq.~\eqref{eq:S2_Phi} implies $1 - \xi \ge e^{-1} 2^{-2C} e^{-C G_Q(R)} \ge c\,e^{-C G_Q(R)}$, proving Eq.~\eqref{eq:S2_X5}.

\emph{3. Contraction with two weights [Eq.~\eqref{eq:S2_X6}].}
By weighted Cauchy--Schwarz, Eq.~\eqref{eq:S2_X6} is equivalent to $|\E_Q[\tau f g]| \le \eta_\theta$ whenever $\E_X[f^2(\mathcal{N}w/v)^d] = \E_Y[g^2(\mathcal{M}v/w)^d] = 1$.
Set $Z = \E_Q[|fg|]$ and $R = Q|fg|/Z$.
Applying the variational log inequality to $f^2(\mathcal{N}w/v)^d$ under $R_X$ and to $g^2(\mathcal{M}v/w)^d$ under $R_Y$ gives
\begin{equation}
  G_Q(R) \le -2\ln Z + d\,\E_R\Bigl[\ln\frac{vw}{(\mathcal{M}v)(\mathcal{N}w)}\Bigr] \le -2\ln Z + d\,G_Q(R), \label{eq:S2_Z_G}
\end{equation}
because $v/(\mathcal{M}v)$ has reference conditional mean~$1$ given $Y$, bounding its expected logarithm under $R$ by $D(R\|Q) - D(R_Y\|Q_Y)$, and $w/(\mathcal{N}w)$ contributes the symmetric conditional divergence.
Thus $Z\le e^{-\theta G_Q(R)/2}$.
Applying Eq.~\eqref{eq:S2_X5} to the signs of $f, g$ gives $|\E_Q[\tau f g]| \le Z(1 - c e^{-C G_Q(R)}) \le \exp[-\theta G_Q(R)/2 - c e^{-C G_Q(R)}] \le \eta_\theta$, minimizing at $C G_Q(R) = \ln(\theta_0/\theta)$.
\end{proof}

\begin{theorem}[All-budget doubly exponential interactive converse]\label{thm:S2_converse}
Suppose that on an event $G$ the records can be simulated locally from $n\ge j\ge1$ independent blocks of Eq.~\eqref{eq:S2_block_law}, with independent fair signs and target $\tau=\prod_i\tau_i$. Here $j$ is fixed, and the entire product law holds conditional on each simulator configuration in $G$, with common $\rho_{\rm aux}\in(0,1)$. Every interactive protocol of worst-case depth $b$ satisfies
\begin{equation}
 2P^{\leftrightarrow}(b)-1\le 1-\pr(G)\bigl(1-\exp[-cj\,2^{-Cb/j}]\bigr),
 \label{eq:S2_blocks}
\end{equation}
with $c,C$ from Lemma~\ref{lem:S2_oneblock}. In particular, under Proposition~\ref{prop:S2_sim}, even with randomization and arbitrary local quantum instruments at Bob,
\begin{equation}
  2P^{\leftrightarrow}(b) - 1 \le q_{\mathrm{bad}} + (1 - q_{\mathrm{bad}})\exp\bigl[-c_2 H\,2^{-C_2 b/H}\bigr], \qquad \forall\, b\ge 0, \label{eq:S2_double_exp}
\end{equation}
where $c_2 = c\gamma_{\rm cut}$, $C_2 = C/\gamma_{\rm cut}$, and $q_{\mathrm{bad}}\le C_1(1 + W)e^{-c_1 H}$.
\end{theorem}

\begin{proof}
Condition on a configuration in $G$ and fix the independent protocol and local sampling coins. The auxiliary noise remains hidden. Independence and the product target give $\mathcal{M}=\bigotimes_i \mathcal{M}_i$, $\mathcal{N}=\bigotimes_i \mathcal{N}_i$ and $K=\bigotimes_i K_i$.
If a block has length zero, its independent fair sign is unobserved, so $K_i=0$ and the conditional bias vanishes. Otherwise we compose Eq.~\eqref{eq:S2_X6} across independent blocks with arbitrary \emph{nonproduct} weights $v(X), w(Y)$.
For two independent groups $(X_0, Y_0)$ and $(X_1, Y_1)$, define the intermediate weights $v_1(y_0, x_1) = (\mathcal{M}_0 v)(y_0, x_1)$ and $w_1(y_0, x_1) = (\mathcal{N}_1 w)(y_0, x_1)$.
Applying Eq.~\eqref{eq:S2_X6} to group~$0$ at each fixed $x_1$ with weights $(v, w_1)$ sends input weight $(\mathcal{N}_0 \mathcal{N}_1 w / v)^d$ to output weight $(w_1 / v_1)^d$. Applying Eq.~\eqref{eq:S2_X6} to group~$1$ at each fixed $y_0$ with weights $(v_1, w)$ requires exactly the input weight $(w_1/v_1)^d$ and outputs $(w/(\mathcal{M}_1 \mathcal{M}_0 v))^d$.

By induction, the $n$-block product operator satisfies Eq.~\eqref{eq:S2_X6} with $\eta_\theta^n$ in place of $\eta_\theta$ for arbitrary nonproduct $v, w$.

The at most $2^b$ leaf rectangles $A_\ell\times B_\ell$ partition the inputs. For Bob's decision $s_\ell(Y)\in\{\pm1\}$, we take $f=\ind_{A_\ell}$ and $g=\ind_{B_\ell}s_\ell$ in the product bilinear bound, letting positive $v,w$ tend to the two indicators. With $z_\ell=Q(A_\ell\times B_\ell)$, H\"older's inequality gives
\begin{equation}
  \E_X\bigl[\ind_{A_\ell}(\mathcal{N}\ind_{B_\ell})^{1-\theta}\bigr] \le z_\ell^{1-\theta}\, Q_X(A_\ell)^\theta, \label{eq:S2_leaf_holder}
\end{equation}
and identically on Bob's side, bounding leaf $\ell$'s signed bias contribution by
\begin{equation}
  \bigl|\E_Q[\tau\,\ind_{A_\ell}(X)\ind_{B_\ell}(Y) s_\ell(Y)]\bigr|
  \le \eta_\theta^n\, z_\ell^{1-\theta}\bigl[Q_X(A_\ell) Q_Y(B_\ell)\bigr]^{\theta/2}. \label{eq:S2_X7}
\end{equation}
Because the disjoint rectangles $\{A_\ell\times B_\ell\}$ partition the full product space, both $\sum_\ell z_\ell = 1$ and $\sum_\ell Q_X(A_\ell) Q_Y(B_\ell) = 1$.

Applying H\"older's inequality with exponents $1/(1-\theta)$ and $1/\theta$, followed by Cauchy--Schwarz across the at most $2^b$ leaves, bounds the total bias by $\eta_\theta^n 2^{b\theta/2}$.
Choosing $\theta = \theta_0 2^{-C b/n}$ cancels the $b$ terms in the exponent to yield $\exp[-c n\, 2^{-C b/n}]$.
Since $n2^{-Cb/n}$ increases with $n$, averaging over configurations and coins with bias at most one on $G^c$ proves Eq.~\eqref{eq:S2_blocks}. Taking $G=E_{\rm bad}^c$ and $j=\lceil\gamma_{\rm cut}H\rceil$ gives Eq.~\eqref{eq:S2_double_exp}.
\end{proof}

For $\ln W\le c_1H/2$ the exceptional probability is $o(1)$. By Eq.~\eqref{eq:S1_sandwich}, $F\ge1/2+\delta$ requires bias at least $2\delta$, hence $H2^{-C_2b/H}=O_\delta(1)$ and $b=\Omega(H\ln H)$. See Sec.~\ref{sec:S1_flags_markov} for expected budgets and Sec.~\ref{sec:S9_width} for attainable precision.

\FloatBarrier

%% file: supp/sec04_budget_width.tex
\section{Communication at arbitrary budgets and widths}\label{sec:S9_direct}

At fixed noise rates, Bob can lose the phase on a square patch yet recover it at exponentially large width. When both records are individually disordered, each has a positive crossover exponent. For $r>0$, we extend the communication lower bound to widths whose exponential growth rate lies strictly below both exponents (Sec.~\ref{sec:S2_wide}). Section~\ref{sec:S9_width} gives the direct width range and the cost of attaining a prescribed accuracy. Section~\ref{sec:S9_critical} treats critical squares with perfect readout.

\subsection{Information shared by separated windows}\label{sec:S4_mixing}

Neighboring windows share a whole column of spins. Sections~\ref{sec:S4_crossover} and~\ref{sec:S2_wide} need a bound on the information across this column even when individual pair correlations are small.

\begin{lemma}[Whole-column buffer mutual information]\label{lem:S4_buffer_MI}
Assume $\mathcal{D}$ with i.i.d.\ public visibilities $v_e$ obeying $0 < \bar{v} = \E[v_e] < 1$.
In a strip of height $H$ and width $d$, fix the top and bottom spins. Let $X_{\rm left},X_{\rm right}$ be the side spins at interior heights and $Y$ the internal reports. Omit side-parallel bonds or assign them to neighboring bands on the unrotated lattice.
For every $A > 0$, there exists $d = d_H = O_A(H\ln(2+H))$ (uniformly over checkerboard parities and fixed end lists) such that
  \begin{equation}
    I(X_{\mathrm{left}}; X_{\mathrm{right}}\mid Y, T) \le e^{-A H}. \label{eq:S4_buffer_W9}
\end{equation}
\end{lemma}

\begin{proof}
\emph{1. Separating spins on a common face.}
Let $A,B$ be disjoint spin lists on one face, with $A$ consecutive in cyclic order. At fixed data, zeroing the cross moments $c_{ij}$ ($i\in A,j\in B$) in the free posterior gives $P_A P_B$ by block factorization of the Pfaffian. For $x=\sum_{i\in A,j\in B}|c_{ij}|$, Eq.~\eqref{eq:S2_pf_perturb} bounds the change in sum norm by $\min(2,e^x-1)\le4x$. Thus
\begin{equation}
  \|P_{AB} - P_A P_B\|_1 \le 4\sum_{i\in A, j\in B} |c_{ij}|. \label{eq:S4_W8}
\end{equation}

Next, consider a finite input $X$, hidden output $Z$, and observations $Y = (Y_0, J)$, where $y$ denotes a realization of $Y_0$ alone and $p_x := \pr(X = x\mid Y_0 = y)$.
Suppose a kernel $\nu_y$, independent of the prior on $X$, obeys $\E_{Y_0\mid X=x}\|P(Z\in\cdot\mid X=x, Y_0) - \nu_{Y_0}\|_1 \le \delta \le 2^{-16}$ for every input $x$, and suppose the conditional law of $J$ given $(X, Y_0, Z)$ dominates $\epsilon > 0$ times a reference probability law depending at most on $Y_0$.
For any prior on $X$ and any centered real $f(X)$ with variance $v_f$, write $s := \operatorname{Var}(f\mid Y_0 = y)$, $R_0(y) := \operatorname{Var}(\E[f\mid Y_0, Z]\mid Y_0 = y)$, $d_x(y) := \|P(Z\in\cdot\mid X=x, Y_0=y) - \nu_y\|_1$, and $d(y) := \sum_x p_x d_x(y)$. The law of total variance gives $0\le R_0(y)\le s$.

Subtracting $C(z) = \min(Q(z), \nu_y(z))$ from $Q_x(z) = P(Z=z\mid X=x, Y_0=y)$, where $Q := \sum_x p_x Q_x$, gives $R_0(y) \le 4\sum_x p_x f_x^2 d_x + 6 d \sum_x p_x f_x^2$.
Splitting on $d \le \sqrt{\delta}$ versus $d > \sqrt{\delta}$, where the latter event has probability at most $\sqrt{\delta}$, and applying Cauchy--Schwarz yields $\E\sqrt{R_0(Y_0)} \le (\sqrt{4\delta + 6\sqrt{\delta}} + \delta^{1/4})\sqrt{v_f} \le \frac{1}{2}\sqrt{v_f}$ for every input prior.
Under the common-component domination on $J$ given $(X, Y_0, Z)$, the total conditional variance given $Y_0 = y$ obeys $\E[\operatorname{Var}(\E[f\mid Y, Z]\mid Y)\mid Y_0 = y] \le (1-\epsilon)s + \epsilon R_0(y)$. Because $0\le R_0(y)\le s$, concavity gives $\sqrt{(1-\epsilon)s + \epsilon R_0(y)} \le (1 - \epsilon/2)\sqrt{s} + (\epsilon/2)\sqrt{R_0(y)}$, and Jensen's inequality gives the uniform contraction
\begin{equation}
  \E\sqrt{\operatorname{Var}(\E[f\mid Y, Z]\mid Y)} \le (1 - \epsilon/4)\sqrt{v_f}. \label{eq:S4_W7}
\end{equation}

\emph{2. Joining bands to form a buffer.}
Take a band of width $R=\lceil C_0\ln(2+H)\rceil$ with fixed end spins and interior side lists $X,Z$. Put in $J$ the reports and types of the at most $8(K+1)$ edges incident to $X$ within distance $K$ of either end. Put the rest in $Y_0$. A visibility-$v$ report has fair mass $1-v$, so $J$ has common mass at least $\epsilon=(1-\bar v)^{8(K+1)}>0$.

Temporarily free both end lists $U$ and take $X$ uniform. The lists $X,Z,U$ are cofacial and excising the corner edges separates $X$ from $(Z,U)$ by at least $\min(K,R)$.

Applying Eq.~\eqref{eq:S4_W8} and the deterministic-subgraph decay of Proposition~\ref{prop:S2_D} yields $\E\|P_{XZU\mid Y_0} - P_{X\mid Y_0} P_{ZU\mid Y_0}\|_1 \le C_1(e^{-c_1 K} + H^2 e^{-c_1 R})$.
For a prescribed end list $u$ use $\nu_{y,u}=P_{Z\mid Y_0=y,U=u}$ under the reference law with uniform $X$. Indeed, writing $P$ for the posterior at fixed $Y_0$ in the free experiment, the triangle inequality and marginalization give
\[
 \|P_{XZU}-P_{XU}P_{Z\mid U}\|_1
 \le \|P_{XZU}-P_XP_{ZU}\|_1+\|P_{XU}-P_XP_U\|_1
 \le 2\|P_{XZU}-P_XP_{ZU}\|_1 .
\]
The left side averages the distance from $\nu_{y,u}$ over $X,U$. After averaging over $Y_0$, gauge symmetry makes this distance identical for all $(x,u)$. The kernel is independent of the incoming prior, so choosing $K$ then $C_0$ large makes the distance at most $2^{-16}$ and verifies Eq.~\eqref{eq:S4_W7}.

Finally, we concatenate $n = \lceil C_A H\rceil$ bands of width $R$, giving total buffer width $d = n R = O_A(H\ln(2+H))$.
For each indicator $f = \ind_{\{X_{\mathrm{left}} = x\}}$, the centered posterior increment $\E[f\mid\text{past}, X_{\mathrm{current}}] - \E[f\mid\text{past}]$ updates at each band by Eq.~\eqref{eq:S4_W7}, so its final expected standard deviation is at most $(1 - \epsilon/4)^n$.
By Cauchy--Schwarz and summing over all at most $2^{H+1}$ values of $x$, the mean TV discrepancy $u$ between the posterior of $X_{\mathrm{left}}$ with and without $X_{\mathrm{right}}$ obeys $u \le 2^{H+1}(1 - \epsilon/4)^n$.
Coupling the two laws via their common mass bounds the conditional entropy difference by $[h_2(u) + u(H+1)]\ln 2$ nats, with $h_2$ the binary entropy in bits. Taking $C_A$ large proves Eq.~\eqref{eq:S4_buffer_W9}.
\end{proof}

\subsection{Phase recovery on wide patches}\label{sec:S4_crossover}

In the ordered regime, the strip error exponent controls the fidelity comparison in Sec.~\ref{sec:S5_ordering}. In the disordered regime, the residual phase information determines the crossover width $W_c(H)$ used in Sec.~\ref{sec:S2_wide}.

\begin{proposition}[Strip error exponent]\label{prop:S4_rates}
For an i.i.d.\ reflection-invariant channel with $0<\bar v=\E[v_e]<1$, let $h=2e=1-\beta$ and let $\bar h$ maximize $h$ over checkerboard parities on the rotated lattice ($\bar h=h$ on the unrotated lattice). Set
\begin{equation}
 \sigma=\inf_{H,W\ge1}\frac1W\ln\frac{H}{\bar h(H,W)} .
 \label{eq:S4_V1}
\end{equation}
Then $\sigma>0$ exactly under $\mathcal O$, and $h(H,W)\le H e^{-\sigma W}$ for every parity. As $H,W\to\infty$ without an aspect-ratio restriction,
\[
 -\ln\beta(H,W)=H\exp[-\sigma W+o(W)] .
\]
In particular, $-W^{-1}\ln h(H,W)\to\sigma$ if $\ln H=o(W)$.
\end{proposition}

\begin{proof}
The upper bound on $h$ is immediate from Eq.~\eqref{eq:S4_V1}. For the lower bound choose an $H_0\times W_0$ block attaining $h_0=\bar h(H_0,W_0)$. Weight the coupling of Lemma~\ref{lem:S3_switch}(2) for each ordered sector pair by the smaller sector mass. Both marginals are dominated by the original sector laws and summing both directions gives mass $h_0$. Let $T_{ij}$ be the part toggling sites $i,j$ on opposite walls, each of size at most $H_0$.

Juxtapose $k$ copies, reflecting alternate ones horizontally. Keep only tuples with matching toggles at each seam, so the changes cancel. Reflection preserves checkerboard parity even for odd $W_0$. On the unrotated grid sample missing vertical seam bonds identically in both chains. The restricted marginals remain dominated, so surviving mass lower-bounds the sector overlap.

To compute this mass, let $d$ denote the row or column sums of $T$ on the corresponding side. Start a bipartite walk with law $d/h_0$ on the left and use transitions $T_{ij}/d_i$ or $T_{ij}/d_j$ alternately, omitting zero degrees. The walk retains law $d/h_0$ on each successive side. Writing $V_l$ for the visited addresses, the sum of the matched products is
\[
 h_0\,\E\prod_{l=1}^{k-1}d(V_l)
 \ \ge\ h_0\exp\!\left(\sum_{l=1}^{k-1}\E\ln d(V_l)\right)
 \ \ge\ H_0(h_0/H_0)^k .
\]
The last inequality uses entropy at most $\ln H_0$ on each side.

Take $k=\lceil W/W_0\rceil$. Restricting the sign experiment to width $W$ discards reports and cannot decrease $h$. Stack at least $H/[2(H_0+1)]$ such slabs for sufficiently large $H$, leaving at most one row per slab for parity and a final incomplete slab. Disclose the true offsets within each separating row, keeping the common row orientation hidden. Given the offsets the successive relative signs are independent fair signs whose product is the target. Reports in different slabs use disjoint bonds, as bonds along a disclosed row contain no information on the row orientation. Gauging away the offsets thus multiplies the slab biases. Unused pieces contribute factors at most one. Since disclosure increases expected absolute bias and $-\ln(1-x)\ge x$, we obtain
\[
 -\ln\beta(H,W)\ge c_0 H e^{-\sigma_0 W},\qquad
 \sigma_0=W_0^{-1}\ln(H_0/h_0).
\]
Letting $\sigma_0\downarrow\sigma$ gives the required lower bound on $-\ln\beta$.

For the upper bound on $-\ln\beta$, free both terminal rows of an $H_0\times W_0$ block of a fixed parity. Let $a$ be the largest expected absolute pair moment between these rows. First release one row, using Eq.~\eqref{eq:S2_exit_pt} with the opposite row still fused, and then release the other for each resulting pair. Indeed disclosing a row fixes the row offsets and global orientation, and the latter only changes the sign of the estimator. Gauge symmetry makes the averaged advantage independent of the disclosed offsets. Since each row has at most $W_0$ sites, $\beta(H_0,W_0)\le W_0^2 a$.

Stack $k=\lceil H/H_0\rceil$ copies of the free experiment, reflecting alternate copies about the shared horizontal row. The selected sites coincide in pairs on every shared row, even for odd $H_0$ on the rotated grid. The free blocks have no along-row bonds on the terminal rows. Conditional on the full true spin field, the signed accuracies of the pair estimators are therefore independent. Gauge covariance gives each mean $a$ for every field, with fair independent tie breaking. The product estimator cancels the shared spin at each seam and has advantage $a^k$ for the two exterior sites.

Disclose the offsets on the outer rows and at height $H$. The relative-sign argument factors the resulting bias at the cut. Taking the factor of the upper piece to be at most one gives $\beta(H,W_0)\ge a^k$ at the chosen parity.

If $\sigma>0$ and $H\le e^{\sigma W}/2$, the bound on $h$ gives $-\ln\beta(H,W)\le 2H e^{-\sigma W}$. For taller strips and large $W$, take $W_0=W$ and $H_0=\lfloor e^{\sigma W}/2\rfloor$. Then $\beta(H_0,W)\ge1/2$, so $-\ln\beta(H,W)\le\lceil H/H_0\rceil\ln(2W^2)$. For bounded $W$ or $\sigma=0$, a single path gives $\beta(H,W)\ge\bar v^H$. Thus on either lattice,
\begin{equation}
 -\ln\beta(H,W)\le C H e^{-\sigma W}\ln(2W). \label{eq:S4_ordered_bias}
\end{equation}
This proves the uniform asymptotic. Since $1-e^{-z}\asymp\min(1,z)$ for $z\ge0$, the limit for $h$ follows when $\ln H=o(W)$. A positive $\sigma$ passes the finite-box test of Proposition~\ref{prop:S3_O}, and conversely the exponential bound there gives $\sigma>0$ along squares.
\end{proof}

Now assume $\mathcal{D}$ with $0 < \bar{v} = \E[v_e] < 1$.
Fix an even reference width $r_H=2\lceil H^2/2\rceil$ and define
\begin{equation}
 c_H=\chi(H,r_H)=\E[D_{H,r_H}^2],\qquad a_H=\frac{c_H}{r_H},\qquad W_c(H)=\frac{1}{a_H}.
 \label{eq:S4_aH_def}
\end{equation}
At fixed terminal sign, $W/r_H$ disjoint windows contribute total second moment of order $W a_H$. We show that restoring the omitted columns preserves this recovery scale, giving $W_c^{(i)}$ for each observer in main-text Sec.~III.C.

\begin{figure}[htbp]
  \centering
  \includegraphics[width=0.52\linewidth]{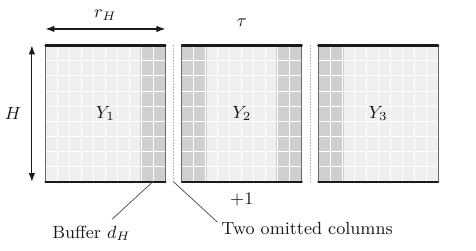}
  \caption{Two omitted columns separate windows of width $r_H$, making reports in different windows independent given $\tau$ with the bottom spin pinned to $+1$. Shaded buffers of width $d_H$ control the information gained by extending a window.}
  \label{fig:S5_windows}
\end{figure}

\begin{theorem}[Width for phase recovery from a single record]\label{thm:S4_crossover}
Assume $\mathcal D$ with i.i.d.\ public visibilities and $0<\bar v=\E[v_e]<1$. The width exponent
\begin{equation}
 \mu=\lim_{H\to\infty}\frac{\ln W_c(H)}H
     =\lim_{H\to\infty}-\frac{\ln a_H}H\in(0,\infty)
 \label{eq:S4_mu_def}
\end{equation}
exists and is independent of checkerboard parity. For arbitrary widths the phase bias vanishes when $W/W_c\to0$, stays bounded away from zero when $\liminf W/W_c>0$, and tends to one when $W/W_c\to\infty$.
\end{theorem}

\begin{proof}
\emph{1. Comparing windows.}
Let $\bar\chi$ maximize over checkerboard parities and write $I(H,w)=I(T;Y_{H,w})$ in nats. Binary divergence to a fair bit gives $\chi/2\le I\le\chi$ by curvature and $\ln x\le x-1$. Choose $A>2\ln(1/\bar v)+2$ in Lemma~\ref{lem:S4_buffer_MI}, giving a buffer $d=d_H=O_A(H\ln(2+H))$. A single column gives $\chi\ge\bar v^{2H}$.

Extend a strip by a piece $J$ of width $q\le d+2$. Let $U$ be the adjacent buffer and $V$ the earlier reports. Given $T$, the two boundary lists of $U$ separate $J$ from $V$. By the chain rule and data processing across $U$,
\[
 I(T;J\mid U,V)\le I(T;J,U)+I(J;V\mid T,U)
 \le\bar\chi(H,d+q+4)+e^{-AH}.
\]
The extra columns cover the seams. Start with $\min(w,d+2)$ columns and add pieces of width $d+2$, shortening the last as needed. Summing and using $\chi\le2I$ gives, for $D_H=4d+16$,
\begin{equation}
  \bar{\chi}(H, w) \le C\bigl(1 + w/D_H\bigr)\,\bar{\chi}(H, D_H) \qquad (\forall\, w\ge 1). \label{eq:S4_W12}
\end{equation}
Write $m_H = \bar{\chi}(H, D_H)$.
Fit $k\asymp r_H/D_H$ disjoint windows of width $D_H$ and the better parity inside $r_H$, with one or two unused columns between windows. For their posterior means $Z_i$, conditional independence and symmetry give $\E[\tau Z_i]=\E[Z_i^2]=m_H$ and $\E[Z_iZ_j]=m_H^2$ for $i\ne j$. Projecting onto $\sum_i Z_i$ gives $c_H\ge k m_H/[1+(k-1)m_H]$. Since $c_H\le\beta(H,r_H)\to0$, this forces $k m_H\to0$. Together with Eq.~\eqref{eq:S4_W12} we obtain $c_H\asymp(r_H/D_H)m_H$ for either checkerboard parity.

\emph{2. Existence of the width exponent $\mu$.}
Set $A_j := -\ln\bar{\chi}(j, r_j) \in [0, 2j\ln(1/\bar{v})]$.
Disclosing true relative signs on a horizontal cut splitting height $i + j$ into $i$ and $j$ yields two independent sign experiments, so $\bar{\chi}(i+j, r_{i+j}) \le \bar{\chi}(i, r_{i+j})\bar{\chi}(j, r_{i+j})$.
Applying Eq.~\eqref{eq:S4_W12} to each factor and using $\bar{\chi}(k, D_k) \le \bar{\chi}(k, r_k)$ for large $k$ gives the near-superadditive inequality
\begin{equation}
  A_{i+j} \ge A_i + A_j - C\ln(i + j) \label{eq:S4_A_super}
\end{equation}
for all large $i, j$.
For height $H\ge\ell$, write $H=n_\ell\ell+u$ with $n_\ell=\lfloor H/\ell\rfloor$ and $0\le u<\ell$, and split $H$ into $n_\ell-1$ pieces of length $\ell$ and one of length $\ell+u$. Merge adjacent pairs in dyadic rounds, carrying any unmatched piece forward. At round $j\ge1$ there are at most $2n_\ell/2^j$ merges of total length at most $2^{j+1}\ell$ each. Summing the logarithmic losses in Eq.~\eqref{eq:S4_A_super} and using $A_{\ell+u}\ge0$ gives $\liminf_{H\to\infty} A_H/H\ge A_\ell/\ell-C'(1+\ln\ell)/\ell$. Taking $\ell$ along a $\limsup$ subsequence proves convergence. Step~1 makes $c_H$ comparable for both parities, and $\ln r_H=o(H)$, so $-H^{-1}\ln a_H$ has this same limit.

Indeed $\bar v^{2H}\le c_H\le\beta(H,r_H)\le C(1+r_H)e^{-cH}$ by the single-path bound and Proposition~\ref{prop:S2_D}, so $0<\mu<\infty$.

\emph{3. Phase recovery.}
For every width, Eq.~\eqref{eq:S4_W12} and $m_H\asymp D_H a_H$ give $\beta(H,W)^2\le\chi(H,W)\le C(W+D_H)a_H$. Since $\mu>0$, this tends to zero when $W a_H\to0$.

Conversely, fit $n=\lfloor W/(r_H+2)\rfloor$ windows as in Fig.~\ref{fig:S5_windows}. A shift by at most one column fixes the parity since $r_H$ is even. Equation~\eqref{eq:S3_bhatt_D} bounds each sign-conditioned overlap by $\E\sqrt{1-D_{H,r_H}^2}\le1-c_H/2$. The window overlaps multiply by conditional independence and including the omitted reports can only decrease the overlap. Thus
\[
 1-\beta(H,W)\le (1-c_H/2)^n\le e^{-n c_H/2}.
\]
If $\liminf W a_H>0$, then $W/r_H\to\infty$ and $nc_H\sim W a_H$. This gives a fixed positive bias at width of order $W_c$ and vanishing phase error when $W/W_c\to\infty$.
\end{proof}

\subsection{Communication below the first crossover}\label{sec:S2_wide}

At fixed $H$, the upper bound on $q_{\mathrm{bad}}$ in Theorem~\ref{thm:S2_converse} grows linearly with $W$. For $0<m<1$, $0<r,p_Z<1/2$, and $\mathcal D_{\rm Alice}\cap\mathcal D_{\rm Bob}$, we extend the converse up to the first single-record recovery crossover, $\limsup H^{-1}\ln W<\mu_*=\min_i\mu_i$, where $\mu_i>0$ is observer $i$'s recovery-width exponent (Theorem~\ref{thm:S4_crossover}). For Alice, the exact-bond comparison in Sec.~\ref{sec:S4_frustrated} applies with $q$ replaced by $m$ and $v$ by $1-2r$. Since $m(1-2r)<1/2$ for $m\le1/2$, Eq.~\eqref{eq:S4_exact_reveal} gives $\mathcal D_{\rm Alice}$.

Given a separate record $y=(M,y_A,y_B)$ from Eq.~\eqref{eq:S2_P_sep}, we represent the physical inputs by random shifts hiding the same signs in every window. For high budgets we bound the residual error directly.

\paragraph*{Conditional shifts.}
\begin{lemma}[Sparse changes to a transcript and a physical representation]\label{lem:S2_sparse}
Fix public data, protocol coins and local processing. On a finite set $V$ draw all bits independently, with fair bits $X_v$ and noise bits $N_v$ of rate $0<\epsilon_0<1/2$ forming vectors $X$ and $N$. For a depth-$b$ protocol on $(X,X\oplus d\oplus N)$ let $P_d$ be the law of its transcript $\Pi$ with one decision bit appended. If $S$ is independent of $(X,N)$ with $\sup_v\pr(v\in S)\le\delta$, then
\begin{equation}
  \E_S\bigl[D(P_d\| P_{d\oplus\ind_S})\bigr] \le C_{\epsilon_0}\delta(b + 1), \qquad
  \TV\bigl(P_d,\, \E_S P_{d\oplus\ind_S}\bigr) \le \sqrt{C_{\epsilon_0}\delta(b + 1)/2}. \label{eq:S2_Q1}
\end{equation}
For shifts $(R,R')$ independent of $(X,N)$ with $\sup_v\pr(R'_v\ne R_v\mid R)\le\delta$ almost surely, $Q_0=\E P_R$ and $Q_1=\E P_{R'}$ satisfy
\begin{equation}
  1 - \TV(Q_0, Q_1) \ge \tfrac{1}{2}\exp\bigl[-C_{\epsilon_0}\delta(b + 1)\bigr]. \label{eq:S2_Q3}
\end{equation}

On a two-terminal graph of nonterminal degree at most $\Delta$, draw $y\sim P_t^{\mathcal P}$. There is a zero-terminal shift $R\sim\nu_t(\cdot\mid y)$ for which the physical records at $T=t$ have the law of
\begin{equation}
  Y_B = y_B \oplus (\nabla X)|_B, \qquad Y_A = y_A \oplus (\nabla(X \oplus R \oplus N))|_M, \label{eq:S2_Q4}
\end{equation}
using fresh $X,N$ on nonterminals, set to zero at both terminals, with $\epsilon_0$ depending only on $r$ and $\Delta$. Averaging Eq.~\eqref{eq:S2_Q4} over $y\sim P_t^{\mathcal P}$ recovers the physical record distribution at $T=t$, whereas conditioning on a fixed $y$ holds invariants such as Bob's cycle parities fixed.
\end{lemma}

\begin{proof}
\emph{Sparse changes.}
Absorb $d$ into the second input $Y$. With $\rho=1-2\epsilon_0$, each reference pair $B_v=(X_v,Y_v)$ is generated by sending a common fair bit $L_v$ through two independent binary symmetric channels of crossover $(1-\sqrt\rho)/2$. The alternative flips $Y_S$. Disclose $L_{\bar S}$ in both experiments. Integrating the conditionally independent outside inputs over any deterministic leaf gives the same factors $u(X_S)v(Y_S)$ in the two laws $\mu,\mu'$ on $B_S$.

Put $z=\E_\mu[uv]$, $z'=\E_{\mu'}[uv]$ and $D_0=D(\mu uv/z\|\mu)$. As in Lemma~\ref{lem:S2_oneblock}, Eq.~\eqref{eq:S2_hyper} bounds the marginal divergence sum by $J\le(1+\rho)D_0$ and gives $\ln(z/z')\le J/(1-\rho)-D_0\le 2\rho D_0/(1-\rho)$. Averaging and dropping the disclosure gives
\begin{equation}
  D(P_d\| P_{d\oplus\ind_S}) \le \frac{2\rho}{1-\rho}\, I(\Pi; B_S\mid L_{\bar{S}}). \label{eq:S2_Q2}
\end{equation}
The reverse channel $L_v\mid B_v$ has a uniform fair component of weight $\eta>0$. Thus $L_S$ can be generated from a random subset of $B_S$ retained at rate $1-\eta$. For independent coordinates the chain rule bounds the information in such a subset by the retention rate times the total information, since conditioning on more preceding coordinates increases each term. Applying this first given $L_{\bar S}$ and then given $L$ yields
\[
 \eta I(\Pi;B_S\mid L_{\bar S})\le I(\Pi;B_S\mid L),\qquad
 \E_S I(\Pi;B_S\mid L)\le\delta I(\Pi;B\mid L)\le\delta(b+1)\ln2 .
\]
This proves Eq.~\eqref{eq:S2_Q1} by convexity and Pinsker's inequality. Conditioning on $R$ and taking $S=\{v:R_v\ne R'_v\}$ gives $D(Q_0\|Q_1)\le C_{\epsilon_0}\delta(b+1)$ by joint convexity, and the Bretagnolle--Huber bound $1-\TV\ge e^{-D}/2$ yields Eq.~\eqref{eq:S2_Q3}.

\emph{Physical inputs.}
Let $\phi_A,\phi_B$ be the two independent fields generating $y$ at fixed $t$. Split each Alice flip into two independent incidence flips of rate $\omega=(1-\sqrt{1-2r})/2$.
Independently at each nonterminal vertex $v$ of Alice degree $k\le\Delta$, write the incidence vector as $F_v\oplus L_v\mathbf1$ by Lemma~\ref{lem:S2_inversion}, with residual $F_v$ independent of $L_v\sim\mathrm{Bernoulli}(\epsilon_0)$, $0<\epsilon_0<\epsilon_\Delta(\omega)$. At both terminals set $L=0$ and keep the original flips.
Putting $\widetilde{\phi}_A = \phi_A \oplus L$ makes $L$ independent of $(\widetilde{\phi}_A, \phi_B, y_A, y_B)$ because $L$ cancels from $y_A = (\nabla\widetilde{\phi}_A)|_M \oplus (\text{sums of } F\text{ incidences})$.
Setting $R = \widetilde{\phi}_A \oplus \phi_B$ allows replacing $L$ in law by fresh independent $N$ in Eq.~\eqref{eq:S2_Q4}, so both records share the uniform physical field $\phi_B \oplus X$ with exact independent noises.

To sample $\nu_t$ given $y$, draw the two fields from the two independent posteriors. On each Alice edge draw the incidence pair conditional on XOR $y_A\oplus\nabla\phi_A$ there. At each nonterminal $v$ draw $L_v$ conditional on the incident bits and set $R_v=\phi_{A,v}\oplus\phi_{B,v}\oplus L_v$. This range-one kernel uses only the site sum, incident Alice gradients and local coins, and in particular remains invariant under a common constant flip in the neighborhood.
\end{proof}

\begin{lemma}[Conditioned window flips and buffered core factorization]\label{lem:S2_window_decomp}
Under the disorder assumptions of this subsection the following hold for any $A>0$ and sufficiently large $H$.
\begin{enumerate}
  \item[(i)] \emph{Simultaneous flips.} For some channel-dependent $\nu_{\rm w}>0$, every isolated window of width $w\le R_*=\lfloor e^{\nu_{\rm w}H}\rfloor$ admits an extension of $(y,R)$ at either $t$ with an initial exception $E$ and a success event $G$ satisfying
  \begin{equation}
    \pr_t(E) \le e^{-A H}, \qquad
    \pr_t(G^c\mid\text{initial sample}) \le e^{-c H}\ \text{off } E, \qquad
    \pr_0(y, G) = \pr_1(y, G)\ \text{pointwise}. \label{eq:S2_Q6}
  \end{equation}
Whenever $\pr_0(y,G)>0$, a random tape independent of $\mathbf u\in\F^n$ realizes both conditional laws by
  \begin{equation}
    R(\mathbf{u}) = R(0) \oplus \bigoplus_{i=1}^n u_i g_i, \qquad
    \operatorname{law}\bigl(R(\mathbf{u})\bigr) = \operatorname{law}_{\oplus_i u_i}(R\mid y, G). \label{eq:S2_Q7}
  \end{equation}
Here $n\ge cH$ is a deterministic power of two common to all windows and the $g_i$ have disjoint supports. Toggling a uniform index therefore couples the two successful laws with change probability at most $1/n$ per site given the initial shift.

  \item[(ii)] \emph{Buffered windows.} For $W\le e^{a_0H}$, $a_0>0$, cut columns every $R_*$ with uniform random offset, using no cuts if $W\le R_*$. Drop seam bonds on the unrotated lattice and free shared seam vertices on the rotated lattice. Trim nonterminals within distance $d+6$ of interior seams, $d=O_{A,a_0}(H\ln(2+H))$. The remaining cores $V_j$ and omitted set $S$ satisfy
  \begin{equation}
    \sup_v \pr_{\mathrm{offset}}(v\in S) \le C(d + 10)/R_*. \label{eq:S2_Q9}
  \end{equation}
  For each $t\in\{0, 1\}$, outside a $P_t^{\mathcal{P}}$-exceptional event of probability at most $e^{-A H}$, simultaneously for every offset and every core assignment $\{r_j\}$,
  \begin{equation}
    \pr_t\bigl(R_{V_j} = r_j\ \forall j\mid y\bigr) = (1 + \epsilon)\prod_j \pr_t^j\bigl(R_{V_j} = r_j\mid y_j\bigr), \qquad |\epsilon| \le e^{-A H}, \label{eq:S2_Q10}
  \end{equation}
  where $\pr_t^j(\cdot\mid y_j)$ denotes the isolated-window shift law with free sides and internal record $y_j$.
\end{enumerate}
\end{lemma}

\begin{proof}
\emph{(i) Two channels on the same cells.}
Use the middle band of Proposition~\ref{prop:S2_sim} with $J\asymp H/K$ rows, the same seam convention, independent right padding and aligned corners ($4\mid K$ on the rotated lattice). Keep even nonphysical corners as height variables. A shared side break assigns ports to the two adjacent corner arcs, with a deterministic fallback. Strict disorder permits increasing both visibilities by $(1-\xi)^{-1}$ and introducing independent fair-output flags of rate $\xi>0$ on all bonds.

For each observer let $P_C$ be the cell channel at the strengthened rates conditional on the flags. We use the $2a$-port breaks and invariant core of Proposition~\ref{prop:S2_sim}. When all breaks succeed, we scale the invariant core by $1-\eta$, leaving a residual that dominates $\eta P_C$ pointwise; a residual tag for either observer marks the cell bad. If a break fails, we mark the cell bad and use $P_C$ directly. Interiors are sampled from their original posterior given flags, ports, and words. By the cofacial estimate~\eqref{eq:S2_bC_bound}, choosing $\eta$ small and then $a,K$ large makes the bad probability $u$ arbitrarily small, with mutual independence within each of the $100$ residue classes modulo~$10$.

The slack $\eta$ gives a uniform likelihood-ratio bound $B_2$ over port assignments at fixed flags and tags. Indeed, on a successful break the two pieces dominate $(1-\eta)\min_x P_C(y\mid x)$ and $\eta P_C(y\mid x)$, respectively. All admissible words have positive likelihood, tag masses are port independent, and at fixed $K$ there are finitely many cases.

\emph{Keeping the number of bad cells on the cuts small.}
Set $N_{\rm lv}=\lfloor J/4\rfloor$, and assign cell corners integer heights in $[0,N_{\rm lv}]$, fixed to $0$ on the bottom and $N_{\rm lv}$ on the top and varying by at most one across each cell, to minimize the number $C_*$ of nonconstant bad cells.

A minimum-cost circulation computes $C_*$. Fuse the bottom and top boundaries to terminals $s$ and $t_*$. For each cell, connect its corners to an entrance and its exit to the corners by zero-cost arcs. The entrance-to-exit arc has unit cost. A bad cell also has a parallel zero-cost arc of capacity~$1$, while all other capacities are unlimited, and a return arc from $t_*$ to $s$ has cost $-N_{\rm lv}$. The maximum gain, defined as minus the circulation cost, equals $C_*$ by linear-programming duality. Unlimited arcs enforce $h_v-h_u\le c_{uv}$ on dual potentials, so each cell's entrance and exit bracket its corner heights within gap~$1$ while $h_{t_*}-h_s\ge N_{\rm lv}$, and each unit-capacity free arc pays that gap in the dual. Tightening the brackets to the corner extrema, translating, and clipping to $[0,N_{\rm lv}]$ cannot increase the dual objective, and total unimodularity of the incidence matrix gives integer optima on both sides.

Each positive-gain simple cycle uses the return arc. This route visits $l\ge J$ distinct cells and uses $q$ free steps with $N_{\rm lv}-l+q>0$, hence $q>3l/4$. These steps are distinct across routes by capacity. For total length $l$, at most $2^l8^l w_0^{l/J}2^l$ choices specify route breaks, steps, starting columns and free steps, with $w_0\le C(1+w)$ columns. At least $l/200$ specified bad cells share a color. Take $64u^{1/200}<1/2$ and then $\nu_{\rm w}$ small so $w_0^{1/J}\le2$. Since gain is at most length, summing over $l>M_0H$ gives
\begin{equation}
  \pr_t(C_* > M_0 H) \le e^{-A H} \label{eq:S2_Q8}
\end{equation}
for $M_0(A)$ sufficiently large. Define $E = \{C_* > M_0 H\}$.

\emph{Refreshing the cuts.}
On a bad cell split the joint tagged channel $P(y_C\mid x_C)$ once more, reserving $\tfrac12\min_x P(y_C\mid x)$ as a port-independent part. Given the entire initial sample (fields, padding, flags, tags, $y,R$), independently choose this part with the corresponding posterior probability, at least $1/(2B_2)$, leaving the interior posterior unchanged. At each threshold $l=8,16,\ldots\le N_{\rm lv}$ mark corners of height at least $l$. Extend the indicator constantly along each corner arc and by zero below and one above the band. Each cell is active (nonconstant) at most once. Off $E$, at least half the thresholds meet at most $C_KM_0$ active bad cells each. Complete refreshes across these thresholds are conditionally independent with probabilities at least $(2B_2)^{-\lceil C_KM_0\rceil}$. By Chernoff, for a fixed power of two $n\ge cH$ common to all windows, fewer than $n$ succeed with conditional probability at most $e^{-cH}$. Let $G$ require $E^c$ and at least $n$ successes.

Select the first $n$ successful levels with threshold indicators $d_i$ as in Proposition~\ref{prop:S2_sim}. Translating both skeletons by $\bigoplus_i u_i d_i$ preserves all exterior and integrated cell likelihoods, since active cells are invariant or refreshed. This translation changes the terminal by $\bigoplus_i u_i$, proving the mass identity in Eq.~\eqref{eq:S2_Q6}. On a cell active at $i$, store interior samples for the two port choices and use the sample indexed by $u_i$, translating both fields by the other (constant) flips. Inactive cells need one sample. Use common coins for the range-one kernel of Lemma~\ref{lem:S2_sparse} on the physical graph with the original rates. Incident cells share a corner or side, so spacing eight leaves at most one active threshold per neighborhood. All other flips cancel. Each shift bit depends on at most one $u_i$, hence is affine with the disjoint supports in Eq.~\eqref{eq:S2_Q7}.

\emph{(ii) Relative error across buffers.}
Each period trims at most $2(d+6)+1$ columns, proving Eq.~\eqref{eq:S2_Q9}. At each cut end of a nonempty core's window insert a length-$d$ buffer clear of the core and its one-step neighborhood. For the joint posterior $K(x,z)$ of both observers' boundary lists in an isolated buffer, the mean mutual information is at most $2e^{-BH}$ by conditional independence at fixed $(M,t)$ and Lemma~\ref{lem:S4_buffer_MI}, choosing $d=O_B(H\ln(2+H))$.

Positive noise gives each marginal atom mass at least $e^{-C_0H}$, since changing a boundary list affects only $O(H)$ bonds. An entrywise relative error above $e^{-B'H}$ from $K_XK_Z$ thus forces sum distance above $e^{-(2C_0+B')H}$. Pinsker's and Markov's inequalities, together with a union bound over $O(W^2)$ placements, bound the failure probability by $C e^{-(B-4C_0-2B'-2a_0)H}$. Take $B'>A+a_0+1$, then $B$ large. Replacing at most $2(W+1)$ buffer factors by products leaves the same inward factors in the isolated and global laws. Nonnegative summation against the local shift kernels and normalization preserve relative error $O(We^{-B'H})\le e^{-AH}$, proving Eq.~\eqref{eq:S2_Q10}.
\end{proof}

\paragraph*{Recovery and Bell fidelity.}
The matching bias bound must also cover budgets too small for reliable strip decoding.

\begin{lemma}[Phase recovery at all budgets and Bell-bias conversion]\label{lem:S2_narrow_lower}
For $0<m<1$, $0<r,p_Z<1/2$ and $\mathcal O_{\rm full}$, there are channel-dependent $c,C>0$ such that for $0\le b\le N$,
\begin{equation}
  2P^{\to}(b) - 1 \ge \exp\bigl[-C H e^{-c b/H}\bigr]. \label{eq:S2_R5}
\end{equation}
Under $\mathcal{O}_{\mathrm{Bob}}$, the zero-bit advantage satisfies $2P(0) - 1 \ge \exp[-C H e^{-c W}]$.
In addition, for any independent spin law as in Theorem~\ref{thm:S1_css}, setting $A_b = 2P(b) - 1$ and $\mathcal{B}_b = 2F(b)/S - 1$ (in either the one-way or two-way model),
\begin{equation}
  A_b^2 \le \frac{A_b}{2 - A_b} \le \mathcal{B}_b \le \frac{2 A_b}{1 + A_b} \le \sqrt{A_b}, \qquad
  \tfrac{1}{4}(1 - A_b) \le S - F(b) \le \tfrac{1}{2}(1 - A_b). \label{eq:S2_R7}
\end{equation}
\end{lemma}

\begin{proof}
Send the outcomes in a width-$w$ strip with $w=\lfloor b/(2H)\rfloor\le W$. For $w\ge1$ this costs at most $2Hw$ bits and Eq.~\eqref{eq:S4_ordered_bias} gives
\[
 -\ln\beta_{\rm full}(H,w)\le CH e^{-\sigma_{\rm full}w}\ln(2w)
 \le C'H e^{-\sigma_{\rm full} b/(4H)} .
\]
At $w=0$ use one length-$H$ logical path if fully retained and guess otherwise, giving bias $[(1-m)(1-2p_Z)]^H$. Applying the strip bound directly to Bob at width $W$ proves the ordered zero-bit claim.

For $a_M=2P_M(b)-1$, the odds $\mathcal B_b/(1-\mathcal B_b)=\E[S_Ma_M]/\E[S_M(1-a_M)]$ lie within a factor two of $A_b/(1-A_b)$ since $1/2\le S_M\le1$. This and Eq.~\eqref{eq:S1_sandwich} give Eq.~\eqref{eq:S2_R7}, including endpoints by continuity.
\end{proof}

\paragraph*{All-budget converse.}
For moderate budgets an additive approximation to the transcript suffices. When the error is exponentially small we instead couple the two shifts while retaining a fixed fraction of both laws.

\begin{theorem}[Extension to wider strips]\label{thm:S2_wide}
Assume $0 < m < 1$, $0 < r, p_Z < 1/2$, and $\mathcal{D}_{\mathrm{Alice}}\cap\mathcal{D}_{\mathrm{Bob}}$. Suppose $\limsup_{H\to\infty} H^{-1}\ln W < \mu_* = \min(\mu_{\mathrm{Alice}}, \mu_{\mathrm{Bob}})$.
\begin{enumerate}
  \item[(i)] For all sufficiently large $H$ and all $b\ge0$, with constants depending only on the rates and the gap to $\mu_*$,
  \begin{equation}
    2P^{\leftrightarrow}(b) - 1 \le \exp\bigl[-c' H e^{-C' b/H}\bigr]. \label{eq:S2_subcross}
  \end{equation}
  \item[(ii)] Assume $\mathcal O_{\rm full}$. The following holds for the phase bias $Z_b=A_b=2P(b)-1$ and, under Eq.~\eqref{eq:S1_mutual_indep}, for the normalized Bell bias $Z_b=\mathcal B_b=2F(b)/S-1$, possibly with different constants.
  \begin{equation}
    e^{-C H e^{-c b/H}}\le Z_b^\to\le Z_b^{\leftrightarrow}\le e^{-c'H e^{-C'b/H}}\qquad(0\le b\le N).
    \label{eq:S2_two_sided_env}
  \end{equation}
  Consequently, for every attainable error tolerance $0 < \varepsilon \le 1/4$, meaning $\varepsilon \ge 1 - P(N)$, which holds whenever $W\ge C_0\ln(H/\varepsilon)$,
  \begin{equation}
    C_{\mathrm{err}}^{\leftrightarrow}(\varepsilon) \asymp C_{\mathrm{err}}^{\to}(\varepsilon) \asymp H\ln(H/\varepsilon). \label{eq:S2_Cerr_scale}
  \end{equation}
For any fixed $F_*\in(1/2,1)$ attainable at full record ($F(N)\ge F_*$) with $\delta_S=S-F_*>0$, even if $\delta_S\to0$,
  \begin{equation}
    C^{\leftrightarrow}(F_*) \asymp C^{\to}(F_*) \asymp H\ln(H/\delta_S), \label{eq:S2_CF_margin}
  \end{equation}
with constants depending only on $(m,r,p_Z,F_*)$ and the width margin. In particular the cost is $\Theta(H\ln H)$ at fixed spin margin, with attainability guaranteed for $W\ge C_1\ln(2+H)$ for a sufficiently large $C_1$ depending also on the spin margin.
\end{enumerate}
\end{theorem}

\begin{proof}
\emph{Common records.}
Fix $\limsup H^{-1}\ln W<a_0<\mu_*$ and weight each $y$ by $\omega(y)=\min_t P_t^{\mathcal P}(y)$. This overlap has mass $1-\beta_{\mathcal P}$. For either observer, Step~3 of the proof of Theorem~\ref{thm:S4_crossover} gives at every width
\[
 \beta_i^2\le\chi_i(H,W)\le C(W+D_H)a_i(H),\qquad
 D_H=O(H\ln(2+H)),\quad a_i(H)=e^{-\mu_i H+o(H)} .
\]
Thus $\beta_{\mathcal P}\le\beta_{\rm Alice}+\beta_{\rm Bob}\le2e^{-c_*H}$ by the product bound at fixed $M$, for $0<c_*<(\mu_*-a_0)/2$.

Write $\nu_t$ for the shift law given $y$ and $\nu_t^j$ for its isolated counterpart given $y_j$. Choose $A>c_*$, $D>A+2$, $D'>2D+4a_0+10$, and $z=e^{-DH}$. Outside $\omega$-mass $e^{-AH}$ we have simultaneously for both bits and all offsets:
\begin{enumerate}
 \item The global core law is within a factor $1\pm z$ of the isolated product.
 \item Each isolated window has $\pr_t^j(E_j\mid y_j)\le e^{-D'H}$, hence $p_t^j:=\pr_t^j(G_j\mid y_j)\ge1-e^{-d_0H}$ for some $d_0>0$.
 \item On a set $\mathcal R_y$ of $\nu_0$-mass at least $1-z$, every isolated lift satisfies $\pr_0^j(E_j\mid y_j,R_{V_j})\le z$.
\end{enumerate}
Indeed, we apply Lemma~\ref{lem:S2_window_decomp}(ii) at exponent $D$ and Lemma~\ref{lem:S2_window_decomp}(i) at exponent $2D'+4a_0+10$. Claim~2 follows from Markov's inequality and a union bound over $O((1+W)^2)$ windows because $\omega\le P_t^{\mathcal P}$. For Claim~3, the conditional exception probability has isolated mean at most $e^{-D'H}$ by Claim~2 and global mean at most twice as large by Claim~1, so Markov's inequality and the same union bound apply again.

Fix such a record and protocol coins. Let $\alpha_y$ be the signed advantage with equal priors on $t$, using Eq.~\eqref{eq:S2_Q4} with identical postprocessing for both bits.

\emph{Low and intermediate budgets.}
Draw the offset independently of $R$. Zero the omitted sites and replace the core law by the isolated product. By Eqs.~\eqref{eq:S2_Q9} and~\eqref{eq:S2_Q1} and claim~1, this costs $O(e^{-d_2H}\sqrt{b+1}+z)$ in transcript variation for some $d_2>0$. Replacing the isolated laws by the conditioned success laws costs the same order. Indeed, starting from success, resample each core from the corresponding failure law with probability $1-p_t^j$. This restores the original product while changing each site with conditional probability at most $e^{-d_0H}$, so Eq.~\eqref{eq:S2_Q1} applies again.

Use the same $n\ge cH$ fair bits $\mathbf u$ in every window with $t=\bigoplus_i u_i$ and independent tapes from Eq.~\eqref{eq:S2_Q7}. Conditional on tapes and offset, remove the fixed shift $R(0)$. Disjoint supports give independent blocks of correlation $\rho_{\rm aux}=1-2\epsilon_0$, with unused coordinates sampled by shared coins. Equation~\eqref{eq:S2_blocks} then gives
\begin{equation}
  \alpha_y \le \exp\bigl[-c_1 H e^{-C_1 b/H}\bigr] + e^{-d_1 H}\sqrt{b + 1} \label{eq:S2_Q17}
\end{equation}
for some $d_1>0$.

\emph{High budgets.}
Keep the full shift $R\sim\nu_0$ and draw the offset independently. In each core lift $R_{V_j}$ to its isolated bit-zero construction. On success, keep the lift with probability $q_j/p_0^j$, $q_j=\min_t p_t^j$. Disintegrate the tape given the core and toggle a uniform index on kept lifts. Otherwise sample from the normalized remainder of $\nu_1^j-q_j\nu_1^j(\cdot\mid G_j)$ on that core. Each kernel takes the isolated zero law exactly to the isolated one law. By claim~1 the product kernel therefore gives a core law dominated by $(1+z)/(1-z)$ times the global bit-one law. Complete $R'$ on omitted sites from $\nu_1$ conditional on these cores, preserving domination after offset averaging.

For $R\in\mathcal R_y$ a given site is omitted with probability $O((d+10)/R_*)$. Otherwise the enclosing window has initial exception probability at most $z$, subsequent failure off the exception at most $e^{-cH}$ by Eq.~\eqref{eq:S2_Q6}, and thinning probability $O(e^{-d_0H})$. On retained success the toggle affects the site with probability at most $1/n$. Thus
\begin{equation}
  \sup_v \pr(R'_v \neq R_v\mid R, y) \le C/H \qquad (R\in\mathcal{R}_y). \label{eq:S2_Q18}
\end{equation}
Restrict to $\mathcal R_y$ and multiply by $(1-z)/(1+z)$. Both marginals are now submeasures of $\nu_0,\nu_1$ of common mass $1-O(z)$. Restriction uses only $R$, preserving Eq.~\eqref{eq:S2_Q18}. Applying Eq.~\eqref{eq:S2_Q3} after normalization and restoring this mass yields
\begin{equation}
  1 - \alpha_y \ge c_2 e^{-C_2 b/H} \label{eq:S2_Q19}
\end{equation}
uniformly in $b$.

\emph{Combining the bounds.}
Take $C_1\vartheta,c_1<d_1/4$, reducing $c_1$ if needed. For $b\le\vartheta H^2$, $u=c_1H e^{-C_1b/H}$ satisfies $e^{-u/2}-e^{-u}\ge(u/2)e^{-u}\gg e^{-d_1H}\sqrt{b+1}$, absorbing the additive error in Eq.~\eqref{eq:S2_Q17}. For $b>\vartheta H^2$ and $C>\max(C_1,C_2)$, $cHe^{-Cb/H}\le c_2e^{-C_2b/H}\le1-\alpha_y$ by Eq.~\eqref{eq:S2_Q19}. Hence $\alpha_y\le\exp[-cH e^{-Cb/H}]$ throughout for $c\le c_1/2$.

Lower-bound each conditional error contribution by using $\omega$ on the retained records only. With $h_{\mathcal P}=1-\beta_{\mathcal P}$ this gives
\begin{equation}
  2\bigl[1 - P^{\leftrightarrow}(b)\bigr] \ge \bigl(h_{\mathcal{P}} - e^{-A H}\bigr)\Bigl(1 - \exp\bigl[-c H e^{-C b/H}\bigr]\Bigr). \label{eq:S2_Q20}
\end{equation}
The prefactor exceeds $1-3e^{-c_*H}$. Taking $u=2c'H e^{-Cb/H}$ with $0<2c'<\min(c,c_*)$ gives $3e^{-c_*H}(1+e^{u/2})\le1$, so the right side is at least $1-e^{-u/2}$. This proves Eq.~\eqref{eq:S2_subcross}. Lemma~\ref{lem:S2_narrow_lower} now gives Eq.~\eqref{eq:S2_two_sided_env}, and the \hyperref[par:S9_precision]{precision argument} of Sec.~\ref{sec:S9_width} gives Eqs.~\eqref{eq:S2_Cerr_scale} and~\eqref{eq:S2_CF_margin}.
\end{proof}

\subsection{Direct width range and attainable precision}\label{sec:S9_width}

\paragraph*{Uniform extension to $m=1/2$ for $r>0$.}
To extend Proposition~\ref{prop:S2_sim} to $m=1/2$ for $r>0$, we independently replace each measured report by a fair bit with probability $\lambda_A=r$, and on the remaining informative subset $A_0\subseteq M$ apply a binary symmetric channel with error rate
\begin{equation}
 r_0=\frac{r-\lambda_A/2}{1-\lambda_A}
     =\frac{r}{2(1-r)}\in(0,1/2),\qquad
 \pr(e\in A_0)=m(1-\lambda_A)\le\frac{1-r}{2}<\frac12.
 \label{eq:S9_split}
\end{equation}
This split reproduces $r=\lambda_A/2+(1-\lambda_A)r_0$ without changing $M$ or $B$. We apply the arm tests and touched-component definitions to $A_0$ while averaging Bob's cell correlation bound over $M$. The two failure probabilities add by a union bound, and tests within one residue class use disjoint data. Equation~\eqref{eq:S2_gauge} preserves Bob's residuals, and Alice's likelihood ratios on each touched component are bounded by $[(1-r_0)/r_0]^{D_0}$ in both directions so that Lemma~\ref{lem:S2_inversion} applies uniformly. Mixing flags and tags restores the joint law with the original spin weight, giving Eq.~\eqref{eq:S2_double_exp}.

\paragraph*{Direct width range.}
Let $a_{\rm sim}=c_1$ in Eq.~\eqref{eq:S2_qbad}. If $\limsup H^{-1}\ln W<a_{\rm sim}/2$, then $q_{\rm bad}\le e^{-a_{\rm sim}H/3}$ for all sufficiently large $H$. Setting $c_0=\min(c_2,a_{\rm sim}/2)$ and $u=c_0H\,2^{-C_2 b/H}$ gives $u/2\le a_{\rm sim}H/4$, so $q_{\rm bad}(1+e^{u/2})\le1$ for all large $H$, uniformly in $b$. Factoring the difference yields
\begin{equation}
 2P^{\leftrightarrow}(b)-1\le q_{\rm bad}+(1-q_{\rm bad})e^{-u}\le e^{-u/2}.
 \label{eq:S9_absorb}
\end{equation}
Retaining the prefactor $1-q_{\rm bad}$ is essential when the target error is smaller than $q_{\rm bad}$.

\paragraph*{Precision in both width ranges.}\phantomsection\label{par:S9_precision}
Equations~\eqref{eq:S9_absorb} and~\eqref{eq:S2_subcross} each give $2P^{\leftrightarrow}(b)-1\le\exp[-cH e^{-Cb/H}]$ in the corresponding width range. A phase error at most $\varepsilon\le1/4$ thus requires
\[
 cH e^{-Cb/H}\le-\ln(1-2\varepsilon)\le4(\ln2)\varepsilon.
\]
Under $\mathcal O_{\rm full}$, Proposition~\ref{prop:S3_O} achieves this accuracy with a strip of width $w=\lceil C_s\ln(H/\varepsilon)\rceil$ at cost at most $2Hw$. If $w>W$, full disclosure costs $N\le2HW<2Hw$ and suffices for every attainable target. Thus both costs scale as $\Theta(H\ln(H/\varepsilon))$.

For fixed $F_*\in(1/2,1)$ with $F(N)\ge F_*$ and $\delta_S=S-F_*>0$, Eq.~\eqref{eq:S1_sandwich} requires $P(b)\ge\max(F_*,1-2\delta_S)$; we apply the phase-error lower bound at $\varepsilon=2\delta_S$ when $\delta_S\le1/8$ and the fixed-bias bound $2P(b)-1\ge2F_*-1$ otherwise. Conversely, a strip with error $\min(\delta_S,1/4)$ suffices whenever that strip fits inside the patch, and full disclosure suffices otherwise. The cost in either model is therefore $\Theta(H\ln(H/\delta_S))$, even for a shrinking margin.

\subsection{Perfect readout on critical squares}\label{sec:S9_critical}

At $(m,r)=(1/2,0)$ the informative measured bonds are themselves critical. We consider unrotated squares ($H=W$) with fixed $0<p_Z<1/2$ and write $v=1-2p_Z$. Section~\ref{sec:S10_critical} treats elongated rectangles and logarithmic widths at criticality.

\paragraph*{One bit on a critical square.}
Setting $p_X=0$, write $K_{\rm ret}$ for the minimum number of retained bonds on a bottom-to-top dual path, and assign primal edges capacity $1$ on $B$ and $0$ on $M$. Planar duality between cuts and paths together with the integral max-flow min-cut theorem~\cite{FordFulkerson1956} identifies $K_{\rm ret}$ with the maximum number of edge-disjoint left-to-right primal crossings in $B$. Self-duality gives $\pr(K_{\rm ret}\ge1)=1/2$, so the BK inequality~\cite{BK1985} gives $\pr(K_{\rm ret}\ge j)\le2^{-j}$.

The public layout fixes a minimizing path with deterministic tie-breaking. Alice sends the parity on the measured bonds of that path. Adding the retained parity in the phase game of Theorem~\ref{thm:S1_css} gives $P_M^{\rm path}=(1+v^{K_{\rm ret}})/2$ without disturbing a surviving logical qubit. We have $S_M=1/2$ for $K_{\rm ret}=0$ and $S_M=1$ otherwise, hence $S=3/4$. Multiplying before averaging and summing by parts gives
\begin{align*}
 F^\to(1)&\ge \E_M[S_M P_M^{\rm path}]
 =\tfrac12+\tfrac12\,\E_M\bigl[v^{K_{\rm ret}}\ind_{\{K_{\rm ret}\ge 1\}}\bigr] \\
 &=\tfrac12+\tfrac12\Bigl(v\,\pr(K_{\rm ret}\ge 1)-(1-v)\sum_{j=2}^\infty v^{j-1}\pr(K_{\rm ret}\ge j)\Bigr)
 \ge \tfrac12+\frac{v}{4(2-v)}
 =\frac{3+2p_Z}{4(1+2p_Z)}.
\end{align*}
At zero bits, $qv=v/2<1/2$ gives $\mathcal D_{\rm Bob}$ by Eq.~\eqref{eq:S4_exact_reveal} in Sec.~\ref{sec:S4_frustrated}, so $0\le F(0)-S/2\le P(0)-1/2\to0$. Thus $F(0)\to3/8$ and the minimum worst-case cost in either model is exactly one bit for every fixed $1/2<F_*\le(3+2p_Z)/[4(1+2p_Z)]$ on sufficiently large squares. For fixed $0<p_X<1/2$ the transposed spin channel likewise has exact-bond density $(1-2p_X)/2<1/2$, so $S\to1/2$.

\paragraph*{Constant-bit recovery up to the $3/4$ spin ceiling.}
For $1/2<F_*<3/4$ and $p_X=0$, set $\eta=(3/4-F_*)/2$, and apply Lemma~\ref{lem:S4_extraction} (Sec.~\ref{sec:S4_nearcrit}) with retained bonds costly, $\delta=1/2$ by square duality, and the annulus-circuit bound $\rho>0$ supplied by RSW as in \hyperref[step:S4_record]{Step~5} of Sec.~\ref{sec:S4_nearcrit}. Choosing $K$ so that the first term of Eq.~\eqref{eq:S4_critical_paths} lies below $\eta/2$ and then odd $t$ with $\exp(-tv^{2K}/2)<\eta$ ensures that extraction fails with probability below $\eta$ on sufficiently large squares. When paths $\gamma_1,\ldots,\gamma_t$ are extracted, reusing any fully measured path without deleting bonds, Alice sends each measured parity and Bob completes the path parities in the simulated phase game of Theorem~\ref{thm:S1_css} to obtain $\widehat T_i=T\oplus\bigoplus_{e\in\gamma_i\cap B}e_{B,e}$. Because the retained sets $\gamma_i\cap B$ are disjoint, the vote errors are independent conditional on the layout and true signs. Taking a majority vote, and guessing fairly on extraction failure, gives $1-P^\to(t)<2\eta$ and hence $F^\to(t)>F_*$ by Eq.~\eqref{eq:S1_sandwich}. Since $F(0)\to3/8$, both costs are $\Theta(1)$ at fixed $1/2<F_*<3/4$, whereas approaching $3/4$ requires a diverging budget by Proposition~\ref{prop:S10_error_floor}.

\paragraph*{One bit with noisy readout at finite distance.}
Take $H=W=49$, $m=1/2$, $p_Z=0.042$, and $r=p_X=0.003$. For a logical-$X$ path with $K$ retained and $\ell$ measured bonds, independent flips give a parity bias $v^K(1-2r)^\ell$. We maximize it by finding a shortest path with bond lengths $-\ln v$ on $B$ and $-\ln(1-2r)$ on $M$. On a shortest retained logical-$Z$ path of length $D$, guessing even spin-flip parity succeeds with probability $[1+(1-2p_X)^D]/2$. If there is no such path, set the spin bias $(1-2p_X)^D$ to zero. By Theorem~\ref{thm:S1_css},
\[
 F^\to(1)\ge\E_M G_M,\qquad
 G_M=\tfrac14\bigl[1+(1-2p_X)^D\bigr]\bigl[1+v^K(1-2r)^\ell\bigr].
\]
To bound $F(0)$, mark each retained bond independently with probability $v$ and let $J$ indicate a bottom-to-top crossing of marked bonds. The exact-bond comparison of Sec.~\ref{sec:S4_frustrated} gives $2P(0)-1\le\E J$. Since $S\le3/4$ and $S_M\le1$, we have $F(0)\le S/2+P(0)-1/2\le3/8+\E J/2$.

In $n=262\,144$ independent trials we obtained $\overline G\simeq0.51253781$ and $\sum J=8333$. With $t=\sqrt{\ln(2\times10^{12})/(2n)}$, one-sided Hoeffding bounds for $G_M\in[1/4,1]$ and $J\in[0,1]$ give
\[
 F^\to(1)\ge\overline G-3t/4>0.507,\qquad
 F(0)\le3/8+(\overline J+t)/2<0.395
\]
with joint nominal risk at most $10^{-12}$. Both bounds hold throughout $0\le r,p_X\le0.003$. For fixed paths, reducing either rate can only increase $G_M$, and the upper bound is independent of both rates.

\FloatBarrier

%% file: supp/sec05_analytic_bounds.tex
\section{Analytic bounds on the decoding phases}\label{sec:S4_disorder}

Phase~I requires order with the full record and disorder with Bob's record alone. We test both conditions by treating the bonds on alternating plaquettes jointly. Bounding the overlap of the logical sectors also certifies spin order on the transposed lattice. The disorder test uses the four-state inequality proved in Sec.~\ref{sec:fourmass}.

\subsection{Decoding the parities of a face together}\label{sec:S3_coin}

To bound the phase error in main-text Fig.~3(a), let $\mathsf A$ map an error vector $z$ to its syndrome and logical error bit, and let $d$ toggle only that logical bit. At fixed public flags $F$, write $P_y=\pr(\mathsf A z=y\mid F)$. Each syndrome contributes $\min(P_y,P_{y\oplus d})$ to the maximum-likelihood error $D_{\rm ML}$, and summing over all $y$ counts each sector pair $\{y,y\oplus d\}$ twice, so $2D_{\rm ML}=\sum_y\min(P_y,P_{y\oplus d})\le\sum_y\sqrt{P_yP_{y\oplus d}}$. We bound this square-root overlap jointly on each face.

Throughout this subsection, define the unconditional mean edge phase-error probability
\begin{equation}
  \bar{q} := m r + (1 - m) p_Z \in [0, 1/2]. \label{eq:S3_qbar}
\end{equation}
Partition the bonds into black checkerboard squares and clipped edges [Fig.~\ref{fig:S3_strip_plaquette}(b)]. On a square, errors modulo simultaneous complement give a symbol $z\in\F^3$ specifying an even set of corners. At fixed syndrome two patterns differing by $c$ occupy the same sector for $\mathsf A c=0$ and opposite sectors for $\mathsf A c=d$.

\begin{lemma}[Public-flag square averaging]\label{lem:S3_flag_avg}
On each checkerboard block $i$ (either a complete black square or a clipped edge), let $\pi_f$ be the independent public-flag distribution, $P_f$ the conditional block error law, $t_f(c) = \sum_z\sqrt{P_f(z)P_f(z\oplus c)}$, and $\bar{t}_i(c) = \E_f[t_f(c)]$. For $t_f(c)>0$ define $W_{f,c}(z) = \sqrt{P_f(z)P_f(z\oplus c)}/t_f(c)$; terms with $t_f(c)=0$ have zero weight in the tilted mixture and require no normalized law.
If for every flag $f$ and shift $c$ (with $t_f(c) > 0$) and every pair of block laws $\mu, \nu$,
\begin{equation}
  \mathcal{H}(\mu * W_{f,c},\, \nu * W_{f,c}) \ge \mathcal{H}(\mu * P_f,\, \nu * P_f), \qquad \mathcal{H}(P, Q) := \sum_z \sqrt{P(z)Q(z)}, \label{eq:S3_H_mon}
\end{equation}
then the averaged ML error obeys
\begin{equation}
  2\E[D_{\mathrm{ML}}] \le \frac{\sum_{\mathsf A c = d}\prod_i \bar{t}_i(c_i)}{\sum_{\mathsf A c = 0}\prod_i \bar{t}_i(c_i)}. \label{eq:S3_avg_ratio}
\end{equation}
On a clipped edge a nonzero shift makes $W_{f,c}$ uniform and gives average weight $t=\E[2\sqrt{p(1-p)}]$. Equation~\eqref{eq:S3_H_mon} holds on squares for at most two distinct error rates in $[0,1/2]$, and for arbitrary rates on two-edge shifts.
\end{lemma}

\begin{proof}
We first rewrite the averaged square-root overlap as a mixture over kernel shifts $c\in\ker\mathsf A$ and replace each tilted block law by $P_f$ via Eq.~\eqref{eq:S3_H_mon}, then verify Eq.~\eqref{eq:S3_H_mon} explicitly on single- and two-edge shifts through Fourier analysis.
Set $Q_{F, y} = \sqrt{\pi_F}\sum_{\mathsf A z = y}\sqrt{P_F(z)}$ over full flag vectors $F$.
Grouping pairs by difference $c$ shows $\sum_{F, y} Q_{F, y} Q_{F, y\oplus d}$ equals the numerator of Eq.~\eqref{eq:S3_avg_ratio} and $\sum_{F, y} Q_{F, y}^2$ equals the denominator.
Thus $Q^2/\sum Q^2$ is a mixture over kernel differences $c\in\ker\mathsf A$ in which block $i$ has tilted flag law $\pi_f t_f(c_i)/\bar{t}_i(c_i)$ and conditional error law $W_{f, c_i}$.
We apply Eq.~\eqref{eq:S3_H_mon} one block at a time on each coset of its syndrome image, lifting the remaining laws uniformly onto the fibers of the block map.
Because an additional independent flip acts as a common convolution, both $t_f(c)$ and $\mathcal{H}(\mu * P_f, \nu * P_f)$ increase in each edge error rate, so positive association of independent binary flags removes the flag tilt while only decreasing the right-hand side. Mixing over $c$ by Cauchy--Schwarz proves Eq.~\eqref{eq:S3_avg_ratio}.

On a square the laws coincide for $c=0$. When $c\ne0$, adding an independent fair multiple of $c$ can only increase the overlap and reduces the square to the two-bit quotient. We verify Eq.~\eqref{eq:S3_H_mon} for interior error rates in $(0,1/2)$ first, after which multiplying by $t_f(c)$ and taking limits covers the endpoints $\{0,1/2\}$.
\begin{itemize}
  \item \emph{Single-edge shift.} Let the shifted edge have rate $e$ and the three remaining edges have rates $p_k=(1-v_k)/2$ ($k=0,1,2$); since at most two distinct rates occur on the square, at least two of the three agree, so order them with $v_1=v_2$. Setting $T = \prod_{k=0}^2 p_k(1-p_k)$ and $P_{ij} = (1 + i v_0 v_1 + j v_0 v_2 + ij v_1 v_2)/4$ ($i, j = \pm 1$) gives $t_f(c) = 2\sum_{i,j}\sqrt{e(1-e)P_{ij}^2 + (1-2e)^2 T}$ and $P = (A, B, B, C)$ with $D = A+C \ge 2B$, $AC \ge B^2$.
  Writing $g(x) = \sqrt{x^2 + K}$ ($K = (1-2e)^2 T/[e(1-e)]$), $J = g(A) + g(C)$, and $G = J + 2g(B)$, the ratios of the four Fourier characters of $W_{f,c}$ to those of $P$ are $1, u, u, v$ with $u = D/(JG)$ and $v = [J - 2g(B)]/[(D - 2B)G]$.
  Cauchy--Schwarz yields $\sqrt{D^2 + 4K} \le J \le D g(B)/B$, whence $v \le 1$ and $1 + v \ge 2u$. Thus the inverse Fourier transform $(1+2u+v, 1-v, 1-v, 1-2u+v)/4$ is a valid probability vector and $W_{f,c}$ is a genuine additive-noise degradation of $P$.
  \item \emph{Two-edge shift.} For the two pairs of visibilities $(a,b)$ and $(c',d')$, put $h=ab$, $k=c'd'$. Both are positive, so $P$ is invertible.
  Writing $\lambda_i = (1+ih)/2$, $\mu_j = (1+jk)/2$, $P_{ij} = \lambda_i\mu_j$, $X_{ij} = (a+ib)(c'+jd')/4$, and $L_{ij} = \sqrt{P_{ij}^2 - X_{ij}^2}$, we obtain $t_f(c) = \sum_{i,j} L_{ij}$ and $W_{ij} = L_{ij}/t_f(c)$.
  From $L_{ij}^2 = \beta\lambda_i^2 + \alpha\mu_j^2 - \alpha\beta$ (where $\alpha = (1-a^2)(1-b^2)/4$, $\beta = (1-c'^2)(1-d'^2)/4$), we have $\sum_{i,j} ij W_{ij}^2 = 0$, so the three nontrivial Fourier character means of $W$ are $(r_{\mathrm{loc}}, s_{\mathrm{loc}}, -r_{\mathrm{loc}} s_{\mathrm{loc}})$ with $r_{\mathrm{loc}}, s_{\mathrm{loc}}\ge 0$, whereas those of $P$ are $(h, k, hk)$.
  Putting $u = r_{\mathrm{loc}}/h$, $v = s_{\mathrm{loc}}/k$, $U = (1 - s_{\mathrm{loc}})/(1 + s_{\mathrm{loc}})$, and $V = (1 - r_{\mathrm{loc}})/(1 + r_{\mathrm{loc}})$, the identity $L_{++}^2 - L_{-+}^2 = L_{+-}^2 - L_{--}^2$ and $L_{+-}/L_{--} \le \lambda_+/\lambda_-$ give $r_{\mathrm{loc}} \le u \le U$ and symmetrically $s_{\mathrm{loc}} \le v \le V$.

The possibly signed convolution $D=WP^{-1}$ has Fourier multipliers $(1,u,v,-uv)$. In this basis $\operatorname{diag}(W_{\cdot0})-D\operatorname{diag}(P_{\cdot0})D^{\mathsf T}$ has zero constant row and column. Reversing the last character's sign gives the remaining block
  \begin{equation}
    \begin{pmatrix}
      1 - u^2 & -2 r_{\mathrm{loc}} s_{\mathrm{loc}} & -s_{\mathrm{loc}}(1 + u^2) \\
      -2 r_{\mathrm{loc}} s_{\mathrm{loc}} & 1 - v^2 & -r_{\mathrm{loc}}(1 + v^2) \\
      -s_{\mathrm{loc}}(1 + u^2) & -r_{\mathrm{loc}}(1 + v^2) & 1 - u^2 v^2
    \end{pmatrix}. \label{eq:S3_var_mat}
  \end{equation}
  All off-diagonal entries are nonpositive, and substituting $u\le U, v\le V$ bounds the three row sums below by $2 s_{\mathrm{loc}}(U - r_{\mathrm{loc}}) \ge 0$, $2 r_{\mathrm{loc}}(V - s_{\mathrm{loc}}) \ge 0$, and $2s_{\mathrm{loc}}(V^2 - s_{\mathrm{loc}}^2)/(1+s_{\mathrm{loc}})^2 + 2r_{\mathrm{loc}}(U^2 - r_{\mathrm{loc}}^2)/(1+r_{\mathrm{loc}})^2 \ge 0$, respectively.
Thus Eq.~\eqref{eq:S3_var_mat} is positive semidefinite by diagonal dominance. Translation and averaging give $\operatorname{diag}(W\pi)\succeq D\operatorname{diag}(P\pi)D^{\mathsf T}$ for every prior $\pi$, or $\|\operatorname{diag}(W\pi)^{-1/2}D\operatorname{diag}(P\pi)^{1/2}\|_2\le1$.
  Taking $\pi = (s\mu + \nu)/(s + 1)$ ($s > 0$) and writing $p = P\mu$, $q = P\nu$ shows that $D$ contracts $\sum (p-q)^2/(sp+q)$, equivalently increasing $\sum pq/(sp+q) = (1+s)^{-1} - s(1+s)^{-2}\sum(p-q)^2/(sp+q)$ for every $s > 0$. Integrating against $ds/(\pi\sqrt{s})$ (substituting $s = (q/p)x^2$ termwise) yields $\mathcal{H}(W\mu, W\nu) \ge \mathcal{H}(P\mu, P\nu)$, proving Eq.~\eqref{eq:S3_H_mon}.
\end{itemize}
\end{proof}

\begin{proposition}[Two-parity Pfaffian coin strip bound]\label{prop:S3_coin}
On each black square the folded law has mean overlap $A$ for adjacent corners and $B$ for opposite or all four corners. With probability $u\in[0,1]$ add a fair multiple of the opposite-edge shift $F$. This projects the symbol onto two independent opposite-edge parities, each with expected overlap $z=\E\sqrt{1-v_j^2v_k^2}$.
Define
\begin{equation}
  \begin{gathered}
    a = A + u(z - A), \qquad b = B + u(z^2 - B), \qquad c = B + u(1 - B), \\
    J(u) = 2a^2 - b^2 - c, \qquad \rho(u) = \sqrt{2}\,a + b.
  \end{gathered} \label{eq:S3_coin_eqs}
\end{equation}
Let $n$ bound the number of split leaves on each vertical wall and $d_{\rm cell}$ lower-bound the number of local matrix factors connecting the walls. We may take $n=H$ on both lattices, with $d_{\rm cell}=W$ on the unrotated lattice and $d_{\rm cell}=\lceil W/2\rceil$ on the rotated lattice. If $J(0) > 0 > J(u_0)$, $\rho(0), \rho(u_0) < \rho_*$ for some $\rho_*\in[0.85,1)$, and the clipped-edge weight obeys $t < 0.45$, then
\begin{equation}
  \E[D_{\mathrm{ML}}] \le \min\bigl\{1/2,\, 4 n \rho_*^{d_{\rm cell}} / (1 - \rho_*)\bigr\}. \label{eq:S3_coin_bound}
\end{equation}
\end{proposition}

\begin{proof}
For each coin outcome $h$ with positive overlap $t_{fh}(c)$ use the tilted law $W'_{fh,c}$ of Lemma~\ref{lem:S3_flag_avg} for the original ($h=0$) or projected ($h=1$) face law. For $h=0$ the lemma gives Eq.~\eqref{eq:S3_H_mon}. For $h=1$ adding a fair multiple of $F$ increases overlap, then tilting randomizes exactly the toggled parities. Both operations are common convolutions.

The coin is independent of the errors given $f$. The component flag weight is proportional to $\pi(f)\pi(h\mid f)t_{fh}(c)$. For fixed coin probability both overlaps, hence the average overlap, increase with edge rates. The flag argument of Lemma~\ref{lem:S3_flag_avg} gives Eq.~\eqref{eq:S3_avg_ratio} with weights $(a,b,c)$.

Continuity gives a root $u_*\in(0,u_0)$ of $J$, with $\rho(u_*)<\rho_*$ by linearity.
At $u = u_*$, the even-corner weights $(1, a, b, c)$ are the signed even principal Pfaffians of the single $4\times 4$ skew-symmetric matrix $K$ with upper triangle $K_{12} = K_{23} = K_{34} = K_{14} = a$ and $K_{13} = K_{24} = -b$ (clockwise corner numbering): indeed $\operatorname{Pf}(K) = 2a^2 - b^2 = c$, and the singular values of $K$ are $|\sqrt{2}a \pm b| \le \rho(u_*) < \rho_*$.

On any clipped boundary square, we average each surviving edge independently. Because the surviving edges form a forest, each two-corner weight is the product along the unique connecting path (or zero if disconnected). Writing the cyclic perimeter weights as $x,y,z,w\in\{0,t\}$ with $xyzw=0$, the same sign convention yields the skew matrix $K_{\mathrm{clip}}$ with
\[
  K_{12}=x+yzw,\quad K_{23}=y+zwx,\quad K_{34}=z+wxy,\quad K_{14}=w+xyz,\quad K_{13}=-(xy+wz),\quad K_{24}=-(yz+wx),
\]
so $\operatorname{Pf}(K_{\mathrm{clip}})=xz+yw$ matches the four-odd-corner weight. Because the singular values of a $4\times 4$ skew matrix occur in equal pairs and a clipped forest has at most three edges, $\|K_{\mathrm{clip}}\|_2^2 \le \sum_{i<j} K_{ij}^2 \le 3t^2 + 2t^4 + t^6 < 0.85^2 \le \rho_*^2$ for $t < 0.45$.

Before wiring the walls, we draw each black cell as a disk and link ports at shared interior vertices. We split each wall vertex into its incident cell ports and sum wall parities at the end. Each active wall port has a private dummy in $\mathcal A$ or $\mathcal B$. Each unrotated wall has $H$ degree-one vertices. On a rotated wall we can assign each active port a distinct incident primal diagonal. There are $H$ such diagonals for either checkerboard parity. Thus $|\mathcal A|,|\mathcal B|\le H=n$. Each remaining unpaired port has a private nonwall dummy. The oriented unit links form a perfect matching with $J^{\mathsf T}J=I$. We set $D=J+\bigoplus K$, extending $K$ by zero on dummies. Missing corners have zero rows in $K_{\mathrm{clip}}$. Nonwall dummies are never deleted and must match their ports.

Splitting the walls can disconnect the graph. We orient each component separately, omitting the diagonals but retaining zero-weight perimeter edges. Each disk already has an odd clockwise count. For the faces outside the disks, we root a dual spanning tree of inter-disk links at the unbounded face. After orienting nontree links arbitrarily, we work from the leaves inward, orienting each parent link to make its face clockwise odd. Restoring either diagonal preserves this parity in both triangles.

For even $S\subseteq\mathcal A\cup\mathcal B$, let $Z_S$ be the total weight of shifts with odd parity precisely at the split ports indexed by $S$. Both $Z_S$ and $|\operatorname{Pf}D_{\bar S}|$ factor over components. They vanish if any component loses an odd number of dummies. Otherwise we pair the deleted dummies consecutively along each component's outer face. The noncrossing exterior arcs extend the remaining matchings. We orient them from inside out to preserve odd clockwise counts. Each term using at most one diagonal per disk shares a planar Kasteleyn drawing~\cite{Kasteleyn1963} with the all-links matching, hence the same orientation-adjusted sign by Euler's formula. Two diagonals in one disk contribute a crossing minus sign. Summing locally gives $a^2-b^2+a^2=c$ on complete squares and $xz+yw$ on clipped squares, so $Z_S=|\operatorname{Pf}D_{\bar S}|$.

Because $\|K\| \le \rho_* < 1$, $D$ is invertible via the Neumann series $D^{-1} = \sum_{k\ge 0}(-J^{-1}\bigoplus K)^k J^{-1}$. Letting $F$ denote $D^{-1}$ restricted to boundary dummies, Jacobi's complementary-minor identity gives $Z_S/Z_\varnothing = |\operatorname{Pf} F_S|$. Since $J^{-1}$ preserves the horizontal coordinate while one local $K$-factor spans at most one column on the unrotated lattice and two columns on the rotated lattice, every nonzero entry of $F_{\mathcal A,\mathcal B}$ requires at least $d_{\rm cell}$ local factors, giving $\|F_{\mathcal A, \mathcal B}\|_2 \le R_d := \rho_*^{d_{\rm cell}}/(1 - \rho_*)$.
Since $D$ is block diagonal by component, $F_{ij}=0$ across components. To bound $e:=\sum_{i\in\mathcal A,j\in\mathcal B}|F_{ij}|$, we add an exterior edge $ij$ of weight $s$ between opposite walls in a single component. Its sign $\epsilon_{ij}$ from $i$ to $j$ makes the enclosed face clockwise odd.
By the same matching comparison, the linear coefficient of $s$ relative to the constant term in $\operatorname{Pf} D(s)$ is nonnegative, and differentiating $\det D(s) = (\operatorname{Pf} D(s))^2$ at $s = 0$ identifies this coefficient as $\epsilon_{ij} F_{ji}$.

In each component meeting both walls, we cut the outer boundary walk so that all $\mathcal B$ dummies precede those in $\mathcal A$. Then $\epsilon_{ij}=(-1)^{c_{ji}}$, where the forward edge count $c_{ji}$ from $j$ to $i$ is a difference of prefix counts. Thus $\epsilon_{ij}=\alpha_i\beta_j$ within each component. Concatenating these sign vectors, with arbitrary signs on components meeting only one wall, gives
\[
  e = \bigl|\alpha^{\mathsf{T}} F_{\mathcal A,\mathcal B} \beta\bigr| \le \sqrt{|\mathcal A||\mathcal B|}\,\|F_{\mathcal A,\mathcal B}\|_2 \le n R_d.
\]
Let $U = \sum_{I\subseteq\mathcal A\text{ even}}|\operatorname{Pf} F_I|$ and define $V$ on $\mathcal B$ analogously. Fixing $k$ distinct-endpoint cross-wall pairings leaves within-wall sums bounded by $UV$; ordering the $k$ pairs and relaxing endpoint distinctness bounds the order-$k$ absolute contribution by $UV e^k/k!$, so the odd cross-wall sum is at most $UV\sinh e$ and the even sum is at least $UV(2-\cosh e)$. When $e \le 1/8$, Eq.~\eqref{eq:S3_avg_ratio} gives $2\E[D_{\mathrm{ML}}] \le \sinh e / (2 - \cosh e) \le 2e \le 2n R_d$; when $e > 1/8$, $4n R_d \ge 4e > 1/2$ and $D_{\mathrm{ML}} \le 1/2$ prove Eq.~\eqref{eq:S3_coin_bound}.
\end{proof}

\begin{corollary}[Explicit analytic strip thresholds]\label{cor:S3_thresholds}
Proposition~\ref{prop:S3_coin} gives the phase and spin thresholds below.
\begin{enumerate}
  \item \emph{Public readout flags (Table~\ref{tab:S3_coin_phase}):}
  With visibilities $v_r = 1 - 2r$ and $v_p = 1 - 2p_Z$, we have $z = m^2\sqrt{1 - v_r^4} + 2m(1-m)\sqrt{1 - v_r^2 v_p^2} + (1-m)^2\sqrt{1 - v_p^4}$, while $A$ and $B$ are the binomial averages over the number of high-rate bonds in the face.
  To transfer a certified row $(m_0,r_0,p_0)$ to rates satisfying $m\ge m_0$, $r\le r_0$, and $\bar q\le m_0r_0+(1-m_0)p_0$, we draw a coarser flag of probability $m_0$ independently across bonds. If $\bar q\le r_0$ we ignore $M$, and otherwise we mix independent selection with selecting measured bonds at rate $m_0/m$ so that the flagged class has error rate $r_0$. The mean-rate bound then gives a complementary error rate of at most $p_0$, so forgetting the finer flag and adding independent flips reaches $(m_0,r_0,p_0)$.

  \item \emph{Selective erasure-free spin coin (Table~\ref{tab:S3_coin_spin}):}
  For spin decoding (rate $1/2$ on measured edges and $x = p_X$ on retained edges), set $z_x = x(1-x)$, $y_x = 1 - 2z_x$, $U = \sqrt{x^4+(1-x)^4}$, $V = \sqrt{z_x y_x}$, $W = \sqrt{2}\,z_x$, $a_2 = 2\sqrt{2 z_x y_x}$, $a_3 = 2\sqrt{z_x(1-3z_x)} + 2z_x$, $a_4 = 2V(U+3W)$, and $b_4 = 2UW + 4z_x y_x + 4z_x^2$.
  Conditioning on the erasure count on a square gives $A = m + R(m^3 + 3R m^2 a_2 + 3R^2 m a_3 + R^3 a_4)$ and $B = m^4 + 4R m^3 + 2R^2 m^2 + 4R^2 m^2 a_2 + 4R^3 m a_3 + R^4 b_4$ ($R = 1-m$).
  Applying the coin only on erasure-free faces with conditional probability $u/R^4$ replaces Eq.~\eqref{eq:S3_coin_eqs} by
  \begin{equation}
    a = A + u(a_2 - a_4), \qquad b = B + u(a_2^2 - b_4), \qquad c = B + u(1 - b_4). \label{eq:S3_spin_coin}
  \end{equation}
  For Table~\ref{tab:S3_coin_spin} we must check the flag tilt in Lemma~\ref{lem:S3_flag_avg} only at $m=0.401$. Let $T$ be the original increasing overlap on the four erasure bits, $d=\min_j\E[\Delta_j T]$ and $G$ any nonconstant increasing indicator. Conditioning on bit $j$ gives $\operatorname{Cov}(T,G)\ge mR d\,\E[\Delta_j G]$. Averaging over $j$ and using $mR\sum_j\E[\Delta_jG]\ge\operatorname{Var}(G)\ge R^4\E[G]$ shows that an increase on the erasure-free face of unconditional mass at most $dR^4/4$ preserves nonnegative covariance.

  For a double shift the paired edge is erased and the opposite pair is not fully erased with probability $m(1-m^2)$. For a single shift, use the event that the target is retained and the other two edges erased when varying a nontarget edge, or that all others are retained when varying the target (probabilities $Rm^2$ and $R^3\ge Rm^2$). Each event raises the overlap from below $0.09$ to one upon erasure. Thus the allowances $dR^4/4$ exceed $0.0098$ and $0.0028$, respectively, covering $u_0=0.00580$ and $u_0a_2<0.00057$. Adding independent spin erasures up to $m=0.401$ establishes $\mathcal O_X$ for $m\le0.401$ and $p_X\le6.66\times10^{-4}$ (main-text Sec.~IV.A), including the point $m=0.400$ used in main-text Sec.~V.C.
\end{enumerate}
\end{corollary}

\begin{table}[htbp]
  \centering
  \small
  \setlength{\tabcolsep}{4.8pt}
  \caption{Two-parity Pfaffian coin parameters for phase decoding with public readout flags (Proposition~\ref{prop:S3_coin}). Values of $A, B, z$ are rounded to $2\times 10^{-7}$. Every row satisfies the strict bounds $J(0) > 0.015$, $J(u_0) < -4\times 10^{-5}$, $\rho(u_0) < 0.9996$, and $t < 0.45$.}
  \label{tab:S3_coin_phase}
  \begin{tabular}{@{}rrrrrrrrl@{}}
    \toprule
    $m_0$ & $r_0$ & $p_0$ & $\bar{q}_0$ & $A$ (approx.) & $B$ (approx.) & $z$ (approx.) & $u_0$ & Usage \\
    \midrule
    $0.280$ & $0.01$ & $0.0793$ & $0.0598960$ & $0.4708667$ & $0.3210253$ & $0.6160818$ & $0.0445$ & main-text Sec.~IV.A ($0.28\le m\le0.49$) \\
    $0.300$ & $0.01$ & $0.0825$ & $0.0607500$ & $0.4711657$ & $0.3216434$ & $0.6177462$ & $0.0433$ & Table~\ref{tab:S6_phasemap} ($m=0.30,0.40$) \\
    $0.450$ & $0.01$ & $0.1165$ & $0.0685750$ & $0.4701854$ & $0.3224543$ & $0.6275160$ & $0.0370$ & Table~\ref{tab:S6_phasemap} ($m=0.45,0.49$) \\
    \bottomrule
  \end{tabular}
\end{table}

\begin{table}[htbp]
  \centering
  \small
  \setlength{\tabcolsep}{6.5pt}
  \caption{Spin certificate for Eq.~\eqref{eq:S3_spin_coin}. Here $J(0)>0.003$, $J(u_0)<-5\times10^{-5}$, $\rho(u_0)<\rho_*$ and $t<0.45$. The tolerance on $A,B$ is $2\times10^{-7}$.}
  \label{tab:S3_coin_spin}
  \begin{tabular}{@{}rrrrrrl@{}}
    \toprule
    $m$ & $p_X$ & $A$ (approx.) & $B$ (approx.) & $u_0$ & Strict $\rho_* > \rho(u_0)$ & Usage \\
    \midrule
    $0.401$ & $6.66\times 10^{-4}$ & $0.4725649$ & $0.3313865$ & $0.00580$ & $0.99990$ & $\mathcal{O}_X$ ($m\le 0.401$; Table~\ref{tab:S6_phasemap}) \\
    \bottomrule
  \end{tabular}
\end{table}

\FloatBarrier

\subsection{Disorder bounds from frustrated plaquettes}\label{sec:S4_frustrated}

We now discard Alice's record and bound the phase bias that Bob can attain on his own. Throughout this subsection, we write $q = 1 - m$, $\zeta = q - 1/2 = 1/2 - m \ge 0$, $v = 1 - 2p_Z$, $x = v^2$, and $t = qx$.
\paragraph*{Exact-bond comparison.}
In the exact-bond representation of main-text Sec.~II.C, each retained bond reveals its exact spin gradient with probability $v$ and returns an independent fair sign otherwise. Disclosing which bonds are exact can only increase the mean absolute posterior bias $\beta$. Unless the exact bonds connect the terminals, flipping the top component preserves all reports and reverses the target. Hence $\beta$ is bounded by the crossing probability at bond density $qv$. For $qv\le t_*<1/2$, summing the subcritical decay bound~\cite{Kesten1980,BollobasHarris2006,DuminilCopin2015} over bottom contacts on either lattice gives
\begin{equation}
 \beta(H,W)\le C(1+W)e^{-cH}\qquad (c,C\text{ depending only on }t_*).
 \label{eq:S4_exact_reveal}
\end{equation}
The same comparison bounds a free pair moment in mean absolute value by its connection probability, also on subgraphs. In particular $qv<1/2$ implies $\mathcal D_{\rm Bob}$.

For posterior second moments the $\mathcal Q$ comparison~\cite{AbbeBoix2020,PolyanskiyWu2019} reduces the reveal probability to $x=v^2$. Conditional on previous observations, the gain for any scalar target $Z_*$ from observing $U$ through $\mathrm{BSC}(p_Z)$ is
\[
  \frac{x\operatorname{Cov}(Z_*,U)^2}{1-x(\E U)^2}
  \le x\,\frac{\operatorname{Cov}(Z_*,U)^2}{1-(\E U)^2}.
\]
The right side is the gain from a perfect reveal with probability $x$ (zero if $U$ is known). Iterating gives $\mathcal D_{\rm Bob}$ for $qv^2<1/2$.

\paragraph*{Comparison on a square.}
Around any elementary plaquette, a negative product of the four reports certifies an odd number of phase faults. To exploit this frustration without reusing bonds, we work on the black checkerboard faces [Fig.~\ref{fig:S3_strip_plaquette}(b)], applying independent $\mathcal Q$ reveals on incomplete faces and assigning probabilities $f_4,b_4,c_4$ to full connection, each singleton, and each pair on fully retained faces of probability $q^4$, with the remaining mass empty. For any nonconstant exterior connection query, planarity restricts the counts of winning singletons and pairs to
\begin{equation}
  (i, j) \in \{(0, 2),\, (0, 4),\, (1, 3),\, (1, 4),\, (2, 5)\}. \label{eq:S4_five_classes}
\end{equation}

After averaging, $f=4mt^3+q^4f_4$, $b=t(1-t)^3+q^4[b_4-x(1-x)^3]$ and $c=t^2(1-t)^2+q^4[c_4-x^2(1-x)^2]$. Suppose these and $1-f-4b-6c$ are nonnegative. If all five excesses $D_{ij}=f+ib+jc-(5+i+j)/16$ are negative, continuity gives one i.i.d.\ density $t'<1/2$ dominating every such query. Splitting the wired ends by Eq.~\eqref{eq:S2_exit_pt} then gives $\mathcal D_{\rm Bob}$.

\begin{proposition}[Closed-form frustrated-square disorder curve]\label{prop:S4_closed}
With $a = 67/32$, $\mathcal{D}_{\mathrm{Bob}}$ holds whenever $0 < \zeta\le 1/2$ and
\begin{equation}
  p_Z \ge P(\zeta) := \frac{\sqrt{a^2 + 16\zeta} - a}{8} = \frac{32}{67}\zeta + O(\zeta^2). \label{eq:S4_Pdelta}
\end{equation}
\end{proposition}

\begin{proof}
We bound the residual variance left unexplained by the odd- and even-syndrome branches of a fully retained face separately, convert those variance floors into dominating singleton and empty-face masses, and check the resulting three extremal polynomial inequalities~\eqref{eq:S4_three_poly}.
On a fully retained face, which supports eight even-parity gradient inputs in four antipodal pairs, define $\pi = 4p_Z(1-p_Z)[(1-p_Z)^2 + p_Z^2]$, $B_{\mathrm{ev}} = p_Z^2(1-p_Z)^2$, and $g = 4p_Z(1-p_Z)v^2 / [(1-p_Z)^2 + p_Z^2]$.
Conditioned on an odd-parity face syndrome (probability $\pi$), the observation up to complement selects a uniform single-edge address with visibility $v/[(1-p_Z)^2 + p_Z^2]$ and informative mass $g\le \pi$.
For any four-point set $Q$, define the subset variance $V(S)=\min_c\sum_{i\in S}\pi_i(f_i-c)^2$ and the combination $A(Q)=\sum_{|S|=3}V(S)-\tfrac12\sum_{|S|=2}V(S)$. After normalizing $Q$ to unit mass and centering $f$ so that $d_i=\pi_i f_i$ satisfies $\sum_i d_i=0$, let $V=V(Q)$, $D=\sum_i d_i^2/(1-\pi_i)$, and $F=\sum_{i=1}^3 h_i^2/[s_i(1-s_i)]$, where $h_i=d_i+d_4$ and $s_i=\pi_i+\pi_4$. Pooling complementary pairs then gives $\sum_{|S|=2}V(S)=3V-F$, whereas deleting a single point gives $\sum_{|S|=3}V(S)=3V-D$.

For the three balanced cuts $\{i,4\}$, let $U$ be the matrix of cut signs ($+1$ on the pair) and set $P=\operatorname{diag}(s_i(1-s_i))$. Then $d=Uh/2$, and for $w\in\mathbb R^4$,
\[
 \sum_i(1-\pi_i)w_i^2-\tfrac12 w^{\mathsf T}UPU^{\mathsf T}w
 =\sum_{i<j}\big[(\pi_j w_i+\pi_i w_j)^2+\pi_i\pi_j(w_k+w_l)^2\big]\ge0,
\]
where $k,l$ complement $i,j$. With $w_i=d_i/(1-\pi_i)$, Cauchy--Schwarz gives $D^2=(w^{\mathsf T}d)^2\le DF/2$. Thus
\begin{equation}
 2D\le F,\qquad \tfrac32 V\le A(Q)=\tfrac32 V+F/2-D\le 2V .
 \label{eq:S4_balanced}
\end{equation}
For the upper bound, on the centered space with squared norm $V$ each term of $F$ is a squared projection onto a normalized centered cut indicator. Similarly $D$ sums the squared projections onto normalized centered singleton indicators with weights $\pi_i$. Thus $F-2D$ is positive semidefinite with trace $3-2\sum_i\pi_i=1$, so $F-2D\le V$. Zero masses follow by continuity, and homogeneity removes the normalization.
Because the eight odd-syndrome neighborhoods and the eight single-edge even classes have identical pair and triple multiplicities, both families share the same sum of $A(Q)$, so $\sum_{\mathrm{odd}} V(Q) \ge \frac{3}{4}\sum_{\mathrm{even}} V(Q)$.

Subtracting from the prior variance shows that the odd-syndrome branch is dominated by full reveal with probability $g/4$, each single edge with probability $3g/16$, and empty otherwise.
For the even syndrome let $W_i(y)$ be the unnormalized rows. The variance left unexplained is at least the prior variance times $\min_{i\ne j}\sum_y 2W_i(y)W_j(y)/(W_i(y)+W_j(y))$. To see this, normalize the common row mass. For a centered output test $h$, the fraction of variance explained by the input is $\sum_i\pi_i(W_i h)^2/\sum_i\pi_i W_i(h^2)$. The maximum of this ratio over priors with $\sum_i\pi_i W_i h=0$ occurs at a vertex, supported on at most two inputs. On two rows at weights $s,1-s$ the residual fraction is $\sum_y W_iW_j/[sW_i+(1-s)W_j]$ by binary conditional variance. Convexity and translation symmetry minimize this fraction at $s=1/2$. Optimizing over $h$ and restoring the row mass proves the bound. For input distances four and two the minima are $6B_{\rm ev}+4AC/(A+C)$ and $8B_{\rm ev}$, respectively, where $A=(1-p_Z)^4$, $C=p_Z^4$ and $AC=B_{\rm ev}^2$. Thus one may assign mass $6B_{\rm ev}$ to no information and the remainder to full revelation.

Writing $f_{ij}(z) = i z(1-z)^3 + j z^2(1-z)^2 + z^3(4 - 3z)$ and $G_{ij} = f_{ij}(x) - 1 + \pi + 6B_{\mathrm{ev}} - (4 + 3i)g/16$, all five excesses $D_{ij}$ are negative as soon as the three extremal inequalities
\begin{equation}
  f_{ij}(t) - f_{ij}(1/2) < q^4 G_{ij}, \qquad (i, j) \in \{(0, 2),\, (1, 3),\, (2, 5)\} \label{eq:S4_three_poly}
\end{equation}
hold.
By channel degradation, take $\zeta = a p_Z + 4p_Z^2$ ($0 < p_Z < 1/4$).
If $t < 1/2$, independent edge replacement suffices.
Otherwise $0\le d := t - 1/2 \le \frac{3}{32}p_Z - \frac{19}{8}p_Z^2$ for $p_Z\le 3/76$.

On $[1/2, 1]$, the three polynomials $2z^2 - z^4$, $z + (1-z)z^3$, and $2z - z^2$ have derivatives bounded by $M_i = 8/5, 5/4, 1$ and deficits from~$1$ at $x$ bounded by $n_i(1-x)^2$ ($n_i = 4, 3, 1$).
Using $1 - x\le 4p_Z$, $g\le \pi$, and $\pi\ge 4p_Z(1-3p_Z)$ gives $G_{ij}\ge p_Z[A_i - (3A_i + 16n_i)p_Z]$ with $A_i = 3 - 3i/4$. Checking $M_i(3/2 - 38p_Z) < A_i - (3A_i + 16n_i)p_Z$ on $(0, 3/76]$ and multiplying by $p_Z/16\le q^4 p_Z$ proves Eq.~\eqref{eq:S4_three_poly}.
\end{proof}

\begin{proposition}[Analytic checkerboard bounds for Bob's record]\label{prop:S4_analytic_Q}
The first ten rows of Table~\ref{tab:S4_analytic_Q} certify $\mathcal D_{\rm Bob}$ via the following two comparisons.
\begin{enumerate}
  \item \emph{Joint comparison of even and odd sectors.}
  Set $d_{\rm ev}=p_Z^2+(1-p_Z)^2$, $B_0=2p_Z^2v$, $h_0=2p_Z^2/x$, $\omega=8p_Z^4+4p_Z(1-p_Z)(d_{\rm ev}-x/d_{\rm ev})$, and $a_0=g+4B_0$. Both comparisons use $\lambda>0$ satisfying
  \begin{equation}
    (3+4h_0)\lambda\le a_0(1+h_0)+B_0+2\sqrt{B_0\lambda}. \label{eq:S4_joint_lambda}
  \end{equation}
  For the first three rows, a fully retained face has empty mass $\omega$, total singleton and pair masses $B_4=C_4=3\lambda/2$ distributed uniformly within each class, and connected mass $1-\omega-3\lambda$.

  \item \emph{Public-layout comparison for $0.39\le m\le 0.45$.}
  Averaging across incomplete and complete face layouts at the same prior before testing the five excesses allows formal full-face totals
  \begin{equation}
    B_4 = \lambda(3 - d_0 + 2\beta), \qquad C_4 = -3\lambda\beta \label{eq:S4_flagged_B4C4}
  \end{equation}
  inside the single nonnegative annealed face law
  \begin{equation}
    f = 4mt^3 + q^4(1 - \omega - B_4 - C_4), \qquad
    b = t(1-t)^3 + q^4\bigl[B_4/4 - x(1-x)^3\bigr], \qquad
    c = t^2(1-t)^2 + q^4\bigl[C_4/6 - x^2(1-x)^2\bigr] \label{eq:S4_flagged_annealed}
  \end{equation}
  provided Eq.~\eqref{eq:S4_joint_lambda} holds and every four-point prior on $Q$ satisfies $D(Q)+\beta(F(Q)-V(Q))\le d_0 V(Q)+T_{\rm inc}(Q)$. Here $T_{\rm inc}$ is the gain saved on incomplete faces in units of $q^4\lambda/4$.
  On $m\in[0.39, 0.45]$, interpolating the flagged savings with weight $w\in[0, 1]$ sets $\beta = -(1-w)/2$ and $d_0 = \frac{1}{2} - \frac{w}{12} + 1.68 w[(2+x)/(1+x) - 1.523]_+$.
\end{enumerate}
\end{proposition}

\begin{proof}
(1)~In each four-point class $Q$, set $t_i=\pi_i/\sum_{k\in Q}\pi_k$, $z_i=\pi_i(f_i-\bar f_Q)^2$ and $D(Q)=\sum_{i\in Q}z_i t_i/(1-t_i)$. As above, $\sum_{R\subset Q,\,|R|=3}V(R)=3V(Q)-D(Q)$.
Peeling the floor $p_Z^4$ from each even output and splitting each remaining even column (multiplier $v d_{\rm ev}$ at $i$ and $p_Z^2 v$ at nonantipodal neighbors) across the four odd neighborhoods containing $i$ gives residual variance at least $\omega V_{\mathrm{all}} + \frac{1}{4}\sum_{\mathrm{odd}\,Q}\sum_{i\in Q} z_i[a_0 + B_0/(h_0 + t_i)]$.
By Cauchy--Schwarz and Eq.~\eqref{eq:S4_joint_lambda}, $a_0+B_0/(h_0+t_i)+\lambda/(1-t_i)\ge a_0+(\sqrt{B_0}+\sqrt\lambda)^2/(1+h_0)\ge4\lambda$. Thus each inner sum covers $\lambda(3V-D)$. Equal triple multiplicities transfer this bound to the even classes, where $D\le F/2$ gives $\lambda(3V-D)\ge B_4V+C_4(3V-F)/3$.

(2)~For local two-terminal bias, the face erasure pattern is independent of exterior observations and of the prior before inspecting that face.
Normalize the prior in each class $Q$ after one face sign is revealed. Write $V,D$ as in part (1) for these normalized weights, $g_i$ for the three balanced-cut gains, $\mu_i$ for the corresponding sign means and $F=\sum_i g_i$. With $V_{jk}=t_jt_k(f_j-f_k)^2/(t_j+t_k)$ and $\delta_{jk}=(t_j-t_k)/(t_j+t_k)$ put
\[
 M_x=\sum_i\frac{\mu_i^2g_i}{1-x\mu_i^2},\qquad H_x=\sum_{j<k}\frac{\delta_{jk}^2 V_{jk}}{1-x\delta_{jk}^2}.
\]
A clean reveal at rate $x$ gains $xg_i$ whereas the noisy sign gains $x(1-\mu_i^2)g_i/(1-x\mu_i^2)$. The sum of the three differences is $x(1-x)M_x$. For two remaining signs write $P_{ij}$ for the excess gain of independent reveals over noisy observations. Then
\[
 \sum_{i<j}P_{ij}\ge x^2(1-x)H_x+x(1-x)^2 M_x,\qquad
 \sum_{i<j}P_{ij}\ge x(1-x)\left[g_1+g_2-\frac{2+x}{1+x}V\right]_+.
\]

For the first inequality replace a uniformly chosen sign of each pair first. On revelation the second distinguishes two atoms. Summing gives all six pairs of atoms once. On erasure the second sign sees the original prior. For the second inequality keep only pair $(1,2)$, whose independent gain is $x^2V+x(1-x)(g_1+g_2)$. The two-row argument above bounds the noisy gain by $2xV/(1+x)$, attained for two opposite words at equal prior.

Set $z_m=m/q$, $A_f=4x^2(1-x)/\lambda$. In units of $q^4\lambda/4$, summed over first-coordinate choices with the probability of each revealed value restored, the savings per class obey
\[
 T_{\rm inc}\ge \tfrac12 A_f z_m^2 M_x+\frac{4z_m x}{3\lambda}\sum_{i<j}P_{ij}.
\]
Indeed a specified retained pair or triple carries relative layout mass $z_m^2$ or $z_m$, has first-choice probability $1/2$ or $1/3$, and reveals that coordinate with probability $x$. This accounting uses the same prior for every face layout. For any $0\le\theta\le0.70$, mixing the two lower bounds on the sum gives
\[
 T_{\rm inc}\ge a_M M_x+(1-\theta)a_H H_x+
      \theta a_G[g_1+g_2-kV]_+,
\]
\[
 (a_M,a_H,a_G)=A_f\left(z_m^2/2+z_m(1-x)/10,z_m x/3,z_m/3\right),
 \quad k=(2+x)/(1+x).
\]
For $0.390\le m\le 0.450$, we apply Lemma~\ref{lem:four-interpolation}, proved independently in Sec.~\ref{sec:fourmass}, with $M$ evaluated at $x_0=0.88$ and $H$ at $x_0=0.91$. Transfer each denominator by $1/(1-xu)\ge\min(1,(1-x_0)/(1-x))/(1-x_0u)$ for $0\le u\le1$. The table choices satisfy
$3w\le a_M\min(1,0.12/(1-x))$, $2.2w\le a_H\min(1,0.09/(1-x))$ and $2.4w\le a_G$.

Combining that estimate with weight $w$ and $D\le F/2$ with weight $1-w$ yields
\[
 D+\beta(F-V)\le d_0 V+T_{\rm inc},\qquad
 \beta=-(1-w)/2,\qquad d_0=\tfrac12-w/12+1.68w[k-1.523]_+.
\]
Since $B_4V+C_4(3V-F)/3=\lambda[(3-d_0-\beta)V+\beta F]$, the comparison uses only the annealed law~\eqref{eq:S4_flagged_annealed}. Rational arithmetic gives strictly positive masses $(f,b,c,1-f-4b-6c)$ and slacks $-D_{ij}$ in all ten rows.
\end{proof}

\begin{table}[htbp]
  \centering
  \small
  \setlength{\tabcolsep}{5.5pt}
  \caption{Analytic bounds for $\mathcal D_{\rm Bob}$ in main-text Fig.~3(a), valid up to $p_Z=1/2$ by degradation. The first ten rows use Proposition~\ref{prop:S4_analytic_Q}. For $0.390\le m\le0.450$, $d_0$ is rounded up to five places for display only. Slacks use the exact value of $d_0$. The final four thresholds are $P(1/2-m)$ from Proposition~\ref{prop:S4_closed} rounded up to six places; blank auxiliary-parameter cells indicate that those parameters are unused in the closed-form rows.}
  \label{tab:S4_analytic_Q}
  \begin{tabular}{@{}rrlrrrrr@{}}
    \toprule
    $m$ & $p_Z$ & Law & $\lambda$ & $w$ & $d_0$ & $\beta$ & Min.\ slack ($\times 10^{-6}$) \\
    \midrule
    $0.280$ & $0.079280$ & Joint ($w=0$) & $0.120985$ & $0$ & $0.50000$ & $-0.500$ & $> 160$ \\
    $0.300$ & $0.073433$ & Joint ($w=0$) & $0.112290$ & $0$ & $0.50000$ & $-0.500$ & $> 0.40$ \\
    $0.303$ & $0.072620$ & Joint ($w=0$) & $0.111069$ & $0$ & $0.50000$ & $-0.500$ & $> 160$ \\
    $0.390$ & $0.044752$ & Flagged Eq.~\eqref{eq:S4_flagged_annealed} & $0.068088$ & $0.280$ & $0.48784$ & $-0.360$ & $> 630$ \\
    $0.400$ & $0.041149$ & Flagged Eq.~\eqref{eq:S4_flagged_annealed} & $0.062442$ & $0.340$ & $0.48300$ & $-0.330$ & $> 484$ \\
    $0.410$ & $0.037418$ & Flagged Eq.~\eqref{eq:S4_flagged_annealed} & $0.056595$ & $0.410$ & $0.47673$ & $-0.295$ & $> 252$ \\
    $0.420$ & $0.033618$ & Flagged Eq.~\eqref{eq:S4_flagged_annealed} & $0.050646$ & $0.500$ & $0.46820$ & $-0.250$ & $> 88$ \\
    $0.430$ & $0.029749$ & Flagged Eq.~\eqref{eq:S4_flagged_annealed} & $0.044604$ & $0.630$ & $0.45558$ & $-0.185$ & $> 18$ \\
    $0.440$ & $0.025808$ & Flagged Eq.~\eqref{eq:S4_flagged_annealed} & $0.038474$ & $0.805$ & $0.43762$ & $-0.0975$ & $> 1.78$ \\
    $0.450$ & $0.021783$ & Flagged Eq.~\eqref{eq:S4_flagged_annealed} & $0.032250$ & $1.000$ & $0.41667$ & $0$ & $> 1.89$ \\
    $0.460$ & $0.018454$ & Closed form Eq.~\eqref{eq:S4_Pdelta} &  &  &  &  &  \\
    $0.470$ & $0.013957$ & Closed form Eq.~\eqref{eq:S4_Pdelta} &  &  &  &  &  \\
    $0.480$ & $0.009385$ & Closed form Eq.~\eqref{eq:S4_Pdelta} &  &  &  &  &  \\
    $0.490$ & $0.004734$ & Closed form Eq.~\eqref{eq:S4_Pdelta} &  &  &  &  &  \\
    \bottomrule
  \end{tabular}
\end{table}

\noindent\emph{From the finite tests to the analytic window of main-text Sec.~IV.A.}
Pairing the $r$-independent thresholds of Table~\ref{tab:S4_analytic_Q} with Table~\ref{tab:S3_coin_phase} at $r=0.01$ (transferred via Sec.~\ref{sec:S7_transfer} as needed) gives $0.041149\le p_Z\le0.094580$ at $m=0.400$ (Table~\ref{tab:S6_phasemap}). For the reversal point $(m,p_Z)=(0.400,0.042)$ at $r=0$ in main-text Sec.~V.C and Fig.~4(c), $qv^2=0.5034336>1/2$ lies beyond both single-bond tests; setting $r=0$ preserves $\mathcal O_{\rm full}$ by degradation while $\mathcal D_{\rm Bob}$ is independent of $r$, and Table~\ref{tab:S3_coin_spin} certifies $\mathcal O_X$ down to $p_X=0$ from $p_X=0.000666$.
For the whole range $0.280\le m\le 0.490$, fix $r=0.01$ and take
\[
 \min\{0.079280,P(\zeta)\}<p_Z<\min\{0.079300,\zeta/(2q)\}.
\]
The interval is nonempty since $P(\zeta)=\zeta/(67/32+4P(\zeta))<\zeta/2$.
Bob is disordered by the $m=0.280$ row of Table~\ref{tab:S4_analytic_Q} followed by extra erasures, or by Eq.~\eqref{eq:S4_Pdelta}, whichever gives the lower threshold.
The full record is ordered by the $m_0=0.280$ row of Table~\ref{tab:S3_coin_phase}, since $mr+qp_Z\le 0.280r+0.720(0.079300)$. Throughout this interval $q(1-2p_Z)>1/2$.

\FloatBarrier

\subsection{Four-state inequality for the phase diagram}\label{sec:fourmass}
The four bond gradients of a square admit eight even-parity patterns. Revealing one gradient leaves four possible patterns. Proposition~\ref{prop:S4_analytic_Q}(2) uses the same prior across face layouts, allowing the gains $M$, $H$, and $g_1+g_2$ on incomplete faces to refine Eq.~\eqref{eq:S4_balanced} for $0.390\le m\le0.450$ in Table~\ref{tab:S4_analytic_Q}. All terminating decimals are exact.

\begin{lemma}[Interpolation over balanced cuts]\label{lem:four-interpolation}
Let $t_1\ge t_2\ge t_3\ge t_4>0$ sum to one, $\sum t_i f_i=0$ and $0.91\le x<1$.
Put $z_i=t_i f_i^2,\ d_i=t_i f_i,\ V=\sum z_i,\ D=\sum z_i t_i/(1-t_i)$.
Index the balanced cuts by $\{i,4\}$, $1\le i\le3$. Write
\[
 s_i=t_i+t_4,\quad \mu_i=2s_i-1,\quad
 g_i=\frac{(d_i+d_4)^2}{s_i(1-s_i)},\qquad
 M=\sum_{i=1}^3\frac{\mu_i^2}{1-x\mu_i^2}g_i .
\]
For the within-pair contribution put
\[
 H=\sum_{i<j}\frac{(t_i-t_j)^2}{(t_i+t_j)^2-x(t_i-t_j)^2}
               \frac{t_it_j(f_i-f_j)^2}{t_i+t_j}.
\]
There exists a weight $0\le\theta\le0.70$ for which
\begin{equation}
  D\le \tfrac5{12}V+3M+2.2(1-\theta)H+
                  2.4\theta(g_1+g_2-1.523V).                 \label{eq:S8_A1}
\end{equation}
The bound also holds with $M$ evaluated at $x=0.88$ and $H$ at $x=0.91$.
\end{lemma}

\begin{proof}
We prove the bound at these two reference values of $x$. Both $M$ and $H$ increase with $x$, which gives the result throughout $0.91\le x<1$. The variance comparison extends to zero masses by continuity, taking the maximum over the four possible weights before passing to the limit.

\paragraph*{Simplex interior and variance identity.}

Let $F=\sum_i g_i$ and $M_0=\sum_i\mu_i^2 g_i$. Since $\sum_{i=1}^3(d_i+d_4)^2=\sum_{i=1}^4d_i^2$ and $1-\mu_i^2=4s_i(1-s_i)$,
\[
 F=4\sum_i t_i z_i+M_0,\qquad D\le V,\qquad 2D\le F.
\]
The first inequality uses $z_i\le(1-t_i)V$ by centering and Cauchy--Schwarz. The second is Eq.~\eqref{eq:S4_balanced} with $\pi_i=t_i$.

For $t_1\ge0.65$ every $|\mu_i|\ge0.30$, so $3M\ge 0.27 F/(1-0.88\cdot0.09)>7D/12$ if $D>0$. Thus $\theta=0$ suffices in this case, and we may now assume $t_1<0.65$.

To isolate atoms of small probability $t_i$, we expand the pairwise variance sum
\begin{equation}
 J_{ij}=\frac{(t_i-t_j)^2(f_i-f_j)^2}{t_i+t_j},\qquad
 \sum_{i<j}J_{ij}=\sum_i\frac{(4t_i-1)^2}{t_i}z_i+4M_0.          \label{eq:S8_A2}
\end{equation}
Indeed, the sum on the left equals $4V+\sum f_i^2-4(3V-F)$ by centering and pairing the within-class variances for each cut. Also $4H=\sum\chi_{ij}J_{ij}$ with
\[
 \chi_{ij}=\left[1+\frac{(1-x)(t_i-t_j)^2}{4t_it_j}\right]^{-1}
      \ge \frac{t}{t+0.0147},\qquad t=\min(t_i,t_j),
\]
since $0.09\cdot0.65/4<0.0147$. Put $\alpha=2/3,\ r_i=\min(\alpha,t_i/(t_i+0.0147)),\ W=\sum(\alpha-r_i)$, and call a mass small if $t_i<0.0294$, which holds precisely when $r_i<\alpha$.

We charge each deficit $\alpha-r_j$ once at the smaller endpoint $j$ of each pair, breaking ties arbitrarily. All pairs charged to $j$ have total $J_{ij}$ at most $\sum_i t_i(f_i-f_j)^2=V+f_j^2$, so Eq.~\eqref{eq:S8_A2} gives
\begin{equation}
 4H\ge4\alpha M_0+\sum_i z_i
                 [r_i/t_i+16\alpha t_i-8\alpha-W].             \label{eq:S8_A3}
\end{equation}
If there are no small atoms, take $\theta=0$. By Eq.~\eqref{eq:S8_A3}, showing
$\tfrac5{12}+\tfrac{11}{30}(4t-1)^2/t-t/(1-t)>0$ for $0<t\le0.65$ suffices.
Multiplying by $60t(1-t)$ gives $(0.65-t)(352t^2-214.2t+33.77)+0.0495$, which is positive because the quadratic factor has negative discriminant.

\paragraph*{One or two small atoms.}

Since $t_1<0.65$, at most two masses are small. Write $n$ for the number of small masses and $d=t_4$.
For $n=1$, we set $\ell=1$ and take $\theta=0.05$ when $s_3>0.24$ and $\theta=0.35$ otherwise;
for $n=2$, we set $(\ell,\theta)=(0.40,0.70)$.
With $L=0.55(1-\theta),\ a=L\alpha,\ k=2.4\theta$, consider the difference between the right and left sides of Eq.~\eqref{eq:S8_A1}. Using Eq.~\eqref{eq:S8_A3}, $g_1+g_2=F-g_3$, and $M$ evaluated at $x=0.88$, the difference is at least
\begin{equation}
 \sum_{i=1}^4 z_i U_i+\sum_{i=1}^3 h_i(d_i+d_4)^2,
\quad
 \begin{aligned}
 U_i&=\tfrac5{12}+L[r_i/t_i+16\alpha t_i-8\alpha-W]
                  +k(4t_i-1.523)-t_i/(1-t_i),\\
 h_i&=\frac{[3/(1-0.88\mu_i^2)+4a+k]\mu_i^2
                    -k\,\ind_{i=3}}{s_i(1-s_i)} .
 \end{aligned}                                                   \label{eq:S8_A4}
\end{equation}
Each $h_i$ is nonnegative: this is immediate for $i\in\{1,2\}$ and follows for $i=3$ in the three $(\theta,n)$ cases from $s_3\le(1+2d)/3<0.354$, $s_3\le0.24$, and $s_3<0.06$, respectively.

For a small atom $t=t_i$, $r_i=t/(t+0.0147)\ge22t$ and $W\le n\alpha-r_i$. Consequently $U_i$ is at least
\[
 \tfrac5{12}+L[1/(t+0.0147)-(8+n)\alpha+(16\alpha+22)t]
                   +k(4t-1.523)-t/(1-t).
\]
Differentiation shows that this bound decreases up to 0.0294, where the three values exceed $9,5,0.82$. Thus the fourth term can contribute $\ell z_4$ for each nonsmall atom, with at least $2z_4$ to spare when $n=1$. Use
\[
 h_i(d_i+d_4)^2+\ell z_4
               \ \ge\ z_i\,\frac{t_i h_i}{1+d h_i/\ell}
\]
by completing a square. Since $W\le n\alpha-22nd$, the resulting coefficient for any nonsmall atom of mass $t=t_i$ is at least
\begin{equation}
 B(t)+22nLd+\frac{t h_i}{1+d h_i/\ell},\qquad
 B(t)=\tfrac5{12}+a(16t-8-n+1/t)+k(4t-1.523)-t/(1-t).
                                                                    \label{eq:S8_A5}
\end{equation}

\paragraph*{One-variable checks for Eq.~\eqref{eq:S8_A5}.}

With $u=(1-2s_i)^2$ and $K\le3/(1-0.88u)+4a+k$, the following choices give
\[
 \frac{h_i}{1+d h_i/\ell}
 \ge\frac{4(Ku-k\ind_{i=3})}{1-u+4d(Ku-k\ind_{i=3})/\ell}
 \ge C u-b .
\]
The denominator bounds use $d\le0.03$.

\begin{center}\small\begin{tabular}{@{}cccccc@{}}\toprule
$\theta$ & $i$ & $K$ & denominator $\le$ & $C$ & $b$ \\\midrule
0.05 & all & 4.45 & 1 & 17.8 & 0.48 for 3, else 0 \\
0.35 & 1,2 & 4.725 & 1 & 18.9 & 0 \\
0.35 & 3 & 5.70 & 0.82 & 27.8 & 4.1 \\
0.70 & 1,2 & 5.1 & 1.094 & 18.5 & 0 \\
\bottomrule\end{tabular}\end{center}

In the third row we use $u\ge0.52^2$, whereas in the fourth row $t_1,t_2>0.29$ and $0.29<s_i<0.68$ imply $u\le0.42^2$. Expanding $u=(1-2t-2d)^2$ and dropping the positive $4d^2$ term gives Eq.~\eqref{eq:S8_A5} the lower bound
\begin{equation}
 G(t)-0.03[4Ct(1-2t)-22nL]_+,\qquad
 G(t)=B(t)+t[C(1-2t)^2-b].                                   \label{eq:S8_A6}
\end{equation}
Using $t(1-2t)\le1/8$, the subtracted term in the four rows is respectively zero, below $0.048$ and zero for $t\ge0.375$, below $0.182$, and below $0.060$ and zero for $t\ge0.37$.

The table gives strict lower bounds $v$ for $G$ between consecutive breakpoints ($t>0$); adjacent subintervals with equal lower bounds are verified separately in the rational polynomial check below.
\begin{center}\small\begin{tabular}{@{}cccc@{}}\toprule
$\theta$ & $i$ & endpoints & strict lower bounds on $G$, in order \\\midrule
0.05 & 1,2 & $0,0.335,0.36,0.40,0.425,0.49,0.65$ & $0.29,0.16,0,-0.08,-0.19,-0.19$ \\
0.05 & 3 & $0,0.30,1/3$ & $0.32,0.10$ \\
0.35 & 1,2 & $0,0.25,0.375,0.46,0.65$ & $0.10,0.10,0,0$ \\
0.35 & 3 & $0,0.24$ & $0.19$ \\
0.70 & 1,2 & $0.29,0.37,0.41,0.65$ & $0.061,0,0$ \\
\bottomrule\end{tabular}\end{center}

\emph{A common interval check.}
For each floor put $P=t(1-t)(G-v)$. On a subinterval $[l,r']$ form
\[
 R(y)=(1+y)^5P\bigl((l+r'y)/(1+y)\bigr)
      =\sum_{j=0}^5 [t^j]P(t)\,(l+r'y)^j(1+y)^{5-j}.
\]
For $y\ge0$ this covers the interval up to the right endpoint $r'$, where the leading coefficient is $P(r')$. All 96 coefficients on the 16 intervals are positive in exact rational arithmetic, with minimum $353971/640000000$ at the right end of $[0.40,0.425]$ for $\theta=0.05$, $i=1,2$.

For $\theta=0.35,0.70$ the bounds already pay the entire subtraction in Eq.~\eqref{eq:S8_A6}. For $\theta=0.05$, the only possible negative term is from $t_1>0.40$ since $t_1+t_2<0.76$. Then $t_3<0.30$. For $0.40<t_1\le0.425$ the loss is at most $0.08z_1$ and all other coefficients exceed 0.16. For $t_1>0.425$, $t_2<0.335$, the loss is at most $0.19 z_1$ and all other coefficients exceed 0.29. In both cases $z_1\le(1-t_1)V<0.60V$ for $V>0$. The two comparisons $0.60\cdot0.08<0.40\cdot0.16$ and $0.60\cdot0.19<0.40\cdot0.29$ finish Eq.~\eqref{eq:S8_A1}.
\end{proof}

%% file: supp/sec06_numerical.tex
\section{Widening the Phase~I region with sampled tests}\label{sec:S7_numerical}

At $r=0.01$, the analytic bounds of Sec.~\ref{sec:S4_disorder} certify Phase~I down to $m=0.280$. Sampled block tests extend this region to lower measurement rates, while a direct strip test sharpens Bob's disorder bound at $m=0.450$. Table~\ref{tab:S6_phasemap} certifies Phase~I wherever the bounds for Bob's disorder and full-record order overlap, $p_{\rm lo}\le p_Z\le p_{\rm hi}$. We use the comparison channel $\mathcal Q$ only to certify $\mathcal D_{\rm Bob}$. The converse (Theorem~\ref{thm:S2_converse}) applies directly to the physical records.

\paragraph*{Sampling assumptions.} The nominal type-I risks reported below assume faithful numerical implementation, independent confirmation draws, and test statistics and stopping rules fixed beforehand on disjoint design data, with shared confirmation samples combined via a union bound. Within this section, these assumptions apply only to the sampled bounds. The Data Availability statement in the main text describes access to the code.

\subsection{Moving a bound to nearby rates}\label{sec:S7_transfer}

\paragraph*{Bob's record.} To transfer a certified disorder point $(m_0,p_0)$ to nearby rates, we replace one bond at a time. Given the other reports, let $U$ be the clean edge sign and $t=(\E U)^2$. With $R=1-m$, $x=(1-2p_Z)^2$, the second-moment gain is $\operatorname{Cov}(\tau,U)^2Rx/(1-xt)$ by Sec.~\ref{sec:S4_frustrated}. To keep this coefficient no larger than its value at $(m_0,p_0)$, cross multiply and check the resulting affine inequality at $t=0,1$. For $0<x,x_0<1$ this gives
\begin{equation}
  (1 - 2p_Z)^2 = x \le \min\left\{\frac{a_0}{R},\, \frac{b_0}{R + b_0}\right\}, \qquad
  a_0 := R_0 x_0, \qquad b_0 := \frac{a_0}{1 - x_0}. \label{eq:S7_twosided_DB}
\end{equation}
Since $\beta^2\le\E[D^2]\le\beta$, exponential decay then transfers to every $0\le m<1/2$ allowed by Eq.~\eqref{eq:S7_twosided_DB}.

\paragraph*{Full record.} For $r_0\le p_0$, Corollary~\ref{cor:S3_thresholds} transfers order to $m\ge m_0$, $r\le r_0$ and $mr+(1-m)p_Z\le m_0r_0+(1-m_0)p_0$. Some rows of Table~\ref{tab:S6_phasemap} also need $m<m_0$. With $y=(1-2r)^2$, $u=Rx+my$, $s=x+y$ and $c=xy$, the full record multiplies the same squared covariance by
\[
 J(t)=\frac{Rx}{1-xt}+\frac{my}{1-yt}=\frac{u-ct}{1-st+ct^2}.
\]
If $J\ge J_0$ throughout $[0,1)$, where the subscript zero marks the base point, each replacement increases $\E[D^2]$, and $1-\beta\le 1-\E[D^2]\le2(1-\beta)$ transfers an exponential error bound. At $t=1$ the edge is already known. For positive rates the condition is the nonnegativity of
\[
 (u-u_0)+(-us_0-c+u_0 s+c_0)t
       +(uc_0+cs_0-u_0c-c_0 s)t^2
\]
at both endpoints and at any interior minimum.

\paragraph*{Transferred endpoints and Table~\ref{tab:S6_phasemap}.} Both Eq.~\eqref{eq:S7_twosided_DB} and $J\ge J_0$ compare the physical observation channels across rates. For each specified pair of sampled tests, we determine the transferred endpoints on a $10^{-6}$ grid by taking the lowest $p_Z$ satisfying Eq.~\eqref{eq:S7_twosided_DB} and the highest satisfying $J\ge J_0$. The direct strip bound at $m=0.450$ is obtained separately in Sec.~\ref{sec:S7_strip}. In Table~\ref{tab:S6_phasemap}, the two analytic coin bounds marked with a single asterisk are conservative mean-rate transfers rounded down, whereas the double asterisk marks the rounded-up value of $P(0.01)$. Without additional samples or risk budget, transferring the rectangle test at $m_0=0.15$ and the matching test at $m_0=0.10$ on the $10^{-6}$ grid yields certified Phase~I intervals below the main-text Fig.~3(a) plotting cutoff, giving $[0.109271,0.110253]$ at $m=0.130$, $[0.109719,0.109994]$ at $m=0.128$, and $[0.109831,0.109929]$ at $m=0.1275$.

\paragraph*{Main-text Fig.~3(a) shading.} The plotted sampled region starts at $m=0.134$ (the lowest $m$-cell covered by the annulus and boundary tests in Table~\ref{tab:S6_phasemap}), and the analytic region starts at $m=0.280$. Analytic shading pairs the $\mathcal D_{\rm Bob}$ anchors of Table~\ref{tab:S4_analytic_Q} with the $\mathcal O_{\rm full}$ anchors of Table~\ref{tab:S3_coin_phase}, whereas sampled shading uses the two numerical columns of Table~\ref{tab:S6_phasemap}. At the left edge $m$ of each cell of width $0.0005$, letting $x_j(m)$ denote the right-hand side of Eq.~\eqref{eq:S7_twosided_DB} for the $j$th $\mathcal D_{\rm Bob}$ anchor and restricting $\mathcal O_{\rm full}$ anchors to $m_j\le m$, we set
\[
  p_{\rm lo}(m)=\frac{1-\sqrt{\max_j x_j(m)}}{2},\qquad
  p_{\rm hi}(m)=\frac{\max_{m_j\le m}\bar q_j - m r}{1 - m}.
\]
As $m$ increases, $p_{\rm lo}(m)$ is nonincreasing and $p_{\rm hi}(m)$ is nondecreasing across the rows used, so the left-edge values cover the entire cell. The slice at $m=0.490$ uses that point alone, and the lower ratio panel plots the selected inputs without transfer.

\begin{table}[htbp]
  \centering
  \caption{Bounds at $r=0.01$, rounded up for $\mathcal D_{\rm Bob}$ ($p_Z\ge p_{\rm lo}$) and down for $\mathcal O_{\rm full}$ ($p_Z\le p_{\rm hi}$). Blank analytic entries indicate that no bound is reported here. Except for the direct strip bound, numerical entries give the test and the base $m_0$ in Table~\ref{list:S6_bob} or~\ref{list:S6_full}.}
  \label{tab:S6_phasemap}
  \footnotesize
  \setlength{\tabcolsep}{3.0pt}
  \begin{tabular}{@{}rllll@{}}
    \toprule
    $m$ & Ana.\ $\mathcal{D}_{\mathrm{Bob}}$ ($p_Z\ge$) & Ana.\ $\mathcal{O}_{\mathrm{full}}$ ($p_Z\le$) & Num.\ $\mathcal{D}_{\mathrm{Bob}}$ ($p_Z\ge$) & Num.\ $\mathcal{O}_{\mathrm{full}}$ ($p_Z\le$) \\
    \midrule
    $0.134$ &  &  & $0.109717$ ($\mathcal{Q}$ annulus, $0.30$) & $0.109740$ (boundary, $0.20$) \\
    $0.150$ &  &  & $0.106061$ ($\mathcal{Q}$ annulus, $0.30$) & $0.115000$ (boundary, $0.15$) \\
    $0.250$ &  &  & $0.080620$ ($\mathcal{Q}$ annulus, $0.30$) & $0.137000$ (boundary, $0.25$) \\
    $0.280$ & $0.079280$ (joint) & $0.079300$ (coin) & $0.071972$ ($\mathcal{Q}$ annulus, $0.30$) & $0.143271$ (boundary, $0.25$) \\
    $0.300$ & $0.073433$ (joint) & $0.082500$ (coin) & $0.065900$ ($\mathcal{Q}$ annulus, $0.30$) & $0.150000$ (boundary, $0.30$) \\
    $0.400$ & $0.041149$ (flag-$\mathcal{Q}$) & $0.094580$ (coin$^*$) & $0.034500$ ($\mathcal{Q}$ annulus, $0.40$) & $0.180000$ (boundary, $0.40$) \\
    $0.450$ & $0.021783$ (flag-$\mathcal{Q}$) & $0.116500$ (coin) & $0.014900$ (direct$^{\ddagger}$) & $0.206000$ (boundary, $0.45$) \\
    $0.490$ & $0.004734$ ($P^{**}$) & $0.124850$ (coin$^*$) & $0.003450$ ($\mathcal Q$ rectangle, $0.49$) & $0.231000$ (boundary, $0.49$) \\
    \bottomrule
  \end{tabular}
  \begin{flushleft}
  \footnotesize $^*$Mean-rate transfer from Table~\ref{tab:S3_coin_phase} at $(m_0,\bar q_0)=(0.300,0.060750),(0.450,0.068575)$ for $m=0.400,0.490$, rounded down from $0.094583\ldots$ and $0.124852\ldots$, respectively.
  $^{**}$Proposition~\ref{prop:S4_closed} gives $P(0.01)=0.004733317\ldots$, rounded up to $0.004734$.
  Table~\ref{tab:S3_coin_spin} allows $p_X\le6.66\times10^{-4}$ for $m\le 0.401$ by downward transfer.
  $^{\ddagger}$\hyperref[sec:S7_strip]{Physical strip}, distinct from the annulus test.
  \end{flushleft}
\end{table}

\subsection{Sampled block tests}\label{sec:S7_tests}

Tables~\ref{list:S6_bob} and~\ref{list:S6_full} independently test \hyperref[par:S7_bob_phase]{Bob's disorder} and \hyperref[par:S7_full_phase]{full-record order}. In $n$ trials, $k\le k_{\max}$ events reject a probability of at least $q_0$. Tile sides $l$ count sites and box dimensions count tiles.

\begin{table}[htbp]
\centering
\footnotesize
\caption{Sampled tests for disorder of Bob's record. An event is a short-direction crossing of a rectangle, or a simple rim-to-rim path through the central tiles of an annulus.}
\label{list:S6_bob}
\begin{minipage}{0.86\textwidth}
\begin{tabular*}{\linewidth}{@{\extracolsep{\fill}}lrrrrrrr@{}}
\toprule
Test & $m_0$ & $p_0$ & $l$ & $k$ & $n$ & $k_{\max}$ & $q_0$\\
\midrule
Rectangle $42\times21$ & 0.15 & 0.104700 & 192 & 0 & 512 & 0 & 0.063\\
Rectangle $30\times15$ & 0.49 & 0.003450 & 448 & 2 & 768 & 5 & 0.063\\
Annulus $7$ in $21$ & 0.30 & 0.065900 & 256 & 1 & 640 & 6 & 0.072\\
Annulus $7$ in $21$ & 0.40 & 0.034500 & 224 & 3 & 640 & 6 & 0.072\\
\bottomrule
\end{tabular*}
\end{minipage}
\end{table}
\begin{table}[htbp]
\centering
\footnotesize
\caption{Sampled tests for order of the full record. An event is a wrong prediction for a pair of adjacent tiles.}
\label{list:S6_full}
\begin{minipage}{0.86\textwidth}
\begin{tabular*}{\linewidth}{@{\extracolsep{\fill}}lrrrrrrrr@{}}
\toprule
Test & $m_0$ & $r_0$ & $p_0$ & $l$ & $k$ & $n$ & $k_{\max}$ & $q_0$\\
\midrule
Matching & 0.10 & 0.01 & 0.106500 & 193 & 171 & 65536 & 175 & 0.004630\\
Boundary predictor & 0.15 & 0.01 & 0.115000 & 240 & 0 & 20480 & 5 & 0.002209\\
Boundary predictor & 0.20 & 0.02 & 0.117500 & 208 & 6 & 32768 & 19 & 0.002209\\
Boundary predictor & 0.25 & 0.01 & 0.137000 & 240 & 0 & 20480 & 5 & 0.002209\\
Boundary predictor & 0.30 & 0.01 & 0.150000 & 240 & 0 & 20480 & 5 & 0.002209\\
Boundary predictor & 0.40 & 0.01 & 0.180000 & 192 & 0 & 20480 & 5 & 0.002209\\
Boundary predictor & 0.45 & 0.01 & 0.206000 & 192 & 0 & 20480 & 5 & 0.002209\\
Boundary predictor & 0.49 & 0.01 & 0.231000 & 192 & 0 & 20480 & 5 & 0.002209\\
\bottomrule
\end{tabular*}
\end{minipage}
\end{table}
For $m_0=0.20$, the boundary test recorded six errors in the first $20{,}480$ trials, exceeding the initial cutoff of five. No additional errors occurred by the second prespecified look at $32{,}768$ trials, where the cutoff was 19.

\paragraph*{Comparison channel $\mathcal Q$.}
To certify $\mathcal D_{\rm Bob}$ without solving the full lattice, we replace Bob's channel inside each $l\times l$ tile by an informative partition-and-offset channel constructed through local variance-increasing graph reductions. We partition the sites into disjoint $l\times l$ tiles with boundary ports, where each tile outputs a vertex partition together with exact relative spins within every class, while each seam gradient is revealed independently with probability $(1-m_0)(1-2p_0)^2$. Inside each tile, measured edges are deleted and retained edges start at visibility $1-2p_0$.

To lower a link from visibility $v$ to $0\le z<v$, we reveal the edge difference and contract the edge with probability $(v^2-z^2)/(1-z^2)$, and otherwise retain the link at visibility $z$, deleting the edge when $z=0$. This update preserves the mean squared visibility, so convexity of $x/(1-tx)$ for $t<1$ ensures that the expected second moment cannot decrease under any prior, while at $t=1$ the sign is already known. Offsets are aligned after each contraction. Parallel links of visibilities $a,b$ agree with probability $(1+ab)/2$, merging into a single link of visibility $(a+b)/(1+ab)$ on agreement and $|a-b|/(1-ab)$ on disagreement, with zero-probability branches omitted. Nonport leaves are attached exactly, and degree-two nonports are eliminated by series links of visibility $ab$.

The annulus test also eliminates any pair of adjacent degree-three nonports sharing the same two other neighbors. Both this five-bond elimination and series reduction follow from the same two-terminal rule for an arbitrary prior. Given the cycle syndrome, let $z_h$ be the mass of error words of parity $h$ along a fixed path between terminals $0,1$. For $z_0z_1>0$, use a link of visibility $|z_0-z_1|/(z_0+z_1)$, reversing its sign if needed, and draw an error word $e^h$ conditional on each parity. Since the XOR $e^0\oplus e^1$ equals $\nabla b$ with $b_0=0,b_1=1$, attaching each interior site $i$ to endpoint $b_i$ by revealing $d_i=x_i\oplus x_{b_i}$ for spin bits $x_i$ lets the noisy parity $Y=x_0\oplus x_1\oplus h$ reconstruct the original reports in law via
\[
 e^0\oplus\nabla d\oplus Y\nabla b=e^h\oplus\nabla x .
\]
When the parity is deterministic, all internal differences are revealed, and no noisy branch joins separate ports. Conditioning on the disclosed differences leaves an arbitrary prior for the next step, so backward induction covers adaptive reduction, and choices depend only on input-independent labels, preserving gauge invariance.

Rational draws and upward rounding of visibilities preserve dominance by degradation. Contraction retains port status if either endpoint is a port. Rectangle tiles are independently transposed with probability $1/2$ and exhaust leaf and series reductions before each link update. Annulus tiles also use the five-bond rule. With $z_0=1-2p_0$, sweep $j\ge1$ updates links above $z_j=1-10^{-6}\lfloor 1.2\times10^6(1-z_{j-1})\rfloor$. At the first $z_j\le0.05$ we use zero instead, contracting or deleting all remaining links. The elimination order was fixed before confirmation.

\paragraph*{From crossings to disorder.}\phantomsection\label{par:S7_bob_phase}
Contracting the within-tile classes and joining them by the revealed seams gives a random graph on the tiles. The rectangle statistic is a short-direction crossing with free sides. Let $a_h,b_h$ be the crossing probabilities in $2h\times h$ and $h\times h$ tiles. In each half of a $4h\times2h$ rectangle, a traversal either lies in one of three width-$2h$ windows spaced by $h$ or crosses one of the two square overlaps transversely. The two halves use disjoint tiles and omit the common seams. Transposition symmetry and the same split of the square then give
\[
 a_{2h}\le(3a_h+2b_h)^2,\qquad b_{2h}\le a_h^2,\qquad b_h\le a_h.
\]
Starting both bounds at $0.063$, seven iterations bring them below $1/40$, after which $a_{2h}\le25a_h^2$ gives exponential decay. A path to distance $L$ in tile units crosses a slab of dyadic height comparable to $L$ within distance $L$ of its start, and the same overlapping windows cover this slab with boundedly many tests.

The annulus event is a simple path inside a $3a\times3a$ tile box joining distinct rim classes through a central $a\times a$ tile square, where rim classes touch the outermost row or column. Adding an apex adjacent once to each rim class turns this event into a cycle through the apex and a central vertex.

Tiling the plane by these central squares, we trace any long simple path by recording its starting square and then successively recording the square entered immediately after the last visit within $\ell_\infty$ distance two of the previously recorded index, stopping once the endpoint lies within that distance. Recorded indices are pairwise separated by at least three, yielding disjoint threefold boxes, and at each intermediate index the path segment between its two exits witnesses the annulus event.

The steps between recorded squares are integer pairs with maximum absolute coordinate three and minimum below three, since exits are cardinal. From the starts $(0,0)$ and $(3,i)$ with $i=0,1,2$, appending four steps and discarding any point within distance two of an earlier one leaves $34{,}709$, $32{,}859$, and $34{,}574$ lists. By symmetry and by forgetting older restrictions, there are at most $C\,34{,}709^{j/4}$ lists of $j$ steps. For a fixed list the events are independent, so a union bound gives exponential decay because $34{,}709(0.072)^4<1$ and $j\ge L/(3a)-1$.

Near the patch boundaries, we complete partial tiles with auxiliary spins and observations, and trim any bottom-to-top connection to the segment from its last departure from the bottom terminal to its first arrival at the top terminal. The resulting path in the split graph obeys the tile bound even for nonport endpoints, while without a connection flipping the top component leaves the target unbiased. Summing long-path probabilities over $O(W)$ starts therefore bounds the second moment and proves $\mathcal D_{\rm Bob}$.

\paragraph*{Two full-record predictors.}
To test $\mathcal O_{\rm full}$ locally, we assign each tile a single latent sign and a random orientation shared across all incident comparisons, and predict the product of the two latent signs of adjacent tiles from their internal reports and shared seam. Gauge invariance allows counting prediction errors in the all-plus gauge; disjoint pairs have independent errors, whereas neighboring pairs can share a tile.

\paragraph*{Matching.} We estimate vertex potentials $\hat x_i$ on single tiles after independent fair transpositions and $\hat x_{ij}$ on horizontal tile pairs, then map both back to physical coordinates. Sparse Blossom~\cite{Higgott2025} matches plaquette defects to one another or to a free boundary at minimum weight, with weights $42$ on measured bonds and $20$ on retained bonds. The \hyperref[par:S7_full_phase]{pair-error criterion} allows any fixed gauge-invariant correction. For the reported count we fixed the event order and tie rules before confirmation. We inserted defects in row-major order using the PyMatching 2.4.0 solver. Path reconstruction breaks distance ties by vertex index and keeps the first predecessor at equal cost.
XORing the matching correction with the reported bonds gives a consistent gradient field. Fixing the upper-left potential to zero, we integrate down the first column and across each row to obtain $\hat x_i$ and $\hat x_{ij}$. With $L_i$ denoting the odd majority after trimming $13$ boundary layers and $x_i$ the true vertex bits, the tile's latent bit is $L_i(\hat x_i\oplus x_i)$, and the predicted pair XOR is
\[
 L_i(\hat x_i\oplus\hat x_{ij})\oplus L_j(\hat x_j\oplus\hat x_{ij}).
\]
A gauge change preserves defects and weights and shifts the estimates by the gauge bits up to constants. The pair constant cancels, and individual tile constants enter the prediction and target equally.

\paragraph*{Boundary predictor.} Each tile receives an independent uniform quarter turn. Let $a_i$ be the sign product to site $i$ along a fixed tree from root 0, and normalize each internal report by $a_ia_j$. The free boundary pair matrix $A$ collects the posterior two-point moments of the boundary sites under the normalized reports, ordered clockwise from the top with corners counted twice and unit diagonal. A power iteration estimates its leading direction. The vector $u$ starts at the first coordinate vector whose row has maximal squared norm and is updated seven times by $u\gets Au/\|Au\|_\infty$, with nonfinite entries set to zero and $u$ kept when the norm vanishes. The latent sign is $\sigma_0\sgn\sum_i u_i a_i\sigma_i\sigma_0$ with $\sgn(0)=1$.

For a pair of tiles the second side is reversed into the common seam order. A seam report with sign $\xi_{ij}=(-1)^{Y_{ij}}$ and crossover $q_{ij}$ gives $t_i=a_i a'_j\xi_{ij}(1-2q_{ij})$. Let $h=\sgn(t_1)$ and $V=\operatorname{diag}(h t_i)$, let $X,Z$ be the seam pair matrices extended from their strict upper triangles by skew symmetry, and let $L,R$ be the moment matrices from the remaining boundary indices to the seam. The prediction is
\[
 h\,\sgn\!\left[u_{\rm out}^{\,t}L(I-VZVX)^{-1}V R^t u'_{\rm out}\right],
\]
where $u_{\rm out}$ and $u'_{\rm out}$ are the two leading vectors restricted to the indices off the seam, and a failed solve contributes zero inside the sign. The root spins enter only through $h$, as in the latent product, and the normalized inputs depend only on noise, layouts, and rotations. The implementation uses binary64 arithmetic, bisecting the longer dimension, width first on ties, down to sides of at most six, sweeping rows on the small pieces and joining them at seams. The inference relies on these invariances, including on ties, rather than on optimal predictions or exact rounding of moments.

\paragraph*{From pair errors to order.}\phantomsection\label{par:S7_full_phase}
To convert a small pair-prediction error rate $\epsilon$ into full-record strip order $\mathcal O_{\rm full}$, we pad each terminal row with copies of its spin and simulated independent noisy reports so that the outer tile rows have known latent signs up to the terminal spins, and drop any incomplete columns. A feasible sign assignment respects these terminal constraints and all nearest-neighbor predictions away from marked tiles, subject to having fewer than half of the vertices marked along every induced left-to-right eight-neighbor path, where induced paths are simple and have no nonconsecutive neighbors.

Two feasible assignments disagreeing on the terminal sign would have to block every bottom-to-top nearest-neighbor path with the union of the two mark sets, since the ratio of the two assignments is constant along any unblocked path. The bottom-reachable boundary then gives a left-to-right marked chain, whose shortest subchain has no chord, contradicting the two strict half-path bounds.

For the true assignment we mark a minimum vertex cover of erroneous comparisons. In this bipartite comparison graph, alternating paths from unmatched left vertices give a cover of unreached left and reached right vertices, one per edge of a maximum matching, so the marked tiles carry vertex-disjoint erroneous witnesses. Decoding failure therefore requires an induced path of $n$ vertices with $j\ge n/2$ marks, and each fixed choice of disjoint witnesses has probability at most $\epsilon^j$.

Keeping only the last three labeled vertices relaxes the path constraints and therefore gives an upper bound. An unmarked vertex has weight~$1$, and each of the four cardinal witness labels has weight $a=0.34$. Start with the empty suffix and place the first vertex at the origin. Check each new labeled vertex against the preceding three for repetitions, chords, and intersecting witnesses. Keeping at most three vertices relative to the newest gives $2{,}974$ states. Let $P$ collect the transition weights and initialize $v_i=10^9$. Fifteen rounds of
\[
 w=100Pv,\qquad v_i=1+\lfloor10^9w_i/\max_j w_j\rfloor
\]
and one further evaluation of $w$ give $\min_i[100(8569207)v_i-10^6 w_i]=4869993000>0$, hence $Pv<8.569207v$. Since $\epsilon^j\le a^j(\epsilon/a)^{n/2}$ and $(8.569207)^2(0.004630)<a$, the sum over paths from a given site decays exponentially in the number of tile columns. Summing over starting sites gives $C(1+H)e^{-cW}$ for fixed tile size, which proves $\mathcal O_{\rm full}$ for either passing threshold.

\subsection{Physical strip test}\label{sec:S7_strip}

For the physical strip entry of Table~\ref{tab:S6_phasemap}, Eq.~\eqref{eq:S2_D_equiv} requires $(8kh)^2\beta_{\rm Bob}(h,2kh+1)^k<1$. We apply Pfaffian contraction at $(h,k,W)=(2{,}048,40,163{,}841)$. Rounding $m=0.45$ and $p_Z=0.01490$ down to the $2^{-32}$ grid is conservative by degradation. Per bond, two independent uniform 32-bit integers below $1{,}932{,}735{,}283$ and $63{,}995{,}012$ trigger deletion and a truth-gauged flip, respectively.

A completed draw scores $S_i=2^{-24}\lceil2^{24}\min(1,|\widehat D_i|)\rceil$, and a numerical abort scores $S_i=1$ without resampling. With $g=0.4958$, a prespecified mixture~\cite{WaudbySmith2024} is evaluated on all draws after each batch of 32, up to 192 draws, and the test stops when the mixture first exceeds $10^{11}$. The mixture was $4.99255\times10^5$ after 32 draws and, after 64,
\[
 \frac{1}{3}\sum_{\omega\in\{1/2,\,7/8,\,31/32\}}
 \prod_{i=1}^{64}\frac{1-\omega S_i}{1-\omega g}
 \simeq 2.0009\times 10^{13}>10^{11}.
\]
Under $\E[S_i\mid S_1,\ldots,S_{i-1}]\ge g$ each factor is nonnegative with conditional mean at most one. Ville's inequality therefore gives nominal type-I risk at most $10^{-11}$ for this test and $10^{-10}$ for the ten planned tests together.

The 64 scores $a_i=2^{24}S_i$ have $\sum_i a_i=122{,}249{,}920$ and $\sum_i a_i^2=602{,}938{,}483{,}888{,}456$, so the mean score is $\bar S=\sum_i a_i/(64\cdot2^{24})\simeq0.11385411$. The reported sums include the conservative score $S_{32}=1$ assigned when the cumulative rounding-error limit was reached. These two sums already confirm the threshold. For $0\le x\le1$ and $0<\omega<1$, expanding the logarithm gives $\ln(1-\omega x)\ge-\omega x+[\ln(1-\omega)+\omega]x^2$, so the $\omega=7/8$ term alone satisfies $\sum_i\ln[(1-\omega S_i)/(1-\omega g)]>27.45>\ln(3\times10^{11})$.

At cumulative cap $E=2^{-7}$ the \hyperref[par:S7_arithmetic]{rounding allowance} bounds the mean score shortfall over reports by $2(e^E-1)\le2E/(1-E)<0.016$. Thus
\[
 \beta_{\rm Bob}(2{,}048,163{,}841)<0.4958+0.016=0.5118,
 \qquad (8kh)^2(0.5118)^{40}\simeq0.99305<1.
\]

\paragraph*{Rounding allowance.}\phantomsection\label{par:S7_arithmetic}
To bound the floating-point bias in the physical strip test, we track the entrywise rounding error of each Pfaffian update and propagate the resulting $\ell^1$ error down the report tree via Eq.~\eqref{eq:S2_pf_perturb}. Sweeping the boundary ports (one per bond incidence while retaining two marked terminal copies), let $\Gamma$ be the skew matrix in cyclic order with $\Gamma_{ab}=m_{ab}=\langle\sigma_a\sigma_b\rangle$ for $a<b$. Joining cyclic neighbors $i<j$ multiplies the weight by $1+t\sigma_i\sigma_j$ for signed visibility $t$; normalizing by $1+t\,m_{ij}$ and applying the four-point identity~\cite{Groeneveld1978,Aizenman2019} in Eq.~\eqref{eq:S2_pfaff} of Sec.~\ref{sec:S2_pfaffian} gives, for surviving $x<y$,
\[
 m'_{xy}=\Gamma_{xy}+(t/z)(\Gamma_{xj}\Gamma_{yi}-\Gamma_{xi}\Gamma_{yj}),\qquad z=1+t\,m_{ij}>0 .
\]
Merging two components adds the $(n_1-1)(n_2-1)$ cross entries $(t\,m_{xi})m_{jy}$. Both updates preserve a Pfaffian moment table in exact arithmetic with a contraction order determined solely by the layout, and a draw aborts if a merged component exceeds $6{,}144$ ports, if a new entry exceeds $9/8$ in modulus, or if the computed $\hat z$ falls below $2^{-16}$.

The arithmetic is binary64 with rounding to nearest, gradual underflow, separate multiplications and additions, and no reassociation. Write $u=2^{-53}$, $\mathcal R(v)=uv+2^{-1074}$ for $v\ge0$, and $B=9/8$. The two multiplications of a cross entry cost at most $B\mathcal R(B)+\mathcal R((B+\mathcal R(B))B)<4u$. An internal update is evaluated as $(\Gamma_{xy}+(\Gamma_{xj}f)\Gamma_{yi})-(\Gamma_{xi}f)\Gamma_{yj}$ with $f=\operatorname{fl}(t/\hat z)$. Here $z=1+t\,m_{ij}$ is evaluated exactly on the stored inputs, $|\hat z-z|\le4u$, and $\hat z\ge2^{-16}$ gives $1/\hat z\le g_0:=2^{\max(0,-\lfloor\log_2\hat z\rfloor)}$. The rounded quotient has magnitude at most $v_0=g_0+\mathcal R(g_0)$ and error at most $e_0=\mathcal R(g_0)+4ug_0^2/(1-4ug_0)$. Each of the two multiplications advances these bounds by $v_{j+1}=Bv_j+\mathcal R(Bv_j)$ and $e_{j+1}=Be_j+\mathcal R(Bv_j)$. With $a=\mathcal R(B+v_2)$, the two additions leave an error of at most
\[
 2e_2+a+\mathcal R(B+2v_2+a)<24u(1+g_0^2)\qquad(g_0=2^j,\ 0\le j\le16).
\] Each draw accumulates these charges and scores one once the total would exceed $2^{46}u=E$.

For each stored input, Eq.~\eqref{eq:S2_pf_perturb} bounds the relative $\ell^1$ error in its unnormalized signed mass by $e^\eta-1$ for new entry errors of total magnitude $\eta$.

Because the exact report maps satisfy $\sum_y\|K_yv\|_1\le\|v\|_1$, sending unit flow down the report tree in proportion to these norms ensures by contractivity that at flow $w$ and accumulated charge $\alpha$, a new charge $\eta$ contributes at most $w(e^{\alpha+\eta}-e^\alpha)$ at the leaves. Telescoping along each path bounds the total $\ell^1$ error by $e^E-1$, so the target moment and normalizing mass each cost at most $e^E-1$ on average, yielding $2(e^E-1)$. Clipping, upward rounding, and scoring aborts as one cannot increase the shortfall. Because the contraction order depends only on the layout and sign changes commute with rounding and guards, the fixed-truth gauge preserves the score law.

\subsection{Joint risk}\label{sec:S7_risk}

Write $B(n,k;q)=\pr\{\mathrm{Bin}(n,q)\le k\}$. For $q=x/y$ this probability is evaluated exactly as $y^{-n}\sum_{i=0}^{k}\binom ni x^i(y-x)^{n-i}$. Each plan stops at the first passing complete prefix. Skips, futility stops and time limits give no credit for unobserved samples. Every planned look is charged, including unused ones, and a passing test reused at several rates counts once.

The 154 rectangle plans at $q=0.063$ use the first schedule of $(n,k)$ below, and the 25 matching plans at $q=0.004630$ use the second.
\[
\begin{aligned}
 &(512,0),\ (768,5),\ (1024,12),\ (1536,30),\ (2560,72),\ (4096,143),\\
 &(8192,1),\ (16384,17),\ (24576,39),\ (40960,90),\ (65536,175).
\end{aligned}
\]
Rectangle depths were chosen on separate 64-trial samples that do not enter the tests. The second rectangle had one crossing at 512, and the matching counts were cumulatively $18,41,71,112,171$. After a failed look, a plan stops for futility once the observed fraction reaches $0.060$ for rectangles or $0.005$ for matching. Conditional on selection, the sum of $B$ over the 1,049 looks is below $9.83209\times10^{-13}$.

For the annulus and boundary plans, $k$ is the largest integer with $B(n,k;q_0)<10^{-13}$, and a plan also stops once the final cutoff is exceeded. The table below lists the prespecified null probabilities $q_0$ and sample sizes $n$.
\begin{center}
\footnotesize
\begin{tabular}{@{}lll@{}}
\toprule
Prefixes $n$ & $10^6q_0$ in order & Numbers of rows\\
\midrule
$(640,960,1536)$ & $1000\times(67,68,69,70,71,72)$ & $(1,6,3,4,7,99)$\\
$(896,1280,1856)$ & $1000\times(51,60,61,63,64,66)$ & $(1,2,1,1,2,4)$\\
$(20480,32768,49152)$ & $2209$ & $53$\\
\bottomrule
\end{tabular}
\end{center}
The cutoffs are $(6,18,43)$ at $0.072$ and $(5,19,41)$ at $0.002209$. The 552 looks cost less than $3.00965\times10^{-11}$. Adding $10^{-10}$ for the ten physical strip tests gives a joint nominal risk below $1.311\times10^{-10}$.

%% file: supp/sec07_near_critical.tex
\section{Near-critical scaling of the phase boundaries}\label{sec:S4_nearcrit}

With $q=1-m=1/2+\zeta$ and $v=1-2p_Z$, the single-bond criteria $qv=1/2$ and $qv^2=1/2$ in main-text Fig.~3(a) predict linear slopes $p_Z/\zeta\to1$ and $1/2$ as $\zeta\downarrow0$, respectively. The single-plaquette bound $P(\zeta)$ in Eq.~\eqref{eq:S4_Pdelta} of Sec.~\ref{sec:S4_frustrated} lowers the coefficient to $32/67$. Two-bond bottlenecks across multiple length scales change the scaling law itself to $\Theta(\zeta/\ln(1/\zeta))$, even for Bob alone.

Fix $0\le m<1/2$ for $\alpha=\mathrm{Bob}$ or $0\le m\le1/2$ at fixed $0<r<1/2$ for $\alpha=\mathrm{full}$ (writing $\zeta=1/2-m$). Channel degradation makes $\mathcal O_\alpha$ downward closed and $\mathcal D_\alpha$ upward closed in $p_Z$. Define
\begin{equation}
  p_{\mathrm{ord}}^{\alpha}(m) := \sup\{p_Z\in[0, 1/2] : (m, p_Z)\in\mathcal{O}_\alpha\}, \qquad
  p_{\mathrm{dis}}^{\alpha}(m) := \inf\{p_Z\in[0, 1/2] : (m, p_Z)\in\mathcal{D}_\alpha\} \qquad (\alpha\in\{\mathrm{Bob}, \mathrm{full}\}). \label{eq:S4_endpoints}
\end{equation}
Thus $p_{\mathrm{ord}}^\alpha\le p_{\mathrm{dis}}^\alpha$. Equality remains open.

\begin{theorem}[Sharp near-critical scaling up to constants]\label{thm:S4_nearcrit}
\begin{enumerate}
  \item There exist absolute constants $0 < c < A$ and $\zeta_0 > 0$ such that for all $0 < \zeta = 1/2 - m < \zeta_0$, $0\le p_Z \le c\,\zeta/\ln(1/\zeta) \implies \mathcal{O}_{\mathrm{Bob}}$, and $A\,\zeta/\ln(1/\zeta) \le p_Z \le 1/2 \implies \mathcal{D}_{\mathrm{Bob}}$.
  In particular, $p_{\mathrm{ord}}^{\mathrm{Bob}}(1/2-\zeta)$ and $p_{\mathrm{dis}}^{\mathrm{Bob}}(1/2-\zeta)$ are both $\Theta(\zeta/\ln(1/\zeta))$.
  \item For every fixed $0<r<1/2$ there is a $b_r>0$ such that $\mathcal O_{\rm full}$ holds for all $0\le m\le1/2$ and $0\le p_Z<b_r$.
  Consequently, for every $0 < \zeta < b_r$, the open interval $(P(\zeta), b_r)$ lies inside Phase~I.
  \item In the weak-readout corner $r\uparrow 1/2$, set $u = (1-2r)^2 > 0$ and $\zeta_{\rm eff} = \zeta + u$, as in main-text Theorem~2.
  There exist absolute constants $0 < c' < A'$ and $\zeta_* > 0$ such that for all $0\le \zeta$, $u > 0$ with $\zeta_{\rm eff} < \zeta_*$,
  \begin{equation}
    0 \le p_Z \le c'\,\frac{\zeta_{\rm eff}}{\ln(1/\zeta_{\rm eff})} \implies \mathcal{O}_{\mathrm{full}}, \qquad
    A'\,\frac{\zeta_{\rm eff}}{\ln(1/\zeta_{\rm eff})} \le p_Z \le \frac{1}{2} \implies \mathcal{D}_{\mathrm{full}}. \label{eq:S4_weak_readout}
  \end{equation}
\end{enumerate}
\end{theorem}

\begin{figure}[htbp]
  \centering
  \includegraphics[width=0.97\linewidth]{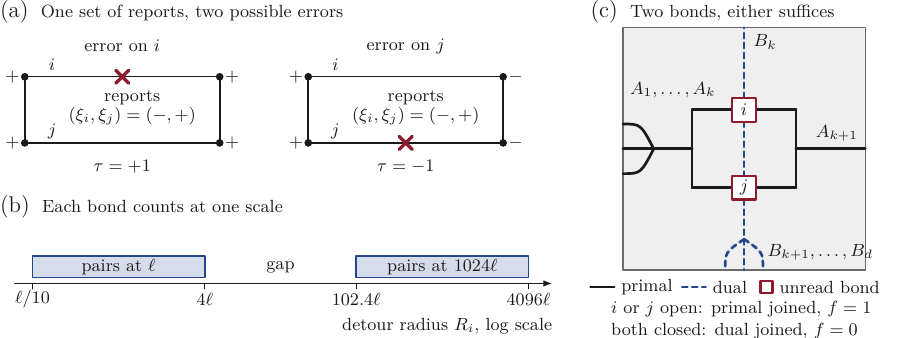}
  \caption{Counting two-bond ambiguities across scales in the disorder bound of main-text Sec.~IV.B.
  (a)~As in main-text Fig.~3(b), the two locations of a single fault (red cross) give identical reports for opposite values of $\tau$.
  (b)~The detour radius $R_i$ is the smallest radius within which the endpoints of $i$ reconnect after removing $i$. The admissible ranges at successive scales are disjoint, so a bond contributes to at most one scale.
  (c)~Lemma~\ref{lem:S4_twobond} for a fixed exterior, shown schematically. Retained primal gaps $A$ alternate with erased dual gaps $B$. Trees join $A_1,\ldots,A_k$ on the left and $B_{k+1},\ldots,B_d$ below. Either occupied root $i$ or $j$ connects the left tree to $A_{k+1}$, giving $f=1$. With both vacant, $B_k$ reaches the lower tree and $f=0$.}
  \label{fig:S4_cut_pairs}
\end{figure}

Suppose two retained bonds provide the only connection between two regions [Fig.~\ref{fig:S4_cut_pairs}(a)]. Exactly one bond flips with probability $2p_Z(1-p_Z)$. Exchanging the two possible fault locations and reversing one region preserves both reports, hiding the relative sign.

Such bottlenecks occur on $\Theta(\ln(1/\zeta))$ scales below $L_{\rm perc}(\zeta)$. For the disorder bound, we charge each bond to at most one detour scale. For the order bound, we count fault chains on the contracted syndrome graph, where only pairs of isolated steps contribute a logarithmic factor.

We first give the path construction shared by Step~5, Sec.~\ref{sec:S9_critical} and Lemma~\ref{lem:S10_corridor}.

\begin{lemma}[Greedy path extraction]\label{lem:S4_extraction}
Consider a planar region bounded by two end arcs and two side arcs, with each edge labeled cheap or costly. Fix integers $K,t\ge1$. In a fixed deterministic order, extract up to $t$ dual paths between the end arcs, each with at most $K$ costly edges, deleting after each extraction only the costly edges used by that path. A path without costly edges deletes nothing and may be extracted repeatedly. If fewer than $t$ paths are found, the deleted set $J_{\rm del}$ has $|J_{\rm del}|\le K(t-1)<Kt$, and for every integer $D_0\ge1$ one of the following holds in the primal grid before any boundary identification:
\begin{enumerate}
  \item[(a)] at least $\lceil(K+1)/D_0\rceil$ edge-disjoint primal walls of costly edges join the two side arcs;
  \item[(b)] some endpoint $v$ of an edge of $J_{\rm del}$ starts at least $D_0$ paths of costly edges to the farther side arc, pairwise edge-disjoint outside $J_{\rm del}$.
\end{enumerate}
For a predetermined rectangle of bounded aspect ratio and scale $R$, suppose the labels are i.i.d., a cheap dual crossing between the ends has probability at least $\delta>0$, and cheap dual circuits in square annuli of radii $(u,6u)$ in the extended plane centered at any primal site have probability at least $\rho>0$ for $1\le u\le R$. There is an integer $D_0$ depending only on $\rho$ such that, for fixed $K$ and uniformly in $1\le t\le\kappa\ln R$ with $0<\kappa<1/(4K\ln 8)$,
\begin{equation}
 \pr(\text{extraction fails})\le (1-\delta)^{\lceil(K+1)/D_0\rceil}+o(1)
 \qquad (R\to\infty). \label{eq:S4_critical_paths}
\end{equation}
\end{lemma}

\begin{proof}
On extraction failure, we assign cheap, available costly, and deleted edges the lengths $0$, $1$, and $\infty$, respectively. Every dual path between the end arcs then has length at least $K+1$, so for $k=0,\dots,K$ the dual vertices within distance $k$ of the first end arc miss the second. By planar duality the edge boundary of this set contains a primal wall $\pi_k$ between the side arcs, and its edges are costly. An available costly edge changes the distance by at most one, so an edge outside $J_{\rm del}$ lies on at most one wall. If every edge lies on at most $D_0$ walls, flow $1/D_0$ along each wall, with opposite flows canceled, is a unit-capacity flow of value $(K+1)/D_0$, and integral max-flow min-cut gives~(a). Otherwise some edge lies on at least $D_0+1\ge2$ walls and therefore belongs to $J_{\rm del}$. The pieces of these walls from one endpoint of the edge to the farther side give~(b).

In the rectangle, each costly wall excludes a cheap crossing. Disjoint occurrence~\cite{BK1985,Reimer2000} bounds case~(a) by the first term of Eq.~\eqref{eq:S4_critical_paths}. In case~(b) the farther side is at distance at least $cR$ from $v$. Take $J=\ln R/\ln8+O(1)$ disjoint square annuli centered at $v$ of radii $(8^j,6\cdot8^j)$, $1\le j\le J$, with outer radii below $\min(c,1)R/2$. At most $Kt\le J/2$ meet deleted edges. Each remaining annulus carries $D_0$ edge-disjoint costly arms. Extend the labels independently beyond the boundary. A cheap circuit blocks such an arm, so BK within each annulus and independence across annuli bound case~(b) by $CR^2 2^J(1-\rho)^{D_0J/2}$, summing over all centers and subsets of scales to allow adaptive deletions. This is $o(1)$ for $128(1-\rho)^{D_0/2}<1$.
\end{proof}

If only costly bonds are noisy, with independent errors and visibility at least $v>0$, the $t$ path products estimate the same endpoint sign whenever the ends are wired or joined to fixed references by cheap paths. Conditional on the layout and true spins, the error signs are independent with means at least $v^K$. For odd $t$, Hoeffding's inequality~\cite{Hoeffding1963} bounds the majority error by $\exp(-t v^{2K}/2)$.

\begin{proof}[Proof of Theorem~\ref{thm:S4_nearcrit}]
\hyperref[step:S4_box]{Step~1} gives the common geometric estimates. For Bob alone, \hyperref[step:S4_pairs]{Steps~2} and~\hyperref[step:S4_loss]{3} convert local ambiguities into disorder, while \hyperref[step:S4_paths]{Step~4} proves order by decoding in a single box. \hyperref[step:S4_record]{Step~5} treats the full record.

\textbf{\phantomsection\label{step:S4_box}Step 1. Crossing scale and pivotal counts.}
We work in the rotated chart with one bond per tile; Propositions~\ref{prop:S3_O} and~\ref{prop:S2_D} transfer the conclusions to the unrotated lattice. We derive the arm estimates and their link to the crossing scale without assuming critical exponents or a scaling limit~\cite{Kesten1987,BollobasHarris2006,DuminilCopin2026}, noting that crossing stability alone would not supply this link~\cite[Remark~2.3]{DuminilCopin2026}.

For open primal bonds of density $t$, let $F_n(t)$ be the left-to-right crossing probability of $[0,n]\times[0,3n]$ with wired vertical walls and $\widehat F_n(t)$ its maximum over both checkerboard parities. At $t_0=m$ the open bonds are erasures; for $\zeta=1/2-m>0$, set
\begin{equation}
  n := \min\bigl\{2^j : j\ge 0,\ \widehat{F}_{2^j}(t_0) < \epsilon_0\bigr\}, \label{eq:S4_scale_n}
\end{equation}
where $\epsilon_0$ is below both $192^{-2}/4$ and half the uniform critical crossing bound. Thus $n=L_{\rm perc}(\zeta)$.

For dyadic $\ell<n$ and $t_0\le t\le1/2$, one parity crosses with probability at least $\epsilon_0$. In ordinary coordinates the crossing has $\ell_\infty$ diameter at least $\ell/2$ in a box of side $6\ell$. Between successive lines of an even mesh comparable to $\ell/8$, this crossing traverses the short direction of one of a bounded number of fixed-aspect rectangles spanning the box transversely. At least one such rectangle has crossing probability bounded below, and hence so does its long-direction crossing by Russo--Seymour--Welsh (RSW) comparison~\cite[Theorem~1]{KohlerSchindler2020}. Chaining overlapping rectangles with transverse joins at a smaller comparable dyadic scale yields uniform crossing bounds for all fixed aspect ratios and orientations up to any fixed multiple of $n$, while prescribing bonds at bounded scales and comparing with density $1/2$ covers dual crossings.

\emph{Interfaces at a straight boundary.}
A medial interface follows one of two turns around the corners off the selected tile diagonal. Each bank follows a connected path of one color, using the diagonal or a corner. In a square half-annulus with tile-side cuts let $P_j(u,v)$ be the probability of $j=1,2$ traversals between radii $u,v$ without intermediate contact with the line. The two traversals may belong to one strand but share no arc. Bounds are uniform in translation and parity. Independent blocking circuits in separated annuli bound a one-color arm by $C(u/v)^a$, $0<a<1$.

A strand from a fixed line midpoint reaches distance $D$ before returning with probability $O(1/D)$. Indeed, group same-parity starts along length $D/4$. Each successful bank crosses one of a bounded number of fixed-aspect rectangles. Since a bond supports at most two turns and a strand has two ends, $j$ banks across one rectangle force $\lceil j/4\rceil$ edge-disjoint crossings by integral max-flow. A transverse dual crossing has probability bounded below, so disjoint occurrence~\cite{BK1985,Reimer2000} gives a geometric tail. Translation invariance divides the bounded expected count by order $D$.

The first traversal cuts the half-annulus in two. The second lies on one side, and its outward bank needs no bond of the first witness. In a shared tile the diagonal separates the two turns, so this bank uses only the outer corner. Trimming the rims by fixed factors and summing over colors, Reimer's inequality gives $P_2(u,v)\le C(u/v)^a P_1(u,v)$.

We complete the inner half-box independently and continue a traversal inward. If it hits the line before leaving radius $Ku$, reversing it gives one of $O(Ku)$ boundary starts reaching distance $v-Ku$. Otherwise the continuation gives a second traversal from $u$ to $Ku$, even on a loop. The two inner traversals together witness the event defining $P_2(u,Ku)$. This event is independent of a crossing from $2Ku$ to $v$ because the annuli are disjoint. Without specifying a strand, their joint probability is bounded by $P_2(u,Ku)P_1(2Ku,v)$. The preceding bound gives, for $v\ge4Ku$,
\[
 P_1(u,v)\le CK u/v+C K^{-a}P_1(u,Ku)P_1(2Ku,v).
\]
Given $P_1(u,Ku)\le C_dK^{-d}$, take the truncated supremum of $(v/u)^{d'}P_1(u,v)$ with $d'=\min(1,d+a/2)$. For large $K$ its coefficient on the right is $CC_d2^{d'}K^{d'-d-a}<1/2$, and smaller ratios cost at most $(4K)^{d'}$. Iterating from $d=0$ gives $P_1\le Cu/v$ and $P_2\le C(u/v)^{1+a}$.

\emph{Attaching an interface to a new crossing.}
We trace strands from a source rim to their first hit on a square cut of radius $\ell$, pairing returns to the source. Each query reveals both turns of a tile, leaving unread tiles independent given the entire record, as we approach outward through $[\ell/2,\ell]$ or inward through $[\ell,2\ell]$ from beyond this collar.

Given a tolerance $b>0$, we choose $1\gg\rho\gg\eta\gg\theta>0$ successively and call an exploration record \emph{regular} if its tips lie at least $2\rho\ell$ from the corners and $40\eta\ell$ apart, and if every trace point within depth $\theta\ell$ of the cut lies within $\eta\ell/10$ of its tip along the terminal piece after the last entrance into that tip's $\eta\ell$ half-square.

For large $\ell$, irregular records are covered by an event on the collar tiles alone of probability at most $b$. Corner approaches cost $O(\rho^a)$. Away from corners, nearby tips force two traversals from one of $O(1/\eta)$ windows of radius $O(\eta\ell)$ to $\rho\ell/2$, costing $O_\rho(\eta^a)$ by $P_2$. From any remaining near-cut violation both trace directions exit radius $\eta\ell/40$, since an earlier tip would satisfy the terminal condition. Two traversals from one of $O(1/\theta)$ windows of radius $4\theta\ell$ cost $O_\eta(\theta^a)$. These are unconditional bounds.

For a regular record the terminal piece is a crosscut of the corresponding half-square. Narrow entrances at tangential offsets $\pm\eta\ell/3$ from the tip reach the depth band $[\theta\ell/3,2\theta\ell/3]$ from the fresh side on opposite sides of the crosscut, missing all read tiles. On each side use the actual unread tiles on that side and independent copies elsewhere. In each field cross the band in the bank color past the opposite entrance and join transversely through the starting entrance. Up to first contact with a crosscut tile this uses actual tiles. If the contact tile's diagonal has the path color, both endpoints lie on the bank. Otherwise first contact is at the near corner, since the strand separates the far one. For a double turn each outer corner touches the corresponding bank. Thus the two attachments use disjoint actual randomness and succeed with probability bounded below.

Selected exits are then routed to prescribed separated windows in cyclic order on the fresh side by lifting normalized perimeter coordinates to the line, repeating the first point one period later. Linear interpolation preserves the smaller endpoint spacing of each consecutive pair, and the disjoint tubes of width proportional to $\ell$ require only boundedly many rectangle crossings and transverse joins. Positive association~\cite{Harris1960,FKG1971} within each color and disjoint actual tiles across colors, including the entrances, yield a cost depending only on $b$ and the crossing bounds since there are $O(1/\eta)$ tips.

\emph{Preparing the four arms.}
To couple four-arm events across dyadic scales, let $\pi_t(u,v)$ denote the probability of four alternating arms between radii $u,v$. Outer preparation $J_+(u,v)$ confines each arm beyond $3v/4$, including returns, to its assigned side-midpoint strip of half-width $hv$ ($h=1/64$), alternating colors, while inner preparation $J_-(u,v)$ confines portions below $5u/4$ similarly at width $hu$ on each side of the centerline.

Outward extension crosses $[0.80v,2v]$ longitudinally at half-width $hv/2$ and $[0.84v,0.90v]$ transversely at half-width $2hv$ to join old and new arms; inward extension uses $[u/2,1.20u]$, $[1.10u,1.16u]$ and half-widths $hu/3,2hu$. Conditioning only outside the four disjoint working regions leaves the old restricted strips and crossing rectangles random, and both preparation and extension increase in the assigned color in each region. Positive association gives a fixed $c_0>0$ with
\[
 J_+(u,2v)\ge c_0 J_+(u,v),\qquad
 J_-(u/2,v)\ge c_0 J_-(u,v).
\]
Four alternating arms force four through strands. Conversely the same cyclic bank of four consecutive through strands gives alternating arms since returns pair off. Select them from the record and attach at $\ell=v$ or $u$. Finish interpolation and joins by $1.45v$ or $0.68u$, then continue straight at half-width $hv/2$ or $hu/3$. The new restricted layers start at $1.5v$ or $0.625u$, so backtracking respects confinement. This succeeds with conditional probability at least $c_b>0$ on regular records. The irregularity cover is independent of the shorter annulus, giving
\[
 \begin{aligned}
 \pi_t(u,v)&\le c_b^{-1}J_+(u,2v)+b\,\pi_t(u,v/2),\\
 \pi_t(u,v)&\le c_b^{-1}J_-(u/2,v)+b\,\pi_t(2u,v).
 \end{aligned}
\]
We choose $b<c_0/2$ before fixing the tolerances and minimum working scale. After $k$ reductions the prepared term is bounded by $c_b^{-1}(b/c_0)^k$ times the target $J_+$ or $J_-$, and four fixed corridors absorb the bounded-aspect remainder. Below the working scale, connecting the prepared windows to the central bond's four lattice exits takes finitely many prescribed turns at uniform cost because $t$ stays bounded away from zero and one; thus preparation costs only a constant factor. Preparing arms at $s/2$ and $2s$ and linking their windows transversely across four disjoint corridors joins scales at $s$, while independence across an omitted collar gives the reverse inequality and allows fixed changes of radius or lattice origin.

\emph{Improving on the area exponent.}
On a torus of side comparable to $v$, odd horizontal open winding has variance bounded below by open horizontal and blocking dual vertical crossings. We explore open components meeting a uniformly chosen vertical grid line by querying independent squares of side comparable to $u$; beyond distance $d=\sqrt{uv}$, querying a square requires an open arm of length comparable to $d$, bounding each square's revealment by $O(d/v+(u/d)^a)=O((u/v)^{\alpha_{\rm arm}})$ for some $0<\alpha_{\rm arm}<1$.

If resampling one square changes the winding parity, the surrounding annulus must contain two distinct open crossing clusters separated on both sides by dual arms. Otherwise the excursions through the square could be reconnected within the annulus without changing the winding parity. This change probability is $O(\pi_t(u,v))$. Applying the OSSS decision-tree inequality~\cite[Theorem~3.1]{OSSS2005SM} to the independent square coordinates bounds twice the variance by the sum of revealments times change probabilities. Across the $O((v/u)^2)$ squares, combining this bound with the preceding arm comparison yields, uniformly up to any fixed multiple $C_1 n$,
\begin{align}
  \pi_t(u, v) &\asymp \pi_t(u, s)\pi_t(s, v), \qquad
  \pi_t(u, v) \ge c(u/v)^{2-\alpha_{\rm arm}}, \nonumber \\
  \frac{M_t(u)}{M_t(v)} &\le C(u/v)^{\alpha_{\rm arm}} \qquad (1\le u\le s\le v \le C_1 n), \label{eq:S4_arms}
\end{align}
where $M_t(R) := R^2\pi_t(1, R)$.

\emph{Arms near the walls.}
For two distinct open clusters crossing the annulus about $z$ with $v\le n/20$, reaching a wired wall suffices and a wall touching the inner box may itself count. Let $d_1\le d_2$ be the two nearest side distances clipped to $[u,v]$. We bound the probability $P(z;u,v)$ of the following necessary events on annular tiles alone.

Up to radius $d_1/2$ both dual separators are present, requiring four alternating arms, whereas between radii $4d_1$ and $d_2/4$ around the projection onto the nearest wall we obtain a half-annulus traversal by tracing the inter-cluster interface at a free wall or the wall-facing boundary of the cluster avoiding both wired flanks at a wired wall. These two tests use disjoint tiles, and we omit empty radial ranges while imposing no condition beyond $d_2$. Thus $P(z;u,v)\le C\pi_t(u,d_1)d_1/d_2$, so Eq.~\eqref{eq:S4_arms} gives
\[
 P(z;u,v)\le C\pi_t(u,v)(d_2/d_1)^{1-\alpha_{\rm arm}}(v/d_2)^{2-\alpha_{\rm arm}}.
\]
On a mesh of spacing comparable to $u$ in a box of side $C_1v$, at most $C ab/u^2$ centers have $d_1\asymp a,d_2\asymp b$, since $b\asymp v$ or the sides meet at a corner. Relative to $(v/u)^2\pi_t(u,v)$ their cost is $O((a/b)^{\alpha_{\rm arm}}(b/v)^{\alpha_{\rm arm}})$. Dyadic summation gives $\sum_zP(z;u,v)\le C'(v/u)^2\pi_t(u,v)$.

\emph{Pivotal bonds at the chosen scale.}
Differentiating $F(t) = F_n(t)$ on $[t_0, 1/2]$ identifies $F'(t)$ with the expected number of pivotal bonds, yielding $c M_t(n) \le F'(t) \le C M_t(n)$ by rooting arms in the bulk (lower) and summing $P(z; 1, n/20)$ (upper).
Only two-bond AND/OR terms contribute to $F''(t)$ after fixing the other bonds. At separation $[s,2s)$ test for two clusters around each bond to $s/C_0$ and around both from $C_0s$ to $n/20$, on disjoint tile sets. In neighboring side-$s$ boxes the two inner sums each cost $O(M_t(s))$, while the outer sum over the mesh costs $O(M_t(n)/M_t(s))$.
Summing over dyadic $s$ via Eq.~\eqref{eq:S4_arms} yields $|F''(t)| \le C M_t(n)^2 \le C' F'(t)^2$, so $|\ln F'(t) - \ln F'(t')| \le C'|\int_{t'}^t F'(v)\,dv| \le C'$.
The fixed gap $F(1/2)-F(t_0)$ therefore gives $M_t(n)\asymp1/\zeta$ throughout the interval. Using Eq.~\eqref{eq:S4_arms} and $M_t(n)\le n^2$,
\begin{equation}
  M_{t_0}(n) \asymp \zeta^{-1}, \qquad \ln n \asymp \ln(1/\zeta). \label{eq:S4_N1}
\end{equation}

\textbf{\phantomsection\label{step:S4_pairs}Step 2. A local ambiguity for a fixed exterior.}
On the spin observation graph, retained bonds are occupied at density $q=1/2+\zeta$, and erased bonds are vacant with occupied duals. For Steps~2 and~3 we take a smaller tile square $Q$ of side $n_{\rm box}=\lfloor p_Z^{-1/4}\rfloor$ with central half-sized square $Q^0$, fix any noncrossing exterior partition of the rim, and let $f(D)$ indicate connectivity between two prescribed rim classes through the occupied bonds $D$ in $Q$, assuming $f$ is nonconstant.

First work at density $1/2$, writing $\pi_4(\ell)=\pi_{1/2}(1,\ell)$, $M=M_{1/2}$, $I_i=\pr_{1/2}(i\text{ pivotal for } f)$, $I_0=\sum_{i\in Q^0}I_i$ and $I=\sum_{i\in Q}I_i$. Use $J\asymp\ln n_{\rm box}$ scales $\ell=1024^k\le n_{\rm box}/100$ starting at a large fixed $k_0(b)$. For each half-open grid box of side $\ell/8$ meeting $Q^0$, center two side-$\ell/64$ squares at offsets $(0,\pm\ell/8)$ from its center $z$. Count candidates $N_\pm$ there by four rooted alternating arms to $\ell/128$, leaving the root state unread.

\emph{Weights that charge each bond at one scale.}
Let $R_i$ be the smallest sup-radius about $i$ in which the endpoints of $i$ reconnect in $D\setminus\{i\}$ inside $Q$, or $\infty$ if none. Weight an occupied candidate pair $i,j$ from opposite squares by $1/(N_++N_-)$ if both radii lie in $[\ell/10,4\ell]$ and deleting both $\{i,j\}$ disconnects the endpoints of each bond in $Q$. Give all other pairs weight zero. Partner weights sum to at most one per center. A tile belongs to at most one square of each sign per scale, and the detour intervals are disjoint across scales in the same $Q$ [Fig.~\ref{fig:S4_cut_pairs}(b)]. Summing and dividing by $10^4$ gives symmetric weights independent of the query, with
\begin{equation}
  \sum_{j\neq i} w_{ij}(D) \le 1 \quad\forall\, i\in Q. \label{eq:S4_wij_sum}
\end{equation}

\emph{Records that leave the query open.}
Trace from the rim of $Q$ to the radius-$\ell$ cut about $z$ as in Step~1. Record rim returns (caps) and ordered stopped ends (tips). A record $\mathcal E$ is productive if two noncrossing completions give different answers to $f$. A pivotal in the grid box forces productivity and four arms to $\ell/4$ in unread tiles, since with the bond absent its two paths to the rim are separated on both sides by dual paths. Thus the expected pivotal count on regular records is at most $CM(\ell)\pr(\text{regular and productive})$.

\begin{lemma}[Two prescribed bonds for a fixed exterior]\label{lem:S4_twobond}
Fix any regular productive record and any two tiles $i,j$, one in each of the side-$\ell/64$ squares. Conditional on the record, with probability at least $c_b\pi_4(\ell)^2$, both $i$ and $j$ are occupied candidates on a common circuit inside $Q$, pass both detour tests and satisfy
\[
 f(D)=f(D\setminus\{i\})=f(D\setminus\{j\})=1,\qquad
 f(D\setminus\{i,j\})=0.
\]
The constant is uniform in the exterior, record and locations.
\end{lemma}

\emph{Proof of the lemma.}
We first suppress the caps, each of which encloses only capped ends while its cut-facing bank connects across them, so that the surviving gaps reach the tips in alternating primal and dual cyclic order $A_1,B_1,\ldots,A_d,B_d$. Before restoring exterior identifications, any completion partitions these gaps into $d+1$ classes across both colors. Indeed, the $d$ pairing arcs divide the disk into $d+1$ regions meeting the gaps, and interior loops cannot disconnect a region's boundary contacts along corners and selected diagonals, so enforcing a $(d+1)$-block partition excludes further mergers.

For $1\le k\le d$, joining $A_1,\ldots,A_k$ by a primal tree cuts off the intervening dual gaps, leaving $B_k,\ldots,B_d$ connected and every remaining gap isolated. Because $f$ increases under primal mergers even after exterior identifications, productivity forces $f=0$ at $k=1$ and $f=1$ at $k=d$. At the first transition $k\to k+1$ where $f$ jumps from $0$ to $1$, we bring four groups inward in cyclic order [Fig.~\ref{fig:S4_cut_pairs}(c)]:
\[
 \{A_1,\ldots,A_k\},\qquad \{B_k\},\qquad
 \{A_{k+1}\},\qquad \{B_{k+1},\ldots,B_d\}.
\]
Joining the two dual groups realizes the partition at $k$, whereas joining the two primal groups realizes that at $k+1$.

Using the entrances of Step~1, we connect the facing banks of consecutive tips in disjoint collar intervals. Ordered interpolation carries one branch from each interval to equally spaced windows at radius $3\ell/4$. Within each sector we merge the branches of each nonsingleton group, cutting off the intervening singletons. The four resulting groups enter the west, north, east, and south windows at radius $3\ell/8$. Since $2d\le C/\eta$, finitely many templates suffice, with corridor width and separation at least $c_b\ell$ away from junctions.

From the west and east branches we run vertical primal tracks along $x-z_x=\pm\ell/4$, $|y-z_y|\le\ell/5$. Inside disjoint radius-$\ell/32$ squares around $i$ and $j$, we prepare four alternating arms from each tile's primal and dual endpoints, landing primal arms west and east and dual arms north and south for either tile orientation. Connecting the horizontal primal arms to the vertical tracks near heights $\pm\ell/8$, the facing dual arms to each other, and the remaining dual arms to the north and south branches leaves proportional clearance across offsets of at most $\ell/128+1$.

Step~1 gives probability at least $c\pi_4(\ell)$ per root by finite prescription at the lattice exits and preparation at $\ell/32$. The arms up to $\ell/128$ certify candidacy. The two tests use disjoint squares and leave both root states unread. Use transverse joins at the landings, keeping restricted strips random. As in Step~1, opposite colors use disjoint actual tiles and preparation and attachments increase in each strip's assigned color. Positive association and boundedly many fixed-aspect crossings cost a further factor $c_b>0$. Occupying both roots costs $1/4$, conditional only on the stopping record before testing candidates or matching.

Either occupied root joins the primal groups. With both vacant the dual connection forces all $d+1$ classes at $k$, so $f=0$. The tracks give bypasses inside radius $\ell$. Every bypass of $i$ must use $j$, or that bypass would preserve success with both absent, and conversely. A simple bypass closed by the deleted bond gives a common circuit. Root separation forces both detour radii into $[\ell/10,4\ell]$. \hfill$\diamond$

\textbf{\phantomsection\label{step:S4_loss}Step 3. Disorder by comparison with lower density.}
On a regular productive record let $X$ count successful pairs from Lemma~\ref{lem:S4_twobond}. Each candidate count has mean $O(M(\ell))$. For two candidates in one square at separation $[s,2s)$, test disjoint four-arm events to $s/4$ and a common one from $4s$ to $\ell/128$, omitting empty ranges. Equation~\eqref{eq:S4_arms} bounds their probability by $C\pi_4(s)\pi_4(\ell)$. The dyadic costs $CM(s)M(\ell)$ sum to $O(M(\ell)^2)$ including the diagonal. Conditional on the stopped exploration $\mathcal E$, $N_+$ and $N_-$ depend on disjoint sets of unread tiles inside the radius-$\ell$ cut. Combining their conditional independence and $X\le N_+N_-$ with Lemma~\ref{lem:S4_twobond} gives
\[
 \E[X\mid\mathcal E]\ge c_b M(\ell)^2,\qquad
  \E[XN_{\rm cand}\mid\mathcal E]\le C M(\ell)^3,\qquad N_{\rm cand}=N_++N_-.
\]
Cauchy--Schwarz gives $\E[X/N_{\rm cand}\mid\mathcal E]\ge\E[X\mid\mathcal E]^2/\E[XN_{\rm cand}\mid\mathcal E]\ge c_b'M(\ell)$, with $0/0=0$. Integrating pays a constant fraction of the regular pivotal count.
For each central edge the grid centers shift by at most $\ell/8$, so the irregularity covers lie in disjoint collars across the $1024$-spaced scales. Before conditioning on pivotality, the chance of more than half irregular scales is at most $(2\sqrt b)^J$. Thus the expected regular pivotal count summed over scales is at least $JI_0/2-n_{\rm box}^2J(2\sqrt b)^J$. Only the covers need be independent.

Joining one representative from each queried rim class forces $f=1$. Conversely, because the exterior partition is noncrossing, the second class lies between consecutive representatives of the first, or across a full turn when the first class is a singleton, so joining the flanking dual gaps forces $f=0$. Both events require only local turns and $O(\ln n_{\rm box})$ fixed-aspect crossings even near corners, yielding polynomial lower bounds on $\min\{\pr(f=1),\pr(f=0)\}$ and hence $I\ge2\operatorname{Var}(f)\ge cn_{\rm box}^{-A}$ by resampling. Choosing $2\sqrt b<1024^{-(A+3)}$ before fixing $k_0(b)$ and using $J=\ln n_{\rm box}/\ln1024+O_b(1)$ absorbs the irregular-scale term into $I/32$, giving
\begin{equation}
  \E_{1/2}\sum_{\{i,j\}} w_{ij}(D)\bigl[f(D) - f(D\setminus\{i,j\})\bigr] \ge c_1 (\ln n_{\rm box}) I_0 - \frac{I}{32}. \label{eq:S4_E23}
\end{equation}

\emph{Trading single errors for a lower density.}
For $1/2\le q\le1/2+p_Z\ln(1/p_Z)$, the bond law on $Q$ has likelihood ratio in $[1/2,2]$ relative to density $1/2$ because $n_{\rm box}^2p_Z\ln(1/p_Z)=o(1)$. Given $D$, we construct a depleted subgraph $D'\subseteq D$ of exact revealed gradients as follows.

On each bridge of $D$, we pair mass $p_Z/4$ of its single-error word with equal mass of the zero-error word and delete the bridge. On each candidate pair $\{i,j\}$, we pair mass $p_Zw_{ij}/4$ from each of the two single-error words and delete both bonds, and on the remaining weight we reveal all of $D$. These allocations fit within the single-error masses $\ge p_Z/2$ by Eq.~\eqref{eq:S4_wij_sum} and within the zero-error mass because $|D|p_Z/4\le(1-p_Z)^{|D|}$.

Bob's reports on $Q$ can then be simulated locally from the exact gradients on $D'$: output an independent fair sign on a deleted bridge, complete a deleted pair from its fixed circuit product before flipping one of the two bonds at random, and sample from the normalized residual noise law on the unlabelled branch. The revealed gradients fix all relative spins within each component of $D'$. Independent global flips of the free components remain uniform, so the mean two-point bias equals the connection probability.

Any occupied pivotal is a bridge in $Q$, since a bypass would preserve $f$. At density $1/2$ the expected count of occupied pivotals is $I/2$. Each label costs $p_Z/2$ times the label weight, so Eq.~\eqref{eq:S4_E23} and the likelihood bound give a loss at $q$ of at least $(p_Z/4)[(15/32)I+c_1(\ln n_{\rm box})I_0]$. Lowering density instead by $\delta_q=c_2p_Z\ln n_{\rm box}$ on $Q^0$ costs at most $2\delta_q I_0$ by integrating pivotal probabilities with the same likelihood bound. Thus for $0<c_2<\min(1,c_1/8)$,
\begin{equation}
  \E_q\bigl[f(D')\bigr] \le \E_{q - \delta_q\ind_{Q^0}}\bigl[f(D)\bigr]. \label{eq:S4_E28}
\end{equation}

This compares connectivity probabilities even though a given bond is deleted with probability only $O(p_Z)$.

\emph{Covering the plane.}
We seed each translate of $Q$ independently with probability $n_{\rm box}^{-2}$, accepting a seeded square whenever no other seed lies within $\ell_\infty$ distance $3n_{\rm box}$ and the square avoids both queried vertices. Accepted squares are pairwise disjoint, and every tile farther than $10n_{\rm box}$ from both vertices lies in an accepted central subsquare $Q^0$ with probability at least $\frac18(1-n_{\rm box}^{-2})^{(6n_{\rm box}+1)^2}\ge c_3>0$.

With the seeds fixed, completing each accepted square that meets the finite free subgraph with fresh spins and observations can only increase the mean absolute posterior correlation while preventing untreated boundary detours. We apply the depleted-subgraph experiment in these squares and reveal exact retained gradients elsewhere. Conditional on each exterior the query is constant or a rim query. Applying Eq.~\eqref{eq:S4_E28} successively bounds connectivity by independent bonds on the plane at density $q-\delta_q$ in accepted centers and $q$ elsewhere.

Now hide the seeds and reveal bond values successively. Changing seeds within $5n_{\rm box}$ of a bulk tile affects densities only within $10n_{\rm box}$, changing the likelihood of any previous bond history by a factor at most $\exp(Cn_{\rm box}^2\delta_q)=1+o(1)$. Even given the exterior seeds, central placement thus retains probability at least $c_3/2$. Coupling with independent uniforms dominates the bulk by product density $t=q-c_3\delta_q/2$.

Take $p_Z=A\zeta/\ln(1/\zeta)$. For fixed large $A$ and small $\zeta$, $q$ is in the comparison range and $t<1/2$ since $\ln n_{\rm box}\sim\tfrac14\ln(1/\zeta)$. Subcritical decay between the bounded endpoint neighborhoods gives $\E|\E[\sigma_x\sigma_y\mid\text{Bob}]|\le C_{p_Z}e^{-c_{p_Z}\|x-y\|_\infty}$. Splitting wired strip ends proves $\mathcal D_{\rm Bob}$, extending to larger $p_Z$ by degradation.

\textbf{\phantomsection\label{step:S4_paths}Step 4. Order by decoding on the contracted lattice.}
Return to the $3n$-by-$n$ syndrome rectangle of Step~1, with $n=L_{\rm perc}(\zeta)$, open erasures and $M=M_{t_0}$. Contract erased clusters, declaring failure if the wired walls merge (probability at most $\epsilon_0$). Internal edges occur twice in the charge sum and cancel. For the cluster $C_L$ of the left wall $L$, the observed interior charges $s_v$ give the known offset
\[
 \widehat q_L=\widehat q_{C_L}\oplus\bigoplus_{v\in C_L\setminus L}s_v .
\]
Each bundle $e$ of $N_e$ parallel retained bonds contributes an independent parity flip with rate $p_e=[1-(1-2p_Z)^{N_e}]/2\le p_ZN_e$. Minimum-log-odds decoding can fail only if a simple wall-to-wall path $\gamma$ carries at least half its weight in errors. Chernoff's bound gives probability at most $\prod_{e\in\gamma}2\sqrt{p_e(1-p_e)}$, hence
\begin{equation}
  \bar{e}_{\mathrm{Bob}}(3n, n) \le \epsilon_0 + \sum_{k\ge 1} (2\sqrt{p_Z})^k U_k, \qquad
  U_k := \E\sum_{\gamma:\,|\gamma| = k}\prod_{e\in\gamma}\sqrt{N_e}. \label{eq:S4_Uk_def}
\end{equation}
We mark one physical bond per step along $\gamma$; for a fixed layout, the unordered mark set $Z$ uniquely determines the simple path. Each step has $N(i)$ choices in the bundle of mark $i$, so
\[
 U_k=\sum_{|Z|=k}\E\left[\ind_{\{Z\text{ admissible}\}}\prod_{i\in Z}N(i)^{-1/2}\right].
\]

\emph{An isolated mark.}
In a side-$\ell$ square $Q$ isolated from other marks by $10\ell\le n/20$, let $N_{\rm loc}$ count tiles passing the two-cluster test to $\ell$, and $K$ count a maximum packing of vertex-disjoint open crossings from $Q$ enlarged by two tiles to distance $5\ell$ without external wiring. Step~1 gives $\E N_{\rm loc}\le CM(\ell)$ and $\E K^2\le C$ by the geometric tail for disjoint crossings in four fixed-aspect strips.

Each incident nonterminal cluster must reach another mark, hence contributes a disjoint crossing. Including the walls leaves at most $(K+2)^2$ possible pairs. If $l_e\le N_e$ candidate marks use pair $e$, then $\sum_e l_e/\sqrt{N_e}\le\sum_e\sqrt{l_e}\le(K+2)\sqrt{N_{\rm loc}}$. This local bound has expectation $O(\sqrt{M(\ell)})$ by Cauchy--Schwarz.

\emph{Marks that lie close together.}
To handle clustered marks without double-counting shared annuli, we organize the mark set $Z$ into a randomly shifted dyadic tree and separate successive scales using boundary-clearance deficits. Apply a uniform random shift in $\{0,\ldots,n-1\}^2$ to a dyadic grid, taking each occupied $n$-square as a root. From any square $S$ of side $L_{\rm sq}$ containing multiple marks, descend to the first subsquare $B$ of side $s$ with at least two occupied children and recurse on those children, terminating at single-mark leaves.
Define the boundary-clearance deficit $d_S = \max(0, \lceil\log_2(L_{\mathrm{sq}}/D_S)\rceil)$ where $D_S = \max\{1, \max_{z\in Z\cap S}\operatorname{dist}_\infty(z, \partial S)\}$.
Root deficits have total mean $O(k)$ since each mark lies within $2^{1-j}n$ of a grid line with probability $O(2^{-j})$. Fix a minimum spanning tree of $Z$ in the sup norm before shifting. Each nonroot $S$ has an occupied sibling, so by the cut property an edge of length $a\le2L_{\rm sq}$ leaves $S$. Charge $d_S$ to this directed edge, at most once per scale. A charge $\ge j$ requires a grid crossing and a start within $2^{1-j}L_{\rm sq}$ of a side, giving expected charge at most
\[
 C\sum_{j\ge1}\min(1,a/L_{\rm sq},2^{1-j})
 \le C'(a/L_{\rm sq})[1+\log_+(L_{\rm sq}/a)] .
\]
Summing over dyadic $L_{\rm sq}\ge a/2$ costs $O(1)$ per directed edge. Hence at least half the shifts have $\sum_S d_S\le C_0 k$ for a fixed $C_0$. Averaging the contributions of these shifts and multiplying by two therefore suffices.

Now fix a shift, a forest of occupied quadrants, and deficits summing to at most $C_0k$ ($C^k$ choices at fixed shift). For given branching scales, set $v=L_{\rm sq}2^{-d_S}/1024$. At any branch with $v\ge100s$, we test the annulus $[4s,v]$ inside $S\setminus B$: every maximal consecutive path segment marked in $B$ has distinct end clusters reaching another mark or a wall, even for paths returning to $B$, so summing the two-cluster test over placements costs at most $C2^{2d_S}M(L_{\rm sq})/M(s)$ by Step~1. When $v<100s$, the same bound follows directly from the $(L_{\rm sq}/s)^2\le C2^{2d_S}$ possible placements.

At each leaf, summing the isolated-mark bound over subsquares of side $\lfloor v\rfloor$ (or counting directly for bounded $v$) costs at most $C2^{2d_S}\sqrt{M(L_{\rm sq})}$. To decouple the leaves at fixed placements and leaf pieces, we enlarge the admissible tuples to the product of the leaf projections and apply $(K+2)\sqrt{N_{\rm loc}}$ to each projection before averaging. Boundary clearance keeps leaf neighborhoods inside disjoint squares while parent annuli avoid $B$, so independence applies to all local bounds.

\emph{Origin of the logarithm.}
A branch at scale $s$ with $j$ children including $l$ leaves contributes $M(s)^\theta$, $\theta=j-1-l/2$. Positive exponents sum geometrically to $O(M(n)^\theta)$ by Eq.~\eqref{eq:S4_arms}. Only branches with two leaf children and no others have $\theta=0$, each costing $1+\log_2n$. There are at most $\lfloor k/2\rfloor$ of these. With $R$ roots including $h_0$ leaves, counting children gives $R-h_0/2+\sum\theta=k/2$. Thus by Eq.~\eqref{eq:S4_N1},
\begin{equation}
  U_k \le C^k M_{t_0}(n)^{k/2}(1 + \ln n)^{\lfloor k/2\rfloor} \implies
  \bar{e}_{\mathrm{Bob}}(3n, n) \le \epsilon_0 + \sum_{k\ge 1}\left(C_1\sqrt{\frac{p_Z\ln(1/\zeta)}{\zeta}}\right)^k. \label{eq:S4_N13}
\end{equation}

Choosing $c > 0$ small makes the sum $< 192^{-2}/2$ (and $\epsilon_0 < 192^{-2}/4$), passing Proposition~\ref{prop:S3_O} and proving $\mathcal{O}_{\mathrm{Bob}}$.

\textbf{\phantomsection\label{step:S4_record}Step 5. Full-record order and weak readout.}

\emph{Fixed readout noise, Part~(2).}
At $m=1/2$ RSW~\cite{KohlerSchindler2020} and positive association give the crossing and circuit bounds of Lemma~\ref{lem:S4_extraction} for the $3W\times W$ strip and the square of Sec.~\ref{sec:S9_critical}, with either bond type cheap. At $p_Z=0$ take measured bonds as costly. Choose $K$, then odd $t$, making the first term of Eq.~\eqref{eq:S4_critical_paths} plus $\exp[-t(1-2r)^{2K}/2]$ below $192^{-2}/2$. For large $W$ the total majority error is below $192^{-2}$. By continuity one such strip passes Proposition~\ref{prop:S3_O} for $p_Z<b_r$ with some $0<b_r\le r$. For $m<1/2$ degrade excess retained bonds to readout noise.

\emph{Weak readout, Part~(3).}
Write $v_r=1-2r$, $u=v_r^2$, $v_Z=1-2p_Z$, and $\zeta_{\rm eff}=\zeta+u$; the boundary values $p_Z=0$ and $p_Z=1/2$ in Eq.~\eqref{eq:S4_weak_readout} follow from interior $p_Z$ by channel degradation. For disorder take $p_Z=A'\zeta_{\rm eff}/\ln(1/\zeta_{\rm eff})$ by degradation, so $v_Z\ge1/2>v_r$ near the corner. Since $v_r^2/(1-v_r^2\mu^2)\le(u/v_Z^2)v_Z^2/(1-v_Z^2\mu^2)$, the single-bond second-moment comparison lets us replace a measured bond by an announced rate-$p_Z$ bond with probability $u/v_Z^2$, erasing the bond otherwise. This gives Bob's model at surplus $\zeta'=\zeta+mu/v_Z^2\le2\zeta_{\rm eff}$. For large $A'$, Part~(1) and $\beta_{\rm full}^2\le\chi_{\rm full}\le\chi_{\rm new}\le\beta_{\rm new}$ give exponential decay.

For order, Part~(1) suffices when $\zeta>u$, since $\zeta_{\rm eff}<2\zeta$. Otherwise degrade to $m=1/2$. We first \hyperref[step:S4_pivots]{control winding under thinning}, then \hyperref[step:S4_marks]{select at most $K$ exact gradients} and \hyperref[step:S4_readvar]{bound the variance from replacing them with readouts}.

Set $\epsilon=10^{-7}$, $h=\alpha u$ ($0<\alpha<1/4$ chosen after $K$), $n=L_{\rm perc}(h)$ and $N_{\rm tor}=80n$. On the unrotated strip of height $H=30n$ ($0,\ldots,30n$) and width $W=10n$ ($0,\ldots,10n-1$), the two end faces are wired separately with no physical bonds along either end face, leaving $|E_{\rm phys}|=30n\cdot10n+(30n-1)(10n-1)$ physical bonds (Sec.~\ref{sec:S1_rotated}). Given the physical retained layout $Y_0\subseteq E_{\rm phys}$, we complete all nonphysical $N_{\rm tor}$-torus edges, including those along the end faces, with independent fair occupancy variables $Y_{\rm aux}$ carrying no physical observations, and set $Y=Y_0\cup Y_{\rm aux}$. Adding an independent mark set $\mathcal M_{\rm mark}$ of density $2h$ gives $\mathcal W=Y\cup\mathcal M_{\rm mark}$. Averaging also over $Y_0$ gives $Y$ and $\mathcal W$ product marginals of densities $1/2$ and $w=1/2+h$, respectively. Write $\mathcal F$ for odd horizontal winding. In units of $n$ use
  \[
    R_0=[0,30]\times[0,10-1/n],\quad R_1=[-2,32]\times[1.5,8.5],\quad
    R_2=[-4,34]\times[3,7].
  \]
Choose the Step~1 tolerance so $\mathcal W$ crosses $R_2$ horizontally with probability $>1-\epsilon/4$. A dual blocker at density $1/2-h$ must cross the short way in one of boundedly many translated test rectangles by its first displacement of one scale in either coordinate, allowing both parities. Step~1 and duality give $D_t=N_{\rm tor}^2\pi_t(1,N_{\rm tor})\asymp1/h$ throughout $[1/2,w]$. Put $D=D_{1/2}$ and note $\ln N_{\rm tor}\asymp\ln(1/h)$.

\smallskip
\noindent\textbf{\phantomsection\label{step:S4_pivots}Pivotal counts and thinning.}
Given $\mathcal W$, keep its edges independently with probability $t/w$, $1/2\le t\le w$. Let $f_{\mathcal W}(t)$ be the chance of $\mathcal F$ after thinning. We show $G(1/2)\le C$ for $G(t)=\E[-\ln f_{\mathcal W}(t)\mid \mathcal F(\mathcal W)]$.

\emph{Joint four-arm bound.} Each pivotal forces four alternating arms to $N_{\rm tor}/8$ by Step~1. Fix disjoint sets $U_1,U_2$ of $a,b$ bond midpoints, $U=U_1\cup U_2$, $k=a+b\ge1$. Let $\mathcal A(U,b)$ require such arms at each $z\in U$ after $z$-dependent changes in $U\cup V$ for \emph{one common set} $V$ of at most $b$ extra sites. Uniformly,
  \begin{equation}
      \sum_{U_1,U_2}\pr_t(\mathcal A(U,b))\le(CD_t)^k(\ln N_{\rm tor})^b,\qquad 1/2\le t\le w . \label{eq:S4_pivotal_count}
  \end{equation}

To prove Eq.~\eqref{eq:S4_pivotal_count}, we thin the primary set $U$ across dyadic scales, exclude scales disturbed by nearby sites in $U\cup V$ so the remaining four-arm rings are disjoint, and sum the telescoped probabilities over a spanning tree of $U$. In the periodic sup norm, set $r_j=2^j/4\le N_{\rm tor}/16$ and, starting from $Z_0=U$, extract successive maximal $r_j$-separated subsets $Z_j\subseteq Z_{j-1}$ in fixed order so that every primary site in $U$ lies within $2r_j$ of $Z_j$.

Next, omit the first 15 and last three levels, and exclude a pair $(z,j)$ with $z\in Z_j$ whenever another primary $z'\in U$ lies at distance in $[r_j/512,2r_j]$. The representative of $z'$ in $Z_{j-15}$ differs from $z$ since $2r_{j-15}<r_j/512$, yet lies within $3r_j$, so one of the two must disappear by level $j+3$. Each removal therefore charges at most 18 levels and $O(1)$ separated centers per level.

To handle the extra sites, record each point of $V$ by a nearest primary $z_*$ and a dyadic distance bin. If a site of $V$ falls in a surviving band $[r_j/128,r_j]$ about $z$, the exclusion rule and $\|z_*-z\|_\infty\le2r_j$ place that site's nearest distance in $[r_j/512,r_j]$. Excluding every pair $(z,j)$ compatible with a recorded bin drops only $O(1)$ pairs per record by separation.

With the record multiset fixed, all surviving bands avoid $U\cup V$, so each contiguous surviving run $l,\ldots,j$ ($l<j$) forces four alternating arms across $[r_l/16,r_j/16]$ in the original field. Distinct runs at the same $z$ are disjoint. Setting $R_z=\max\{r_j:z\in Z_j\}$, any $z'\ne z$ with $R_{z'}\le R_z$ lies at distance at least $R_{z'}$ by separation, while exclusion along the run forces $\|z'-z\|_\infty$ to be either below $r_l/512$ or above $2r_j$; hence the radius-$R_{z'}/16$ disk misses the ring.

Writing $\pi_t(R)=\pi_t(1,R)$ (extended by one below unit scale), each independent annular test costs at most $C\pi_t(r_j)/\pi_t(r_l)$ by Eq.~\eqref{eq:S4_arms}. Because each of the $O(k)$ exclusions creates at most one run and skips at most two bounded dyadic ratios, telescoping yields $C^k\prod_z\pi_t(R_z)$, while for $b>0$ there are at most $\binom{b+\lceil Ck\ln N_{\rm tor}\rceil}{b}\le(C'\ln N_{\rm tor})^b(1+a/b)^b\le e^a(C'\ln N_{\rm tor})^b$ record multisets.

  \emph{Tree sum.} To sum over $U$, link each removed site $z$ to a survivor at distance in $[R_z,2R_z]$ and connect the final survivors ($R_z\asymp N_{\rm tor}$) to one chosen root, so that parent distances replace nonroot radii up to constants. Summing from the leaves upward costs $C\sum_{1\le 2^i\le N_{\rm tor}}M_t(2^i)\le CD_t$ per child by Eq.~\eqref{eq:S4_arms} and $O(N_{\rm tor}^2\pi_t(N_{\rm tor}))$ at the root, while counting rooted labeled trees, the partition into $U_1,U_2$, and label removal contributes at most $k^k\binom{k}{a}/k!\le(2e)^k$.

\emph{Thinning.} For the number $J_t$ of open pivotals of $\mathcal F$, Eq.~\eqref{eq:S4_pivotal_count} at $b=0$ gives $\E\binom{J_t}{a}\le(CD_t)^a$, hence $\E e^{cJ_t/D_t}\le2$ for small $c$. Condition first on $\mathcal F(\mathcal W)$, then on successful thinning at each such $\mathcal W$. Under this law (star), differentiation and the entropy inequality give
  \[
    -G'(t)=\E^\star J_t/t,\qquad
    c\,\E^\star J_t/D_t\le\ln2-\ln\pr(\mathcal F(\mathcal W))+G(t).
  \]
  Each present pivotal contributes $1/t$ to the log derivative. The divergence of the two successive conditionings is $-\ln\pr(\mathcal F(\mathcal W))+G(t)$, and the original thinned marginal is product density $t$. RSW bounds $\pr(\mathcal F(\mathcal W))$ away from zero. Integrating $-G'\le C(1+G)/h$ from $G(w)=0$ gives $G(1/2)\le C$ uniformly.

\smallskip
\noindent\textbf{\phantomsection\label{step:S4_marks}Selecting marks and decoding with exact gradients.}
  For $R_i=[a,b]\times[c,d]$, $i=0,1$, put $R_{i+1}=[a-2,b+2]\times[c',d']$. Let $C_i$ require two closed dual horizontal crossings of $\mathcal W$ from $a-1/2$ to $b+1/2$ in the bands $[c+1/4,c+1]$ and $[d-1,d-1/4]$, joined vertically from $d-1$ to $80+c+1$ within $[13,17]$. In the periodic lift these barriers close the exterior passage, forcing any odd horizontal winding in a subgraph of $\mathcal W$ through $R_i$. Let $A_i$ require open vertical bars on $[a-2,a-1]$ and $[b+1,b+2]$ spanning $[c',d']$, and a horizontal return across $[b+1,80+a-1]\times[c'+1/2,d'-1/2]$. These bars and return path close a crossing of $R_{i+1}$ into a winding. Use $\mathcal W$ for $A_1$ and $Y$ for $A_0$. Round dual lines to face centers. The bond sets of $C_i$ avoid both $A_i$ and $R_{i+1}$, and those of $A_i$ avoid $R_i$. All four events have uniformly positive probability.

  Let $p_{\rm cr}(\mathcal W)$ be the conditional chance of a horizontal $Y$ crossing of $R_1$. At fixed $\mathcal W$, $Y$ is exactly the thinning to $1/2$. Put $B=\{p_{\rm cr}(\mathcal W)\le\eta\}$ and $\mathcal C_2=\{\mathcal W\text{ crosses }R_2\}$. Positive association gives
  \[
   \pr(B,\mathcal C_2,C_1,A_1)\ge\pr(C_1)\pr(A_1)\pr(B,\mathcal C_2).
  \]
  First fix $R_2$ and the bonds of $A_1$ and use that $B,C_1$ decrease. Then fix $R_1$ and use that $\mathcal C_2,A_1$ increase. On the intersection $\mathcal F(\mathcal W)$ holds and $f_{\mathcal W}(1/2)\le\eta$. Thus $\pr(B)\le\epsilon/4+C/\ln(1/\eta)\le\epsilon/2$ for small fixed $\eta$. Off $B$, give edges in $Y$ cost zero and those in $\mathcal W\setminus Y$ cost one. If the crossing costs more than $K$, successive distance sublevels $0,\ldots,K$ provide disjoint certificates of failure of the thinned crossing. Every outgoing edge is deleted and crosses just one level. Conditional on $\mathcal W$, deletions are independent, so the disjoint-occurrence inequality~\cite{BK1985,Reimer2000} bounds the probability by $(1-\eta)^{K+1}\le\epsilon/2$ for fixed large $K$.

  Finally $Q=C_0\cap A_0$ has probability bounded away from zero. The bounded-cost crossing of $R_1$ is increasing in $Y$ and the independent marks. This crossing event remains at least as likely given $A_0$, and $C_0$ uses disjoint coordinates from both. Thus except with conditional probability $\epsilon$ given $Q$, we can select by fixed tie breaking an inclusion-minimal $I\subseteq \mathcal W\setminus Y$ with $|I|\le K$ and $\mathcal F(Y\cup I)=1$.

\emph{Posterior disagreement.} On selection failure set $I=I_{\rm phys}=\varnothing$ and $g=0$. On selection success, $I_{\rm phys}=I\cap E_{\rm phys}\subseteq E_{\rm phys}\setminus Y_0$ carries physical readouts, and we take the posterior majority $g\in\{\pm1\}$ of the terminal sign given retained reports on $Y_0$ and exact gradients on $I_{\rm phys}$. Conditional on the percolation selection, the true fault set $X$ and the fault set $X'$ of a fresh posterior draw are conditionally independent given those shared physical observations, and each has marginal i.i.d.\ rate $p_Z$ on $Y_0$ after averaging over observations. If $+1$ has posterior probability $p$, majority errs with probability $\min(p,1-p)\le2p(1-p)=\pr(T\ne T'\mid\text{observations})$ and incurs squared loss $4$.

On $Q$, if $\mathcal F((Y\setminus(X\cup X'))\cup I)=1$, the barriers of $C_0$ force an $R_0$ crossing. Stopping that crossing at its first visit to the right face and retaining the segment from its last preceding visit to the left face gives a path in $E_{\rm phys}$. Along this path, bonds in $Y_0\setminus(X\cup X')$ are fault free in both samples and the remaining bonds lie in $I_{\rm phys}$ with shared exact gradients, forcing $(-1)^T=(-1)^{T'}$. Hence $T\ne T'$ forces $\mathcal F((Y\setminus(X\cup X'))\cup I)=0$. Take a minimal deletion set $J\subseteq X\cup X'$ destroying winding. By minimality, $I$ is pivotal edge by edge in $Y\cup I$, and $J$ in $(Y\setminus J)\cup I$. Assign each deletion to a sample containing that bond, and take $U_1=I$ and $U_2$ the larger group, so $a\le K$ and $b\ge1$. Both configurations witness $\mathcal A(U_1\cup U_2,b)$ in $Y$ with the same $V=J\setminus U_2$.

In the full product space before conditioning on $Q$, the arm event for fixed $U_1,U_2$ depends only on $Y$. Weight Eq.~\eqref{eq:S4_pivotal_count} at $t=1/2$ by $(2h)^a$ for the marks and by $p_Z^b$ for the marginal faults of whichever sample owns $U_2$. Applying a union bound over the two observation-coupled samples and dividing by $\pr(Q)$ bounds $\pr(\text{selection succeeds and }T\ne T'\mid Q)$ by
  \[
     \frac{2}{\pr(Q)}\sum_{a=0}^K(2ChD)^a
       \sum_{b\ge1}(Cp_ZD\ln N_{\rm tor})^b \le C_Kp_ZD\ln N_{\rm tor}
  \]
  for sufficiently small $c'$.

\smallskip
\noindent\textbf{\phantomsection\label{step:S4_readvar}Readout variance and total error.}
When $\pr(Q\mid Y_0)=0$, an event of zero probability under $Q$, we set $\widehat\tau=0$. Otherwise extend $g$ by zero on inconsistent gradients and substitute the physical readouts $Z_e/v_r$ in its multilinear expansion to form the unbiased estimator $\widetilde g=\sum_{S\subseteq I_{\rm phys}}\widehat g(S)\prod_{e\in S}(Z_e/v_r)$. Averaging $\widetilde g$ over all auxiliary occupancies $Y_{\rm aux}$ (including the end-face bonds) and marks $\mathcal M_{\rm mark}$ conditional on $(Y_0,Q)$, restricted to completions with $\pr(Q\mid Y)>0$, gives $\widehat\tau$. Conditional on $Y_0$, the auxiliary variables are independent of the physical spins and physical report noise, so $\widehat\tau$ uses only physical data.

For fixed $S\subseteq E_{\rm phys}$ and fixed $Y$ with $\pr(Q\mid Y)>0$, $A_0$ is fixed, $C_0$ decreases in $\mathcal M_{\rm mark}$, and $\{S\subseteq I_{\rm phys}\}\subseteq\{S\subseteq\mathcal M_{\rm mark}\}$ with the latter increasing in $\mathcal M_{\rm mark}$. Thus FKG gives $\pr(S\subseteq I_{\rm phys}\mid Y,Q)\le\pr(S\subseteq\mathcal M_{\rm mark}\mid Y,C_0)\le(2h)^{|S|}$. Averaging over $Y\mid(Y_0,Q)$ yields $\pr(S\subseteq I_{\rm phys}\mid Y_0,Q)\le(2h)^{|S|}$. Fix $Y_0$, the physical potentials and the retained reports, and expand around the true gradients $\nabla_e$ in the independent centered variables $Z_e/v_r-\nabla_e$. Each mixed derivative is an alternating average of values of $g$ of magnitude at most one, whose auxiliary-averaged coefficient is at most $\pr(S\subseteq I_{\rm phys}\mid Y_0,Q)$. By orthogonality, with $\sigma_r^2=v_r^{-2}-1$ and two conditionally independent auxiliary draws $I_1,I_2$ given $(Y_0,Q)$, the conditional variance is at most
  \[
     \sum_{S\ne\varnothing}\sigma_r^{2|S|}\pr(S\subseteq I_{\rm phys}\mid Y_0,Q)^2
     \le \E\bigl[(1+\sigma_r^2)^{|I_1\cap I_2|}-1\,\big|\,Y_0,Q\bigr].
  \]
  Conditioning on $I_1$, expanding over its subsets and using $\pr(S\subseteq I_2\mid Y_0,Q)\le(2h)^{|S|}$ with $|I_1|\le K$ and $h=\alpha v_r^2$ gives
  \begin{equation}
    \operatorname{Var}(\widehat{\tau}\mid Y_0,\text{potentials, retained reports})
    \le (1+2h\sigma_r^2)^K-1\le(1+2\alpha)^K-1. \label{eq:S4_var_T}
  \end{equation}
  \emph{Combining the errors.} Threshold $\widehat{\tau}$ at zero, so a wrong sign incurs squared error at least one. Conditional averaging cannot increase the mean squared error of the noiseless estimator: given $Q$, selection failure contributes at most $\epsilon$ to the mean squared error, while on successful selection a wrong majority incurs squared loss $4$ and contributes at most $4C_Kp_ZD\ln N_{\rm tor}$. Choosing $\alpha$ small enough that Eq.~\eqref{eq:S4_var_T} is below $\epsilon$ and then $c'$ small enough that $4C_Kp_ZD\ln N_{\rm tor}<\epsilon$ (with $p_Z<r$) gives $\E[e_{\mathrm{full}}(Y_0)\mid Q]\le3\epsilon$ for the optimal fixed-layout error $e_{\mathrm{full}}(Y_0)$.
  Finally, for $p_Z<r$ both $e_{\mathrm{full}}(Y_0)$ and $C_0$ decrease as physical retained indicators in $Y_0$ increase, while $A_0$ uses only exterior coordinates disjoint from $(Y_0,C_0)$. Applying FKG in the full product space gives $e_{\mathrm{full}}(30n,10n)=\E[e_{\mathrm{full}}(Y_0)] \le \E[e_{\mathrm{full}}(Y_0)\mid C_0] = \E[e_{\mathrm{full}}(Y_0)\mid Q] \le 3\epsilon < 192^{-2}$, passing Proposition~\ref{prop:S3_O} at $\ell_0 = 10n$ and proving $\mathcal{O}_{\mathrm{full}}$.
\end{proof}

\paragraph*{Duality estimates in main-text Fig.~3(a).}
The red curves use the entropy ansatz~\cite{NishimoriNemoto2002,Ohzeki2012} $(1-m)h_2(p^{\rm dual})=\tfrac12-mh_2(r)$, with $r=1/2$ for Bob alone. Expanding the binary entropy in bits at $p=0$ and $r=1/2$ gives
\[
 p^{\rm dual}\sim\frac{2(\ln2)\zeta+v_r^2/2}{\ln[1/(\zeta+v_r^2)]},
 \qquad v_r=1-2r,\quad (\zeta,v_r)\to(0,0).
\]
The scale agrees with Theorem~\ref{thm:S4_nearcrit}. The prefactors remain conjectural.

\FloatBarrier

%% file: supp/sec08_critical_communication.tex
\section{Communication near percolation with perfect readout}\label{sec:S10_critical}

With perfect readout, one parity bit from Alice conveys the exact relative spin across any measured path. On the unrotated patches of main-text Theorem~3, this reduces the effective span to $n_{\rm eff}=H/\min\{W,L_{\rm perc}(\zeta)\}$. Bond-type switching and a one-way grid protocol give matching bounds on the communication cost.

\subsection{Setting and main statements}\label{sec:S10_setup}

We consider the unrotated patch of Sec.~\ref{sec:S1_rotated} with $(H,W)=(d_X,d_Z)$, $r=0$, $0<m\le1/2$, and fixed $0<p_Z<1/2$, writing $v=1-2p_Z$, $\zeta=1/2-m\ge0$, and $L_{\rm perc}(\zeta)$ from Eq.~\eqref{eq:S4_scale_n} with $L_{\rm perc}(0)=\infty$.

At $r=0$ and fixed $0<p_Z<1/2$, a neighborhood of $m=1/2$ automatically lies in Phase~I. For $0\le\zeta<(1-v)/(2v)$ we have $(1-m)v<1/2$, so Eq.~\eqref{eq:S4_exact_reveal} certifies $\mathcal D_{\rm Bob}$. At $m=1/2$ and $r=0$ the measured bonds are noiseless. Interchanging the two bond types in \hyperref[step:S4_record]{Step~5} of Sec.~\ref{sec:S4_nearcrit} and applying Lemma~\ref{lem:S4_extraction} on a predetermined $3\ell_0\times\ell_0$ unrotated strip, with $K$, odd $t$, and finite $\ell_0$ chosen in that order, gives $e_{\rm full}(3\ell_0,\ell_0;1/2)<192^{-2}/2$. On this fixed strip of $N_0$ data qubits, the optimal fixed-layout error $e_{{\rm full},M}$ is independent of $m$, so $e_{\rm full}(3\ell_0,\ell_0;m)=\sum_M m^{|M|}(1-m)^{N_0-|M|}e_{{\rm full},M}$ is a polynomial in $m$. Continuity keeps this mean error below $192^{-2}$ on $[1/2-\zeta_1,1/2]$ for some $0<\zeta_1(p_Z)<(1-v)/(2v)$, certifying $\mathcal O_{\rm full}$ there by Proposition~\ref{prop:S3_O}.

\begin{theorem}[Communication cost near percolation, main-text Theorem~3]\label{thm:S10_critical_cost}
Fix $B_{\rm asp}\ge1$, $r=0$, $0<p_Z<1/2$, and any $p_X\in[0,1/2)$. For $W\ge1$, $H\ge W$, and $\zeta=1/2-m\ge0$, define
\begin{equation}
  \ell := \min\bigl\{W,\, L_{\rm perc}(\zeta)\bigr\}, \qquad
  n_{\rm eff} := \frac{H}{\ell}, \qquad
  w := \frac{W}{\ell}, \qquad
  a := \frac{H}{W}, \qquad
  n_{\rm eff} = a w. \label{eq:S10_neff}
\end{equation}
For fixed $1/2<F_*<1$ and $\Delta>0$, there exist constants $W_0,\zeta_0,c,C>0$ depending only on $(p_Z,B_{\rm asp},F_*,\Delta,\epsilon_0)$ such that whenever $W\ge W_0$, $W\le H\le W^{B_{\rm asp}}$, $0\le\zeta\le\zeta_0$, and $S\ge F_*+\Delta$, the worst-case costs satisfy
\begin{equation}
  c\, n_{\rm eff}\ln(2 + n_{\rm eff})
  \le C^{\leftrightarrow}(F_*)
  \le C^{\to}(F_*)
  \le C\, n_{\rm eff}\ln(2 + n_{\rm eff}). \label{eq:S10_main}
\end{equation}
For a fixed phase target $1/2<P_*<1$, there exist constants $W_0,\zeta_0,c,C>0$ depending only on $(p_Z,B_{\rm asp},P_*,\epsilon_0)$ such that Eq.~\eqref{eq:S10_main} holds for $C_{\mathrm{err}}^{\leftrightarrow}(1-P_*)$ and $C_{\mathrm{err}}^{\to}(1-P_*)$ whenever $W\ge W_0$, $W\le H\le W^{B_{\rm asp}}$, and $0\le\zeta\le\zeta_0$, without a spin-margin condition.
\end{theorem}

Geometrically, $n_{\rm eff}$ measures the height $H$ in units of the comparison scale $\ell$. In the dual-spin model of Sec.~\ref{sec:S2_experiments}, we test crossings on the unwired grid $0\le x<W$, $0\le y\le H$, which carries horizontal bonds only on interior rows $0<y<H$, before identifying the spins within each terminal row. At $p_X=0$, a bottom-to-top measured crossing gives $S_M=1/2$ and its absence gives $S_M=1$, with Eq.~\eqref{eq:S1_sandwich} linking phase error to Bell fidelity.

\begin{proposition}[Spin-ceiling collapse at fixed $p_X > 0$]\label{prop:S10_px_collapse}
On the unrotated patch with $W\to\infty$, $W\le H\le W^{B_{\rm asp}}$ for fixed $B_{\rm asp}\ge1$, $\zeta=1/2-m\to0$ (possibly $\zeta\equiv0$), and fixed $0<p_X<1/2$, the spin ceiling satisfies $S\to1/2$.
\end{proposition}

\begin{proof}
By transposition (Sec.~\ref{sec:S1_rotated}), $S$ is Bob's success probability on height $W$ and width $H$ with flip rate $p_X$. Since $(1-m)(1-2p_X)\to(1-2p_X)/2<1/2$, Eq.~\eqref{eq:S4_exact_reveal} gives $2S-1\le C(1+H)e^{-cW}=o(1)$ uniformly for $H\le W^{B_{\rm asp}}$. Hence $F(b)\le S$ rules out any fixed $F_*>1/2$.
\end{proof}

\paragraph*{Vanishing readout error.}
For the rectangles of Theorem~\ref{thm:S10_critical_cost}, let $F(b;m,r)$ and $P(b;m,r)$ denote the optimal Bell fidelity and phase success. Alice can add readout noise locally. Couple the phase games at rates $0$ and $r$ using the same layout, ideal string, phase flips and protocol coins. A fixed protocol gives identical outputs unless a report flips, so Eq.~\eqref{eq:S1_css} gives, with or without feedback,
\[
  0\le F(b;m,0)-F(b;m,r)\le 1-(1-mr)^N\le Nmr.
\]
If $rN=o(1)$ and $S\ge F_*+\Delta$, the perfect-readout protocol for target $F_*+\Delta/2$ and margin $\Delta/2$ still attains $F_*$ for large $W$. Thus the upper bound in Eq.~\eqref{eq:S10_main} persists, as does the lower bound by monotonicity.

For a converse, retain each bond of $M$ independently with probability $1-2r$ to form $M'$ of density $m'=m(1-2r)$. For each fixed pair $M'\subseteq M$, run the protocol for $M$ in the perfect-readout game~\eqref{eq:S1_game} on $M'$. Alice supplies independent fair bits on $M\setminus M'$ and Bob ignores his reports there. Averaging over $M'$ at fixed $M$ reproduces independent readout flips of rate $r$. At fixed $M'$, each such protocol respects the same budget $b$, so its success averaged over $M$ conditional on $M'$ cannot exceed the optimum for $M'$. Hence
\[
  F(b;m,r)\le P(b;m,r)\le P(b;m',0).
\]
Since $1/2-m'=\zeta+2mr$, the phase bound in Theorem~\ref{thm:S10_critical_cost} at $P_*=F_*$ gives $C^{\leftrightarrow}(F_*)=\Omega(n_r\ln(2+n_r))$ for sufficiently small $\zeta+2mr$, where $n_r=H/\min\{W,L_{\rm perc}(\zeta+2mr)\}$.

On a square at $m=1/2$ and $p_X=0$, we have $S=3/4$, $N\asymp H^2$, and $1/2-m'=r$. For fixed $1/2<F_*<3/4$, bounded communication therefore suffices if $rH^2\to0$ and is impossible if $L_{\rm perc}(r)=o(H)$. For $r$ above a small fixed $r_0>0$, the lower bound at $r_0$ applies by monotonicity.

\subsection{Local sign comparisons and wired decoding}\label{sec:S10_local}

\begin{lemma}[Predetermined corridor comparison]\label{lem:S10_corridor}
Consider two axially aligned centers at separation in $[R/2,3R]$, $R\le C_* L_{\rm perc}$. Interior centers are at least $R/3$ from the patch boundary. One center may lie on a wired terminal row perpendicular to the segment. Given $\eta>0$, there are $K,\kappa,R_0$ depending only on $(p_Z,C_*,\epsilon_0,\eta)$ such that for $R\ge R_0$ and odd $1\le t\le\kappa\ln R$, the layout selects a reference on a measured circuit around each interior center and tests the connecting paths. Geometric failure has probability at most $\eta$. On success Alice sends at most $t$ bits and, conditional on the layout and spins,
\begin{equation}
 \pr(\text{wrong relative sign})\le e^{-\lambda t},\qquad \lambda=v^{2K}/2 .
 \label{eq:S10_vote_err}
\end{equation}
The same test can certify all four combinations of reference scales $R,R/2$ at the endpoints. Every queried bond lies within $O(R)$ of the segment with an absolute constant. A missing reference defaults to the grid center and a failed edge carries a placeholder sign. Contacts on one terminal share the terminal spin and compare as $+1$.
\end{lemma}

\begin{proof}
By \hyperref[step:S4_box]{Step~1} of Sec.~\ref{sec:S4_nearcrit}, measured crossings of fixed-aspect rectangles up to scale $O(L_{\rm perc})$ have uniformly positive probability, and gluing four such crossings by FKG~\cite{FKG1971} gives the same conclusion for circuits in square annuli. At each center and scale we use a deterministic order to select a circuit and vertex shared by all incident edges. A fixed number of independent concentric annuli suffices to make failure arbitrarily unlikely. For both scales their radii lie between $c_*R$ and $R/16$ for some $c_*>0$.

Before inspecting $M$, we fix a corridor of width $c_*R/4$ with short ends through the centers, inside all candidate circuits or on the terminal itself, and apply Lemma~\ref{lem:S4_extraction} with measured bonds cheap and the lateral sides unwired. Choosing $K$ large, $\kappa<1/(4K\ln8)$ and then $R_0$ large in Eq.~\eqref{eq:S4_critical_paths}, a union bound over the circuit and extraction tests for all endpoint choices bounds the failure probability by $\eta$ without conditioning on the selected circuits.

Each extracted crossing is stopped at its first contact with the second circuit and started at its last preceding contact with the first, using the physical contact at a terminal and omitting steps along the end rows, then completed along the circuits. The retained sets remain disjoint. Alice sends the measured parities and Bob completes each path product and votes, giving Eq.~\eqref{eq:S10_vote_err} by Lemma~\ref{lem:S4_extraction}.
\end{proof}

\begin{lemma}[Coarse-strip decoding with wired terminals]\label{lem:S10_coarse}
On a nearest-neighbor grid with $J$ columns and $I$ vertical intervals, wire both terminal rows. Pin the bottom sign and minimize unsatisfied comparisons with deterministic tie breaking. If events covering the edge errors have probability at most $\eta_0$ and dependency degree at most $D_1$, then for sufficiently small $\eta_0$ depending only on $D_1$,
\begin{equation}
  \pr(\text{terminal sign error}) \le C I e^{-cJ}, \label{eq:S10_coarse_err}
\end{equation}
for constants $C, c > 0$ depending only on $(D_1, \eta_0)$.
\end{lemma}

\begin{proof}
Temporarily unwiring the terminal rows and inserting exact horizontal comparisons there, disagreements between fitted and true spin products have even parity around every face, while a wrong top sign gives odd parity along every vertical line. Pairing disagreements across faces yields a dual arc joining opposite lateral sides because closed loops and returning arcs have even intersection parity. Erasing loops and flipping the fit above that simple arc preserves the wired constraints, so optimality requires errors on at least half of its edges.

There are at most $CI3^l$ arcs of length $l\ge J$. Among any specified half of their edges, at least $l/[2(D_1+1)]$ have independent covering events. Summing $CI(6\eta_0^{1/[2(D_1+1)]})^l$ proves the bound.

On a regular grid the support boxes of Lemma~\ref{lem:S10_corridor} fix $D_1$ before choosing $\eta<\eta_0/2$ and a fixed odd $t$ with $e^{-\lambda t}<\eta_0/2$. Use geometric failure or an erroneous majority as the covering event. True spins cancel in the votes, so even comparisons sharing a wired terminal depend only on their local layouts and noise.
\end{proof}

\subsection{Lower bound from bond-type switching}\label{sec:S10_simulation}

We couple the number of hidden signs to the minimum number $K_{\rm ret}$ of retained bonds in a crossing. Restrict to $0\le\zeta\le\zeta_0$ with
\[
  \zeta_0 \le \min\left\{\zeta_1(p_Z),\,\frac{1-v}{2(3+v)},\,\frac{1-v}{4v}\right\},
\]
so $u=m/(1-m)=(1-2\zeta)/(1+2\zeta)\ge u_0:=(1+v)/2>v$ and $(1-m)v=(1/2+\zeta)v\le(1+v)/4<1/2$. We color measured bonds $\mathrm A$, and independently color each retained bond $\mathrm B$ with probability $u$ or delete that bond ($\partial$). The three probabilities are $(m,m,1-2m)$. A deleted bond returns a fair sign. On a $\mathrm B$-bond, independent flips at the two endpoint slots with rate $\alpha=(1-\sqrt{v/u})/2\ge\alpha_0=(1-\sqrt{v/u_0})/2>0$ recover visibility $u(1-2\alpha)^2=v$ after averaging the auxiliary colors.

Fix $0<e_*<\epsilon_4(\alpha_0)$ as in Lemma~\ref{lem:S2_inversion}. At each interior vertex $x$ with $d\le4$ incident $\mathrm B$-slots, independently generate their i.i.d.\ rate-$\alpha$ flips as $\eta_x(-1)^{Z_{x,e}}$, using a common sign with $\pr(\eta_x=-1)=e_*$ and an independent residual vector $Z_x\sim Q_d$ from the lemma. This works uniformly since $\epsilon_4(\alpha)\ge\epsilon_4(\alpha_0)$. At the wired terminals, whose degrees can grow with $W$, set $X=Y=\eta=1$ and draw each slot flip directly at rate $\alpha$.

\paragraph*{Switching distance.}
Condition on $\partial$ and wire the terminals. Starting at the bottom in layer $\mathrm A$, follow edges of the current color for free and pay one to switch layers at any vertex. Let $d(x)$ be the minimum cost to reach $x$ in either layer and $J_A=d(\mathrm{top})$. Encode $\mathrm A,\mathrm B$ as $0,1$. On the bottom component set
\begin{equation}
  c'_{xy} := c_{xy} \oplus \bigl(\min(d(x), d(y)) \bmod 2\bigr), \label{eq:S10_bijection}
\end{equation}
leaving colors unchanged on components unreachable from bottom ($d = \infty$).

\begin{lemma}[Bijective switching-distance comparison]\label{lem:S10_bijection}
Conditional on $\partial$, the map $c\mapsto c'$ in Eq.~\eqref{eq:S10_bijection} is a bijection from $\{\mathrm{A}, \mathrm{B}\}$-colorings to $\{0, 1\}$-edge weights under which the ordinary shortest-path distance from bottom equals $d$ at every vertex. Consequently, letting $J$ denote the minimum switching distance between bottom and top when interlayer transitions at both terminals are free,
\begin{equation}
  \pr(J < j) \le \pr(K_{\rm ret} < j + 1) \qquad (\forall\, j\ge 1), \label{eq:S10_J_Kret}
\end{equation}
where $K_{\rm ret}$ is the minimum number of retained bonds on a bottom-to-top dual path under the ordinary i.i.d.\ layout of rate $m$.
\end{lemma}

\begin{proof}
Starting at the bottom, exhaust $\mathrm A$ edges at stage zero. At stage $k\ge1$ switch all reached vertices to color $k\bmod2$ and exhaust that color. Adjacent distances differ by at most one. Edges from height $k$ to $k+1$ must have color $(k+1)\bmod2$, hence weight one. Edges used to spread within height $k$ have weight zero. Every path pays at least its height gain and the exploration attains equality. Thus $c'$ determines $d$ and by Eq.~\eqref{eq:S10_bijection} also $c$. This injection between finite sets of equal size is bijective.

Along any bottom-to-top path, trimming returns to the bottom terminal and stopping at the first visit to the top terminal shows that free terminal switches save at most the initial layer choice, so $J_A-1\le J\le J_A$ whenever the terminals are connected. Given $\partial$, independent fair colors map to independent fair weights, and restoring deleted edges at weight~$1$ can only shorten distances, even across disconnected components. Averaging over $\partial$ gives i.i.d.\ weights with $\pr(c'=0)=m$, proving Eq.~\eqref{eq:S10_J_Kret}.
\end{proof}

\paragraph*{Joint simulation.}
On $G=\{J\ge j\}$ let $d_A,d_B$ be distances from the bottom pair to the two copies of each vertex, with free terminal switches, truncated at $j$ even on unreachable components. These two distances agree at both terminals ($0$ below, $j$ above), differ by at most one elsewhere, and $d_A$ is constant across $\mathrm A$-edges, $d_B$ across $\mathrm B$-edges. For independent fair hidden signs put $U_i=\prod_{l=1}^i\tau_l$, $U_0=1$. Draw independent fair $X_x$ at interior vertices and set
\begin{equation}
  \sigma_x := X_x U_{d_A(x)}, \qquad
  Y_x := X_x U_{d_A(x)} U_{d_B(x)} \eta_x. \label{eq:S10_joint_sim}
\end{equation}
The terminal convention above gives $\sigma_{\rm bot}=1$ and $\sigma_{\rm top}=U_j$. At unequal distances with maximum $i$, Alice's $X_x$ and Bob's $Y_x=X_x\tau_i\eta_x$ form block $i$ of Eq.~\eqref{eq:S2_block_law} with $\rho_{\rm aux}=1-2e_*$, so neither party learns the hidden sign or common flip. At vertices with $d_A(x)=d_B(x)$, we make $X_x$ public and let Bob apply $\eta_x$ locally.

Alice outputs $X_xX_y=\sigma_x\sigma_y$ on $\mathrm A$-edges. On $\mathrm B$-edges the prefixes in $Y_xY_y$ cancel, so Bob adds only the two residual slot flips, or direct flips at the terminals. Conditional on the hidden signs, the interior spins remain independent fair signs independent of all noise, realizing the physical channel at the given colors. On $G^c$ we sample directly with the same color-dependent noise, and averaging over colors in both branches recovers the physical law. On $G$, we condition only on randomness independent of the auxiliary blocks, including the colors, protocol coins, fair reports on deleted edges $\partial$, and residual slot noise. Neither party sees the hidden signs or the common flips at unequal-distance vertices. An empty block gives zero bias. The simulation preserves depth, so Eq.~\eqref{eq:S2_blocks} applies with constants depending only on $p_Z$.

\paragraph*{Lower tail on the number of switches.}
We first bound measured paths leaving a box, then count the retained bonds a crossing must use.

\begin{lemma}[Scale-up box exit bound]\label{lem:S10_box_exit}
Suppose $L_{\rm perc}(\zeta) < \infty$. For any large integer $A$, consider an ordinary-lattice square box of side $b = A L_{\rm perc}$ and its concentric outer box expanded by $b$ on all four sides. The probability of a measured path from the inner box to the outer boundary is at most $C(1 + A)^2 e^{-cA}$, with $c, C > 0$ independent of $L_{\rm perc}$. More generally, the probability that a measured path joins a lattice segment of length $D$ to $\ell_\infty$ distance $b$ is at most $C(1 + D/L_{\rm perc})^2 e^{-cb/L_{\rm perc}}$.
\end{lemma}

\begin{proof}
Write $L=L_{\rm perc}$. The map $(x,y)\mapsto(x+y,x-y)$ does not decrease $\ell_\infty$ distance and gives diagonal unit steps. Tile the image by closed squares $Q$ of side $L$. A measured exit from $Q$ to the rim of $3Q$ crosses a fixed $L\times3L$ rectangle after its last visit to the supporting line of the exited side of $Q$. Summing over sides and using both parities in Eq.~\eqref{eq:S4_scale_n} bounds this probability by $4\epsilon_0$.

Restart at the exit in a tile with one of the twelve length-$L$ rim segments as a side, fixing ties in advance. Each piece, including the last, travels at most $2L$, so a simple path to distance $b$ completes at least $q=\lfloor b/(2L)\rfloor-1$ exits. The edge witnesses of these pieces are disjoint even for overlapping boxes. BK and the twelve choices give at most $(48\epsilon_0)^q$ per starting tile, with $48\epsilon_0<1$. There are $O((1+A)^2)$ starting tiles for the box and $O(1+D/L)$ for the segment. Extend the layout independently across physical boundaries and enlarge $C$ for bounded $b/L$.
\end{proof}

\begin{lemma}[Typical retained-bond lower tail]\label{lem:S10_Kret_tail}
Whenever $H \ge W$ and $n_{\rm eff} = H/\min\{W, L_{\rm perc}\}$ is sufficiently large, there exist constants $c_1, c_2, C > 0$ (depending only on $\epsilon_0$) such that
\begin{equation}
  \pr(K_{\rm ret} < c_1 n_{\rm eff}) \le C e^{-c_2 n_{\rm eff}}. \label{eq:S10_Kret_tail}
\end{equation}
\end{lemma}

\begin{proof}
Fix a large integer $A$. If $W\le A L_{\rm perc}$, stack $\lfloor H/W\rfloor$ squares, omitting horizontal edges on their end rows. Each independently lacks a measured vertical crossing with probability at least $1/2$ by duality and monotonicity. Each such square forces one retained bond, so a binomial tail suffices since $H/W\ge n_{\rm eff}/A$.

When $W>A L_{\rm perc}$, we instead tile the patch by half-open squares of side $b=A L_{\rm perc}$. Mark a square on the exit event of Lemma~\ref{lem:S10_box_exit}. Choose $A$ so its probability $\pi$ satisfies $16\pi^{1/50}<1/2$. Coloring both coordinates modulo five gives 25 classes with disjoint expanded boxes within each class.

Loop-erase the box sequence of a simple crossing and take the eight-neighbor subchain from the last visit to row $3$ before first reaching row $\lfloor H/b\rfloor-4$. This subchain has length $l\ge H/b-O(1)$. If half are marked, some specified subset of $\lceil l/2\rceil$ marked boxes contains at least $l/50$ of one color. Summing over starts, chains and subsets costs at most
\[
 C(1+W/b)\sum_{l\ge H/b-O(1)}8^l2^l\pi^{l/50}\le C'e^{-c'n_{\rm eff}},
\]
since $W/b\le H/b=n_{\rm eff}/A$. Otherwise the path visits $\Omega(H/b)$ unmarked interior boxes. From first entry until leaving each expanded box the path uses a retained bond, and bounded overlap charges each bond $O(1)$ times.
\end{proof}

\paragraph*{Bias tail.}
Combining Lemma~\ref{lem:S10_bijection}, Eq.~\eqref{eq:S2_blocks}, and Lemma~\ref{lem:S10_Kret_tail} with $j=\lfloor c_1 n_{\rm eff}/2\rfloor$ gives, for $H\ge W$ and sufficiently large $n_{\rm eff}$,
\begin{equation}
  2P^{\leftrightarrow}(b) - 1 \le C e^{-c n_{\rm eff}} + \exp\bigl[-c' n_{\rm eff}\exp(-C' b/n_{\rm eff})\bigr], \label{eq:S10_bias_tail}
\end{equation}
with positive constants depending only on $(p_Z, \epsilon_0)$. Choosing a target-dependent cutoff $n_0$ large enough that $Ce^{-c n_0}$ is at most half the target bias $2P_*-1>0$ (or $2F_*-1>0$ via $F\le P$) forces $b \ge c'' n_{\rm eff}\ln(2 + n_{\rm eff})$ for all $n_{\rm eff}\ge n_0$. This lower bound requires no polynomial bound on $H$ in terms of $W$; in particular, at $(m,r)=(1/2,0)$ where $n_{\rm eff}=H/W$, any elongated rectangle with $H/W\to\infty$ requires $\Omega((H/W)\ln(H/W))$ bits even with feedback.

For bounded spans $1\le n_{\rm eff}<n_0$, since $(1-m)v\le(1+v)/4<1/2$ for all $0\le\zeta\le\zeta_0$ and $H\ge W$, Eq.~\eqref{eq:S4_exact_reveal} gives $2P(0)-1\le C(1+W)e^{-cH}\le C(1+W)e^{-cW}$, which lies uniformly below the target bias for all $W\ge W_0$ once $W_0$ is large enough. Thus $b\ge1$ is required throughout $1\le n_{\rm eff}<n_0$, establishing the lower bound in Eq.~\eqref{eq:S10_main} uniformly.

\begin{proposition}[Positive phase-error floor at fixed finite budget]\label{prop:S10_error_floor}
On the unrotated patch at $r=0$, fixed $0<p_Z<1/2$, any $p_X\in[0,1/2)$, and $0\le\zeta\le\zeta_0$, there exist constants $W_1,c_0,c,C>0$ depending only on $p_Z$ such that for every fixed budget $b\ge0$ and all $H\ge W\ge W_1$, setting $a_b=\exp[-c\,2^{-Cb}]$ gives
\begin{equation}
  1 - P^{\leftrightarrow}(b) \ge \frac{c_0}{2}(1 - a_b) > 0, \qquad
  S - F^{\leftrightarrow}(b) \ge \frac{c_0}{4}(1 - a_b) > 0. \label{eq:S10_error_floor}
\end{equation}
\end{proposition}

\begin{proof}
Choose two disjoint full-width primal bands of height $\lfloor W/3\rfloor$ away from the terminal rows, possible since $H\ge W$. At retained density $1-m\ge1/2$, RSW and independence give probability at least $c_0>0$ that both have horizontal retained crossings. Each dual path must then use two retained bonds. Thus $\pr(J\ge1)\ge\pr(K_{\rm ret}\ge2)\ge c_0$ by Lemma~\ref{lem:S10_bijection}.
Taking $G=\{J\ge1\}$ and $j=1$ in Eq.~\eqref{eq:S2_blocks} gives the phase bound, and Eq.~\eqref{eq:S1_sandwich} gives the Bell bound. Even on critical squares with $S=3/4$, approaching the ceiling requires a diverging budget. Section~\ref{sec:S10_precision} determines this scaling on critical squares across a range of vanishing errors.
\end{proof}

\subsection{One-way upper bound by local sign comparisons}\label{sec:S10_grids}

Put $\Lambda=\ln(2+n_{\rm eff})$. We achieve any fixed phase error $\delta>0$ with $O(n_{\rm eff}\Lambda)$ bits. For Bell recovery choose $\delta<\Delta$ in Eq.~\eqref{eq:S1_sandwich}. A grid with $\Theta(\Lambda)$ columns suffices whenever that grid fits inside the patch. Otherwise we first decode overlapping windows, refining only where the public layout forces refinement, and then align the window signs.

\paragraph*{Single grid when $w\ge\Lambda$.}
Fix the dependency degree $D_1$ and error threshold $\eta_0$ of Lemma~\ref{lem:S10_coarse}. Choose $\eta<\eta_0/2$ to obtain $(K,\kappa,R_0)$ from Lemma~\ref{lem:S10_corridor} at $C_*=1$, and fix an odd vote count $t$ with $e^{-\lambda t}<\eta_0/2$. Choose $C_1$ large enough that $CC_0 n_{\rm eff}(2+n_{\rm eff})^{-cC_1}<\delta$ for all $n_{\rm eff}\ge1$, where $C_0=4(C_1+3)$. Set $R_{\rm wide}:=\max\{16,R_0,\lceil e^{t/\kappa}\rceil\}$ and $L_*:=C_0(R_{\rm wide}+1)$. Because the finitely many dyadic crossing probabilities $\widehat F_{2^j}(m)$ with $2^j<L_*$ exceed $2\epsilon_0$ at $m=1/2$, continuity and monotonicity allow shrinking $\zeta_0>0$ so that $L_{\rm perc}(\zeta)\ge L_*$ for all $0\le\zeta\le\zeta_0$. Taking $W_0\ge L_*$ gives $\ell\ge L_*$, so $R=\lfloor\ell/C_0\rfloor\ge R_{\rm wide}\ge R_0$ and $t\le\kappa\ln R$. Placing $J=\lceil C_1\Lambda\rceil$ columns at $R,2R,\ldots,JR$ (with side margins at least $R$) and rows at $\lfloor iH/I\rfloor$ with $I=\lfloor H/R\rfloor\le2C_0 n_{\rm eff}$ gives, uniformly in $n_{\rm eff}\ge1$,
\begin{equation}
 b^\to=O(IJ)=O(n_{\rm eff}\Lambda),\qquad
 1-P^\to\le C C_0 n_{\rm eff}(2+n_{\rm eff})^{-cC_1}<\delta .
 \label{eq:S10_wide_upper}
\end{equation}

\paragraph*{Overlapping windows when $w<\Lambda$.}
For $w<\Lambda$, the preceding grid need not fit across the patch. More votes suppress errors on retained bonds but cannot supply missing comparison paths. We therefore use overlapping windows with grid resolutions adapted to the public layout $M$. Set
\begin{equation}
  \begin{gathered}
    k := \max(2, \lceil w\rceil), \qquad
    L_{\rm mac} := \left\lfloor\frac{W - 1}{k + 4}\right\rfloor, \qquad
    I := \left\lfloor\frac{H}{L_{\rm mac}}\right\rfloor, \\
    X_i := (i + 1)L_{\rm mac}\ (0\le i\le k+1), \qquad
    Y_j := \left\lfloor\frac{j H}{I}\right\rfloor\ (0\le j\le I).
  \end{gathered} \label{eq:S10_macro}
\end{equation}
Then $k\asymp w$, $L_{\rm mac}\asymp \ell$, $L_{\rm mac}\le L_{\rm perc}$, and $I\asymp n_{\rm eff}$. Each macro-center $(i, j)$ with $1\le i\le k$ and $0\le j\le I$ owns the closed macro-window
\begin{equation}
  \mathcal{W}_{i,j} := [X_{i-1}, X_{i+1}] \times \bigl[Y_{\max(0, j-1)},\, Y_{\min(I, j+1)}\bigr], \label{eq:S10_window}
\end{equation}
with a margin on each side of the patch. In the intersection graph $\mathcal G$ two centers are adjacent if both index differences are at most two. This includes corner contacts and gives $O((1+r)^2)$ centers within graph distance $r$.

For dyadic levels $h_0\le h\le d$, subdividing each base interval $[a,b]$ at $a+\lfloor r(b-a)/h\rfloor$, $0\le r\le h$, yields nested grids of $2h+1$ columns and $2h+1$ rows, or $h+1$ rows at a terminal. Once $L_{\rm mac}/d\ge R_0$, spacings lie in $[R/2,3R]$ with $R=L_{\rm mac}/h$ and interior points lie at least $R/2$ from the patch boundary.

\emph{Public tests.}
Fix the reference at each location and level through $2d$ once for the whole patch. For each level-$h$ edge test all four endpoint choices in $\{h,2h\}$ by Lemma~\ref{lem:S10_corridor}, with the smallest odd vote count
\begin{equation}
 A_1d/h\le t_h<A_1d/h+2. \label{eq:S10_th}
\end{equation}
An edge is geometrically bad if any choice fails. These tests use only $M$. Each fails with probability at most $\eta$, subject to the vote ceiling checked below. At fixed $h$ the $O(R)$ support boxes give a bounded dependency degree $D_2$ independent of $\eta$. Alice sends votes only for the final choice.

\paragraph*{Reliability of a single window.}
At a chosen level $h$, Bob fits signs by minimizing unsatisfied comparisons on the free rectangle, with deterministic tie breaking and placeholders on bad edges. Terminal vertices remain distinct optimization variables, with identical true spins and horizontal comparisons $+1$. Write $\sigma_x$ for the final reference spins and $\theta$ for the majority of $\widehat\sigma_x\sigma_x$, breaking ties toward $+1$. Reliability means
\begin{equation}
  \#\bigl\{x\in\mathcal{L} : \widehat{\sigma}_x \ne \theta \sigma_x\bigr\} \le \gamma h
  \quad\text{for every full row and every full column }\mathcal{L},
  \qquad \gamma := \frac{1}{16}. \label{eq:S10_reliable}
\end{equation}
Bob need not know $\theta$, and the deterministic criterion below selects the level without seeing the noise.

\emph{Cuts witnessing failure.}
Group edges across which $z_x=\widehat\sigma_x\sigma_x$ changes sign by adjacency through elementary faces. Every component $J_\nu$ meets each face evenly, hence is a cut since faces generate the cycle space. Flipping the fit on one side and using optimality gives
\begin{equation}
  \bigl|J_\nu \cap E_{\rm err}\bigr| \ge \frac{|J_\nu|}{2}, \label{eq:S10_cut_energy}
\end{equation}
where $E_{\rm err}$ includes wrong placeholders. On a sign change of $z$, the fit satisfies exactly the erroneous comparisons.

A component of $l$ edges spans at most $l$ steps in either coordinate. If $l<h/4$, the rows and columns outside the bounding box of the component form a connected exterior. Choose the cut side disjoint from that exterior; this side affects at most $l+1$ sites per line. For $l\ge h/4$ either side affects at most $2h+1\le12l$ sites per line. In both cases affected lines lie within $12l$ of the component. The product of these flips has the gradient of $z$, fixing one common sign. If all lines have at most $\gamma h$ discrepancies with this common sign, that sign is the majority. Thus failure implies a line with an edge-disjoint family of nearby components of total length $u\ge c_0h$, $c_0=\gamma/12$.

For a fixed line a component of length $l$ has at most $Ch(l+1)^2$ possible roots and $C_2^l$ spanning-tree traversals of length at most $2l$. Even dropping disjointness, the coefficient of $x^u$ in $\prod_J(1+x^{|J|})$ is at most $x^{-u}\exp[Ch\sum_{l\ge1}(l+1)^2(C_2x)^l]$ at fixed $0<x<1/C_2$. Since $u\ge c_0h$, at most $C_3^u$ families remain after summing over lines.

\emph{Separate layout and noise tests.}
A level is inadmissible if some such edge-disjoint family contains at least $u/4$ bad edges. Choosing this subset and extracting at least $u/[4(D_2+1)]$ independent events gives
\begin{equation}
  \pr(\text{level } h \text{ inadmissible})
  \le \sum_{u\ge c_0 h}\bigl[2 C_3\, \eta^{1/[4(D_2 + 1)]}\bigr]^u
  \le C e^{-c_g h}. \label{eq:S10_inadm}
\end{equation}
Choose $\eta$ for $c_g\ge1$. Conversely, fix $M$ including the levels and references selected below. At an admissible level, failure forces at least $u/4$ wrong votes on good edges of some family by Eq.~\eqref{eq:S10_cut_energy}, even charging every placeholder as wrong. This is the noise witness. Since true spins cancel, its edge errors depend only on local retained noise. The same count with Eq.~\eqref{eq:S10_vote_err} gives
\begin{equation}
  \pr(\text{noise witness} \mid M)
  \le \sum_{u\ge c_0 h}\Bigl[2 C_3 \exp\bigl\{-\lambda A_1 d / [4h(D_2 + 1)]\bigr\}\Bigr]^u
  \le C e^{-c_e d}. \label{eq:S10_noise_wit}
\end{equation}
Here $c_e\ge1$ for large enough $A_1$ since $d/h\ge1$ and $u/h\ge c_0$.

\paragraph*{Selecting levels and aligning signs.}
Index windows by $i$. On the event $G_i$ that level $d$ is inadmissible, set $h_i=d$. Otherwise take the smallest dyadic $h_i$ for which all levels from $h_i$ through $d$ are admissible. Summing Eq.~\eqref{eq:S10_inadm} without assuming independence across levels gives
\begin{equation}
  \pr(G_i) \le C e^{-c_g d}, \qquad
  \pr(h_i > h) \le C' e^{-c'_g h} \quad (h\ge h_0). \label{eq:S10_hi_tail}
\end{equation}
Each pair $(G_i,h_i)$ depends only on a fixed expansion of window $i$. To match resolutions on overlaps, set
\begin{equation}
  \widetilde{h}_i := \max_j\, h_j\, 2^{-\mathrm{dist}_{\mathcal{G}}(i, j)}. \label{eq:S10_smooth}
\end{equation}
This dyadic level lies in $[h_i,d]$ and is admissible off $G_i$. Intersecting windows differ by at most a factor two. Quadratic ball growth gives
\begin{equation}
  \sum_i \widetilde{h}_i
  \le \sum_j h_j \sum_i 2^{-\mathrm{dist}_{\mathcal{G}}(i, j)}
  \le C_s \sum_j h_j. \label{eq:S10_smooth_sum}
\end{equation}
At every shared point use the reference of the finest grid containing that point. In each incident window this is one of the two prechecked levels. For axial neighbors let $h=\min(\widetilde h_i,\widetilde h_j)$. The center segment shared by the two windows contains $h+1$ common points by nesting. Bob compares the two fits by majority of the spin products there. If both are reliable, at most $\gamma(\widetilde h_i+\widetilde h_j)\le3h/16$ products differ from $\theta_i\theta_j$. On each end window a majority along the terminal row likewise gives $\theta_i\sigma_{\rm end}$. This defines a grid of $k$ columns and $I+1$ free rows joined to two wired terminals.

\emph{Joint failure bound.}
Color the fixed expanded window boxes with $\chi=O(1)$ colors so boxes of one color are disjoint, including all possible comparison supports. For any $u$ specified windows, let $R$ index those with $G_i$. At least $|R|/\chi$ of these layout events have disjoint supports. Conditional on $M$, at least $(u-|R|)/\chi$ of the remaining windows have disjoint noise supports even though the smoothed levels depend on $M$. Integrating Eq.~\eqref{eq:S10_noise_wit} and using Eq.~\eqref{eq:S10_hi_tail} gives
\begin{equation}
  \pr(\text{all } u \text{ specified windows fail})
  \le \sum_{R\subseteq[u]} (C e^{-c_g d})^{|R|/\chi} (C e^{-c_e d})^{(u - |R|)/\chi}
  \le e^{-c_4 d u}, \label{eq:S10_u_fail}
\end{equation}
where $c_4=1/(2\chi)$ for sufficiently large $h_0$. By the deterministic arc argument of Lemma~\ref{lem:S10_coarse}, a wrong terminal decision requires an arc of length $l\ge k$ with at least $l/2$ wrong comparisons. Each touches a failed window of degree at most four. At least $l/8$ of the at most $2l$ incident windows must therefore fail, giving
\begin{equation}
  \pr(\text{untruncated outer error})
  \le C(I + 2)\sum_{l\ge k} 3^l\, 2^{2l}\, e^{-c_4 d l / 8}
  \le C'(I + 2) e^{-c_5 d k}, \label{eq:S10_outer_err}
\end{equation}
with $c_5=c_4/16$ for large $h_0$.

\paragraph*{Choice of scales and worst-case budget.}
With $(D_2,\chi,C_3,C_s)$ fixed, we choose $\eta$ so that $c_g\ge1$ in Eq.~\eqref{eq:S10_inadm}, fixing $(K,\kappa,R_0)$ in Lemma~\ref{lem:S10_corridor} at $C_*=1$, and then choose $A_1$ so that $c_e\ge1$ in Eq.~\eqref{eq:S10_noise_wit}. Since $I+2=O(n_{\rm eff})$, choose $A_0$ making $C'(I+2)e^{-c_5 A_0\Lambda}$ below $\delta/2$ for all $n_{\rm eff}\ge1$ and vanishing as $n_{\rm eff}\to\infty$. Take dyadic $h_0$ large enough for Eqs.~\eqref{eq:S10_u_fail}--\eqref{eq:S10_outer_err} and $4A_1A_0/h_0<\kappa/(4B_{\rm asp})$. Round $\max(h_0,A_0\Lambda/k)$ up to a power of two $d$. From $k=\max(2,\lceil w\rceil)$, $w<\Lambda$, and $H\le W^{B_{\rm asp}}$ we obtain $2\le k\le2\Lambda$, $A_0\Lambda\le kd\le2(h_0+A_0)\Lambda$, and $\Lambda=O(\ln W)$.

For large $W$ we have $L_{\rm mac}\ge W/(4k)$ and $L_{\rm mac}/(2d)\ge W/(8kd)\gtrsim W/\ln W$. Enlarge $W_0\ge2$ so that $L_{\rm mac}/d\ge\max\{R_0,\exp[(A_1+2)/\kappa]\}$, $\ln[L_{\rm mac}/(2d)]\ge(\ln H)/(2B_{\rm asp})$, and $2\le[\kappa/(8B_{\rm asp})]\ln W_0$ whenever $W\ge W_0$ and $W\le H\le W^{B_{\rm asp}}$. Every dyadic level $h_0\le h\le d$ then satisfies $R_0\le L_{\rm mac}/d\le R=L_{\rm mac}/h\le L_{\rm mac}\le L_{\rm perc}$. For the vote ceiling, if $d=h_0$ then $t_h<A_1+2\le\kappa\ln(L_{\rm mac}/d)\le\kappa\ln R$. If $d>h_0$, then $d<2A_0\Lambda/k\le A_0\Lambda\le2A_0\ln H$, giving $t_h<(2A_1 A_0/h_0)\ln H+2\le[\kappa/(4B_{\rm asp})]\ln H\le\kappa\ln[L_{\rm mac}/(2h)]<\kappa\ln R$.

There are $N_{\rm win}=k(I+1)$ windows, each costing $O(\widetilde h_i^2)$ comparisons of $O(d/\widetilde h_i)$ bits with repetitions. Alignment is local to Bob, so Eq.~\eqref{eq:S10_smooth_sum} gives
\begin{equation}
  b(M) \le C d \sum_i \widetilde{h}_i \le C C_s d \sum_i h_i. \label{eq:S10_bM}
\end{equation}
Equation~\eqref{eq:S10_hi_tail} gives $\E e^{\beta h_i}\le M_0$ uniformly for some fixed $\beta>0$. Independence within each color and H\"older across colors yield
\begin{equation}
  \E\exp\!\left(\frac{\beta}{\chi}\sum_i h_i\right) \le M_0^{N_{\rm win}/\chi}, \qquad
  \pr\!\left(\sum_i h_i > D N_{\rm win}\right) \le \exp\!\left[-\frac{(\beta D - \ln M_0) N_{\rm win}}{\chi}\right]. \label{eq:S10_exp_tail}
\end{equation}
Choose $D$ so this tail is below $\delta/2$ even at $N_{\rm win}=1$. Both parties check the sum using $M$ before communicating. On overflow Bob guesses without a message. Otherwise Alice sends the votes in public order, with all paths, levels and lengths known. Charging the whole overflow event to the error gives
\begin{equation}
  b_{\max} \le C C_s D\, d k (I + 1) = O(n_{\rm eff} \Lambda), \qquad
  1 - P^\to \le C'(I + 2) e^{-c_5 d k} + e^{-c_6 N_{\rm win}} \le \delta. \label{eq:S10_narrow_upper}
\end{equation}
Equations~\eqref{eq:S10_wide_upper} and~\eqref{eq:S10_narrow_upper} complete Theorem~\ref{thm:S10_critical_cost}. The same constants give vanishing phase error when $n_{\rm eff}\to\infty$. For bounded span the budget depends on the fixed tolerance, as Proposition~\ref{prop:S10_error_floor} requires.

\paragraph*{Logarithmic widths at criticality.}
At $(m,r)=(1/2,0)$ and fixed $0<p_Z<1/2$, heights superpolynomial in $W$ lie outside Theorem~\ref{thm:S10_critical_cost}. At full disclosure, each retained bond independently reports a fair sign with probability $2p_Z$ and its exact gradient otherwise. Averaging over $M$ gives i.i.d.\ fair-sign flags of density $p_Z$. Even given the flags, bias vanishes if any of the $H$ disjoint layers of $W$ vertical dual edges is fully flagged. Thus
\[
  2P(N)-1 \le (1-p_Z^W)^H.
\]
If $Hp_Z^W\to\infty$, in particular for $W=o(\ln H)$, $F(N)\le P(N)$ rules out fixed fidelities above $1/2$. Conversely, for $p_X=0$ and $W=\lceil C\ln H\rceil$ with large $C$, $\mathcal O_{\rm full}$ (Sec.~\ref{sec:S10_setup}) and Proposition~\ref{prop:S3_O} give $1-P(N)\le C'(1+H)e^{-cW}\to0$, while $\lfloor H/W\rfloor$ independent squares give $S\to1$. For fixed $1/2<F_*<1$, Eq.~\eqref{eq:S10_bias_tail} with $H/W\sim H/(C\ln H)$ requires $\Omega(H)$ bits even with feedback. The strip protocol uses $O(H\ln H)$ bits, leaving a logarithmic gap.

\subsection{Approaching the spin ceiling on a critical square}\label{sec:S10_precision}

If a layout contains $j$ edge-disjoint horizontal walls of retained bonds, every vertical logical-$X$ path traverses at least $j$ noisy bonds. Such layouts become rare as $j$ grows (Sec.~\ref{sec:S9_critical}), but they constrain the communication cost at high precision.

\begin{proposition}[Precision on a critical square]\label{prop:S10_precision}
Consider an unrotated square $W=H$ at $m=1/2$ and $r=0$, with fixed $0<p_Z<1/2$. There exists $c_0>0$, depending only on $(p_Z,\epsilon_0)$, such that for every fixed $0<\bar\varepsilon<1/2$ and all sufficiently large $H$, uniformly over $0<\varepsilon\le\bar\varepsilon$ with $T=\ln(1/\varepsilon)\le c_0(\ln H)^2$,
\[
 C_{\mathrm{err}}^{\leftrightarrow}(\varepsilon)
 \asymp C_{\mathrm{err}}^{\to}(\varepsilon)
 \asymp (1+T)^{3/2},
\]
with implied constants depending only on $(p_Z,\bar\varepsilon,\epsilon_0)$. For $p_X=0$ and fixed $0<\gamma<1/4$, the same two-sided scaling holds for the Bell costs $C^{\leftrightarrow}(F_*)$ and $C^{\to}(F_*)$ uniformly over $1/2+\gamma\le F_*<3/4$ with $T=\ln(1/\delta_S)\le c_0(\ln H)^2$, where $\delta_S=3/4-F_*$ and the implied constants depend only on $(p_Z,\gamma,\epsilon_0)$. In particular, $F_*=3/4-1/H$ costs $\Theta((\ln H)^{3/2})$ bits.
\end{proposition}

\begin{proof}
\emph{Lower bound with feedback.}
For bounded $T$, attaining $1-P(b)\le\bar\varepsilon$ requires phase bias at least $1-2\bar\varepsilon>0$, so the zero-bit bound preceding Proposition~\ref{prop:S10_error_floor} forces $b\ge1$ for all large $H$. For large $T$, set $j=\lfloor a\sqrt T\rfloor\ge1$ with $a>0$ small, and place $j+1$ edge-disjoint full-width horizontal primal bands of height $\lfloor(H-2)/(j+1)\rfloor-1\asymp H/(j+1)$ strictly between the terminal rows. Because $T\le c_0(\ln H)^2$, this band height diverges uniformly in $T$ as $H\to\infty$. Within each band, chaining $O(j+1)$ overlapping rectangles of bounded aspect ratio with transverse joins in the overlaps yields a horizontal retained crossing with probability at least $e^{-C(j+1)}$ by RSW and FKG. Any $j+1$ such crossings force every bottom-to-top dual path to traverse at least $j+1$ retained bonds. Independence across bands and Eq.~\eqref{eq:S10_J_Kret} give
\[
 \pr(J\ge j)\ge\pr(K_{\rm ret}\ge j+1)\ge e^{-C(j+1)^2}\ge e^{-T/2}
\]
for sufficiently small $a$ and large $T$. Applying the simulation of Sec.~\ref{sec:S10_simulation} on $G=\{J\ge j\}$ in Eq.~\eqref{eq:S2_blocks}, any interactive protocol with phase error at most $e^{-T}$ obeys
\[
 1-\exp[-cj\,2^{-C'b/j}]\le 2e^{-T}/\pr(G)\le 2e^{-T/2}.
\]
Once $T\ge 4\ln 2$, we have $2e^{-T/2}\le 1/2$ and hence $cj\,2^{-C'b/j}\le 4e^{-T/2}$, yielding $b=\Omega(jT)=\Omega(T^{3/2})$.

\emph{One-way upper bound.}
Use the overlapping windows of Sec.~\ref{sec:S10_grids}, replacing $k$ in Eq.~\eqref{eq:S10_macro} by $k=\max(2,\lceil\sqrt T\rceil)$. Retain the local tests and choose $(D_2,\chi,C_3,C_s,\eta,K,\kappa,R_0,A_1)$ as in Sec.~\ref{sec:S10_grids}. Fix a dyadic $h_0$ large enough for Eqs.~\eqref{eq:S10_u_fail}--\eqref{eq:S10_outer_err}; these constants, together with $c_5$ and $C'$, depend only on $(p_Z,\epsilon_0)$. Round $\max(h_0,A(1+T)/k)$ up to a power of two $d$, with $A>0$ chosen below. Equation~\eqref{eq:S10_macro} gives $L_{\rm mac}\asymp H/k$ and $I=\lfloor H/L_{\rm mac}\rfloor\ge k+4$ with $I\asymp k$. Hence $N_{\rm win}=k(I+1)\ge k(k+5)\ge 1+T$, $N_{\rm win}\asymp 1+T$, and $d\asymp\sqrt{1+T}$. The window adjacency rule and the uniform bounds on the dependency degrees are unchanged. At criticality, $L_{\rm perc}=\infty$. Because $dk\ge A(1+T)$ and $I+2=O(\sqrt{1+T})$, choosing $A$ large enough, depending only on $(p_Z,\epsilon_0)$, makes the outer error in Eq.~\eqref{eq:S10_outer_err} obey $C'(I+2)e^{-c_5dk}\le e^{-T}/2$ for all $T>0$. With $A$ fixed, every level $h_0\le h\le d$ satisfies
\[
 R=L_{\rm mac}/h\ge L_{\rm mac}/d\gtrsim H/(1+T),
 \qquad t_h<A_1d/h_0+2\le C_1\sqrt{1+T},
\]
where $C_1$ depends only on $(p_Z,\epsilon_0)$. Choosing $c_0>0$ small enough that $C_1\sqrt{c_0}<\kappa/4$ and then $H$ sufficiently large ensures $L_{\rm mac}/d\ge\max(R_0,H^{1/2})$ and $t_h\le\kappa\ln R$ at every level, as required by Lemma~\ref{lem:S10_corridor}.

Next choose $D$ large enough, depending only on $(p_Z,\epsilon_0)$, that Eq.~\eqref{eq:S10_exp_tail} bounds the overflow event $\sum_i h_i>D N_{\rm win}$ by $\exp(-2N_{\rm win})\le e^{-T}/2$, using $N_{\rm win}\ge 1+T$. Both parties test this condition from the public layout $M$ without extra communication; on overflow Bob guesses, and otherwise Alice sends the votes in public order at worst-case cost $O(d N_{\rm win})=O((1+T)^{3/2})$ bits by Eq.~\eqref{eq:S10_bM}. The total phase error is at most $e^{-T}$.

\emph{Bell fidelity.}
At $p_X=0$, self-duality gives $S=3/4$ (Sec.~\ref{sec:S9_critical}). For $1/2+\gamma\le F_*<3/4$, we have $0<\delta_S<2\delta_S\le 1/2-2\gamma<1/2$. By Eq.~\eqref{eq:S1_sandwich}, phase error at most $\delta_S$ suffices and error at most $2\delta_S$ is necessary. We apply the phase bounds with $\bar\varepsilon=1/2-2\gamma$ and the same $c_0$, noting that $\ln[1/(2\delta_S)]=T-\ln 2<T\le c_0(\ln H)^2$. Because $1+T$ and $1+T-\ln 2$ agree up to constants, the upper and lower Bell bounds match. For $F_*=3/4-1/H$, both the target condition with $\gamma=1/8$ and the precision condition $T=\ln H\le c_0(\ln H)^2$ hold for all sufficiently large $H$.
\end{proof}

\FloatBarrier

%% file: supp/sec09_orientation.tex
\section{Boundary orientation and fidelity reversals}\label{sec:S5_cross_scale}

We compare the orientations $\mathrm S:(H,W)=(s,L)$ and $\mathrm L:(H,W)=(L,s)$ at a common budget. Section~\ref{sec:S5_window} establishes a fidelity gap on either lattice under Phase~I and $\mathcal O_X$. At fixed rates, the lead can pass from $\mathrm L$ to $\mathrm S$ and back to $\mathrm L$ as the budget increases (Sec.~\ref{sec:S5_ordering}). On an unrotated patch with perfect readout, increasing the measurement rate toward percolation can shift the advantage from $\mathrm S$ to $\mathrm L$ at fixed budget (Sec.~\ref{sec:S10_endpoints}). Section~\ref{sec:S9_finite} examines this reversal on finite $s\times s^2$ patches.

\subsection{Uniform fidelity gap at a shared budget}\label{sec:S5_window}

Assume the fixed rates of main-text Theorem~1 with $m<1/2$, Phase~I and $\mathcal O_X$. As $s,L/s\to\infty$ with $\ln L=o(s)$, both orientations satisfy $1-S_o=O((1+W)e^{-c_X H})$ and $1-P_o(N)=O((1+H)e^{-c_F W})$. Thus both spin ceilings and full-record fidelities tend to one by Eq.~\eqref{eq:S1_sandwich}.

With $A_F,c_F$ from main-text Eq.~(11), we choose $B_{\rm win}>2/c_F$ and $0<\alpha_{\rm win}<1/(C_2\ln 2)$ with $C_2$ from Eq.~\eqref{eq:S2_double_exp}, so that $b_-=\lceil B_{\rm win}s\ln s\rceil\le b_+=\lfloor\alpha_{\rm win}L\ln L\rfloor<N$ for all sufficiently large $s$. Because $F_o(b)$ is nondecreasing in $b$, it suffices to bound $\mathrm S$ at $b_-$ and $\mathrm L$ at $b_+$.

In $\mathrm S$, the strip of width $w=\lfloor b_-/(2s)\rfloor$ fits inside the patch and costs at most $2sw\le b_-$ bits. Proposition~\ref{prop:S3_O} gives
\[
 1-P_{\rm S}^{\to}(b_-)\le A_F(1+s)e^{-c_F w}
 =O\!\left(s^{1-c_F B_{\rm win}/2}\right)=o(1).
\]
In $\mathrm L$, Eq.~\eqref{eq:S9_absorb} applies since $\ln s=o(L)$. Even with feedback,
\[
 2P_{\rm L}^{\leftrightarrow}(b_+)-1
 \le \exp\!\left[-\tfrac12 c_0 L\,2^{-C_2 b_+/L}\right]
 \le \exp\!\left[-\tfrac12 c_0 L^{1-C_2\alpha_{\rm win}\ln 2}\right]=o(1).
\]
Monotonicity and Eq.~\eqref{eq:S1_sandwich} now give $F_{\rm S}^{\to}(b)\to1$ and $F_{\rm L}^{\leftrightarrow}(b)\to1/2$ uniformly on $[b_-,b_+]$ [main-text Eq.~(18)]. For $L=s^2$ the window contains $b_*=s^2$, giving main-text Eq.~(17). At bounded aspect ratio both fixed-target costs scale as $\Theta(s\ln s)$, so this argument gives no separation.

For $b\le b_+$ we have $F_{\rm L}^{\leftrightarrow}(b)\le F_{\rm L}^{\leftrightarrow}(b_+)$ and $F_{\rm S}^{\to}(b)\ge S_{\rm S}/2$. For $b\ge b_-$ we have $F_{\rm S}^{\to}(b)\ge F_{\rm S}^{\to}(b_-)$. These ranges cover all budgets, so with $[x]_+=\max(x,0)$,
\[
 \max_{0\le b\le N}\bigl[F_{\rm L}^{\leftrightarrow}(b)-F_{\rm S}^{\to}(b)\bigr]_+
 \le \max\!\left\{F_{\rm L}^{\leftrightarrow}(b_+)-S_{\rm S}/2,\ 1-F_{\rm S}^{\to}(b_-)\right\}\longrightarrow 0 .
\]

\subsection{Budget-driven reversals at finite size}\label{sec:S5_ordering}

To determine whether $\mathrm L$ has a small advantage outside the window, compare the strip exponents $\sigma_X$ and $\sigma_{\rm full}$ of the transposed spin and full-record phase channels (Proposition~\ref{prop:S4_rates}). The three intervals below correspond to main-text Fig.~4(b).

\begin{theorem}[At least two budget-driven orientation reversals]\label{thm:S5_double}
Fix any $0 < p_Z, r < 1/2$ for which the full channel at $m = 1/2$ lies in $\mathcal{O}_{\mathrm{full}}$, for example any $0 < p_Z, r \le 1/40$.
Then for every fixed $m < 1/2$ sufficiently close to $1/2$, with $p_X = 0$ or sufficiently small $p_X > 0$ depending on $m$, one has $\sigma_X < \sigma_{\mathrm{full}}$ and $\mathcal{D}_{\mathrm{Bob}}\cap\mathcal{O}_{\mathrm{full}}\cap\mathcal{O}_X$.
For any rectangle family with $s\to\infty$, $L/s\to\infty$, and $\gamma_L := \limsup_s (\ln L)/s < \sigma_X$, there exist constants $b_0, B_0, b_1 > 0$, depending on the channel and the gap $\sigma_X - \gamma_L$, such that for every fixed $f \in (m\sigma_X/\sigma_{\mathrm{full}}, 1)$ the following inequalities hold for all sufficiently large $s$.
\begin{enumerate}
  \item $0 \le b \le b_0 s \implies F_{\mathrm{L}}(0) > F_{\mathrm{S}}^{\leftrightarrow}(b)$.
  \item $B_0 s \le b \le b_1 N \implies F_{\mathrm{S}}^{\to}(b) > F_{\mathrm{L}}^{\leftrightarrow}(b)$.
  \item $b/N \ge f \implies F_{\mathrm{L}}^{\to}(b) > S_{\mathrm{S}} \ge F_{\mathrm{S}}^{\leftrightarrow}(b)$.
\end{enumerate}
\end{theorem}

For $L=s^2$, the gaps between these intervals lie at $b=\Theta(s)$ and $b=\Theta(N)$. Each contains at least one reversal. The uniform gap of Sec.~\ref{sec:S5_window} occupies only part of the middle interval.

\begin{proof}[Proof of Theorem~\ref{thm:S5_double}]
For the example $p_Z,r\le1/40$, a minimum-weight decoding failure requires a crossing with at least half of the crossing's bonds in error. A union bound over simple crossings gives $e_{\rm full}\le C H\sum_{j\ge W}(6\sqrt{(1/40)(39/40)})^j$ since there are at most $CH3^j$ paths of length $j$.
Write $X_s=\beta_X(L,s)$ and $X_L=\beta_X(s,L)$, so $S_{\rm S}=(1+X_s)/2$ and $S_{\rm L}=(1+X_L)/2$.

\emph{Low budgets.}
We take $p'=p_Z/2$ in Proposition~\ref{prop:S2_sim} together with the readout split of Sec.~\ref{sec:S9_width}. Near $m=1/2$, Alice's informative measured density $m(1-r)$ on $A_0$ and Bob's strengthened exact-reveal density $(1-m)(1-2p')$ on $B$ are uniformly subcritical. Thus Alice's arms on $A_0$ and Bob's cofacial correlations on the original layout $M$ decay uniformly on both lattices (Sec.~\ref{sec:S4_frustrated}), giving $\mathcal D_{\rm Bob}$, and a union bound combines the two failure probabilities after averaging over $M$. One choice of gap, cell size, flag rates and likelihood-ratio bound works throughout. For fixed $b_0>0$ and $b\le b_0s$, Eq.~\eqref{eq:S2_double_exp} gives
\[
 A_{\rm S}:=2P_{\rm S}^{\leftrightarrow}(b)-1
 \le C_1(1+L)e^{-c_1s}+\exp[-c_2s\,2^{-C_2 b_0}]
 \le C(1+L)e^{-as}
\]
with $a>0$ independent of $m$. The strict order test at $m=1/2$ also persists on a fixed box, so Proposition~\ref{prop:S3_O} gives a uniform positive lower bound on $\sigma_{\rm full}$ via Proposition~\ref{prop:S4_rates}.

At $p_X=0$, $2e_X$ is the measured crossing probability, giving $\mathcal O_X$ for $m<1/2$. At $m=1/2$ duality gives $2\bar e_X(\ell,\ell)\ge1/2$, allowing an exchange of rotated parities. For fixed $\ell$ this stays above $1/4$ nearby, hence $\sigma_X(m,0)\le\ell^{-1}\ln(4\ell)$ by Proposition~\ref{prop:S4_rates}. Thus $\sigma_X(m,0)\to0$. Choose $m$ with $\sigma_X<\min(\sigma_{\rm full},a)$. Both this inequality and spin order persist for small $p_X>0$ by finite-box continuity.

Proposition~\ref{prop:S4_rates} and $\gamma_L<\sigma_X$ give $1-S_{\rm S}=\tfrac12 L e^{-\sigma_X s+o(s)}$ and $1-S_{\rm L}=O(s e^{-\sigma_X L+o(L)})$. Since each layout has nonnegative phase bias and $S_M\le1$, Eq.~\eqref{eq:S1_css} yields
\[
 2F_{\rm S}^{\leftrightarrow}(b)\le S_{\rm S}+A_{\rm S},
 \qquad 2F_{\rm L}(0)\ge S_{\rm L}.
\]
Both $A_{\rm S}$ and $1-S_{\rm L}$ are $o(1-S_{\rm S})$. This proves the first strict inequality.

\emph{Intermediate budgets.}
Apply Eqs.~\eqref{eq:S2_R5} and~\eqref{eq:S2_R7} to the short orientation. For the long orientation $\ln s=o(L)$, so Eqs.~\eqref{eq:S9_absorb} and~\eqref{eq:S2_R7} apply. With $\mathcal B_o=2F_o/S_o-1$, these estimates give
\begin{equation}
  \mathcal{B}_{\mathrm{S}}^{\to}(b) \ge e^{-u}, \qquad \mathcal{B}_{\mathrm{L}}^{\leftrightarrow}(b) \le e^{-v}, \qquad
  u = C s e^{-c b/s}, \qquad v = c' L e^{-C' b/L}. \label{eq:S5_uv}
\end{equation}
All four constants are positive. Since $c/s>C'/L$ for all sufficiently large $s$, $u/v\le (C/c')s/L\to0$ uniformly on this range. Thus $e^{-u}-e^{-v}\ge c_1 e^{-u}\min(1,v)$ for a constant $c_1>0$.

Choose $g>0$ with $\gamma_L+3g<\sigma_X$. Choose $B_0>b_0$ large enough that $u\le gs$ at $b=B_0s$, and take $b_1>0$ small enough that $2C'b_1\le g$ and $b_1<m\sigma_X/\sigma_{\rm full}$. For $B_0s\le b\le b_1N$ we then have $v\ge c'L e^{-gs}$ and
\[
 e^{-u}-e^{-v}\ge c_2 e^{-2gs}
 \gg 2(1-S_{\rm S})=L e^{-\sigma_X s+o(s)} .
\]
Since $2F_{\rm S}^{\to}\ge S_{\rm S}(1+e^{-u})$ and $2F_{\rm L}^{\leftrightarrow}\le 1+e^{-v}$, this proves $F_{\rm S}^{\to}(b)>F_{\rm L}^{\leftrightarrow}(b)$ throughout the intermediate range.

\emph{High budgets.}
Choose $\sigma_X/\sigma_{\rm full}<\theta<1$ with $m\theta<f$. A width-$\lfloor\theta s\rfloor$ strip in $\mathrm L$ has $N_\theta=(\theta+o(1))N$ bonds on either lattice. The measured count in this strip is public and binomial of mean $mN_\theta$, so overflow at $b\ge fN$ has probability at most $e^{-c_3N}$ by Chernoff. Alice sends all strip outcomes whenever the count fits within $b$. Otherwise she sends nothing and Bob guesses fairly.
By Proposition~\ref{prop:S4_rates}, the strip's phase advantage is $\beta_{\mathrm{full}}(L, \lfloor\theta s\rfloor) = e^{-y}$ with $y = L e^{-\theta\sigma_{\mathrm{full}} s + o(s)}$, while $X_s = e^{-x}$ with $x = L e^{-\sigma_X s + o(s)}$ and $y/x\to 0$.
In particular $\beta_{\mathrm{full}}-X_s=e^{-y}(1-e^{-(x-y)})\ge c_4 e^{-y}\min(1,x)$. The growth assumption gives $x\to0$ and $\ln x=-o(L)$ since $L/s\to\infty$. By the Bell sandwich of Eq.~\eqref{eq:S1_sandwich}, $F_{\rm L}^{\to}\ge P_{\rm L}^{\to}-(1-S_{\rm L})$, and dropping the overflow layouts costs at most the overflow probability. Consequently
\[
 F_{\rm L}^{\to}(b)-S_{\rm S}
 \ge \tfrac12(\beta_{\mathrm{full}}-X_s)
       -(1-S_{\rm L})-e^{-c_3N}>0 ,
\]
since $1-S_{\rm L}=O(s e^{-\sigma_X L+o(L)})$. This proves the last comparison, including the upper bound $S_{\rm S}\ge F_{\rm S}^{\leftrightarrow}(b)$.

The same bounds quantify the improvement in the error exponent. For $L=s^2$, the strip protocol at $b\ge fN$ gives [main-text Eq.~(19)]
\[
 1-F_{\rm L}^{\to}(b)\le \tfrac12(1-e^{-y})+(1-S_{\rm L})+e^{-c_3 N},
 \qquad
 \frac{1-F_{\rm L}^{\to}(b)}{1-S_{\rm S}}
 \le e^{-(\theta\sigma_{\rm full}-\sigma_X)s+o(s)}\longrightarrow0.
\]
Conversely, for $b\le b_1N$, monotonicity and the intermediate-budget comparison give $F_{\rm L}^{\leftrightarrow}(b)\le F_{\rm L}^{\leftrightarrow}(\lfloor b_1N\rfloor)<S_{\rm S}$. Thus the minimum cost of exceeding the short orientation's spin ceiling is $\Theta(N)$, with or without feedback.
\end{proof}

\subsection{Measurement-driven reversal near percolation}\label{sec:S10_endpoints}

On the unrotated patch at $p_X=r=0$, measured paths help $\mathrm L$ recover the phase, while measured $\bar X$ crossings destroy the $\bar Z$ correlation in $\mathrm S$ [main-text Fig.~4(c)].

\begin{proposition}[Endpoint orientation reversal at a shared budget]\label{prop:S10_endpoints}
On an $s\times s^2$ patch set $\mathrm S=(s,s^2)$, $\mathrm L=(s^2,s)$, $p_Z=0.042$, $p_X=r=0$ and $b_*=s^2$. The limits as $s\to\infty$ are the same with and without feedback.
\begin{center}
\small
\begin{tabular}{@{}ccccc@{}}
\toprule
$m$ & $(S_{\rm S}, S_{\rm L})$ & $(P_{\rm S}(b_*), P_{\rm L}(b_*))$ & $(F_{\rm S}(b_*), F_{\rm L}(b_*))$ & $(F_{\rm S}(N), F_{\rm L}(N))$ \\
\midrule
$0.400$ & $(1, 1)$ & $(1, 1/2)$ & $(1, 1/2)$ & $(1, 1)$ \\
$0.500$ & $(1/2, 1)$ & $(1, 1)$ & $(1/2, 1)$ & $(1/2, 1)$ \\
\bottomrule
\end{tabular}
\end{center}
\end{proposition}

\begin{proof}[Proof of Proposition~\ref{prop:S10_endpoints}]
\emph{Uniform reduction.}
For $0.400\le m\le0.500$, $0\le r\le0.010$ we have $\bar q=mr+(1-m)p_Z\le0.0292<0.059896$ and $m\ge0.280$. Corollary~\ref{cor:S3_thresholds}(1) transfers the first row of Table~\ref{tab:S3_coin_phase} here, so Proposition~\ref{prop:S3_O} makes both full-record phase errors vanish uniformly and a width-$\lfloor s/2\rfloor$ strip in $\mathrm S$ gives $1-P_{\rm S}^\to(b_*)=o(1)$.

In $\mathrm L$ a measured crossing must traverse $s$ independent squares, each with probability at most $1/2$ (Lemma~\ref{lem:S10_Kret_tail}). Thus $1-S_{\rm L}\le2^{-s-1}$. Full disclosure reaches both ceilings up to $o(1)$ and Eq.~\eqref{eq:S1_sandwich} gives in both models
\[
 (F_{\rm S}(b_*),F_{\rm L}(b_*))=(S_{\rm S},P_{\rm L}(b_*))+o(1).
\]

\emph{Endpoints at perfect readout.}
At $m=0.400$, $\mathcal O_X$ gives $S_{\rm S}\to1$. With $\mathcal D_{\rm Bob}$ from Sec.~\ref{sec:S4_frustrated}, Sec.~\ref{sec:S5_window} gives $P_{\rm L}^{\leftrightarrow}(b_*)\to1/2$.

At $m=1/2$, each of $s$ independent squares in $\mathrm S$ has a measured $\bar X$ crossing with probability $1/2$. Such a crossing destroys the $\bar Z$ correlation ($S_M=1/2$) and its parity gives the phase in one bit. The chance of a crossing in these squares is $1-2^{-s}$, so $S_{\rm S}\to1/2$, $P_{\rm S}^\to(1)\to1$, and $F_{\rm S}(1)\to1/2$. In $\mathrm L$, $n_{\rm eff}=s$ and Theorem~\ref{thm:S10_critical_cost} gives $P_{\rm L}^\to(b_*)\to1$ since $s\ln s=o(b_*)$.
\end{proof}

Since $F_{o,M}(b_*)$ is independent of $m$, $F_o(b_*)$ is polynomial in $m$ at fixed $s$. Proposition~\ref{prop:S10_endpoints} thus implies a crossing in $(0.400,0.500)$ for all large $s$ in either model.

\paragraph*{Two crossover scales.}
At $r=p_X=0$, let $m_s=1/2-\zeta_s\to1/2$ ($\zeta_s\ge0$) and $L_{{\rm perc},s}=L_{\rm perc}(\zeta_s)$ as in Sec.~\ref{sec:S10_setup}. Write $x_s\ll y_s$ for $x_s/y_s\to0$. In $\mathrm L$, $n_{\rm eff}=s^2/\min(s,L_{{\rm perc},s})\ge s$. The fixed-accuracy phase cost $\Theta(n_{\rm eff}\ln s)$ of Theorem~\ref{thm:S10_critical_cost} gives $P_{\rm L}^{\leftrightarrow}(b_*)\to1/2$ for $L_{{\rm perc},s}\ll\ln s$ and $P_{\rm L}^\to(b_*)\to1$ for $L_{{\rm perc},s}\gg\ln s$ at $b_*=s^2$.

In $\mathrm S$, $S_{\rm S}=1-q_s/2$ where $q_s$ is the probability of a measured bottom-to-top dual crossing. When $s/L_{{\rm perc},s}\gg\ln s$, unwiring the bottom row and applying Lemma~\ref{lem:S10_box_exit} to that segment gives $q_s\le C(1+s^2/L_{{\rm perc},s})^2e^{-cs/L_{{\rm perc},s}}=o(1)$.

For $s/L_{{\rm perc},s}\ll\ln s$, including $L_{{\rm perc},s}=\infty$, set $r_0=\lfloor\min(s,L_{{\rm perc},s})/8\rfloor$. In each square channel, stack $r_0\times2r_0$ rectangles at stride $r_0$, shortening the final stride if needed. Join measured vertical crossings by horizontal crossings in the overlaps and trim at the last bottom departure and first top arrival. By \hyperref[step:S4_box]{Step~1} of Sec.~\ref{sec:S4_nearcrit} and FKG, each channel succeeds with probability at least $ce^{-Cs/L_{{\rm perc},s}}$. Independence gives
  \begin{equation}
    1 - q_s \le \exp\bigl[-c s\, e^{-C s / L_{{\rm perc},s}}\bigr] \to 0 \qquad (s / L_{{\rm perc},s} \ll \ln s), \label{eq:S10_qs_collapse}
  \end{equation}
so $S_{\rm S}\to1/2$. Both fidelities tend to one for $\ln s\ll L_{{\rm perc},s}\ll s/\ln s$ [main-text Sec.~V.C, Eq.~(20) and Fig.~4(c)].

\paragraph*{Existence of the intermediate regime.}
Take $L=2^{\lfloor(\log_2s)/2\rfloor}\asymp\sqrt{s}$. Continuity of $\widehat F_L$ between $\widehat F_L(0)=0$ and $\widehat F_L(1/2)>2\epsilon_0$ gives $m_s$ with $\widehat F_L(m_s)=\epsilon_0$. Since $\widehat F_L(m)\to0$ at each fixed $m<1/2$, monotonicity gives $m_s\to1/2$. If $L_{{\rm perc},s}/L\to0$ on a subsequence, Lemma~\ref{lem:S10_box_exit} on the tilted grid forces $\widehat F_L(m_s)\to0$. Conversely, starting at $L$ uses only $\widehat F_L(m_s)\le\epsilon_0$ and gives $\widehat F_{AL}(m_s)<\epsilon_0$ for fixed large dyadic $A$, so $L_{{\rm perc},s}\asymp L$.

These limits extend to sufficiently small or large multiples of each scale. For the first, use Eq.~\eqref{eq:S10_bias_tail} and Sec.~\ref{sec:S10_grids} with $n_{\rm eff}\ge s$. Crossover constants, shapes, and the number of finite-size crossings remain open.

\paragraph*{Noisy readout at the threshold.}
At $(m,r)=(0.500,0.010)$ the limiting spin ceilings and full-record fidelities are both $(1/2,1)$. In $\mathrm L$, $(1-m)(1-2p_Z)=0.458<1/2$ implies $\mathcal D_{\rm Bob}$, so a fixed phase target $1/2<P_*<1$ costs $\Theta(s^2\ln s)$ bits (Sec.~\ref{sec:S9_width}). Thus $P_{\rm L}^{\leftrightarrow}(b_*)\to1/2$ and both fidelities at $b_*$ tend to $1/2$.

\subsection{Finite-size comparison near percolation}\label{sec:S9_finite}

\begin{figure}[htbp]
  \centering
  \includegraphics[width=0.94\linewidth]{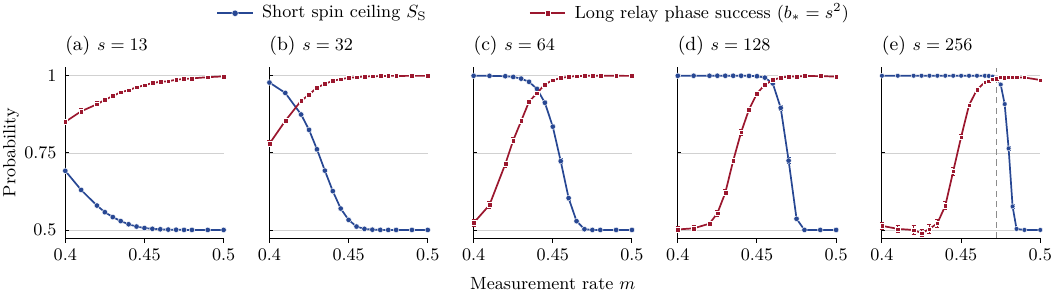}\vspace{-4pt}
  \caption{Finite-size comparison on unrotated $s\times s^2$ patches at $p_Z=0.042$, $p_X=r=0$, and one-way budget $b_*=s^2$. Blue circles show the spin ceiling $S_{\rm S}=1-q_s/2$. Red squares show the phase success of the relay in $\mathrm L$, which exceeds its Bell fidelity by at most $2^{-s-1}$. Error bars show $\pm 1.96$ standard errors across layouts. Lines guide the eye. The dashed line in~(e) marks the measurement rate $m=0.4725$ used for independent confirmation.}
  \label{fig:S9_finite}
\end{figure}

The intermediate regime in main-text Eq.~(20) lies between the scales $\ln s$ and $s/\ln s$ in $L_{\rm perc}$. Both scales correspond to measurement rates approaching $1/2$ as $s$ grows. Figure~\ref{fig:S9_finite} compares the spin ceiling $S_{\rm S}$ with the phase success of a one-way relay in $\mathrm L$ at budget $b_*=s^2$. Throughout this comparison, $p_Z=0.042$ and $p_X=r=0$.

At $s=13$ and $m=0.400$, measured $\bar X$ crossings occur in about $62\%$ of the layouts. They reduce $S_{\rm S}$ to about $0.69$, below the fidelity attained by the relay in $\mathrm L$. This reverses the large-$s$ ordering of Proposition~\ref{prop:S10_endpoints}. At the same measurement rate, $S_{\rm S}$ is already close to one by $s=64$, while the relay's phase success has fallen to about $0.52$. At $s=128$ and $256$, the rise in phase recovery in $\mathrm L$ precedes the drop in $S_{\rm S}$, and both features shift toward $m=1/2$. The independent tests below establish Bell fidelities above $97\%$ in both orientations at $s=256$ and $m=0.4725$. The spin ceiling bounds the optimal fidelity in $\mathrm S$ from above. Subtracting $2^{-s-1}$ from the relay's phase success bounds $F_{\rm L}^\to(b_*)$ from below, so the intersection of the two curves need not locate the optimal reversal.

\paragraph*{One-way relay protocol.}
By the syndrome-assisted simulation in the proof of Theorem~\ref{thm:S1_css}, a relay with phase success $P_{o,M}^{\rm rel}$ on layout $M$ attains Bell fidelity $S_{o,M}P_{o,M}^{\rm rel}$ in orientation $o$. On a patch of logical distances $(H,W_{\rm full})=(d_X,d_Z)$, the relay uses only the leftmost substrip of height $H$ and width $W=\min\{56,W_{\rm full}\}$, keeping the wired terminal rows at $y=0$ and $y=H$. In $\mathrm S$, a measured $\bar X$ crossing anywhere on the full patch takes precedence over the relay. Alice then sends its parity, using a fixed public rule to choose among crossings. Contracting all measured dual bonds in the substrip merges each measured connected component into a vertex while keeping parallel retained bonds between distinct components. At $r=0$, the measured signs determine all relative spins within a component. Alice and Bob fix a reference vertex and a spanning tree in each component using the public layout $M$. For each selected path, Alice sends the product of the measured signs along its lift to the original graph. Bob combines this single parity bit with the retained signs in his simulated record. If the terminals belong to the same measured component, Alice sends the parity of a fixed measured crossing, recovering the phase exactly.

Otherwise set $J=\max\{1,\operatorname{round}(H/21)\}$. For each nonterminal component, let $\bar y\in[1,H-1]$ be the mean row of its dual vertices and $d$ the number of retained bonds to other components, counting parallel bonds separately. Assign the component to bin $j=\operatorname{round}(x)$, where $x=J\bar y/H$. In each nonempty interior bin $1\le j<J$, choose the component maximizing $d/[1+4(x-j)^2]$, resolving ties by a fixed public rule. The anchors, ordered by bin index between the two terminals, define $n\le J\le b_*$ segments. Within each segment, we repeatedly find a shortest path by breadth-first search and remove its retained bonds, stopping after $121$ paths or when no path of length at most $50$ remains. If any segment admits no such path, Alice sends nothing and Bob guesses the phase uniformly.

Within each segment, the extracted paths share no retained bonds, so their vote errors are independent conditional on $M$. A path of $K$ retained bonds has error probability $(1-v^K)/2$ with $v=1-2p_Z=0.916$, and convolving these Bernoulli laws gives the majority error of each odd prefix. For each segment, we retain the odd prefix with the smallest majority error among the paths allocated to it. We initially allocate one path per segment. Each additional pair goes to the eligible segment with the largest remaining majority error. Allocation stops when fewer than two bits remain, no segment admits another pair, or the largest eligible error falls below $10^{-8}/n$. Alice sends one parity bit per path in the selected prefixes, using at most $b_*$ bits, and Bob multiplies the segment majority signs, canceling intermediate reference spins. Different segments may share retained bonds; we draw each bond's phase flip once per noise realization, preserving the correlations between segments. The strip width and nominal bin spacing are fixed independently of $m$, in contrast to Sec.~\ref{sec:S10_grids}. At $s=256$, the phase success of this fixed-width protocol decreases slightly near $m=1/2$ [Fig.~\ref{fig:S9_finite}(e)].

\paragraph*{Sampling and certified bounds.}
In Fig.~\ref{fig:S9_finite}, $S_{\rm S}=1-q_s/2$ is estimated from $16{,}384$, $8{,}192$, $4{,}096$, $2{,}048$, and $4{,}096$ independent layouts at $s=13,32,64,128,256$, respectively, coupling thresholds across $m$ on each layout. The $\mathrm L$ scan uses $160$ independent layouts per rate for $s\le 128$ and $84$ for $s=256$, with $64$ independent phase-flip realizations per layout and random seeds reused across $m$. For certified lower bounds at fixed $(s,m)$, we use $F_{\rm L}^\to(b_*)\ge 1-e_{\rm L}-2^{-s-1}$ in $\mathrm L$, where $e_{\rm L}$ is the mean relay phase error and $1-S_{\rm L}\le 2^{-s-1}$ from Sec.~\ref{sec:S10_endpoints}. In $\mathrm S$, let $e_{{\rm S},M}$ denote the phase error of the width-$56$ strip relay on layout $M$, whether or not the full $s\times s^2$ patch contains a measured $\bar X$ crossing. If such a crossing exists, Alice sends its parity and the Bell fidelity is $1/2$; otherwise the spin is recovered exactly and Alice uses the strip relay. Because $\tfrac12\ind_{\rm cross}+(1-\ind_{\rm cross})(1-e_{{\rm S},M})\ge 1-\tfrac12\ind_{\rm cross}-e_{{\rm S},M}$ on every layout, averaging gives $F_{\rm S}^\to(b_*)\ge 1-q_s/2-e_{\rm S}$ with $e_{\rm S}=\E_M[e_{{\rm S},M}]$, so $q_s$ and $e_{\rm S}$ can be estimated on separate layout samples.

Under the sampling assumptions of Sec.~\ref{sec:S7_numerical}, five prespecified one-sided bounds are evaluated on confirmation samples independent of the scan. At $(s,m)=(13,0.400)$, $3{,}075$ of $8{,}192$ layouts in $\mathrm S$ have no measured crossing. The relay in $\mathrm L$ makes $40{,}315$ phase errors over $4{,}096$ layouts with $64$ noise realizations each, and its largest observed message contains $134$ bits, below the budget of $169$. At $(s,m)=(256,0.4725)$, $33$ of $2{,}048$ layouts in $\mathrm S$ contain a measured crossing, while independent relay tests give no phase errors in $2{,}048\times 64$ trials in $\mathrm S$ and $204$ errors in $448\times 64$ trials in $\mathrm L$. Their largest observed messages contain $684$ and $65{,}101$ bits, respectively, within the $65{,}536$-bit budget. Each layout contributes one observation $X\in[0,1]$: the noncrossing indicator at $s=13$, the crossing indicator at $s=256$, or the fraction of phase errors in $64$ noise realizations. For mean $p=\E X$, convexity gives $\E e^{tX}\le 1-p+pe^t$ for $t<0$~\cite{Hoeffding1963}. Given $n$ independent layouts with sample mean $\hat p<1$, solving
\[
  n\bigl[\hat p\ln(\hat p/u)+(1-\hat p)\ln\bigl((1-\hat p)/(1-u)\bigr)\bigr]=\ln 100
\]
for $u\in(\hat p,1)$, with $0\ln 0=0$, gives a one-sided $99\%$ upper confidence bound on $p$. A union bound over the five limits yields simultaneous $95\%$ bounds:
\[
\begin{aligned}
  (s,m)=(13,0.400):\quad & F_{\rm S}^{\leftrightarrow}(N)\le S_{\rm S}<0.696,\qquad F_{\rm L}^{\to}(b_*)>0.828,\\
  (s,m)=(256,0.4725):\quad & F_{\rm S}^{\to}(b_*)>0.984,\qquad F_{\rm L}^{\to}(b_*)>0.973.
\end{aligned}
\]
At $s=13$, the one-way relay in $\mathrm L$ outperforms even full disclosure in $\mathrm S$. At $s=256$, both orientations exceed $97\%$ Bell fidelity with $s^2$ bits.

\FloatBarrier

%% file: supp/sec10_rotated_cost.tex
\section{Target-driven cost reversal on the rotated \texorpdfstring{$3\times 6$}{3x6} patch}\label{sec:S6_rotated_cost}

On a finite patch, changing the target fidelity can reverse which orientation costs less [main-text Sec.~V.D and Fig.~5]. We enumerate all $2^{18}$ layouts on the rotated $3\times6$ patch. Achievable one-way protocols and upper bounds allowing feedback give
\[
 F_o^{\rm lo}(b)\le F_o^{\to}(b)\le F_o^{\leftrightarrow}(b)\le F_o^{\rm hi}(b).
\]
To convert these into cost bounds, define
\[
 c_o^-(F_*)=\min\{b:F_o^{\rm hi}(b)\ge F_*\},\qquad
 c_o^+(F_*)=\min\{b:F_o^{\rm lo}(b)\ge F_*\},
\]
with $\min\varnothing=\infty$. Then $c_o^-\le C_o^{\leftrightarrow}\le C_o^{\to}\le c_o^+$. Thus $c_w^+<c_v^-$ certifies that orientation $w$ costs less even if only $v$ has feedback; this strict inequality can hold even when the exact cost of $v$ remains bracketed between $c_v^-$ and $c_v^+$.

\subsection{Geometry and the exact phase bias}

In the coordinates of Sec.~\ref{sec:S1_rotated}, we take $(H,W,\epsilon)=(3,6,0)$ for the short orientation $\mathrm S$, where columns support logical $\bar X$, rows support logical $\bar Z$, and Eq.~\eqref{eq:S1_rot_individual} yields ten $X$ checks and seven $Z$ checks. The long orientation $\mathrm L$ exchanges the check types and logical boundaries on the same $18$ cells, giving $(d_X,d_Z)=(6,3)$, which is equivalent to transposing the grid and flipping $\epsilon$. Reflecting the vertical coordinate via $y\mapsto3-y$ identifies the two checkerboard parities.

With the layout $M$, destructive $X$ basis, and independent rates $(p_X,p_Z,r)=(0.01,0.04,0.03)$ held fixed, Theorem~\ref{thm:S1_css} gives
\[
 F_o(b)=\E_M\bigl[S_{o,M}P_{o,M}(b)\bigr]
 =\sum_{M} m^{|M|}(1-m)^{18-|M|} S_{o,M}P_{o,M}(b),
 \qquad o\in\{\mathrm{S},\mathrm{L}\},
\]
for either communication model. We evaluate $S_{o,M}$ as the zero-bit phase-recovery probability in the opposite orientation with $M$ erased and flip rate $p_X$ on $B=M^c$. Because $r\ne p_Z$, even $P_{o,M}(18)$ varies with $M$, so the product is averaged over layouts before comparison.

\paragraph*{Signed-mass Fourier formula for $r\ne p_Z$.}
For fixed $o,M$, let $A$ be the full-rank $d\times18$ matrix of $X$ checks, $d=10$ or $7$, and $R=2^d$. For logical $x$ set $v_j=x\oplus A^{\mathsf T}j$. In Sec.~\ref{sec:S1_css}, $u$ is uniform on $\ker A$, $T=x\cdot u$ and $Y=u\oplus e$, with flip rates $r$ on $M$ and $p_Z$ on $B$. Define
\[
 G(s)=\sum_{j\in\F^d}(-1)^{j\cdot s}(1-2r)^{|v_j\cap M|}(1-2p_Z)^{|v_j\cap B|},
 \qquad s\in\F^d.
\]
Using $\ind_{\{u\in\ker A\}}=R^{-1}\sum_{j\in\F^d}(-1)^{j\cdot Au}$ and substituting $u=y\oplus e$, the joint signed mass of a full observed word $y\in\F^{18}$ is
\[
 \Delta(y):=\E\bigl[(-1)^T\ind_{\{Y=y\}}\bigr]
 =2^{-18}\sum_{e\in\F^{18}}\pr(e)\sum_{j\in\F^d}(-1)^{v_j\cdot(y\oplus e)}
 =2^{-18}(-1)^{x\cdot y}G(Ay),
\]
by independence of the errors. For classes $g$ of words indistinguishable to Bob after a deterministic exchange, optimal success is $(1+\sum_g|\sum_{y\in g}\Delta(y)|)/2$. Grouping by $y_B$ gives $P_{o,M}(0)$. Singleton classes give full-record bias $R^{-1}\sum_s|G(s)|$ since each syndrome has $2^{18-d}$ preimages.

\subsection{Protocols at one and two bits}

\paragraph*{Achievable protocols.}
For $M=\varnothing$, Bob already holds the full record and zero bits achieve full disclosure. For nonempty $M$, at one bit Alice sends $w\cdot y_M$. For each $y_B$ the signed message masses obey $|a_0|+|a_1|=\max(|a_0+a_1|,|a_0-a_1|)$. The difference vanishes unless $w=v_j|_M$ for some $j$; we evaluate this difference by a Walsh--Hadamard transform on cosets of $\operatorname{im}A_M$ and maximize over $w$, including zero. At two bits we maximize over $i\in M$, sending $y_i$ together with the best parity on $M\setminus\{i\}$ under the original $G$ and readout rate $r$. Because $y_i$ and the restriction of any one-bit parity string to $M\setminus\{i\}$ reconstruct the original parity message, this two-bit family includes the best one-bit parity protocol. Both parties know the encoding from $M$.

\paragraph*{Feedback.}
After fixing the protocol coins by Theorem~\ref{thm:S1_css}, any message sent last by Bob is redundant. In a two-bit protocol, if Alice speaks first Bob can omit his second bit, whereas if Bob speaks first Alice can send both of her possible one-bit replies and let Bob select locally. Thus for $b\le2$ both communication models have identical phase success and Bell fidelity, so optimizing a partition of $\F^{|M|}$ into at most $q=2^b$ parts suffices. At $b=3$ an adaptive protocol tree can have four distinct Alice replies, so this reduction does not extend to $b\ge3$.

\subsection{Upper bounds and higher budgets}

\paragraph*{Free-disclosure upper bounds and coset counting.}
For $b=1,2$, we choose $K\subseteq M$ of size $k=|K|\le3$ and set $J=M\setminus K$. Disclosing $Y_J$ to Bob for free and allowing Alice to choose a partition of $\F^k$ conditional on $Y_J$ upper-bounds $\beta_{o,M}^{\leftrightarrow}(b)=2P_{o,M}^{\leftrightarrow}(b)-1$, reducing to full disclosure when $k\le b$. For $q=2$, fixing the label of zero leaves at most $128$ partitions, evaluated via Gray-code updates. For $q=4$ and $k=3$, refinement can only increase the sum of absolute masses, leaving $S(8,4)=1{,}701$ unordered four-part partitions.

Write $C,E,D$ for the images of $A_K,A_J,A_B$, respectively. Set $h=A_Jy_J$ and $g_z(a)=(-1)^{x_K\cdot a}G(z\oplus A_Ka)$. Up to a common sign, $\Delta(a,y_J,y_B)=2^{-18}g_{h\oplus A_By_B}(a)$. Each $h\in E$ has $2^{|J|}/|E|$ preimages and each $z\in h\oplus D$ has $2^{|B|}/|D|$. Define
\[
 B_q(h):=\max_{\pi:\,|\pi|\le q}\ \sum_{z\in h\oplus D}\sum_{P\in\pi}\left|\sum_{a\in P}g_z(a)\right|.
\]
Alice knows $y_J$ but not $y_B$, so she maximizes separately for each $h$ after summing over $z$. The enhanced bias is $\sum_{h\in E}B_q(h)/(2^k|D||E|)$. Translation by $D$ preserves the summation coset. Translation by $A_Ka_0\in C$ merely relabels $a$ and changes a common sign. Thus $B_q$ is constant on cosets of $D+C$. Full row rank of the full check matrix $A$ gives $E+D+C=\F^d$ without any rank assumption on $A_B$, so $E$ samples those cosets uniformly. Averaging over $\F^d$ and grouping by $D$ gives
\[
 \beta_{o,M}^{\leftrightarrow}(b)
 \le \frac{1}{R2^k}\sum_{[h]\in\F^d/D} B_q(h).
\]

When $|M|\le3$, taking $K=M$ yields exact one- and two-bit optima for both bounds. When $|M|\ge4$, we select $K$ maximizing $P_{o,K}(18)-P_{o,K}(b)$ by subset-maximum dynamic programming, using $k=2,3$ for $q=2$ and $k=3$ for $q=4$. Ties are broken in favor of the largest mask $\sum_{(x,y)\in K}2^{6y+x}$, with zero-based column $x$ and row $y$ on the original $3\times6$ grid. For $q=4$ and $4\le|M|\le6$ we also minimize the bound over all triples. The one-bit upper bound is capped by the two-bit and full-record bounds, while for $b\ge3$ we use full disclosure as the upper bound.

\paragraph*{Three-bit linear messages and higher-budget recursion.}
At three bits and $4\le|M|\le6$, covering $30{,}192$ layouts per orientation, Alice can send the coset of $y_M$ modulo a dimension-$(|M|-3)$ kernel $\mathcal K$. Reduced-row-echelon bases enumerate $15$, $155$, and $1{,}395$ kernels for the three sizes, respectively. Counting each coset $|\mathcal K|$ times and each syndrome $2^{18}/R$ times gives
\[
 \beta_{\mathcal K}=\frac{1}{|\mathcal K|}\sum_{y_B\in\F^{|B|}}\sum_{a\in\F^{|M|}}\left|\sum_{u\in \mathcal K}\Delta(a\oplus u,y_B)\right|
 =\frac{1}{R|\mathcal K|}\sum_{s\in\F^d}\left|\sum_{u\in \mathcal K}(-1)^{x_M\cdot u}G(s\oplus A_Mu)\right|.
\]
We set $\ell_3^{\rm lin}(M)=(1+\max_{\mathcal K}\beta_{\mathcal K})/2$ on these layouts and zero elsewhere, take $\ell_2(M)$ to be the exact optimum when $|M|\le3$ and the raw-bit-plus-parity score otherwise, and for $3\le b\le18$ set $\ell_b(M)=P_{o,M}(18)$ when $|M|\le b$ and otherwise
\[
 \ell_3(M):=\max\Bigl\{\ell_2(M),\ \max_{i\in M}\ell_2(M\setminus\{i\}),\ \ell_3^{\rm lin}(M)\Bigr\},
 \qquad
 \ell_b(M):=\max\Bigl\{\ell_{b-1}(M),\ \max_{i\in M}\ell_{b-1}(M\setminus\{i\})\Bigr\}\quad(b\ge 4),
\]
capped at full disclosure in rounded arithmetic. To realize the recursion term on $M\setminus\{i\}$, Alice sends $y_i$ and Bob flips that bit with probability $(p_Z-r)/(1-2r)=1/94$, which is valid because $r<p_Z$ and raises the crossover rate to $r+(1-2r)/94=p_Z$. This simulates a retained report for the remaining $(b-1)$-bit phase protocol without altering the two-bit raw-bit rate $r$ above or the original spin factor $S_{o,M}$, so $P_{o,M}^\to(b)\ge\ell_b(M)$.

\subsection{Certified costs and rounding errors}\label{sec:S6_costs}

\paragraph*{Rounding control.}
For both orientations and $b=0,\ldots,18$, we floor the exact Fourier weights for phase and spin at scale $2^{36}$, changing each $G(s)$ by at most $R2^{-36}$. Grouping signed masses and maximizing in the recursion preserve the resulting $\ell_1$ bound on bias, so each success probability changes by at most $R2^{-37}$, while integer division in the upper and rank-three bounds adds at most $1/(R2^{37})$. Because $R_{\rm S}+R_{\rm L}=1{,}152$, the product error per layout stays below $8.4\times10^{-9}$. Summing the integer numerators over $|M|=j$ yields $A_j$ with denominator $2^{91}$, and we reserve $10^{-7}$ for channel error in each average $p(m)=2^{-91}\sum_j A_jm^j(1-m)^{18-j}$.

We partition $(0,1/2]$ into $10{,}000$ strips $((i-1)h,ih]$ of width $h=1/20{,}000$. Because the checked Bernstein coefficients $c_j=A_j/[\binom{18}{j}2^{91}]$ lie in $[0,1]$, $|\Delta^2 c_j|\le2$ and $|p''|\le2\cdot18\cdot17=612$, bounding the linear-interpolation error by $612h^2/8=1.9125\times10^{-7}$. Strip endpoints are evaluated in exact integer arithmetic, rounded outward to $10^{-9}$, and padded by $2.92\times10^{-7}$ across strips or $10^{-7}$ at single points.

An independent implementation at scale $2^{39}$ uses different rounding rules, generator orderings, logical representatives, and enumeration procedures, sharing only the CSS decomposition and selected subsets $K,\mathcal K$, and agrees within $2.1\times10^{-11}$ per layout. General nonlinear protocols at $b\ge3$ are not enumerated. Exact-integer Horner checks verify disjoint coverage, endpoint inequalities, and witness leads across all $384{,}190$ rectangles of main-text Fig.~5(b), as well as the point bounds below.

\paragraph*{Attainable cost reversal at $m=0.16$.}
\begin{center}
\begin{tabular}{@{}rcccc@{}}
\toprule
$b$ & $F_{\rm S}^{\rm lo}(b)$ & $F_{\rm S}^{\rm hi}(b)$ & $F_{\rm L}^{\rm lo}(b)$ & $F_{\rm L}^{\rm hi}(b)$ \\
\midrule
0  & $0.915044279$ & $0.915044480$ & $0.832851660$ & $0.832851861$ \\
1  & $0.924215367$ & $0.925769215$ & $0.909182551$ & $0.915367743$ \\
2  & $0.927057328$ & $0.927906175$ & $0.933858513$ & $0.941351675$ \\
3  & $0.927885532$ & $0.928183509$ & $0.943934727$ & $0.947270359$ \\
4  & $0.928084685$ & $0.928183509$ & $0.946197994$ & $0.947270359$ \\
18 & $0.928183308$ & $0.928183509$ & $0.947270158$ & $0.947270359$ \\
\bottomrule
\end{tabular}
\end{center}
At $F_*=0.920$, the bounds at zero and one bit for $\mathrm S$ and at one and two bits for $\mathrm L$ give $(C_{\rm S},C_{\rm L})=(1,2)$. The higher target $0.928$ lies just below $F_{\rm S}(18)\simeq0.92818$. Two bits still suffice for $\mathrm L$, while $F_{\rm S}^{\rm hi}(2)<0.928<F_{\rm S}^{\rm lo}(4)$. The three-bit bounds straddle this target, leaving $C_{\rm S}\in\{3,4\}$.

At one bit $\mathrm S$ leads by at least $0.8847$ percentage points. At two bits $\mathrm L$ exceeds even the spin ceiling of $\mathrm S$,
\[
 F_{\rm L}^{\to}(2)\ge0.933858513>0.932848468\ge S_{\rm S}\ge F_{\rm S}(18).
\]
The same enumeration illustrates why the layout-averaged fidelity in main-text Sec.~II.B need not equal the product of the marginal means: at full disclosure, $(S_{\rm S},S_{\rm L})\simeq(0.932848,0.997598)$ and $(P_{\rm S}(18),P_{\rm L}(18))\simeq(0.995024,0.949558)$ give $S_oP_o(18)>F_o(18)$ in both orientations.

\paragraph*{Exact cost reversal at $m=0.147$.}

Keeping the patch and noise rates fixed, we obtain
\[
\begin{aligned}
 F_{\rm S}^{\rm hi}(0)&=0.924748982, & F_{\rm S}^{\rm lo}(1)&=0.932893041,\\
 F_{\rm S}^{\rm hi}(2)&=0.935983244, & F_{\rm S}^{\rm lo}(3)&=0.936005339,\\
 F_{\rm L}^{\rm hi}(1)&=0.918655146, & F_{\rm L}^{\rm lo}(2)&=0.936459351.
\end{aligned}
\]
These six bounds certify $(C_{\rm S},C_{\rm L})=(1,2)$ at $F_*=0.930$ and $(C_{\rm S},C_{\rm L})=(3,2)$ at $F_*=0.936$, establishing an exact cost reversal with a three-bit margin of $5.339\times10^{-6}$.

\paragraph*{Cost and attainability at $m=0.40$.}
For the two targets marked at $m=0.40$ in main-text Fig.~5(b), the enumeration gives
\[
 F_{\rm L}(0)\le0.602101456<0.61<0.623791717\le F_{\rm S}(0),\quad
 F_{\rm S}(18)\le S_{\rm S}\le0.687981577<0.75<0.806342992\le F_{\rm L}^{\to}(1).
\]
Thus $C_{\rm L}=1$ for $0.61\le F_*\le0.75$. At $F_*=0.682$ the bounds $F_{\rm S}^{\rm hi}(1)=0.681022160$ and $F_{\rm S}^{\rm lo}(4)=0.682662054$ give $2\le C_{\rm S}\le4$.

The same reversal holds for $0.395\le m\le0.407$. Across the $240$ strips in this interval, outward rounding gives $F_{\rm L}(0)<0.608$, $F_{\rm S}(0)>0.614$, $F_{\rm S}(18)<0.691$, and $F_{\rm L}^{\to}(1)>0.802$. Thus $(C_{\rm S},C_{\rm L})$ equals $(0,1)$ at $0.61$ and $(\infty,1)$ at $0.75$ throughout the interval, including its left endpoint by continuity.

\paragraph*{Location in the bulk phase diagram.}
Under the sampling assumptions of Sec.~\ref{sec:S7_numerical}, the transfer bounds of Sec.~\ref{sec:S7_transfer} place this interval in Phase~I. For Bob's record, applying Eq.~\eqref{eq:S7_twosided_DB} to the annulus test at $(m_0,p_0)=(0.40,0.0345)$ in Table~\ref{list:S6_bob} gives $\mathcal D_{\rm Bob}$. The right-hand side is smallest at $m=0.395$, where it exceeds $0.85959$, while $x=(1-2p_Z)^2=0.8464$.
For the full record, we add independent flips to Alice's reports to obtain a uniform error rate of $0.04$. This channel has $J(t)=x/(1-xt)$. Taking the matching test at $(m_0,r_0,p_0)=(0.10,0.01,0.1065)$ in Table~\ref{list:S6_full} as the reference, $J(t)-J_0(t)$ has positive denominator and numerator $0.1929279-0.18917570856t>0$ for $0\le t<1$. This proves $\mathcal O_{\rm full}$ for the uniform channel and hence for the original record.

\paragraph*{Reading the cost map in main-text Fig.~5(b).}
Partitioning the $10{,}000$ strips in $m$ at all breakpoints $F_o^{\rm lo}(b),F_o^{\rm hi}(b)$ gives $384{,}190$ rectangles $(m_{\rm a},m_{\rm b}]\times(F_{\rm a},F_{\rm b}]$ (edges plotted by closure). For $c_w^+<c_v^-$, shading gives $100[F_w^{\rm lo}(b_w)-F_v^{\rm hi}(b_w)]$\,pp at $b_w=c_w^+$, interpolating linearly at $0,0.5,1,2,5,10$\,pp. The main panel samples pixel centers and can miss sub-pixel bands. The inset uses the pointwise partition at $m=0.16$ over $F_*\in[0.916,0.932]$.

\paragraph*{Stability of the cost bounds near $m=0.16$ and $r=0.03$.}
Couple readout errors at $r,r'$ using the same independent uniform draw on each measured bond. With all other inputs and coins fixed, a protocol gives identical outputs unless a report changes. Averaging over $|M|\sim\mathrm{Bin}(18,m)$ and optimizing over protocols in either model gives
\[
 |F_o(b;m,r')-F_o(b;m,r)|\le 1-(1-m|r'-r|)^{18}\le18m|r'-r|.
\]
At $r=0.03$ the six inequalities certifying the $m=0.16$ cost bounds at $F_*=0.920$ and $0.928$ have minimum margins of $28{,}747$, $61{,}185$, $52{,}031$ and $19{,}559$ in units of $10^{-9}$ on the four successive strips covering $0.1599\le m\le0.1601$, including rounding and interpolation errors. Continuity covers the left endpoint. For $|r-0.03|\le5\times10^{-6}$ the shift is at most $14{,}409\times10^{-9}$, so all six inequalities persist throughout this rectangle.

\FloatBarrier